\documentclass{article}
\usepackage{arxiv}
\usepackage[T1]{fontenc}
\usepackage{mathptmx}
\usepackage{amsmath,amssymb}
\usepackage{graphicx}
\usepackage{adjustbox}
\usepackage{booktabs}
\usepackage{multirow}
\usepackage{array}
\usepackage{longtable}
\usepackage{pdflscape}
\usepackage[table]{xcolor}
\usepackage{cite}
\usepackage{xurl}
\usepackage[hidelinks]{hyperref}
\usepackage{placeins}
\usepackage{microtype}\DisableLigatures[-]{encoding = T1, family = tt*}
\usepackage{tikz}
\usetikzlibrary{arrows.meta,positioning,fit,backgrounds,calc,decorations.pathreplacing}
\definecolor{c1}{HTML}{2A78D6}\definecolor{c2}{HTML}{EB6834}\definecolor{c3}{HTML}{1BAF7A}
\definecolor{inkc}{HTML}{1F1F1E}\definecolor{ink2}{HTML}{5F5E5A}
\usepackage{seqsplit}
\DeclareRobustCommand{\ft}[1]{\begingroup\edef\ftx{\detokenize{#1}}\texttt{\expandafter\seqsplit\expandafter{\ftx}}\endgroup}

\newcommand{\VXIIIBenignCapAttackIIoT}{0}
\newcommand{\VXIIIBenignCapAttackIoMT}{0}
\newcommand{\VXIIIBenignCapAttackIoT}{0}
\newcommand{\VXIIIBenignCapIIoT}{1,082,456}
\newcommand{\VXIIIBenignCapIoMT}{863,196}
\newcommand{\VXIIIBenignCapIoT}{1,981,238}

\newcommand{\VXIIIDriftIIoTA}{0.24}
\newcommand{\VXIIIDriftIIoTB}{-0.11}

\newcommand{\VXIIIDriftIoMTA}{0.63}
\newcommand{\VXIIIDriftIoMTB}{-0.08}
\newcommand{\VXIIIDriftIoMTC}{-0.09}
\newcommand{\VXIIIDriftIoTA}{-0.75}
\newcommand{\VXIIIDriftIoTB}{-0.79}
\newcommand{\VXIIIDriftIoTC}{-0.77}
\newcommand{\VXIIIFPRIIoT}{2.71}

\newcommand{\VXIIIFineIIoT}{0.968}

\newcommand{\VXIIIMBIIoT}{565}
\newcommand{\VXIIIMBIoMT}{238}
\newcommand{\VXIIIMBIoT}{5,151}
\newcommand{\VXIIIMissedIIoT}{0.04}

\newcommand{\VXIIIPacketsIIoT}{488,163,230}
\newcommand{\VXIIIPacketsIoMT}{687,226,201}
\newcommand{\VXIIIPacketsIoT}{4,482,456,728}
\newcommand{\VXIIIPiecesIIoT}{527}
\newcommand{\VXIIIPiecesIoMT}{51}
\newcommand{\VXIIIPiecesIoT}{309}
\newcommand{\VXIIIRecordsIIoT}{11,149,118}
\newcommand{\VXIIIRecordsIoMT}{2,177,296}
\newcommand{\VXIIIRecordsIoT}{27,780,501}

\newcommand{\VXIIIRelabIIoTBruteForce}{46}

\newcommand{\VXIIIRelabIIoTMirai}{4}
\newcommand{\VXIIIRelabIIoTRecon}{4}

\newcommand{\VXIIIRelabIIoTWeb}{19}

\newcommand{\VXIIIRelabIoMTRecon}{9}
\newcommand{\VXIIIRelabIoMTSpoofing}{98}

\newcommand{\VXIIIRelabIoTBruteForce}{77}

\newcommand{\VXIIIRelabIoTRecon}{79}
\newcommand{\VXIIIRelabIoTSpoofing}{93}
\newcommand{\VXIIIRelabIoTWeb}{94}
\newcommand{\VXIIIReprCapFOneIIoT}{0.636}
\newcommand{\VXIIIReprCapFOneIoMT}{0.653}
\newcommand{\VXIIIReprCapFOneIoT}{0.492}
\newcommand{\VXIIIReprCapFPRIIoT}{9.99}
\newcommand{\VXIIIReprCapFPRIoMT}{8.11}
\newcommand{\VXIIIReprCapFPRIoT}{10.13}
\newcommand{\VXIIIReprFlowFOneIIoT}{0.992}
\newcommand{\VXIIIReprFlowFOneIoMT}{0.920}
\newcommand{\VXIIIReprFlowFOneIoT}{0.975}
\newcommand{\VXIIIReprPubFOneIIoT}{0.676}
\newcommand{\VXIIIReprPubFOneIoMT}{0.646}
\newcommand{\VXIIIReprPubFOneIoT}{0.628}
\newcommand{\VXIIIReprTimeFOneIIoT}{0.650}
\newcommand{\VXIIIReprTimeFOneIoMT}{0.539}
\newcommand{\VXIIIReprTimeFOneIoT}{0.580}
\newcommand{\VXIIIReprWinFOneIIoT}{0.826}
\newcommand{\VXIIIReprWinFOneIoMT}{0.770}
\newcommand{\VXIIIReprWinFOneIoT}{0.665}
\newcommand{\VXIIIReprWinFPRIIoT}{0.86}
\newcommand{\VXIIIReprWinFPRIoMT}{0.36}
\newcommand{\VXIIIReprWinFPRIoT}{0.82}
\newcommand{\VXIIIWindowsIIoT}{98,230}
\newcommand{\VXIIIWindowsIoMT}{118,195}
\newcommand{\VXIIIWindowsIoT}{768,636}
\newcommand{\VXIIIZenodoDOI}{10.5281/zenodo.24382005}
\newcommand{\VXIIIZenodoSize}{6.3}

\providecommand{\maxwidth}[1]{\resizebox{\ifdim\width>\linewidth\linewidth\else\width\fi}{!}{#1}}

\newcommand{\VXIIIIIoTAttackTypes}{46}

\newcommand{\VXIIIIIoTCatMinRecall}{97.6}
\newcommand{\VXIIIIIoTCensusARP}{1.5}
\newcommand{\VXIIIIIoTCensusCaptures}{84}
\newcommand{\VXIIIIIoTCensusDupOneMs}{0.66}
\newcommand{\VXIIIIIoTCensusFrag}{67,669}
\newcommand{\VXIIIIIoTCensusFragCaps}{8}
\newcommand{\VXIIIIIoTCensusFrames}{10.6}
\newcommand{\VXIIIIIoTCensusIPvFour}{98.0}
\newcommand{\VXIIIIIoTCensusMaxFrame}{7,306}
\newcommand{\VXIIIIIoTCensusParserFields}{0}
\newcommand{\VXIIIIIoTCensusParserRows}{3}
\newcommand{\VXIIIIIoTCensusPcapng}{78}
\newcommand{\VXIIIIIoTCensusSuper}{29,726}
\newcommand{\VXIIIIIoTCensusSuperCaps}{63}

\newcommand{\VXIIIIIoTDosDdosChangedOneSec}{3,742}
\newcommand{\VXIIIIIoTDosDdosChangedThreeAtt}{2,081}
\newcommand{\VXIIIIIoTDosDdosRecords}{1,346,937}

\newcommand{\VXIIIIIoTEvMechanism}{11.7}

\newcommand{\VXIIIIIoTEvVolume}{87.9}

\newcommand{\VXIIIIIoTGwCat}{0.982}
\newcommand{\VXIIIIIoTGwFPR}{2.78}
\newcommand{\VXIIIIIoTGwMissed}{0.08}
\newcommand{\VXIIIIIoTGwSpoof}{4.0}
\newcommand{\VXIIIIIoTHistoryComplete}{7.0}

\newcommand{\VXIIIIIoTInvCaptures}{9}
\newcommand{\VXIIIIIoTInvRecords}{106,095}

\newcommand{\VXIIIIIoTInvSwapMax}{2,757}
\newcommand{\VXIIIIIoTInvWeightMax}{203}

\newcommand{\VXIIIIIoTLabelLeakCapAUC}{0.89}
\newcommand{\VXIIIIIoTLabelLeakRefFA}{2.46}

\newcommand{\VXIIIIIoTLabelLeakTopTenFA}{0.45}

\newcommand{\VXIIIIIoTLeakDupAll}{4.7}
\newcommand{\VXIIIIIoTLeakDupBenign}{13}
\newcommand{\VXIIIIIoTLeakDupOther}{21}
\newcommand{\VXIIIIIoTLeakKeyRecords}{12.8}
\newcommand{\VXIIIIIoTLeakMinGap}{2}
\newcommand{\VXIIIIIoTLeakTupleShare}{25}
\newcommand{\VXIIIIIoTLowHttpMqtt}{98.72}
\newcommand{\VXIIIIIoTLowSynTwentytwo}{99.98}
\newcommand{\VXIIIIIoTLowSynonymous}{97.00}
\newcommand{\VXIIIIIoTLowTcpFourFour}{100.00}
\newcommand{\VXIIIIIoTMechClasses}{46}
\newcommand{\VXIIIIIoTMechHalf}{42}
\newcommand{\VXIIIIIoTMechMedian}{95}
\newcommand{\VXIIIIIoTMiraiInfKept}{512}
\newcommand{\VXIIIIIoTMiraiInfProduced}{8,640}
\newcommand{\VXIIIIIoTMiraiPropKept}{26,842}
\newcommand{\VXIIIIIoTMiraiPropProduced}{726,379}
\newcommand{\VXIIIIIoTNoHistDDoS}{72.1}
\newcommand{\VXIIIIIoTNoHistFPR}{0.34}
\newcommand{\VXIIIIIoTNoHistFine}{0.967}
\newcommand{\VXIIIIIoTNoHistMirai}{27}
\newcommand{\VXIIIIIoTNoHistMissed}{0.05}
\newcommand{\VXIIIIIoTNoLaDDoS}{63}
\newcommand{\VXIIIIIoTNoLaFPR}{0.34}
\newcommand{\VXIIIIIoTNoLaFine}{0.971}

\newcommand{\VXIIIIIoTProduced}{85,206,788}
\newcommand{\VXIIIIIoTRefCat}{0.992}
\newcommand{\VXIIIIIoTRefDDoS}{99.9}
\newcommand{\VXIIIIIoTRefFPR}{2.7}
\newcommand{\VXIIIIIoTRefFPRtwo}{2.71}
\newcommand{\VXIIIIIoTRefFine}{0.968}
\newcommand{\VXIIIIIoTRefMirai}{13}

\newcommand{\VXIIIIIoTRefSpoof}{0.09}
\newcommand{\VXIIIIIoTRepCapFPR}{10.0}
\newcommand{\VXIIIIIoTRepCorrFPR}{0.9}
\newcommand{\VXIIIIIoTRepCorrFone}{0.826}
\newcommand{\VXIIIIIoTRepCorrMissed}{1.5}
\newcommand{\VXIIIIIoTRepPubFone}{0.676}
\newcommand{\VXIIIIIoTRepPubMissed}{14.5}
\newcommand{\VXIIIIIoTRepTimeFone}{0.650}

\newcommand{\VXIIIIIoTSuriAttackCaps}{27}
\newcommand{\VXIIIIIoTSuriAttackConns}{19,608}
\newcommand{\VXIIIIIoTSuriAttackLabelled}{8,696}
\newcommand{\VXIIIIIoTSuriBenign}{60}

\newcommand{\VXIIIIIoTSuriBenignUPnP}{60}
\newcommand{\VXIIIIIoTSuriCaptures}{84}
\newcommand{\VXIIIIIoTSuriNoRecord}{10,852}
\newcommand{\VXIIIIIoTSuriNoRecordMirai}{28}
\newcommand{\VXIIIIIoTSuriNoRecordTop}{10,824}
\newcommand{\VXIIIIIoTSuriNoRecordTopCap}{\ft{DOS-SYN-FLOOD-PORT-22}}

\newcommand{\VXIIIIIoTTapArpOther}{0.0}

\newcommand{\VXIIIIIoTTapDnsOther}{1.1}

\newcommand{\VXIIIIIoTTapSynOther}{0.0}

\newcommand{\MergeTestbedBA}{97.0}
\newcommand{\MergeTestbedTop}{\ft{ttl_std} (18\%), \ft{sess_mqtt_publish_10s} (11\%), \ft{init_win_bwd} (9\%), \ft{ctx_src_n_dst_10s} (8\%), \ft{ctx_dst_n_src_10s} (7\%)}
\newcommand{\MergeXferFPRMax}{74}
\newcommand{\MergeXferFPRMin}{4}

\newcommand{\MergedRecords}{38.3}
\newcommand{\MergedBenign}{23.8}
\newcommand{\MergedAttack}{14.5}
\newcommand{\MergedTypes}{57}
\newcommand{\MergedTypesSource}{97}
\newcommand{\MergedShared}{28}
\newcommand{\MergedSharedAll}{12}
\newcommand{\MergedCats}{8}
\newcommand{\MergedTypesIoT}{33}
\newcommand{\MergedTypesIoMT}{18}
\newcommand{\MergedTypesIIoT}{46}
\newcommand{\MergedCatsIoT}{7}
\newcommand{\MergedCatsIoMT}{5}
\newcommand{\MergedCatsIIoT}{7}
\newcommand{\MergedBenignIoT}{20.8}
\newcommand{\MergedBenignIoMT}{1.2}
\newcommand{\MergedBenignIIoT}{1.8}

\newcommand{\FigLabels}{%
\begin{figure*}[!t]\centering
\begin{adjustbox}{max width=\textwidth}\begin{tikzpicture}[font=\scriptsize, x=1cm, y=1cm,
  pk/.style={minimum width=0.23cm, minimum height=0.32cm, inner sep=0, draw=white, line width=0.3pt},
  win/.style={decorate, decoration={brace, amplitude=3pt, mirror}, draw=ink2},
  tag/.style={rounded corners=1pt, inner sep=1.6pt, font=\fontsize{6.5}{7.5}\selectfont\bfseries},
  arr/.style={-{Stealth[length=1.4mm]}, draw=ink2}]
\node[anchor=west, font=\scriptsize\bfseries] at (-0.2,2.55) {(a) Published tables: the label is the file};
\node[anchor=west, align=left, text width=3.3cm] at (-0.2,1.75) {capture file \texttt{XSS.pcap}\\ packets of the whole network, in time order};
\foreach \i in {0,...,39}{\pgfmathsetmacro{\x}{3.4+0.25*\i}\node[pk, fill=ink2!25] at (\x,1.75) {};}
\foreach \i in {2,12,23}{\pgfmathsetmacro{\x}{3.4+0.25*\i}\node[pk, fill=c2] at (\x,1.75) {};}
\foreach \i in {8,16,30}{\pgfmathsetmacro{\x}{3.4+0.25*\i}\node[pk, fill=c2!35] at (\x,1.75) {};}
\foreach \k in {0,1,2,3}{
  \pgfmathsetmacro{\xa}{3.3+2.5*\k}\pgfmathsetmacro{\xb}{3.3+2.5*\k+2.45}
  \draw[win] (\xa,1.5) -- (\xb,1.5);
  \node[tag, fill=c2!20] at ({(\xa+\xb)/2},1.08) {row: ``XSS''};}
\node[anchor=west, text width=3.2cm, align=left, font=\fontsize{6.5}{7.5}\selectfont] at (13.4,1.55) {10-packet windows averaged over all hosts; every row inherits the file name, although 98\% of the packets lie in records that the reference rules assign to other devices (rule-derived, not adjudicated)};
\node[pk, fill=c2] at (3.45,0.45) {}; \node[anchor=west, font=\fontsize{6.5}{7.5}\selectfont] at (3.6,0.45) {attack packet (attacker MAC)};
\node[pk, fill=c2!35] at (7.05,0.45) {}; \node[anchor=west, font=\fontsize{6.5}{7.5}\selectfont] at (7.2,0.45) {attacker's own background (profile: mDNS, ARP, Hue HTTP)};
\node[pk, fill=ink2!25] at (13.45,0.45) {}; \node[anchor=west, font=\fontsize{6.5}{7.5}\selectfont] at (13.6,0.45) {other devices};
\node[anchor=west, font=\scriptsize\bfseries] at (-0.2,-0.25) {(b) Rebuilt records: rule-derived labels, mainly by sender};
\node[draw=ink2, rounded corners=1.5pt, fill=c1!8, align=left, text width=3.0cm, anchor=north west] (inv) at (-0.2,-0.5)
  {\textbf{Reference-label inputs}\\ attacker MACs (inventory)\\ benign profile of each attacker (peer MAC, protocol, port) from the benign capture\\ attackers per target (1\,s, 10\,s)};
\node[anchor=west] (f1) at (4.0,-0.75) {flow: attacker $\rightarrow$ web server, HTTP with \texttt{<script>}};
\node[anchor=west] (f2) at (4.0,-1.30) {flow: camera $\rightarrow$ cloud, TLS};
\node[anchor=west] (f3) at (4.0,-1.85) {flow: attacker $\rightarrow$ Hue bridge, HTTP (profile)};
\node[anchor=west] (f4) at (4.0,-2.40) {flows: 3 attackers $\rightarrow$ one target, SYN (\texttt{DDoS-SYN} file)};
\node[anchor=west] (f5) at (4.0,-2.95) {flows: 1 attacker $\rightarrow$ one target, SYN (\texttt{DDoS-SYN} file)};
\node[tag, fill=c2!25, anchor=west] (l1) at (10.6,-0.75) {XSS};
\node[tag, fill=ink2!15, anchor=west] (l2) at (10.6,-1.30) {BENIGN};
\node[tag, fill=c2!10, anchor=west] (l3) at (10.6,-1.85) {attacker background (own flag)};
\node[tag, fill=c1!25, anchor=west] (l4) at (10.6,-2.40) {DDoS-SYN (behavioural label)};
\node[tag, fill=c1!12, anchor=west] (l5) at (10.6,-2.95) {DoS-SYN (behavioural label)};
\foreach \i in {1,...,5} \draw[arr] (f\i.east) -- (l\i.west);
\node[anchor=west, text width=3.0cm, align=left, font=\fontsize{6.5}{7.5}\selectfont] at (14.0,-1.85) {profile flows count as attack when the peer is being attacked or the rate exceeds the 99.9th percentile of the benign capture};
\node[anchor=west, text width=3.0cm, align=left, font=\fontsize{6.5}{7.5}\selectfont] at (14.0,-2.7) {\texttt{label\_capture} keeps the file name for every record};
\draw[arr, dashed] (inv.east) -- ++(0.5,0) |- (f3.west);
\end{tikzpicture}\end{adjustbox}
\caption{How a record is labelled. (a) In the published tables every row of a capture file carries the file's name, although most packets of many attack captures lie in records that the rule-derived labels assign to other devices. (b) Simplified: in the rebuilt records a flow is attack traffic if an attacker MAC sends or receives it outside its benign profile; the second-pass rules also promote profile traffic of attacked peers, high-volume traffic, mechanism matches and replies to attack packets, traffic relayed by an attacker in the spoofing captures is attack traffic, and in CIC IIoT 2025 the traffic of Mirai-infected devices (rule 9). The labels are rule-derived reference labels; the attacker's own background is flagged separately, DoS and DDoS are decided by the number of attackers that hit the target, and the original file label is kept in its own column.}\label{fig:labels}
\end{figure*}}

\newcommand{\FigPipeline}{%
\begin{figure*}[!t]\centering
\begin{adjustbox}{max width=\textwidth}\begin{tikzpicture}[font=\scriptsize, x=1cm, y=1cm, node distance=3mm and 3.5mm,
  box/.style={draw=ink2, rounded corners=1.5pt, align=center, inner sep=2.5pt, text width=##1, minimum height=1.05cm},
  box/.default=2.75cm, arr/.style={-{Stealth[length=1.5mm]}, draw=ink2}]
\node[box, fill=c1!10] (src) {PCAP pieces (selected\\ranges), SHA-256 checked\\{\tiny 309 + 51 + 527 pieces}};
\node[box, fill=c1!10, right=of src] (ch) {chunks cut on whole\\seconds: core $\le$400\,k\\packets, 11-s tail};
\node[box, fill=c1!10, right=of ch] (st) {capture state carried\\(chain): 61-s event\\tables, bindings, flows};
\node[box, fill=c1!10, right=of st] (pa) {vectorised parser:\\Ethernet, IP, TCP, UDP,\\ICMP, ARP + payloads};
\node[box, fill=c3!12, right=of pa] (fl) {bidirectional flows,\\1-s records,\\5-s idle timeout};
\node[box, fill=c3!12, below=6mm of fl] (cx) {context over the 1, 10\\and 60\,s ending with the\\record's first second};
\node[box, fill=c3!12, left=of cx] (ft) {209 model-input +\\analysis features;\\10-frame windows};
\node[box, fill=c2!12, left=of ft] (lb) {labels: attacker MAC,\\profile + packet rules,\\DoS/DDoS by \#attackers};
\node[box, fill=c2!12, left=of lb] (sm) {flood cap per minute\\and label: $\approx$600\\(CIC IIoT 2025: 40{,}000)};
\node[box, fill=c2!12, left=of sm] (rl) {second pass:\\volume rule; sampling\\weight per record};
\node[box=5.4cm, fill=ink2!8, below=6mm of rl.south west, anchor=north west] (out) {per piece: flow records, window records, dropped records, sampling frame and extraction-log rows};
\node[box=5.4cm, fill=ink2!8, right=6mm of out] (zip) {one folder per dataset (CIC IIoT 2025: 25{,}000 records per DoS/DDoS label, training and test combined); one zip per dataset on Zenodo};
\draw[arr] (src) -- (ch); \draw[arr] (ch) -- (st); \draw[arr] (st) -- (pa); \draw[arr] (pa) -- (fl);
\draw[arr] (fl) -- (cx); \draw[arr] (cx) -- (ft); \draw[arr] (ft) -- (lb); \draw[arr] (lb) -- (sm); \draw[arr] (sm) -- (rl);
\draw[arr] (rl.south) -- (rl.south |- out.north); \draw[arr] (out) -- (zip);
\begin{scope}[shift={(-0.3,-5.3)}]
\node[anchor=west, font=\scriptsize\bfseries] at (0,0.75) {One capture: a chain of pieces, split in time};
\fill[c1!30] (0,0) rectangle (5.0,0.4); \fill[ink2!12] (5.0,0) rectangle (6.3,0.4); \fill[c2!30] (6.3,0) rectangle (9.7,0.4);
\draw[ink2] (0,0) rectangle (9.7,0.4); \draw[ink2] (5.0,0) -- (5.0,0.4); \draw[ink2] (6.3,0) -- (6.3,0.4);
\draw[ink2, densely dotted] (1.7,0) -- (1.7,0.4); \draw[ink2, densely dotted] (3.4,0) -- (3.4,0.4); \draw[ink2, densely dotted] (8.0,0) -- (8.0,0.4);
\node at (2.5,0.2) {training block}; \node at (5.65,0.2) {gap}; \node at (7.15,0.2) {test block};
\draw[-{Stealth[length=1.3mm]}, ink2] (0,-0.25) -- (9.7,-0.25) node[right] {time};
\node[anchor=west, text width=5.6cm, align=left, font=\tiny] at (10.0,0.2) {Dotted: cuts between pieces and chunks; the state is carried across them, so every record is emitted, also in the first seconds of a piece. In the gap ($\ge$65\,s; down to 2\,s in the short CIC IIoT 2025 recordings) no record is used for training or testing and the state is discarded, so no record's history crosses the split.};
\end{scope}
\end{tikzpicture}\end{adjustbox}
\caption{Streaming extraction of the selected extraction ranges. Each processed piece is read in chunks cut on whole seconds; the capture's state (per-second event tables of the last 61\,s, first sightings, IP--MAC bindings, open flows) is carried across chunks and pieces of a chain and discarded in the gaps of the split (at least 65\,s; down to 2\,s in the one-minute CIC IIoT 2025 recordings). Flows, context features and labels are computed per record; the flood records are capped per minute and label with a sampling weight, a second pass applies the volume rule, and the per-piece files are packed into one folder and one zip per dataset.}\label{fig:pipeline}
\end{figure*}}

\begin{document}

\title{IoT-PRISM: CICIoT2023, CICIoMT2024 and CIC IIoT 2025 Rebuilt from Their Packet Captures, with Sender-Derived Labels, Leakage-Controlled Splits and Flow Features for Intrusion Detection}

\renewcommand{\shorttitle}{IoT-PRISM: CICIoT2023, CICIoMT2024 and CIC IIoT 2025 rebuilt from their packet captures}
\renewcommand{\headeright}{Preprint}
\renewcommand{\undertitle}{Preprint}
\date{December 2026}
\author{Hassan N.~Noura\thanks{Corresponding author.} \\
	Institut FEMTO-ST, CNRS UMR 6174\\
	IUT Nord Franche-Comt\'e, Universit\'e Marie et Louis Pasteur\\
	90000 Belfort, France \\
	\texttt{hassan.noura@umlp.fr} \\
	\And
	Ola Salman \\
	DeepVu\\
	California, USA \\
}
\maketitle

\begin{abstract}
CICIoT2023, CICIoMT2024 and CIC IIoT 2025 are widely used benchmarks for intrusion detection in Internet-of-Things (IoT), medical-IoT (IoMT) and industrial-IoT networks. The published feature tables of CICIoT2023 and CICIoMT2024 have three defects that change the results obtained on them: every row carries the name of the capture file it was cut from, so ordinary traffic of other devices is labelled as attack; rows are windows of the whole network's packets, split at random and accompanied by columns that encode the recording; and each row is described by 39 statistics of ten packets. This work rebuilds the three datasets from their packet captures (\VXIIIPacketsIoT{}, \VXIIIPacketsIoMT{} and \VXIIIPacketsIIoT{} packets) with one extractor and releases them as IoT-PRISM, with four contributions. (1) Labels: every one-second bidirectional flow record carries a rule-derived reference label that names its rule, keeps the original capture label and separates the attacking machines' own ordinary traffic. (2) Leakage: the split is in time and fixed in the data, with gaps in which the extractor discards its state, and an audit of every record finds no record or flow on both sides and no history that crosses the split. (3) Features: 209 documented model-input features in eight groups describe each record and its 10--60\,s context. A record-level audit of 782 sampled records by language-model reviewers confirms more than 99.99\% of the attack-labelled and at least 98.2\% of the reference-benign records after weighting, and the disagreements fall on stated conventions. (4) Combination: the three datasets share one set of columns and one name per attack. On CICIoMT2024, correcting the labels lowers the benign false-positive rate of a model on the published features from \VXIIIReprCapFPRIoMT\% to \VXIIIReprWinFPRIoMT\%, and the flow features raise the category macro F1 from \VXIIIReprWinFOneIoMT{} to \VXIIIReprFlowFOneIoMT{}. IoT-PRISM (release 1.3) holds \VXIIIRecordsIoT{}, \VXIIIRecordsIoMT{} and \VXIIIRecordsIIoT{} flow records, window records in the published format with corrected labels, and sampling frames; five benchmark tasks with reference results are defined on them. The records describe laboratory traffic and support controlled comparison of detectors, not claims of performance in deployed networks.
\end{abstract}


\medskip\noindent\textbf{Data availability.} The records are openly available on Zenodo, DOI \href{https://doi.org/10.5281/zenodo.24382005}{10.5281/zenodo.24382005} (CC BY 4.0).

\section{Background \& Summary}
\begin{figure}[!t]\centering
\includegraphics[width=\columnwidth]{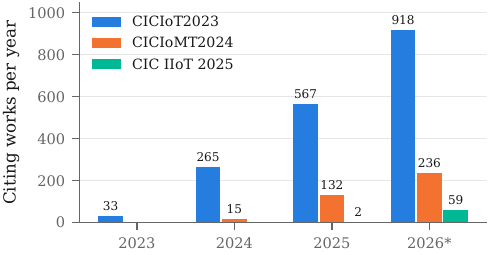}
\caption{Use of the three datasets: works citing the article that introduced each dataset (CICIoT2023~\cite{neto2023ciciot}, CICIoMT2024~\cite{dadkhah2024ciciomt}, CIC IIoT 2025 (DataSense)~\cite{firouzi2025datasense}) per publication year, from OpenAlex~\cite{priem2022openalex}, retrieved 27 November 2026 (*2026 up to that date). The bars count the 1,785, 383 and 61 citing works that OpenAlex groups by publication year (two CICIoT2023 works dated 2027 are left out); the totals in the text (1,823, 387, 61) are OpenAlex's citation counts of the articles, which also count works the grouping does not list; \ft{dataset_citations_openalex.csv}.}\label{fig:citations}
\end{figure}

CICIoT2023~\cite{neto2023ciciot} and CICIoMT2024~\cite{dadkhah2024ciciomt} are reference benchmarks for intrusion detection in Internet-of-Things (IoT) and Internet-of-Medical-Things (IoMT) networks, and CIC IIoT 2025 (DataSense)~\cite{firouzi2025datasense} is a newer industrial-IoT dataset by the same group. They are widely used to train and compare intrusion detectors for these networks, often with near-perfect scores reported on the published tables~\cite{farrukh2024xgnid,chandekar2025iomt,tajgardan2026federated,adjewa2026latent}; what such a score measures is set by how the tables were labelled and split. According to OpenAlex~\cite{priem2022openalex}, the articles that introduced CICIoT2023, CICIoMT2024 and CIC IIoT 2025 (DataSense) are cited by 1,823, 387 and 61 works (27 November 2026), of which 51\%, 62\% and 97\% of those with a publication year were published in 2026 (Fig.~\ref{fig:citations}), and their use is still growing.

\begin{figure*}[!t]\centering
\includegraphics[width=\textwidth]{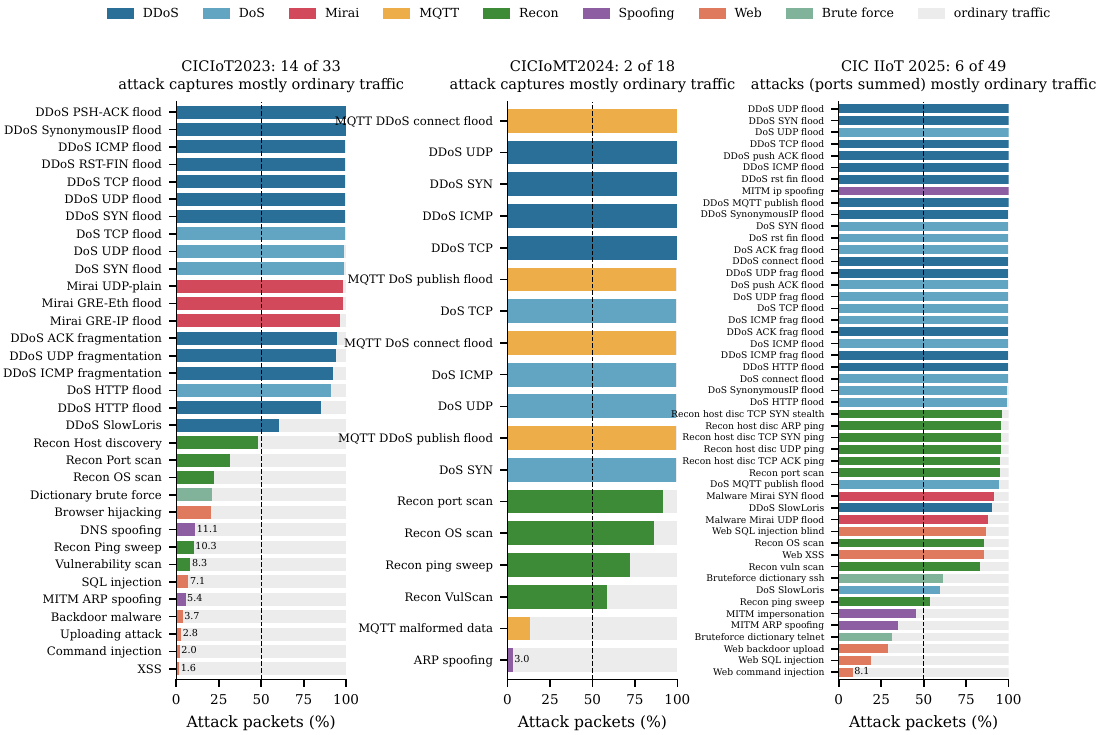}
\caption{Share of attack packets in every attack capture of the three datasets: packets of the flow records that the release labels as attack, over the packets of all its flow records (released records weighted by \ft{sample_weight}, all pieces; CIC IIoT 2025: the recordings of an attack against different ports summed, so 49 attacks). In the published CICIoT2023 and CICIoMT2024 tables every row of these captures is labelled with the attack; left of the dashed line (50\%), most of those rows describe ordinary traffic of other devices. In CIC IIoT 2025 six attacks lie left of the line: three web attacks, Telnet brute force and two MITM attacks (ARP spoofing, impersonation), whose one-minute recordings hold much ordinary traffic.}\label{fig:share}
\end{figure*}

 All three were recorded as packet captures (PCAPs) of a testbed in which attacking machines attack some devices while the rest of the network keeps running. CICIoT2023 and CICIoMT2024 were released as feature tables in which every row averages 10 or 100 consecutive packets of the whole network and inherits the name of the capture file it was cut from (Fig.~\ref{fig:labels}a). Tracing the tables back to the captures (a per-capture inventory of senders compared with the rows) shows three defects, each of which changes what a model trained on them learns and how good it appears (Supplementary Note~\ref{sec:defects}):
\begin{enumerate}
\item \emph{Wrong labels.} The label is the file name. In 14 of the 33 CICIoT2023 attack captures and 2 of the 18 CICIoMT2024 captures most packets lie in flow records that the reference rules assign to the ordinary traffic of the other devices (Fig.~\ref{fig:share}), the attacking machines' own background traffic is labelled as attack, and the DoS/DDoS distinction follows the capture's name rather than the number of attacking machines.
\item \emph{Leakage.} Rows are evaluated with random splits, so neighbouring rows of the same flood minute and the same session fall on both sides; and some columns encode the recording rather than the traffic---\ft{Number}, the averaging window chosen per capture, in CICIoT2023, and \ft{IAT}, a capture clock, in CICIoMT2024---and are the columns that models trained on the tables rely on most.
\item \emph{Limited features.} A row is described by 39 statistics of ten packets of the whole network; it has no flow, no direction, no host or time context, and cannot say which device did what.
\end{enumerate}
None of these can be repaired in the tables, because the packets behind a row are not recorded. The three datasets were therefore rebuilt from the packets with one extractor that reads all packets within the selected extraction ranges (all captures of CICIoT2023, the Wi-Fi and MQTT training captures of CICIoMT2024, and the CIC IIoT 2025 recordings needed to reach the final cap of 25,000 records per DoS and DDoS behavioural label (training and test combined); Section~\ref{sec:records}), and this descriptor releases the result as IoT-PRISM, with four contributions, the first three answering the three defects:
\begin{enumerate}
\item \emph{Corrected labels.} Each record is a one-second slice of a bidirectional flow, labelled from the attacking machines' identity and packet-level rules; it names the rule that made it attack traffic, carries a behavioural DoS/DDoS label measured from the number of attacking machines, keeps the original capture label, and marks the attacking machines' own ordinary traffic as a group of its own (Sections~\ref{sec:labelchecks} and~\ref{sec:labelaudit}).
\item \emph{No leakage.} The split is in time and fixed in the data, with gaps between its sides in which the extractor discards its state, so no record's history crosses it; a gate fixed in an analysis plan before any model fit removed the inputs that follow the age of the extractor's state; and an audit of every record checks inputs, records, flows, histories and duplicates (Section~\ref{sec:leakage}).
\item \emph{Documented flow features.} 209 model-input features in eight groups describe the record, its two directions, its source and target over the last 10--60\,s, layer-2 identity, the TCP/IP stack and application semantics; every feature has a role, group and tags in \ft{features_v13.json}, and runs that leave out one group at a time show what a result rests on (Section~\ref{sec:featurevalue}).
\item \emph{A combined dataset.} Because the three datasets share one extractor and one set of columns, their records form one dataset of \MergedRecords{} million records with \MergedTypes{} distinct attacks in \MergedCats{} categories, against at most \MergedTypesIIoT{} in a single dataset, under one name per attack across the three datasets, and with benign traffic of a consumer IoT, a medical IoT and an industrial testbed; from CIC IIoT 2025 only the network traffic enters (Section~\ref{sec:combined}).
\end{enumerate}
Table~\ref{tab:representation} measures each contribution on the same captures: replacing the capture labels by the corrected labels, the random split by the split in time, and the published features by the flow features each changes the reference model's results substantially. With the corrected labels and the split in time, the flow features raise the reference model's category macro F1 over the 39 published features from 0.665 to 0.975 on CICIoT2023, from 0.770 to 0.920 on CICIoMT2024 and from 0.826 to 0.992 on CIC IIoT 2025, and reduce the missed attacks on all three, at a higher benign false-positive rate on CICIoMT2024 (0.36\% to 0.85\%) and CIC IIoT 2025 (0.86\% to 2.71\%); the comparison changes the unit (10-frame windows against one-second flow records) together with the features, so it measures the representation as a whole, not the number of features; the representation, and what it allows beyond the reference model, is the subject of a separate study.

The release covers CIC IIoT 2025 with the same extractor, into records with the same columns, validated and benchmarked with the same protocol (Section~\ref{sec:datasense}); because its recordings are one minute long, its records and results differ in ways that the corresponding sections state. Every benign record, every record of the attacking machines' own traffic and every attack record is released, except that the attack records of the flood captures, which produce up to 3.4 million records per minute, are capped per minute with a weight that restores the produced counts. A second record type reproduces the published 10-packet windows with corrected labels, for direct comparison with the published tables.

The release serves four purposes: (i) training and evaluating IoT, IoMT and IIoT detectors on label-audited, leakage-controlled data with per-record label evidence; (ii) studying how label noise and representation affect published results, since both the original and the corrected labels are kept for every record; (iii) cross-testbed transfer between datasets that share attacks run from the same attacking machines (four of the seven CICIoT2023 attackers recur in CICIoMT2024); and (iv) training and testing one detector on several networks with the combined dataset, which gives new methods more attack types and more kinds of normal traffic to be tested on than any single dataset (Section~\ref{sec:combined}).

\emph{Related work.} Benchmark intrusion-detection datasets are known to carry labelling and design errors that change published results~\cite{kenyon2020fit,flood2024smells,goldschmidt2025survey}, and learning-based security evaluations are prone to data snooping, spurious correlations and label inaccuracy~\cite{arp2022dos}; labelling network traffic is itself hard to get right~\cite{guerra2022labeling}, and metadata-like columns can contaminate what models learn~\cite{dhooge2022metadata}. The closest precedents re-read the packet captures of an existing dataset. For CICIDS2017 and CSE-CIC-IDS2018, corrected flow meters were re-run on the PCAPs and the flows relabelled from the documented attack schedule~\cite{engelen2021troubleshooting,liu2022error,lanvin2023errors,rosay2022lycos}; the NetFlow re-releases regenerated several datasets from their PCAPs in a common NetFlow schema, transferring the labels from the original ground-truth event lists~\cite{sarhan2022standard,luay2025netflowv3}. So going back to the packets is not new in itself. What this release changes is the defect it repairs and how it labels: (a) in the published CICIoT2023 and CICIoMT2024 tables the label is the file name and the row is a window of the whole network's packets, not a mislabelled flow; (b) labels come from the attacking machines' layer-2 identity, with the attackers' own ordinary traffic as a separate class, not from address-and-time matching against an event list, and the shortcut that identity labelling invites is measured (Sections~\ref{sec:v13results} and~\ref{sec:datasense}); (c) the original label is kept next to the corrected one for every record; (d) every record names the rule behind its label; (e) a split in time with state-resetting gaps and a benchmark protocol with a reference result are fixed in the release. Supplementary Table~\ref{tab:relwork} sets these properties against the precedents. The creators of CICIoT2023 have also released CIC IoT-DIAD 2024, packet-based and CICFlowMeter flow features for the same testbed and attacks~\cite{rabbani2025iotdiad}; it was not examined here, and its documentation does not say how the flow records are labelled, so whether it shares the file-as-label defect is open. Other IoT and IoMT datasets (Bot-IoT~\cite{koroniotis2019botiot}, TON\_IoT~\cite{moustafa2021toniot}, N-BaIoT~\cite{meidan2018nbaiot}, Edge-IIoTset~\cite{ferrag2022edgeiiot}, WUSTL-EHMS-2020~\cite{hady2020wustl}) also derive their labels from attacker addresses, time windows or capture files; the lessons of Supplementary Note~\ref{sec:lessons} apply to them as well.

\emph{Scope.} The records describe laboratory traffic of three testbeds. For CICIoMT2024 the rebuild covers the Wi-Fi and MQTT captures of the public mirror, which holds the training captures; the Bluetooth traffic of the original dataset is not included, so the release is not a complete copy of CICIoMT2024. A held-out capture piece is a later part of the same recording, not an independent scenario, so the split in time measures how a detector carries over to later traffic of the same testbed, not to unseen devices or incidents, and the benchmark results measure detection of non-adaptive attacks on these testbeds under a fixed protocol, not performance in a deployed network~\cite{sommer2010outside,apruzzese2023sok} or robustness to an attacker who adapts. Section~\ref{sec:labelchecks} states which labels rest on attacker identity alone and how many attack records may remain labelled as benign.

\FigLabels

\section{Methods}\label{sec:methods}

This section describes how the three datasets were rebuilt: the rules that the defects of the published tables imply, the source captures, the streaming extraction, the ground truth, the records and their features, the split and the sampling of the release; the steps are the same for the three datasets, and Section~\ref{sec:datasense} gives what CIC IIoT 2025 needs beyond them.

\subsection{Design rules}\label{sec:requirements}
The defects of the published tables (Supplementary Note~\ref{sec:defects}, Table~\ref{tab:defects}) translate into seven rules, each implemented by a step of Section~\ref{sec:methods}:
\begin{enumerate}
\item \emph{Label by sender, per packet} (L1, L2, F6): attack traffic is traffic sent or received by an attacking machine, identified by its MAC address, outside the machine's benign profile; the file name is kept only as a separate column.
\item \emph{Label DoS versus DDoS by behaviour} (L3): count the attackers that hit the target.
\item \emph{Use a record that isolates one exchange} (F1): a one-second slice of a bidirectional flow, not a window of the whole network.
\item \emph{Describe the context through the roles of the record} (F1, L4): the target, the source, the pair and the sender's MAC, over fixed windows, so that DoS versus DDoS, scans and spoofing become visible.
\item \emph{Emit no clock, identifier or processing constant} (F2, F3, F6): no timestamp, address, port number, packet index or extraction setting is a feature; every feature uses only earlier traffic, and every feature that can identify the recording session or the age of the extractor's state is tested and, if it does, released for analysis only or tagged (Section~\ref{sec:v13results}).
\item \emph{Read every packet} (L5): attacks change behaviour during their recordings, so the whole recording must be represented.
\item \emph{Split in time, with gaps no state crosses} (L5, F5): no test record shares a piece (or, for single-file captures, a time block) with training data, and the extractor discards its state in every gap between the two sides, so neither near-duplicates nor context of the other side reach a record.
\end{enumerate}

\subsection{Source captures}
Both datasets were recorded by the Canadian Institute for Cybersecurity (CIC) on laboratory testbeds; the release is a third-party derivative, not produced or endorsed by CIC or the University of New Brunswick. CICIoT2023~\cite{neto2023ciciot} contains one capture per attack (33 attacks) and one benign capture, each split into numbered PCAP pieces of up to 2\,GB; seven Raspberry Pi machines executed the attacks against 105 IoT devices. CICIoMT2024~\cite{dadkhah2024ciciomt} contains the Wi-Fi and MQTT captures of 18 attacks and a benign capture on a testbed of 40 IoMT devices, 25 physical and 15 simulated~\cite{dadkhah2024ciciomt} (Bluetooth attacks are distributed separately and not covered here; the Wi-Fi and MQTT captures contain 28 unicast sender MAC addresses, 25 of them in the benign capture, including the four attacking machines, the gateway and the MQTT broker; the 15 simulated devices send from one virtual-machine MAC address with 15 addresses of a second IPv4 subnet and produce 28\% of the benign capture's packets, and three endpoints use locally administered, probably randomised MAC addresses, \ft{pcap_inventory_ciciomt2024.csv}); its public mirror holds the training captures, several attacks being recorded as separate runs. The public mirrors of both releases on Hugging Face\footnote{\label{fn:mirrors}CICIoT2023: \url{https://huggingface.co/datasets/bencorn/CIC-IoT-2023}, revision \ft{dac6afc7c1f6242202abf6059932e4c4d166e662}, last modified 15 March 2026; CICIoMT2024: \url{https://huggingface.co/datasets/somnath0100/CICIoMT2024Small}, revision \ft{de8fee5b7550b0a2db95659a0a7fb2b75aaab73f}, last modified 2 May 2026. Both revisions were current throughout the processing (October--November 2026).} were used, because the official distribution requires registration. CIC's dataset pages allow its datasets to be redistributed, republished and mirrored in any form on condition that any use or redistribution cites the dataset and its research paper (CIC datasets page, \url{https://www.unb.ca/cic/datasets/index.html}, accessed 11 November 2026); this release cites both~\cite{neto2023ciciot,dadkhah2024ciciomt}, and the README of the record names them and their terms of use. No registration with CIC was made, so terms that may be shown only at registration were not reviewed. The CICIoMT2024 mirror holds the Wi-Fi and MQTT training PCAPs (file names such as \ft{Recon-Port_Scan_train.pcap}, one per attack run), but not the official test PCAPs or the Bluetooth captures; in these files every frame is cut to its first 128 bytes, and the files were last written by \ft{editcap} (Wireshark~3.6.2), as their section header records (Section~\ref{sec:capturecontents}); whether CIC's own distribution is truncated in the same way could not be checked. The mirrored files were not compared byte for byte with CIC's distribution; \ft{source_pcap_sha256.csv} lists the SHA-256 and size of every piece read (from the mirrors' Git LFS objects), so that a user with the official files can check them.

\emph{Capture points.} In CICIoT2023 a network tap between the attacking machines and the victim network copied the traffic to two monitoring computers running Wireshark, one tap port facing the attackers and one the victims~\cite{neto2023ciciot}; in CICIoMT2024 a network tap between the switch and the Wi-Fi/MQTT devices duplicated the packets~\cite{dadkhah2024ciciomt}. Both sensors see the testbed's layer-2 traffic, including MAC addresses and ARP; this vantage point is assumed by the labels (attacker MAC addresses) and by the identity features (Usage Notes). Table~\ref{tab:v13inventory} lists the captures processed. The release contains derived records and no packet payloads. The medical-device traffic it covers is Wi-Fi and MQTT traffic of consumer health devices and of simulated MQTT sensors (the simulated devices publish from virtual machines that share one MAC address); there are no clinical protocols (e.g.\ HL7/FHIR, DICOM, the IEEE 11073 SDC device-to-device protocol, or vendor protocols of infusion pumps and patient monitors) and no hospital network segmentation.

\begin{table*}[p]\centering\scriptsize
\caption{Captures processed (extraction log and sampling frame). Pieces, size and packets read (all packets within the selected extraction ranges); flow records produced and attack records produced (any \ft{label_rule} other than 0); released records, released attack records, released records of the attacking machines' own traffic (\ft{attacker_background}) and released window records.}\label{tab:v13inventory}
\setlength{\tabcolsep}{1.6pt}
\begin{adjustbox}{max width=\textwidth}\begin{tabular}{llrrrrrrrrr}\toprule
Dataset & Capture & Pieces & GB & Packets (M) & Records (M) & Attack rec.\ (M) & Released & Rel.\ attack & Rel.\ attackers' own & Windows\\\midrule
CICIoT2023 & Backdoor\_Malware & 1 & 0.0105 & 0.0334 & 0.015 & 0.000157 & 15,034 & 157 & 733 & 902\\
 & Benign\_Final & 4 & 7 & 11.1 & 1.98 & 0 & 1,981,238 & 0 & 46,871 & 100,801\\
 & BrowserHijacking & 1 & 0.035 & 0.0598 & 0.0173 & 0.000959 & 17,334 & 959 & 343 & 907\\
 & CommandInjection & 1 & 0.0286 & 0.0557 & 0.02 & 0.000359 & 20,019 & 359 & 889 & 1,148\\
 & DDoS-ACK\_Fragmentation & 13 & 25.4 & 28.4 & 14.1 & 13.4 & 961,278 & 223,179 & 63,244 & 23,227\\
 & DDoS-HTTP\_Flood & 1 & 0.611 & 2.88 & 1.69 & 1.54 & 198,746 & 46,766 & 28,929 & 5,862\\
 & DDoS-ICMP\_Flood & 27 & 54.5 & 709 & 1.6 & 0.17 & 1,604,192 & 170,096 & 151,281 & 41,371\\
 & DDoS-ICMP\_Fragmentation & 20 & 40.7 & 45.1 & 1.76 & 0.154 & 1,763,347 & 154,245 & 125,880 & 43,640\\
 & DDoS-PSHACK\_Flood & 16 & 31.3 & 409 & 400 & 399 & 1,111,396 & 249,137 & 87,500 & 24,940\\
 & DDoS-RSTFINFlood & 16 & 31.2 & 404 & 403 & 403 & 1,021,271 & 233,386 & 54,616 & 23,658\\
 & DDoS-SYN\_Flood & 16 & 31.8 & 406 & 401 & 400 & 1,497,236 & 329,789 & 91,287 & 30,794\\
 & DDoS-SlowLoris & 1 & 0.676 & 2.35 & 0.569 & 0.393 & 568,669 & 392,526 & 12,577 & 8,454\\
 & DDoS-SynonymousIP\_Flood & 14 & 27.6 & 360 & 318 & 318 & 962,462 & 232,985 & 59,205 & 23,549\\
 & DDoS-TCP\_Flood & 18 & 35.5 & 450 & 448 & 447 & 1,582,899 & 310,059 & 72,524 & 30,013\\
 & DDoS-UDP\_Flood & 21 & 41.6 & 541 & 2.16 & 0.754 & 1,711,212 & 303,792 & 117,054 & 35,926\\
 & DDoS-UDP\_Fragmentation & 13 & 26 & 29.2 & 1.12 & 0.204 & 1,113,629 & 199,682 & 78,468 & 29,840\\
 & DNS\_Spoofing & 1 & 0.972 & 1.81 & 0.449 & 0.0379 & 449,411 & 37,892 & 6,818 & 17,097\\
 & DictionaryBruteForce & 1 & 0.0391 & 0.133 & 0.0426 & 0.00442 & 42,555 & 4,421 & 858 & 2,064\\
 & DoS-HTTP\_Flood & 2 & 3.54 & 7.18 & 2.94 & 2.73 & 280,683 & 73,345 & 3,345 & 7,530\\
 & DoS-SYN\_Flood & 8 & 15.9 & 203 & 193 & 192 & 1,063,368 & 216,035 & 12,655 & 26,616\\
 & DoS-TCP\_Flood & 11 & 21.1 & 267 & 254 & 253 & 1,224,458 & 257,724 & 7,813 & 26,826\\
 & DoS-UDP\_Flood & 17 & 34.2 & 332 & 94.5 & 93.2 & 1,631,487 & 315,805 & 15,663 & 36,222\\
 & MITM-ArpSpoofing & 2 & 2.68 & 3.09 & 0.357 & 0.00817 & 356,725 & 8,169 & 5,552 & 15,068\\
 & Mirai-greeth\_flood & 29 & 59.4 & 99 & 1.24 & 0.192 & 1,237,446 & 190,034 & 106,545 & 36,996\\
 & Mirai-greip\_flood & 22 & 43.7 & 75 & 1.42 & 0.229 & 1,419,214 & 227,231 & 114,217 & 41,915\\
 & Mirai-udpplain & 25 & 50 & 88.9 & 1.1 & 0.153 & 1,098,948 & 150,706 & 103,905 & 35,778\\
 & Recon-HostDiscovery & 1 & 0.228 & 1.37 & 0.765 & 0.414 & 765,116 & 413,810 & 297 & 20,297\\
 & Recon-OSScan & 1 & 0.324 & 0.992 & 0.333 & 0.143 & 333,401 & 142,995 & 640 & 8,490\\
 & Recon-PingSweep & 1 & 0.00785 & 0.0229 & 0.00792 & 0.00224 & 7,922 & 2,242 & 175 & 250\\
 & Recon-PortScan & 1 & 0.201 & 0.832 & 0.323 & 0.161 & 323,400 & 160,567 & 48 & 7,602\\
 & SqlInjection & 1 & 0.00982 & 0.0535 & 0.0202 & 0.000486 & 20,249 & 486 & 416 & 904\\
 & Uploading\_Attack & 1 & 0.00333 & 0.0129 & 0.00645 & 9.7e-05 & 6,445 & 97 & 282 & 363\\
 & VulnerabilityScan & 1 & 1.03 & 3.8 & 1.37 & 0.0945 & 1,371,350 & 94,495 & 22,797 & 58,494\\
 & XSS & 1 & 0.0126 & 0.0402 & 0.0184 & 0.000157 & 18,361 & 157 & 885 & 1,092\\
& \textbf{Total} & 309 & 587.3 & 4,482.5 & 2,547.4 & 2,524.7 & 27,780,501 & 5,143,328 & 1,394,312 & 768,636\\\midrule
CICIoMT2024 & ARP\_Spoofing & 1 & 0.0219 & 0.161 & 0.026 & 0.00424 & 25,975 & 4,239 & 41 & 1,966\\
 & Benign & 1 & 0.225 & 1.94 & 0.863 & 0 & 863,196 & 0 & 315 & 79,383\\
 & MQTT-DDoS-Connect\_Flood & 1 & 1.77 & 17.3 & 4.04 & 4.03 & 12,006 & 5,358 & 1 & 537\\
 & MQTT-DDoS-Publish\_Flood & 1 & 0.353 & 2.75 & 0.209 & 0.203 & 11,454 & 5,053 & 9 & 527\\
 & MQTT-DoS-Connect\_Flood & 1 & 0.132 & 1.28 & 0.254 & 0.249 & 9,149 & 4,183 & 1 & 418\\
 & MQTT-DoS-Publish\_Flood & 1 & 0.588 & 4.43 & 0.0586 & 0.0521 & 11,936 & 5,400 & 1 & 542\\
 & MQTT-Malformed\_Data & 1 & 0.00659 & 0.0513 & 0.00611 & 0.000743 & 6,110 & 743 & 14 & 440\\
 & Recon-OS\_Scan & 1 & 0.0161 & 0.168 & 0.104 & 0.0935 & 104,274 & 93,517 & 1 & 863\\
 & Recon-Ping\_Sweep & 1 & 0.000731 & 0.00741 & 0.00632 & 0.00528 & 6,315 & 5,275 & 23 & 91\\
 & Recon-Port\_Scan & 1 & 0.0804 & 0.84 & 0.513 & 0.499 & 513,099 & 499,240 & 6 & 1,233\\
 & Recon-VulScan & 1 & 0.00249 & 0.0217 & 0.00877 & 0.0077 & 8,774 & 7,699 & 0 & 277\\
 & TCP\_IP-DDoS-ICMP & 8 & 14.2 & 154 & 0.068 & 0.0101 & 67,980 & 10,097 & 6,941 & 4,491\\
 & TCP\_IP-DDoS-SYN & 4 & 7.38 & 80.2 & 59.3 & 59.3 & 61,534 & 27,041 & 2,830 & 2,621\\
\bottomrule\end{tabular}\end{adjustbox}\end{table*}
\begin{table*}[p]\centering\scriptsize
\caption{Captures processed (continued from Table~\ref{tab:v13inventory}).}
\setlength{\tabcolsep}{1.6pt}
\begin{adjustbox}{max width=\textwidth}\begin{tabular}{llrrrrrrrrr}\toprule
Dataset & Capture & Pieces & GB & Packets (M) & Records (M) & Attack rec.\ (M) & Released & Rel.\ attack & Rel.\ attackers' own & Windows\\\midrule
 & TCP\_IP-DDoS-TCP & 4 & 7.41 & 80.4 & 80 & 80 & 69,539 & 26,997 & 4,104 & 3,182\\
 & TCP\_IP-DDoS-UDP & 8 & 15.1 & 164 & 0.244 & 0.18 & 95,347 & 31,151 & 6,926 & 4,588\\
 & TCP\_IP-DoS-ICMP & 4 & 3.84 & 41.6 & 0.0492 & 0.00269 & 49,166 & 2,686 & 1,237 & 4,038\\
 & TCP\_IP-DoS-SYN & 4 & 4.08 & 44.2 & 33.8 & 33.8 & 84,409 & 36,382 & 886 & 3,788\\
 & TCP\_IP-DoS-TCP & 4 & 3.51 & 38 & 37.8 & 37.8 & 75,814 & 32,188 & 770 & 3,701\\
 & TCP\_IP-DoS-UDP & 4 & 5.24 & 56.7 & 0.129 & 0.062 & 101,219 & 33,927 & 952 & 5,509\\
& \textbf{Total} & 51 & 63.9 & 687.2 & 217.5 & 216.2 & 2,177,296 & 831,176 & 25,058 & 118,195\\\midrule
CIC IIoT 2025 & BRUTEFORCE-DICTIONARY-SSH & 5 & 0.0336 & 0.149 & 0.0277 & 0.00256 & 27,651 & 2,556 & 234 & 1,129\\
 & BRUTEFORCE-DICTIONARY-TELNET & 3 & 0.0113 & 0.0794 & 0.0283 & 0.00413 & 28,311 & 4,135 & 206 & 1,030\\
 & Benign & 1 & 0.397 & 2.59 & 1.08 & 0 & 1,082,456 & 0 & 7,349 & 43,239\\
 & DDOS-ACK-FRAG-FLOOD-PORT-1883 & 1 & 0.665 & 0.619 & 0.363 & 0.362 & 29,048 & 28,459 & 27 & 80\\
 & DDOS-ACK-FRAG-FLOOD-PORT-80 & 1 & 0.67 & 0.661 & 0.408 & 0.407 & 29,366 & 28,619 & 56 & 68\\
 & DDOS-CONNECT-FLOOD & 1 & 0.2 & 1.94 & 0.258 & 0.257 & 30,177 & 28,689 & 77 & 93\\
 & DDOS-HTTP-FLOOD-PORT-1883 & 1 & 0.0222 & 0.219 & 0.115 & 0.114 & 30,381 & 28,683 & 97 & 64\\
 & DDOS-HTTP-FLOOD-PORT-80 & 1 & 0.667 & 1.28 & 0.164 & 0.163 & 29,975 & 29,051 & 33 & 103\\
 & DDOS-ICMP-FLOOD & 26 & 11.2 & 122 & 0.0501 & 0.00601 & 50,090 & 6,005 & 5,414 & 3,314\\
 & DDOS-ICMP-FRAG-FLOOD & 26 & 16.7 & 15.7 & 0.0272 & 0.00618 & 27,198 & 6,184 & 2,161 & 2,229\\
 & DDOS-MQTT-PUBLISH-FLOOD & 1 & 0.509 & 3.6 & 0.192 & 0.19 & 30,281 & 28,769 & 71 & 85\\
 & DDOS-PUSH-ACK-FLOOD-PORT-1883 & 1 & 0.52 & 5.65 & 5.62 & 5.62 & 30,648 & 28,998 & 128 & 127\\
 & DDOS-PUSH-ACK-FLOOD-PORT-80 & 1 & 0.727 & 7.89 & 4.96 & 4.96 & 30,642 & 28,916 & 124 & 175\\
 & DDOS-RST-FIN-FLOOD-PORT-1883 & 1 & 0.433 & 4.7 & 4.7 & 4.7 & 28,682 & 27,696 & 64 & 115\\
 & DDOS-RST-FIN-FLOOD-PORT-80 & 1 & 0.112 & 1.21 & 1.21 & 1.21 & 26,639 & 25,001 & 309 & 88\\
 & DDOS-SLOWLORIS-PORT-1883 & 1 & 0.00922 & 0.0726 & 0.0105 & 0.00888 & 10,535 & 8,882 & 87 & 84\\
 & DDOS-SLOWLORIS-PORT-554 & 1 & 0.00317 & 0.0238 & 0.00474 & 0.00312 & 4,740 & 3,124 & 85 & 99\\
 & DDOS-SLOWLORIS-PORT-80 & 1 & 0.00181 & 0.0132 & 0.00426 & 0.00261 & 4,258 & 2,608 & 75 & 111\\
 & DDOS-SLOWLORIS-PORT-8000 & 1 & 0.00501 & 0.0411 & 0.0116 & 0.01 & 11,609 & 10,010 & 90 & 78\\
 & DDOS-SYN-FLOOD-PORT-1883 & 1 & 0.489 & 5.31 & 5.3 & 5.3 & 30,121 & 28,873 & 114 & 135\\
 & DDOS-SYN-FLOOD-PORT-80 & 1 & 0.504 & 5.48 & 5.35 & 5.35 & 29,983 & 29,058 & 155 & 154\\
 & DDOS-SYNONYMOUSIP-FLOOD-PORT-1883 & 1 & 0.54 & 5.87 & 2.94 & 2.93 & 34,031 & 28,770 & 151 & 151\\
 & DDOS-SYNONYMOUSIP-FLOOD-PORT-80 & 1 & 0.527 & 5.72 & 2.72 & 2.72 & 34,952 & 28,735 & 77 & 119\\
 & DDOS-TCP-FLOOD-PORT-1883 & 1 & 0.521 & 5.66 & 5.65 & 5.65 & 30,031 & 28,883 & 156 & 166\\
 & DDOS-TCP-FLOOD-PORT-80 & 1 & 0.526 & 5.72 & 5.71 & 5.71 & 30,294 & 28,634 & 106 & 133\\
 & DDOS-UDP-FLOOD-PORT-1883 & 2 & 1.45 & 15.7 & 0.0299 & 0.0277 & 27,233 & 25,004 & 232 & 370\\
 & DDOS-UDP-FLOOD-PORT-80 & 2 & 1.45 & 15.8 & 0.0397 & 0.0368 & 27,914 & 25,004 & 272 & 358\\
 & DDOS-UDP-FRAG-FLOOD & 2 & 1.34 & 1.25 & 0.0887 & 0.0876 & 26,098 & 25,001 & 35 & 162\\
 & DOS-ACK-FRAG-FLOOD-PORT-1883 & 1 & 0.749 & 0.724 & 0.398 & 0.398 & 29,528 & 28,994 & 11 & 96\\
 & DOS-ACK-FRAG-FLOOD-PORT-80 & 1 & 0.749 & 0.734 & 0.397 & 0.397 & 29,093 & 28,567 & 15 & 100\\
 & DOS-CONNECT-FLOOD & 1 & 0.07 & 0.672 & 0.0942 & 0.0927 & 30,376 & 28,822 & 11 & 111\\
 & DOS-HTTP-FLOOD-PORT-1883 & 1 & 0.4 & 1.12 & 0.0513 & 0.0498 & 30,082 & 28,609 & 11 & 71\\
 & DOS-HTTP-FLOOD-PORT-443 & 1 & 0.000834 & 0.00468 & 0.00197 & 0.0004 & 1,966 & 400 & 13 & 109\\
 & DOS-HTTP-FLOOD-PORT-554 & 1 & 0.00757 & 0.0146 & 0.00277 & 0.00121 & 2,769 & 1,212 & 11 & 79\\
 & DOS-HTTP-FLOOD-PORT-6668 & 2 & 0.0556 & 0.0898 & 0.00936 & 0.00632 & 9,358 & 6,318 & 23 & 204\\
 & DOS-HTTP-FLOOD-PORT-80 & 2 & 0.478 & 0.796 & 0.0365 & 0.0335 & 31,477 & 28,473 & 22 & 190\\
 & DOS-HTTP-FLOOD-PORT-9595 & 1 & 0.076 & 0.286 & 0.0802 & 0.0786 & 27,933 & 26,319 & 13 & 113\\
 & DOS-ICMP-FLOOD & 28 & 4.22 & 45.8 & 0.0451 & 0.00164 & 45,070 & 1,639 & 723 & 2,690\\
 & DOS-ICMP-FRAG-FLOOD & 26 & 18.8 & 18.3 & 0.02 & 0.00153 & 20,012 & 1,535 & 372 & 2,442\\
 & DOS-MQTT-PUBLISH-FLOOD & 1 & 0.00819 & 0.0652 & 0.00757 & 0.006 & 7,567 & 5,999 & 11 & 119\\
 & DOS-PUSH-ACK-FLOOD-PORT-1883 & 1 & 0.145 & 1.57 & 1.54 & 1.54 & 30,089 & 28,633 & 19 & 117\\
\bottomrule\end{tabular}\end{adjustbox}\end{table*}
\begin{table*}[p]\centering\scriptsize
\caption{Captures processed (continued from Table~\ref{tab:v13inventory}).}
\setlength{\tabcolsep}{1.6pt}
\begin{adjustbox}{max width=\textwidth}\begin{tabular}{llrrrrrrrrr}\toprule
Dataset & Capture & Pieces & GB & Packets (M) & Records (M) & Attack rec.\ (M) & Released & Rel.\ attack & Rel.\ attackers' own & Windows\\\midrule
 & DOS-PUSH-ACK-FLOOD-PORT-80 & 1 & 0.159 & 1.73 & 1.61 & 1.61 & 29,987 & 28,652 & 15 & 111\\
 & DOS-RST-FIN-FLOOD-PORT-1883 & 1 & 0.214 & 2.32 & 2.32 & 2.32 & 30,374 & 29,072 & 14 & 117\\
 & DOS-RST-FIN-FLOOD-PORT-80 & 1 & 0.228 & 2.48 & 2.48 & 2.47 & 30,193 & 28,549 & 17 & 84\\
 & DOS-SLOWLORIS-PORT-1883 & 1 & 0.00206 & 0.0154 & 0.00296 & 0.0015 & 2,959 & 1,502 & 9 & 63\\
 & DOS-SLOWLORIS-PORT-554 & 1 & 0.00172 & 0.00869 & 0.00305 & 0.00149 & 3,052 & 1,490 & 11 & 70\\
 & DOS-SLOWLORIS-PORT-80 & 3 & 0.00327 & 0.0213 & 0.00752 & 0.00295 & 7,523 & 2,952 & 39 & 264\\
 & DOS-SLOWLORIS-PORT-8000 & 1 & 0.0012 & 0.00882 & 0.003 & 0.0015 & 2,998 & 1,500 & 13 & 73\\
 & DOS-SYN-FLOOD-PORT-1883 & 1 & 0.148 & 1.6 & 1.57 & 1.57 & 30,416 & 29,116 & 23 & 74\\
 & DOS-SYN-FLOOD-PORT-22 & 2 & 0.427 & 4.64 & 1.55 & 1.55 & 30,856 & 29,366 & 15 & 104\\
 & DOS-SYN-FLOOD-PORT-23 & 1 & 0.0895 & 0.972 & 0.753 & 0.753 & 28,144 & 27,476 & 4 & 49\\
 & DOS-SYN-FLOOD-PORT-443 & 1 & 0.132 & 1.43 & 0.809 & 0.808 & 28,225 & 27,440 & 8 & 68\\
 & DOS-SYN-FLOOD-PORT-554 & 2 & 0.154 & 1.67 & 1.58 & 1.58 & 26,504 & 25,000 & 18 & 108\\
 & DOS-SYN-FLOOD-PORT-557 & 1 & 0.0921 & 0.999 & 0.786 & 0.785 & 27,647 & 26,941 & 6 & 40\\
 & DOS-SYN-FLOOD-PORT-80 & 1 & 0.133 & 1.44 & 1.44 & 1.43 & 32,579 & 31,338 & 23 & 90\\
 & DOS-SYNONYMOUSIP-FLOOD-PORT-1883 & 1 & 0.279 & 3.03 & 1.52 & 1.51 & 39,388 & 28,542 & 15 & 69\\
 & DOS-SYNONYMOUSIP-FLOOD-PORT-80 & 1 & 0.207 & 2.25 & 1.53 & 1.51 & 51,423 & 28,785 & 6 & 94\\
 & DOS-TCP-FLOOD-PORT-1883 & 1 & 0.146 & 1.58 & 1.55 & 1.55 & 30,360 & 28,841 & 25 & 64\\
 & DOS-TCP-FLOOD-PORT-22 & 2 & 0.13 & 1.41 & 1.41 & 1.41 & 30,710 & 29,164 & 18 & 99\\
 & DOS-TCP-FLOOD-PORT-23 & 1 & 0.0719 & 0.78 & 0.774 & 0.774 & 28,234 & 27,443 & 29 & 42\\
 & DOS-TCP-FLOOD-PORT-443 & 1 & 0.142 & 1.54 & 0.771 & 0.771 & 28,411 & 27,559 & 10 & 49\\
 & DOS-TCP-FLOOD-PORT-554 & 2 & 0.159 & 1.72 & 1.62 & 1.62 & 26,423 & 25,000 & 22 & 157\\
 & DOS-TCP-FLOOD-PORT-80 & 1 & 0.138 & 1.5 & 1.49 & 1.49 & 29,384 & 28,034 & 25 & 105\\
 & DOS-UDP-FLOOD & 5 & 2.32 & 25.2 & 0.0318 & 0.0257 & 31,017 & 25,000 & 101 & 588\\
 & DOS-UDP-FRAG-FLOOD & 26 & 18.9 & 17.9 & 0.568 & 0.554 & 38,428 & 24,999 & 248 & 2,330\\
 & MALWARE-MIRAI-SYN-FLOOD & 8 & 0.105 & 0.91 & 0.498 & 0.464 & 53,918 & 20,158 & 213 & 1,449\\
 & MALWARE-MIRAI-UDP-FLOOD & 8 & 0.132 & 0.849 & 0.483 & 0.444 & 61,741 & 23,018 & 237 & 1,571\\
 & MITM-ARP-SPOOFING & 21 & 0.07 & 0.195 & 0.0552 & 0.00228 & 55,227 & 2,283 & 431 & 2,774\\
 & MITM-IMPERSONATION & 14 & 0.0126 & 0.0909 & 0.0286 & 0.0069 & 28,638 & 6,900 & 160 & 1,280\\
 & MITM-IP-SPOOFING & 25 & 8.13 & 88.4 & 0.0393 & 0.00158 & 39,325 & 1,576 & 303 & 2,214\\
 & RECON-HOST-DISC-ARP-PING & 29 & 0.237 & 2.49 & 1.26 & 1.21 & 1,259,709 & 1,213,799 & 503 & 2,607\\
 & RECON-HOST-DISC-TCP-ACK-PING & 29 & 0.204 & 2.13 & 1.07 & 1.03 & 1,072,817 & 1,027,552 & 501 & 2,493\\
 & RECON-HOST-DISC-TCP-SYN-PING & 29 & 0.224 & 2.34 & 1.18 & 1.14 & 1,181,587 & 1,135,870 & 497 & 2,564\\
 & RECON-HOST-DISC-TCP-SYN-STEALTH & 29 & 0.249 & 2.63 & 1.33 & 1.28 & 1,327,569 & 1,281,649 & 507 & 2,628\\
 & RECON-HOST-DISC-UDP-PING & 29 & 0.225 & 2.35 & 1.19 & 1.14 & 1,185,125 & 1,139,171 & 504 & 2,588\\
 & RECON-OS-SCAN & 29 & 0.0956 & 0.88 & 0.436 & 0.387 & 435,986 & 386,999 & 393 & 2,516\\
 & RECON-PING-SWEEP & 1 & 0.00135 & 0.00934 & 0.00634 & 0.00472 & 6,339 & 4,721 & 12 & 89\\
 & RECON-PORT-SCAN & 29 & 0.238 & 2.44 & 1.22 & 1.17 & 1,223,500 & 1,174,566 & 507 & 2,547\\
 & RECON-VULN-SCAN & 29 & 0.0881 & 0.71 & 0.35 & 0.303 & 349,890 & 303,128 & 380 & 2,596\\
 & WEB-BACKDOOR-UPLOAD & 1 & 0.00281 & 0.0186 & 0.00598 & 0.000481 & 5,980 & 481 & 37 & 219\\
 & WEB-COMMAND-INJECTION & 1 & 0.0118 & 0.073 & 0.0295 & 0.000745 & 29,520 & 745 & 171 & 1,023\\
 & WEB-SQL-INJECTION & 1 & 0.0139 & 0.0372 & 0.0105 & 0.000748 & 10,510 & 748 & 72 & 424\\
 & WEB-SQL-INJECTION-BLIND & 1 & 0.152 & 0.433 & 0.0557 & 0.0305 & 55,651 & 30,502 & 169 & 1,014\\
 & WEB-XSS & 1 & 0.0225 & 0.0861 & 0.0122 & 0.00674 & 12,187 & 6,738 & 39 & 222\\
& \textbf{Total} & 527 & 100.5 & 488.2 & 85.2 & 83.2 & 11,149,118 & 9,114,232 & 25,590 & 98,230\\
\bottomrule\end{tabular}\end{adjustbox}\end{table*}

\subsection{Streaming extraction of every packet}
\FigPipeline

Fig.~\ref{fig:pipeline} summarises the procedure; Supplementary Note~\ref{sec:v12} gives the definitions in full. Every PCAP piece is downloaded from the pinned mirror, checked against its SHA-256 and read in chunks cut on whole seconds. The pieces of a capture are one stream (a \emph{chain}): everything before a cut is folded into the capture's state---per-second event tables of the last 61\,s, from which every windowed feature and attacker count is computed, the first TTL and first sighting of every sender, IP--MAC bindings, the first DNS answer per name, recent ARP and DNS requests, the initiator and start of every open flow---so no record depends on where a chunk starts, and every record is emitted, also in the first seconds of a piece. Windows are the 1, 10 and 60 absolute seconds ending with the record's first second, so features use only earlier traffic. A chain is cut, and its state discarded, where the split changes side (below). \ft{history_s} gives the seconds of state behind every record. On machines that stop a job after some hours, the state of a capture is saved between two pieces and the next job continues from it. A synthetic test checks that every record is identical whatever the chunk size and wherever a capture is cut into pieces, and a pilot repeated this check on segments of real captures of every kind before the extraction.

Packet fields are decoded by a vectorised parser that checks the link type, decodes 802.1Q, QinQ and IPv6, keeps wire lengths, the truncation flag and the TCP sequence numbers that the label rules need, joins non-first fragments to their datagram's flow by IP ID, and passes only frames with an application payload (HTTP, DNS, MQTT, login exchanges, GRE, ICMP errors) to per-packet inspection.

\subsection{Reference labels}
\emph{Attackers.} A per-capture inventory of senders identifies the seven Raspberry Pi attackers of CICIoT2023 by their MAC addresses; four of them recur in CICIoMT2024. Attackers change IP addresses between captures, so IP addresses are never used as identities. Three further Raspberry Pis are victims according to the dataset's victim list.

\emph{Attacker background profile.} In the benign capture, the attackers' traffic is benign by definition. Its (peer MAC, protocol, service port) triples---casting to a Chromecast on port 8009, SSDP and HTTP to a Hue bridge, mDNS, DNS, ARP---form the attackers' background profile.

\emph{Flow labels.} Fig.~\ref{fig:labels} contrasts the two labellings. The release labels in two passes and records the rule behind every attack label in \ft{label_rule} (Table~\ref{tab:v13labels}). The unit of labelling is the record, a one-second slice of a bidirectional flow: it is attack traffic if any rule applies to it, so a record can hold both attack and benign packets. The first pass takes precedence, and the second-pass rules only promote records that the first pass left benign. The labels are therefore rule-derived reference labels, not independently verified ground truth: they depend on the inventory of the attacking machines and on their benign profiles, which decide most attack labels (rule 1, Table~\ref{tab:v13rules}); an attack sent from a machine that is not in the inventory, or one that uses an exchange of the attacking machine's benign profile, stays benign, and a non-profile exchange of an attacking machine is attack traffic even if it did no harm. The label checks of Section~\ref{sec:labelchecks} support the labels, and a record-level audit of a stratified sample by language-model reviewers (Section~\ref{sec:labelaudit}) bounds their error per stratum; neither is an adjudication of every record. First pass: a record is attack traffic if an attacking machine sends or receives it and it is not one of the machine's background exchanges (a profile keyed by peer, protocol and service from the benign capture, pooled over the attacking machines, and background services below a per-service packet limit while the machine is quiet; rule 1); ARP and IPv6 neighbour discovery of the attackers count only for attacks that use ARP; in the spoofing captures, traffic relayed by an attacker and ARP poisoning (an attacker's MAC with a foreign address, from an inventory of the attackers' own addresses per capture) are attack traffic (rule 7, whose code replaces that of rules 1 and 2). Second pass, in a fixed order in which each step sees the labels of the steps before it and only promotes records still benign, with the attacker's activity counted in a window centred on the record (the reference labels may look ahead): profile traffic is attack traffic when its peer is attacked within $\pm$5\,s (rule 2); when the attacking machine sends more packets per second to the record's peer than one threshold per testbed, the 99.9th percentile of the attacking machines' per-second packet rates to a peer in the benign capture, pooled over the machines, and at least 20 packets/s (rule 3, \ft{att_peer_pkts_s}); when a packet-level attack mechanism matches the record (rule 4) or, in scan captures, its host window (rule 6), the mechanisms being re-derived by a statistical criterion against the benign capture; replies to attack packets (TCP SYN-ACK and resets, ICMP echo replies and errors that quote an attack packet) are attack traffic (rules 5, 8); rules 6 and 8 label no released record. In CIC IIoT 2025 a last step first demotes to benign the rule-1 and rule-2 records between an attacking machine and a multicast or broadcast address at or below the volume threshold (outside the ARP captures), and then rule 9 labels the infected devices of the Mirai recordings: a host with a TCP connection to port 48101 of an attacking machine (Mirai's scan-report listener, to which a bot reports the credentials it has brute-forced; the command-and-control channel uses port 23 by default, so a bot that never reports is not identified by this rule) is a bot, and its traffic that it never shows in the benign capture is \ft{MALWARE-MIRAI-<flood>} when it goes to the flood's target and \ft{MALWARE-MIRAI-PROPAGATION} otherwise. Rule 9 runs after the first pass; it promotes only bot records that the earlier rules left benign, and gives the Mirai records of the earlier rules their phase name without changing their rule. \ft{label_rule} keeps one rule per record, the rule that set its final label (rule 7 replaces rules 1 and 2; a demoted record has rule 0), so removing the records of a rule through \ft{label_rule} is exact only where no other rule would also have applied; the label sensitivity analysis measures each rule this way, and an exact recomputation without a rule reruns the labelling of the extraction with that rule disabled.

\emph{Attacker background.} Records that an attacker MAC sends or receives without being attack traffic (in the benign capture, all of them)---its ARP traffic during attacks that do not use ARP, and exchanges matching its background profile---are flagged \ft{attacker_background}. They are neither ordinary background (their source context is that of the ongoing attack) nor attack, and they are released with their own flag so that users can choose how to treat them; the experiments of this descriptor leave them out of the benign class and evaluate them separately.

\emph{DoS versus DDoS.} For every attack record, the distinct attacker MACs sending attack packets to the same target are counted in the record's second (\ft{n_attackers_1s}) and in the 10 absolute seconds ending with it (\ft{n_attackers_10s}). Where both variants of an attack exist, the behavioural label \ft{label_behaviour} is DDoS if at least two attacking machines hit the target in those 10\,s, DoS if one does, and keeps the capture's name if none is measured. The eight CICIoT2023 DDoS captures without a DoS form (ACK, ICMP and UDP fragmentation, ICMP flood, PSH-ACK, RST-FIN, SlowLoris and SynonymousIP) keep the DDoS label.

\subsection{Records and features}
\begin{figure}[!t]\centering
\begin{tikzpicture}[font=\scriptsize, x=1cm, y=1cm,
  lane/.style={draw=ink2!60, rounded corners=1pt, minimum height=0.52cm, inner sep=1.5pt, align=left, anchor=west, text width=3.55cm},
  arr/.style={-{Stealth[length=1.4mm]}, draw=ink2}]
\node[draw=ink2, fill=c1!12, rounded corners=1.5pt, minimum width=1.4cm, minimum height=4.1cm, align=center] (pk) at (0,-0.55) {All packets\\of the piece\\[2pt]$P$};
\node[draw=ink2, fill=c3!15, rounded corners=1.5pt, align=center, anchor=west] (rec) at (1.2,1.12) {record $r=(s_r,d_r,m_r,t_r)$: own packets $P_r$};
\node[lane, fill=c1!6] (l1) at (1.2,0.42) {\textbf{target} $d_r$: packets, sources, SYNs, replies ($t$, B10)};
\node[lane, fill=c1!6] (l2) at (1.2,-0.26) {\textbf{source} $s_r$: targets, ports, failed connections ($t$, B10)};
\node[lane, fill=c1!6] (l3) at (1.2,-0.94) {\textbf{pair} $(s_r,d_r)$: SYNs per port, replies, attempts (B10, B60)};
\node[lane, fill=c1!6] (l4) at (1.2,-1.62) {\textbf{MAC} $m_r$, senders of $d_r$: heavy hitters, claims, relay};
\node[lane, fill=c2!10] (l5) at (1.2,-2.30) {\textbf{history} $H(r)$: IP--MAC binding, first TTL, first seen};
\draw[arr] (pk.east|-rec) -- (rec.west);
\foreach \l in {l1,l2,l3,l4,l5} \draw[arr] (pk.east|-\l) -- (\l.west);
\node[draw=ink2, fill=c3!15, rounded corners=1.5pt, align=center, text width=1.05cm, minimum height=3.15cm] (f) at (6.55,-0.94) {209\\features\\of $r$};
\draw[arr] (rec.east) -| (f.north);
\foreach \l in {l1,l2,l3,l4,l5} \draw[arr] (\l.east) -- (f.west|-\l);
\end{tikzpicture}
\caption{Aggregation of a record's features: its own packets, and context sets keyed by the record's roles (target, source, pair, sender MAC) over 1-, 10- and 60-s windows, plus causal references built from earlier packets. All sets use every packet of the piece, before sampling.}\label{fig:agg}
\end{figure}
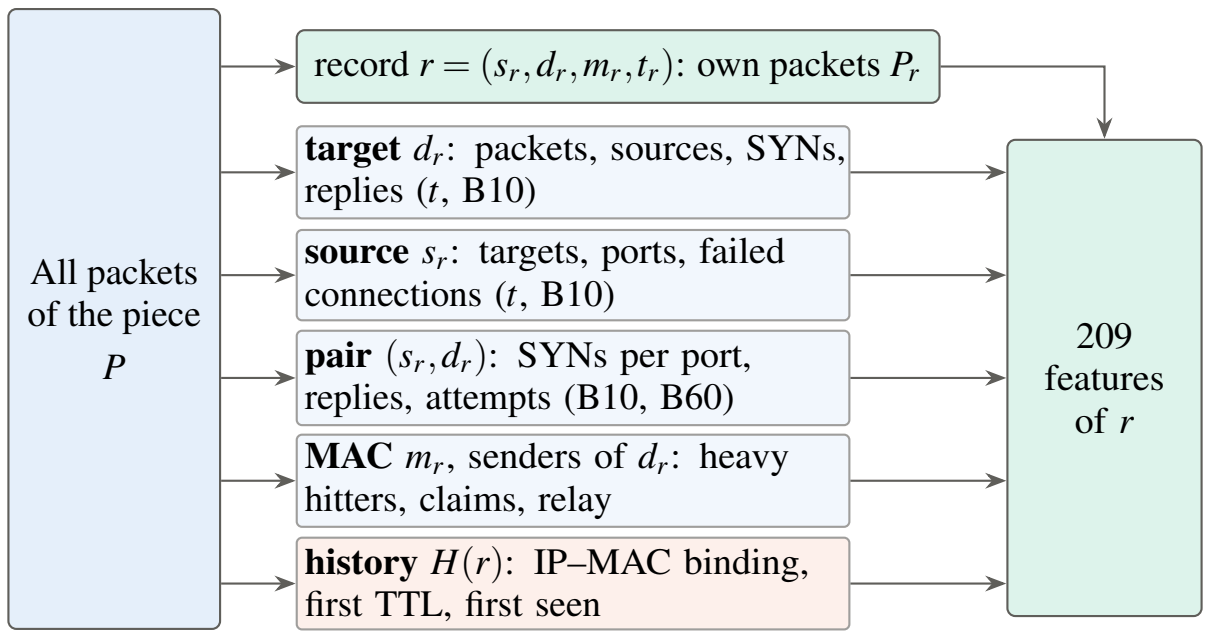

\begin{figure*}[!t]\centering
\includegraphics[width=\textwidth]{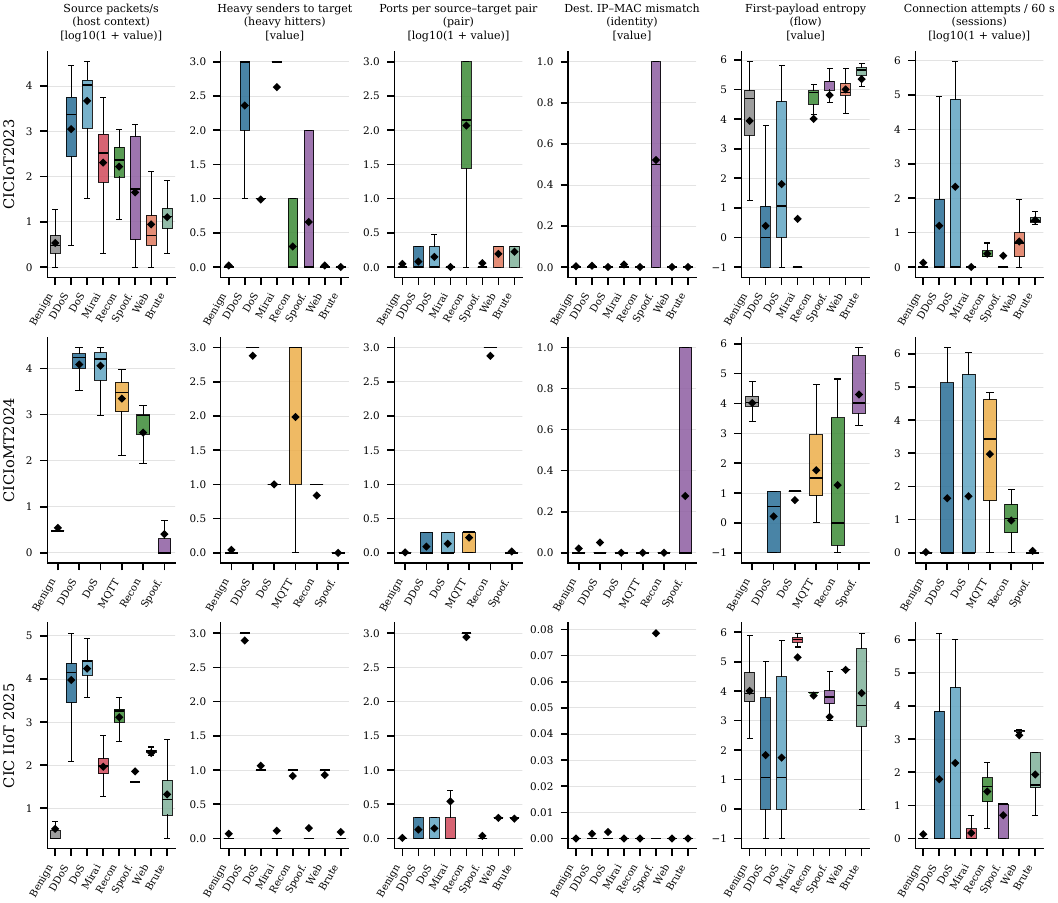}
\caption{Distribution of one feature of each group by attack category on the three datasets (at most 5,000 training records per category, attacker background excluded; CICIoT2023 and CICIoMT2024: training pool of the main benchmark; CIC IIoT 2025: all training records; boxes: quartiles, whiskers: 1.5 interquartile ranges, diamonds: means). Each group separates the categories it was designed for on all three testbeds: host context the floods, heavy hitters DDoS (and, in CICIoT2023 and CICIoMT2024, Mirai and MQTT floods), pair features the scans, identity the spoofing attacks (in CIC IIoT 2025 only some of the MITM records show a mismatch: mean 0.08, median 0), payload entropy the floods without payload, sessions the connection floods.}\label{fig:features}
\end{figure*}

A \emph{flow record} is a one-second slice of a bidirectional flow on the absolute clock (5-tuple for IP traffic, sender/target protocol addresses for ARP; a new SYN on a tuple starts a new flow), described by 209 \emph{model-input features} and by analysis features that are never model inputs. The features aggregate packets along the roles that define the attacks (Fig.~\ref{fig:agg}): the record's own packets; the packets reaching its target, sent by its source, exchanged by the pair, and sent by its MAC address over 1-, 10- and 60-s windows that end with the record; and references kept for the chain (IP--MAC bindings, first TTL, first sighting). \ft{features_v13.json} assigns every column one role and every feature a group---\ft{record} (138), \ft{windowed} (28), \ft{l2} (13), \ft{stack} (10), \ft{xdir_timing} (8), \ft{sender_fingerprint} (6), \ft{hh} (4), \ft{mqtt_malformed} (2)---and tags that name what a value depends on besides the traffic's behaviour (\ft{history_dependent}, \ft{chain_drift}, \ft{offset_sensitive}, \ft{superframe_sensitive}, \ft{l2_sensor}, \ldots), so that a study can leave such features out. The capture-wide analysis features (window statistics over 60\,s, cross-host Z-scores and margins, network-wide context) are released for analysis; they fingerprint the recording session or do not transfer between the testbeds, so they are not model inputs. Supplementary Note~\ref{app:features} lists the 209 features by group with their tags and defines them.

The extraction steps (packet decoding, flow assembly, the state carried along a chain, the windowed context and the two labelling passes) are defined in Supplementary Note~\ref{sec:v12}.

\subsection{Splits}
The split is in time. The pieces of a multi-piece capture are ordered by their first packet and assigned whole to training or test; the chain of pieces is cut where the side changes, and the last 65\,s before the change are released with \ft{split} = \ft{gap}. A single-file capture is cut by active capture time (occupied seconds, so idle periods do not count) into up to five blocks of 70\% training and 30\% test time, each side ending with a gap of length $g$: for a block of at least 650\,s, $g$ = max(5\% of the block, 65\,s); for a shorter block (a capture shorter than 650\,s of active time is one block), $g$ = max(5\% of the block, min(2\,s, 25\% of the block)), so the gaps of the one-minute CIC IIoT 2025 recordings are 2--3\,s; a capture whose gap would be shorter than 2\,s (under 8\,s of active time) is not split. The threshold of 650\,s is an implementation choice: a block just under it gets a gap of 5\% of the block (about 32\,s), one at 650\,s a gap of 65\,s. Each block has two gaps, one at the end of its training part and one at the end of its test part; the chain is cut and the state discarded in every gap. No record's history therefore reaches the other side of the split, also where a gap is shorter than the 60-s windows (Section~\ref{sec:v13results}); a long session (SlowLoris, brute force, relayed MITM sessions) can still have slices on both sides.

\subsection{Release sampling}\label{sec:sampling}
Every record of the benign traffic, of the attacking machines' own traffic and of the classes that are not sampled is released, the records in the split gaps included. The attack records of the flood captures (DDoS, DoS and Mirai, and the MQTT floods of CICIoMT2024; the SlowLoris captures are not capped) produce up to 1.5 million (CICIoT2023) and 3.4 million (CICIoMT2024) records per minute; for them at most 600 records per minute and behavioural label are kept, drawn uniformly without replacement, and \ft{sample_weight} gives the number of produced records each kept record stands for. The draw is made in each analysed span (a chunk of a piece) as it is extracted: the span's quota for a minute and label is the cap times the share of the minute that ends within the span, minus what the earlier spans of that minute kept, and at least one record, so the cap can be exceeded by one record per span. The first-stage stratum is therefore the span, minute and label; a kept record's \ft{sample_weight} is the stratum's produced records divided by its kept records, so the weights of every stratum sum exactly to its produced records, and a different chunk size changes which records are drawn, and the counts per minute and label by at most one record per span (in the chunk-size check of CIC IIoT 2025 they were unchanged). Records of a second-pass rule that the cap removes are kept in \ft{dropped/} with an empty weight; the kept records of their stratum already stand for them. In CIC IIoT 2025 the second, class-level cap is a uniform subsample of each DoS and DDoS class (training and test in proportion) and multiplies the weight by the inverse of the class's sampling fraction, so the final weight is the product of the two inverse inclusion probabilities; after this stage the weighted counts estimate the produced class totals without bias but do not restore them exactly. Weighted counts refer to the extraction ranges that were read, not to the CIC IIoT 2025 recordings that were not read. Both stages keep at least one record of every stratum that has records, so no stratum with records has a zero inclusion probability. The class cap of CIC IIoT 2025 works per behavioural label (the attack and the attacked port): a label with more than 25,000 records in training and test combined keeps 25,000, drawn uniformly within its training and within its test records in proportion to their numbers, so its second-stage strata are the label's training and its test records, each with its own factor (records of the label and split over those kept; kept = max(1, round(25,000 $\times$ share of the split)), seed 13). 45 labels are capped, in 89 training and test parts because \ft{DDOS-RST-FIN-FLOOD-PORT-80} has training records only; the weights were audited per group. The minimum of one record per split and the rounding are reconciled to the total: every capped label keeps exactly 25,000 records, and a split without records of the label (the test side of \ft{DDOS-RST-FIN-FLOOD-PORT-80}) keeps none. The released files of CIC IIoT 2025 were checked against the produced counts: no weight is missing or below 1, no \ft{record_id} repeats, and the weighted sums agree with the produced records to within 0.016\% in each of the 595 capture, label and split groups that only the first stage samples (the weights are written with six significant digits) and to within 0.007\% in each of the 89 training and test parts of the capped labels; within a capped label, the sums per capture are estimates. The released folders of CICIoT2023 and CICIoMT2024 were checked against their sampling frames: no weight is missing, no \ft{record_id} repeats, and the weighted sums equal the produced records of every capture, minute and label to within $5\times10^{-9}$ (2,547,352,130 produced records in CICIoT2023, 217,521,396 in CICIoMT2024). A minute that a split boundary cuts is one first-stage stratum, so per split the weighted counts are estimates there: 21 of the CICIoT2023 and 25 of the CICIoMT2024 capture, label and split groups differ from their produced records by more than $10^{-4}$, by at most 2.6\% and 5.1\%. Span identifiers are not in the release: the spans follow from the chunk settings recorded in the run manifest and are reproduced only by rerunning the extraction with the same code and settings, so the inclusion probability of a single record cannot be recomputed from the release alone; the aggregate checks above hold for every capture, minute and label. A record whose history the event-table cap shortened is identified by \ft{history_s} below \ft{chain_age_s} (capped at 60\,s) less 1\,s; the release has no separate flag for it. The window records' weights sum to the 10-frame windows of each capture (packets of its pieces divided by 10) to within 0.1\%, except the CICIoT2023 UDP-fragmentation capture ($-$2.0\%), whose clock is set back in one piece; per piece they differ by up to 2.4\%, because a minute that spans two pieces of a chain is one stratum. The evaluation pools are a further sampling stage, drawn per class without the weights (with a benign allocation per capture), for balanced evaluation. The benchmark's scores are balanced scores on the pools; the weighted scores that the benchmark also reports apply \ft{sample_weight} within the pools (macro F1 from the weighted confusion matrix, AUROC with weights), which gives sample-weighted pool metrics: they correct for the flood cap within a class but do not estimate the traffic's distribution, because the pools' own inclusion probabilities (the benign allocation per capture included) are not in the weights. Prevalence-weighted metrics should be computed on the full released test split with \ft{sample_weight}, from a weighted confusion matrix; its cells estimate the produced counts, while F1 and AUROC are nonlinear functions of them and not unbiased estimators, and the prevalence they reflect is that of the recordings, not of a real network. Window records are capped at 60 per minute of a piece. Only 7\% of the CIC IIoT 2025 records have a complete 60-s history, because its recordings are about one minute long; its benchmark therefore uses the pools of all records, not those of complete history, and \ft{history_s} lets a study select or compare records by their history. The sampling frame gives the produced and kept records per piece, minute, label, rule, split and chain.

For the experiments, evaluation pools are drawn from the released records (Section~\ref{sec:records}).

\subsection{CIC IIoT 2025 (DataSense): source, labels and attack types}\label{sec:datasense}
The two CIC IoT datasets share one recording methodology; CIC IIoT 2025 was recorded differently, and this subsection gives what its extraction does beyond the steps above. Its records, validation and benchmark results are reported with those of the other two datasets in the following sections.
\begingroup\sloppy                    
\emph{Source.} CIC IIoT 2025 (DataSense)~\cite{firouzi2025datasense} was recorded by the Canadian Institute for Cybersecurity on an industrial-IoT testbed and released as raw captures with synchronised sensor logs; CIC describes 50 attack types in seven categories. The extraction uses the official raw files (\ft{raw_files/}: \ft{benign_data/benign.tar.xz} and \ft{attack_data/}\{\ft{bruteforce}, \ft{ddos}, \ft{dos}, \ft{malware}, \ft{mitm}, \ft{recon}, \ft{web}\}\ft{.tar.xz}); every archive holds, per recording, a PCAP file and a JSON file of the MQTT sensor messages, which are not used. The benign capture (\ft{benign_whole-network3.pcap}, pcapng) covers 12.0\,h of the whole network on 9 September 2025; the attack recordings (pcap) were made in January and February 2025, each of one attack against one target device and about one minute long (median 63\,s, from the extraction's key files). Forty-eight unicast MAC addresses send in the benign capture: the router, the switch, the access point, an edge server running the web application, the MQTT broker, 14 Arduino sensors that publish to it, IP cameras, smart plugs and Raspberry Pis. The benign capture and the attack recordings were recorded seven months apart; the attack captures contain Ethernet frames padded to the 60-byte minimum and the benign capture unpadded frames, so the extractor counts every frame as at least 60 bytes long, which changes nothing on padded captures but removes a length difference that would tell the two periods apart.

\emph{Extraction and labels.} The records are produced by the extractor of CICIoT2023 and CICIoMT2024 with a DataSense profile and the dataset-specific rules documented in the README of the dataset folder. One Raspberry Pi (\ft{e4:5f:01:55:90:c1}) runs every brute-force, web, reconnaissance, MITM and DoS attack and the Mirai command and control (checked on the DoS recordings by the senders of the flood packets); five further Raspberry Pis flood in the DDoS recordings, which are labelled with their own attacker set. Every recording is a chain of its own, so the state of the extractor never carries from one recording to another. Rules specific to DataSense label brute force by the attacked service, demote to benign the rule-1 and rule-2 records between an attacking machine and a multicast or broadcast address at or below the volume threshold outside the ARP attacks, label Mirai by phase (the bots are found by their connection to Mirai's scan-report port 48101; their flows to the flood target take the flood label, infection, control and scanning \ft{MALWARE-MIRAI-PROPAGATION}), label reconnaissance by behaviour (the five host-discovery captures are 99.5\% SYN probes to the default port list, the same traffic as the port scans, so their records are named by what they are), and label an attacker's ARP exchange as spoofing when neither address is its own. The volume rule's threshold, learned from the attacking machine's records in the benign capture, is the floor of 20 packets/s (their 99.9th percentile is 1 packet/s). The benign capture is the only long chain; so that the age of the chain behind a record does not tell the benign capture from the one-minute recordings, it is redrawn in chains that match the chains of the attack recordings, and the uncut capture, used only to check the age of the chain, is not part of the release or its totals.

\emph{What was read, and the records.} All recordings of the brute-force, web, reconnaissance, MITM and malware categories and the benign capture were read whole. The DoS and DDoS archives hold many recordings of the same floods against different targets (the DoS archive 320 recordings, 102.6\,GB uncompressed); of them, every recording of the classes with few records per recording (ICMP and ICMP-fragment floods, SlowLoris, UDP-fragment floods) and enough recordings of the dense floods to reach the final cap of 25,000 records per DoS and DDoS behavioural label (training and test combined) were read whole, in all \VXIIIPiecesIIoT{} recordings with \VXIIIPacketsIIoT{} packets (the recordings read are listed in \ft{ddos_plan_v13_25k.json}, \ft{dos_plan_v13_25k.json} and \ft{dos_plan_v13_extra.json} of the dataset folder); one DDoS recording (RST-FIN flood on port 1883) exceeded the memory of the extraction machine and its first 60\% was read. The extraction ran in five output folders with the smaller analysis spans that CICIoMT2024 used (100,000 packets per span with up to 50,000 packets of history; for the floods 50,000 and 20,000, and a flood cap of 40,000 records per minute and label in the DoS and DDoS recordings, 600 in the Mirai recordings) and produced \VXIIIIIoTProduced{} records; every recording ended with status \ft{ok} and no late packets. When the records are written, every DoS and DDoS behavioural label (the attack and the attacked port) with more than 25,000 records in training and test combined is sampled down to 25,000 (uniformly within its training and within its test records, in proportion to their numbers) and its \ft{sample_weight} multiplied accordingly, so weighted counts estimate the produced records without bias, though they no longer restore them exactly; the gap records are kept. The release holds \VXIIIRecordsIIoT{} records of 83 behavioural labels (Fig.~\ref{fig:v13classesiiot}). The split treats the recordings of an archive attack (the attack and, for the floods, the attacked port) as the pieces of a capture: an attack with several recordings sends each of them whole to one side, so 468 of the 526 attack recordings lie whole on one side, and only the 58 recordings of attacks recorded once are cut in time like a single-file capture of CICIoT2023 and CICIoMT2024 (the RST-FIN flood on port 80 is training only; the SYN and TCP floods on port 554 have one training and one test recording); the benign capture, the 527th recording, is split in time. A behavioural label recorded several times can span attacks recorded once, so the cut recordings still hold most test records of many labels (89.8\% of those of the 38 labels recorded more than once). Because a recording lasts about a minute, only \VXIIIIIoTHistoryComplete\% of the records have 60\,s of history; the benchmark of CIC IIoT 2025 therefore uses all records, as the analysis plan specifies, while the main benchmark of CICIoT2023 and CICIoMT2024 uses those with complete history.

\emph{Attack types: the fine labels without the port.} The archives name every recording by its attack and, for the floods, by the attacked port, and the release keeps these names in \ft{label_behaviour}: 82 attack labels and benign. The port is a setting of the attack tool, not a behaviour of the attack. The floods of one kind were recorded against up to seven services (the DoS SYN flood against ports 22, 23, 80, 443, 554, 557 and 1883, the HTTP flood against six, SlowLoris against four), so the 28 flood names of the dataset's attack list become 64 labels; a model trained on them learns to tell the target's service apart (the service, \ft{svc}, is the input with the largest SHAP share of a reference trained on the 82 labels) rather than the attack, and that does not carry over to a network where the same attack hits another service or the tool is pointed at another port. Every fine-grained result for CIC IIoT 2025 in this paper is therefore on the \VXIIIIIoTAttackTypes{} attack types, \ft{label_behaviour} without its \ft{-PORT-<n>} suffix (Fig.~\ref{fig:v13classesiiot}). They are the attack list published with the dataset (49 names, announced as 50), with its five host-discovery variants as one type, since their records are one probe behaviour (above), and with Mirai's infection, control and scanning traffic (\ft{MALWARE-MIRAI-PROPAGATION}) as a type of its own. The label is changed after sampling: the benchmark samples are still drawn per released label, so every port variant of a flood keeps its share of the type's records.

\endgroup

\section{Data Records}\label{sec:records}
This section describes what the Zenodo record holds for the three datasets: the files, the two kinds of record (flow records and window records), the sampling and split columns, the evaluation pools of the benchmark, the content per class and the keys by which corrections can be joined.

\subsection{Repository}\label{sec:deposit}
The release, IoT-PRISM release 1.3, is deposited in Zenodo as one record, \emph{Corrected-label, leakage-controlled flow records rebuilt from the packet captures of CICIoT2023, CICIoMT2024 and CIC IIoT 2025 (release 1.3)}, DOI \href{https://doi.org/\VXIIIZenodoDOI}{\VXIIIZenodoDOI} (Table~\ref{tab:zenodo}; \VXIIIZenodoSize\,GB). The record was published on 2 December 2026 and is openly accessible. The record holds one zip file per dataset, each with the dataset folder described below, its README and the SHA-256 checksum of every file in it, the two further zips of CIC IIoT 2025, its sampling frame (produced and kept records per piece, minute, label, rule, split and chain; \ft{iiot2025_v13_sampling_frame.zip}) and its records removed by the flood cap after a second-pass promotion (\ft{iiot2025_v13_dropped.zip}), and three files of the record itself: a README (files, how to read them, what is left out), the role and definition of every column (\ft{features_v13.json}) and the checksums of the record's files. The key files (addresses, ports and absolute time per record) are not deposited. The record is built from the extraction: before the upload, the rebuilt CICIoT2023 folder is checked against the folder on which the analyses of this descriptor ran (every file identical except the files cut by rows, which hold the same rows, and the total size recorded in \ft{summary.json}), and every uploaded file is checked by its MD5 checksum. The original captures remain under CIC's terms of use (Section~\ref{sec:methods}): the CIC dataset pages allow the datasets to be redistributed, republished and mirrored in any form, provided that any use or redistribution cites the dataset and its research paper (\url{https://www.unb.ca/cic/datasets/index.html}, accessed 28 November 2026); the derived records are released under CC BY 4.0 with those citations, and the README of the record repeats them.

\begin{table}[!t]\centering\scriptsize
\caption{Files of the Zenodo record (DOI 10.5281/zenodo.24382005; published 2 December 2026; sizes in decimal units). The zip files are stored without compression: the record files inside are gzip-compressed CSV.}\label{tab:zenodo}
\setlength{\tabcolsep}{3pt}
\begin{tabular}{p{5.0cm}>{\raggedright\arraybackslash}p{8.0cm}p{2.0cm}}\toprule
File & Content & Size\\\midrule
\ft{ciciot2023_v13.zip} & CICIoT2023: dataset folder (flow and window records, dropped records, sampling frame, chains, run record, label and split counts, README, SHA256SUMS) & 5.41\,GB\\
\ft{ciciomt2024_v13.zip} & CICIoMT2024: dataset folder (as above) & 250\,MB\\
\ft{iiot2025_v13.zip} & CIC IIoT 2025: flow and window record files, label counts, extraction plans, README, SHA256SUMS & 596\,MB\\
\ft{iiot2025_v13_}\allowbreak\ft{sampling_frame.zip} & CIC IIoT 2025: sampling frame (produced and kept records per piece, minute, label, rule, split and chain) & 105.2\,kB\\
\ft{iiot2025_v13_}\allowbreak\ft{dropped.zip} & CIC IIoT 2025: records removed by the flood cap after a second-pass promotion & 8.8\,kB\\
\ft{README.md} & the record: files, how to read them, what is left out & 2.7\,kB\\
\ft{features_v13.json} & role and definition of every column & 29.9\,kB\\
\ft{SHA256SUMS} & SHA-256 of the other files of the record & 0.6\,kB\\
\bottomrule\end{tabular}\end{table}

\subsection{Files}
Each dataset is one folder written from its extraction (Table~\ref{tab:v13files}). Every processed PCAP piece contributes \ft{parts/}\allowbreak\ft{<capture>__<piece>.flows.csv.gz} (flow records) and \ft{parts/}\allowbreak\ft{<capture>__<piece>.windows.csv.gz} (window records); the CIC IIoT 2025 folder holds the same flow records in row-cut files \ft{iiot2025_v13_part001.csv.gz} to \ft{part007} and its \VXIIIWindowsIIoT{} window records in \ft{iiot2025_v13_windows_part001.csv.gz}, listed in \ft{iiot2025_v13_parts.csv} and \ft{iiot2025_v13_windows_parts.csv}; a file larger than 90\,MB is cut by rows into \ft{.part1}, \ft{.part2}, \ldots{} with the same header, to be concatenated in order (one CICIoMT2024 file and six CICIoT2023 files). Records that the flood cap removed although a label rule had promoted them to attack traffic are kept in \ft{dropped/}. Beside the records the folder holds the sampling frame (produced and kept records per piece, minute, label, rule, split and chain), the chains of pieces processed as one stream, records per capture, label and split, the extraction log and its events, the run manifest without local paths and addresses, the learned volume threshold, a summary and a SHA-256 checksum of every file. The key files of the extraction (addresses, MACs, ports, absolute times, first and last frame numbers and flow identifiers per record) are not released, apart from the first frame number inside \ft{record_id}; they are kept privately so that corrections can be joined on \ft{record_id} without a new extraction. CICIoMT2024 occupies \VXIIIMBIoMT\,MB and CICIoT2023 \VXIIIMBIoT\,MB of gzip-compressed CSV. CIC IIoT 2025 is released in another layout, because it was extracted into five output folders (the benign capture and the non-flood categories; DDoS; DoS) and its DoS and DDoS classes are capped once more when the records are written: its folder holds the flow records of all recordings concatenated into seven files below 100\,MB (\VXIIIMBIIoT\,MB), the records per class and split, the recordings read of the DoS and DDoS archives; the records of the uncut benign capture, used only to check the age of the chain (Section~\ref{sec:datasense}), are not in the release or its totals; its window records were extracted but are not released, and its sampling frame and extraction log are assembled from the five folders.

\begin{table}[!ht]\centering\scriptsize
\caption{Files of a dataset folder; gzip-compressed CSV unless stated. Not released: the key files (addresses, MACs, ports, absolute times per record).}\label{tab:v13files}
\providecommand{\FilesColA}{6.2cm}\providecommand{\FilesColB}{10.65cm}
\begin{tabular}{p{\FilesColA}p{\FilesColB}}\toprule
File & Content\\\midrule
\ft{parts/<capture>__<piece>.flows.csv.gz} & flow records (291 columns; files above 90\,MB cut by rows into \ft{.part<k>})\\
\ft{parts/<capture>__<piece>.windows.csv.gz} & 10-frame window records (51 columns)\\
\ft{dropped/*.dropped.csv.gz} & promoted records removed by the flood cap\\
\ft{sampling_frame.csv} & produced and kept records per piece, minute, label, rule, split and chain\\
\ft{chains_v13.csv} & chains of pieces processed as one stream, with the chain age of their records\\
\ft{label_counts.csv}, \ft{split_counts.csv} & records per capture and label (kept, weighted, with complete history), per capture and split\\
\ft{extraction_log.csv}, \ft{extraction_events_v13.csv} & status, packets and records per piece; events (clock set back)\\
\ft{manifest.json} & code hashes, package versions and settings of the run\\
\ft{volume_threshold_v13.json} & learned volume threshold of the label rules\\
\ft{summary.json}, \ft{SHA256SUMS} & totals; checksum of every file\\\midrule
\multicolumn{2}{l}{\emph{CIC IIoT 2025 folder} (records concatenated from its five extraction folders)}\\
\ft{iiot2025_v13_part001.csv.gz} \ldots{} \ft{part007} & flow records (291 columns), files below 100\,MB\\
\ft{iiot2025_v13_windows_part001.csv.gz} & 10-frame window records (51 columns)\\
\ft{iiot2025_v13_parts.csv}, \ft{iiot2025_v13_windows_parts.csv} & rows per file (manifests)\\
\ft{iiot2025_v13_label_counts.csv}, \ft{iiot2025_v13_windows_label_counts.csv} & records per label and split, and their weighted sums\\
\ft{ddos_plan_v13_25k.json}, \ft{dos_plan_v13_25k.json}, \ft{dos_plan_v13_extra.json}, \ft{ddos_plan_v13_rst1883_first60.json} & recordings read from the DoS and DDoS archives (the RST-FIN recording on port 1883: first 60\%)\\
\ft{README.md}, \ft{SHA256SUMS} & description; checksum of every file\\
\ft{iiot2025_v13_sampling_frame.zip}, \ft{iiot2025_v13_dropped.zip} & sampling frame and dropped records, deposited next to the folder's zip\\
\bottomrule\end{tabular}\end{table}

\subsection{Flow records}
A flow record is a one-second slice of a bidirectional flow on the absolute clock. A flow-record file has 291 columns, each with one role fixed by \ft{features_v13.json}: 3 identifiers, 209 model-input features, 21 reference-label columns (role \ft{ground_truth}), 13 sampling and evaluation columns (Table~\ref{tab:v13labels}) and 45 analysis features (the capture-wide \ft{st_} and \ft{ctx_all_} features and \ft{id_dns_answer_changed_chain}), which are never model inputs. The 209 features fall into the groups \ft{record} (138), \ft{windowed} (28), \ft{l2} (13), \ft{stack} (10), \ft{xdir_timing} (8), \ft{sender_fingerprint} (6), \ft{hh} (4) and \ft{mqtt_malformed} (2); tags name what a value depends on besides the traffic's behaviour (\ft{history_dependent}, \ft{chain_drift}, \ft{offset_sensitive}, \ft{superframe_sensitive}, \ldots). The default inputs of the main benchmark are the 202 features without the tag \ft{chain_drift} (Section~\ref{sec:v13results}). Every file of the three datasets has the same columns, so the files can be concatenated without filling.

\begin{table}[!t]\centering\scriptsize
\caption{Identification, reference-label and sampling columns of a flow record (roles fixed by \ft{features_v13.json}). None of them may be a model input.}\label{tab:v13labels}
\providecommand{\GtColA}{5.6cm}\providecommand{\GtColB}{11.25cm}
\begin{tabular}{p{\GtColA}p{\GtColB}}\toprule
Column & Content\\\midrule
\multicolumn{2}{l}{\emph{Identification}}\\
\ft{record_id} & capture/piece\#frame number of the record's first frame (stable across code versions as long as the flow construction and the choice of the first frame stay unchanged)\\
\ft{capture}, \ft{piece} & capture folder and PCAP piece\\
\multicolumn{2}{l}{\emph{Reference-label metadata} (role \ft{ground_truth})}\\
\ft{label} & the capture's attack if the record is attack traffic, else \ft{BENIGN}\\
\ft{label_behaviour} & \ft{label} with DoS/DDoS named by the measured number of attacking machines (\ft{n_attackers_10s})\\
\ft{label_capture} & label of the original release (the capture name)\\
\ft{label_rule} & why a record is attack traffic: 0 none, 1 attacking machine, 2 profile traffic of an attacked peer, 3 volume, 4 mechanism (record), 5 response to an attack packet, 6 mechanism (host window, scan captures), 7 relayed or poisoned (spoofing captures), 8 error quoting an attack packet, 9 Mirai-infected device (CIC IIoT 2025)\\
\ft{attacker_involved}, \ft{attacker_background}, \ft{background_service} & an attacking machine sends or receives the record; it is not attack traffic; it is one of the machine's background services\\
\ft{n_attackers_1s}, \ft{n_attackers_10s} & attacking machines sending attack packets to the record's target in its second / the 10 seconds ending with it\\
\ft{relayed_pkts}, \ft{own_pkts}, \ft{attack_pkt_share} & relayed packets, the attacker's own packets, share of attack packets in the record\\
\ft{att_peer_pkts_s}, \ft{att_peer_pkts_11s}, \ft{peer_attacked_5s} & packets of the attacking machine to the record's peer (volume rule); peer attacked within $\pm$5\,s\\
\ft{r2_record_match}, \ft{r2_window_match} & mechanism predicates matched by the record / by its host windows\\
\ft{attack_response}, \ft{attack_response_udp} & the record answers an attack packet (TCP, ICMP); UDP replies (counted, no label change)\\
\ft{victim_effect}, \ft{target_under_attack} & benign record of a host receiving attack packets with behaviour it never shows in the benign capture; the record's host is a target in that second\\
\multicolumn{2}{l}{\emph{Sampling and evaluation}}\\
\ft{split} & \ft{train}, \ft{test} or \ft{gap} (between two time blocks; neither)\\
\ft{sample_weight} & produced records a kept record stands for (flood cap)\\
\ft{history_s}, \ft{history_incomplete}, \ft{refs_incomplete} & seconds of extractor state behind the record; less than 60\,s; references (first TTL, bindings) not yet complete\\
\ft{lookahead_s}, \ft{lookahead_incomplete}, \ft{resp_lookback_s} & seconds after the record available to the labels\\
\ft{chain_id}, \ft{chain_age_s} & chain of pieces processed as one stream, and the record's age in it\\
\ft{minute}, \ft{binding_known_share}, \ft{release} & minute of the piece (sampling), share of known IP--MAC bindings, release\\
\bottomrule\end{tabular}\end{table}

\subsection{Window records}
A window-record file has 51 columns: \ft{window_id}, \ft{capture}, \ft{piece}, the 39 features of the published CICIoT2023 CSVs computed on consecutive 10-frame windows (frames $10k+1$ to $10k+10$ of a piece, so independent of how the piece was processed), the capture label \ft{label_capture}, the corrected label \ft{label} (the attack if at least half of the window's packets are attack packets), \ft{attack_packet_share}, and \ft{split}, \ft{sample_weight}, \ft{minute}, \ft{chain_id}, \ft{chain_age_s}, \ft{release}. Window records are capped at 60 per minute of a piece, drawn uniformly with \ft{sample_weight} as for the flow records (\VXIIIWindowsIoT{}, \VXIIIWindowsIoMT{} and \VXIIIWindowsIIoT{} released, 985,061 in all). They reproduce the published representation for comparison and are not recommended for training.

\subsection{Sampling and split}
Attack records of the flood captures are capped at 600 per minute and behavioural label, drawn uniformly in each analysed span with a quota per minute and label (benign records are never capped); \ft{sample_weight} is the inverse inclusion probability of the record's span, minute and label, so the weights of each such stratum sum to its produced records (Section~\ref{sec:sampling}, Table~\ref{tab:v13extraction}). The split is in time: the pieces of a capture are ordered by their first packet and assigned to training or test; a single-file capture is cut into up to five blocks of active capture time, each with 70\% training and 30\% test time. Between a training and a test block lie at least 65\,s (5\% of a block in short captures, down to 2\,s in the one-minute CIC IIoT 2025 recordings) whose records are released with \ft{split} = \ft{gap}; the extractor discards its state there, so no record's history crosses from one side to the other (Section~\ref{sec:v13results}). Records with less than 60\,s of history (\ft{history_incomplete} = 1) are released and flagged; the main benchmark of CICIoT2023 and CICIoMT2024 leaves them out, that of CIC IIoT 2025 keeps them (Section~\ref{sec:datasense}).

\subsection{Evaluation pools and benchmark samples}
The evaluation pools are uniform samples of the released training and test records, drawn with a key that is a hash of \ft{record_id} and the seed, so pools of two versions are paired on the records they share: at most 15,000 training and 6,000 test records per behavioural label, three times as many benign records plus up to 5,000 benign records per capture, and the attacking machines' own traffic as a group of its own. The pools of the main benchmark of CICIoT2023 and CICIoMT2024 hold only records with complete history (\ft{--history_complete}); those of CIC IIoT 2025 hold all records, because only \VXIIIIIoTHistoryComplete\% of its records have complete history (Section~\ref{sec:datasense}). The pools are a sampling stage of their own, without the weights: scores on them are balanced per class, and prevalence-weighted scores need the full test split with \ft{sample_weight} (Section~\ref{sec:sampling}). The benchmark samples of every draw are drawn from these pools (Section~\ref{sec:benchmark}).

\subsection{Content and completeness}
\begin{table*}[!t]\centering\scriptsize
\caption{The complete extractions. All packets within the selected extraction ranges were read: every processed piece whole and ended with status \ft{ok} (no unexpected early termination), except one CIC IIoT 2025 DDoS recording read to 60\% by plan; no error file; no record or piece counted twice; released rows equal the kept records of the extraction log. Records: 1-s slices of flows; produced = before the flood cap; kept = released rows (CIC IIoT 2025: after its second, class-level cap of the DoS and DDoS labels; 12.79\,M records before it, Table~\ref{tab:v13rules}; the flood cap keeps about 600 records per minute and label (at most one more per analysed span), 40,000 in CIC IIoT 2025, whose DoS and DDoS behavioural labels are then capped to 25,000 records each in training and test together; \ft{sample_weight} restores the produced counts, exactly after the per-minute cap and in expectation after the class cap; per stage in Table~\ref{tab:v13rules}). Split shares: train / test / gap (records in the gaps between the time blocks are neither). History complete: records with at least 60\,s of extractor state behind them (\ft{history_incomplete} = 0), the records of the main benchmark of CICIoT2023 and CICIoMT2024 (the CIC IIoT 2025 benchmark uses all records).}\label{tab:v13extraction}
\setlength{\tabcolsep}{3pt}
\begin{tabular}{lrrrrrrcrr}\toprule
Dataset & Captures & Pieces & Packets (M) & Produced (M) & Kept (M) & Labels & Split (\%) & History complete (\%) & Late packets\\\midrule
CICIoT2023 & 34 & 309 & 4,482.5 & 2,547.4 & 27.78 & 34 & 77.7 / 19.7 / 2.6 & 98.2 & 0\\
CICIoMT2024 & 19 & 51 & 687.2 & 217.5 & 2.18 & 19 & 56.5 / 26.8 / 16.8 & 94.1 & 0\\
CIC IIoT 2025 & 84 & 527 & 488.2 & 85.2 & 11.15 & 83 & 79.7 / 17.5 / 2.8 & 7.0 & 0\\
\bottomrule\end{tabular}\end{table*}

\begin{figure*}[!t]\centering
\includegraphics[width=\textwidth]{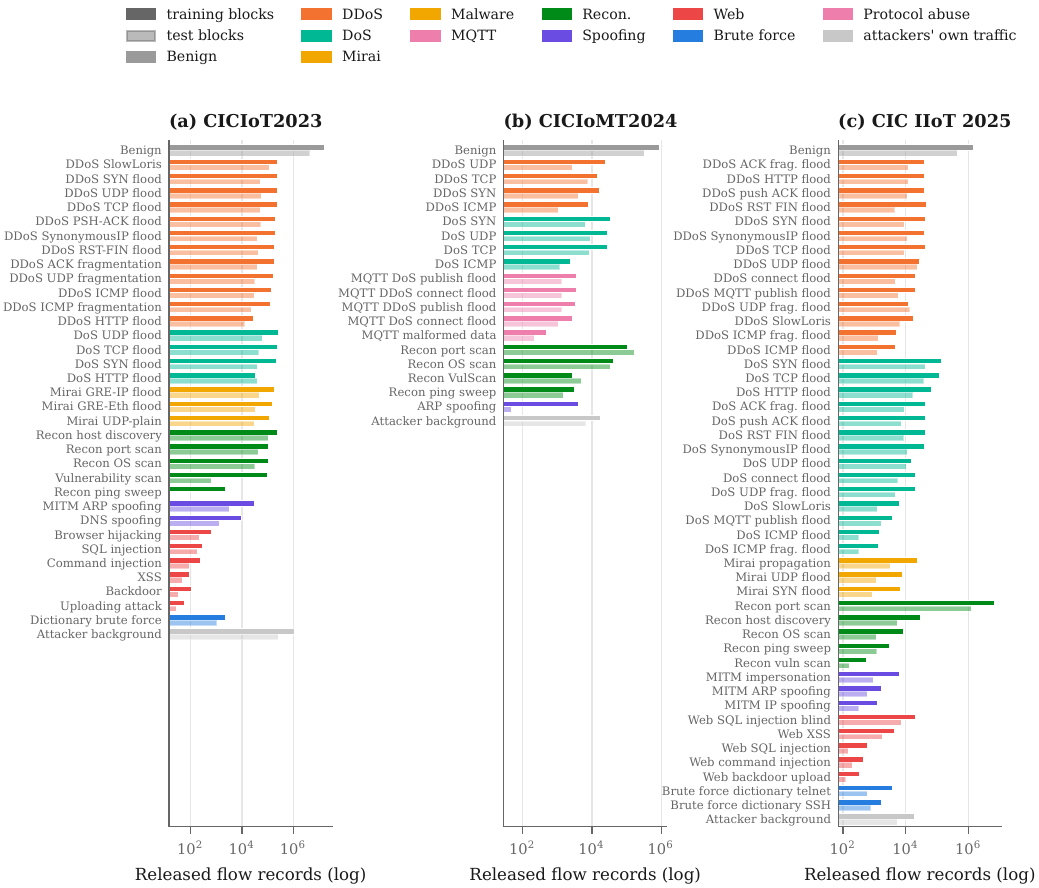}
\caption{Released flow records per class of the three datasets, training blocks (dark) and test blocks (light), log scale; records in the gaps between blocks are not shown. Rows are grouped by attack category (same colours as in every figure of the article) and sorted by size within a category. CIC IIoT 2025 is shown on its 46 attack types (the behavioural labels without the attacked port, port variants summed). The flood classes are capped (CICIoT2023 and CICIoMT2024: 600 records per minute and label; CIC IIoT 2025: at most 25,000 records per DoS and DDoS behavioural label, training and test combined), and \ft{sample_weight} restores the produced counts, exactly for each sampling stratum (capture, analysed span, minute and label) and as an estimate for sums across a split boundary or per capture within a capped CIC IIoT 2025 label; all other classes and the attacking machines' own traffic are released whole.}\label{fig:v13classes}\label{fig:v13classesiiot}
\end{figure*}

Table~\ref{tab:v13extraction} gives the totals and Fig.~\ref{fig:v13classes} the released records per class of the three datasets. All packets within the selected extraction ranges were read: every processed piece whole, except one CIC IIoT 2025 DDoS recording, of which the first 60\% was read by plan (Section~\ref{sec:datasense}); there was no unexpected early termination, no packet arrived later than the extractor's tail could hold, and the published row count of every dataset equals the kept records of its extraction log. Two captures hold a clock that is set back (one CICIoMT2024 benign piece by 12.8\,s, one CICIoT2023 UDP-fragmentation piece): the chain ends there and a new one starts.

\subsection{Combining the three datasets}\label{sec:combined}
The three datasets were produced by one extractor and have the same columns, so they can also be used as one dataset. This subsection describes how the combined dataset is built, what it contains and what it adds; Supplementary Note~\ref{sec:merged} evaluates detectors trained on it.

\begin{figure}[!t]\centering
\includegraphics[width=\columnwidth]{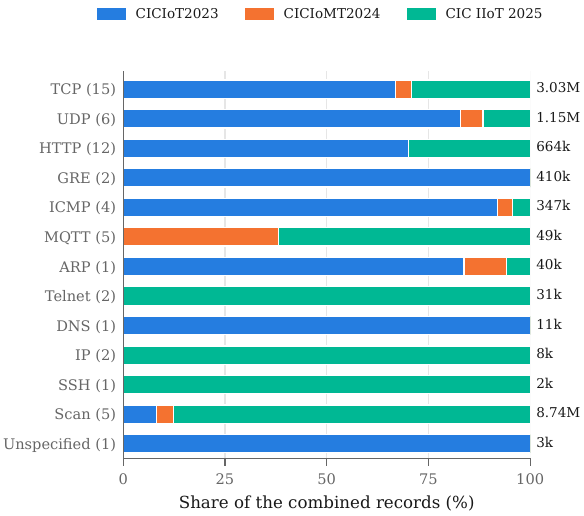}
\caption{Attack records of the combined dataset per protocol the attack targets, split by source dataset, with the combined number at the end of the bar and the number of attacks in brackets (benign records left out; Scan: reconnaissance, which probes several protocols; Unspecified: CICIoT2023's dictionary brute force, whose target service is not documented).}\label{fig:protocols}
\end{figure}

\emph{Construction.} The combined dataset stacks the flow records of the three dataset folders as released, keeps their training and test blocks and the released split (gap records are left out), leaves out the attacking machines' own traffic, and adds seven columns: the source dataset, the attack, the dataset's own label for it, its category, the protocol it targets, the dataset's own category and the binary label. From CIC IIoT 2025 (DataSense) only the network traffic enters, the records extracted from its packet captures, not its sensor and log data. The three datasets spell the same attack differently (CICIoT2023 \ft{DDOS-SYN_FLOOD}, CICIoMT2024 \ft{DDoS-SYN}, CIC IIoT 2025 \ft{DDOS-SYN-FLOOD-PORT-80}), and where the datasets document the same attack (the same process against the same kind of target) the combined dataset gives it one harmonised scenario name and keeps the dataset's own label next to it (Table~\ref{tab:attackmapping}). A shared name means the same scripted attack (the source scenario), not that the same mechanism was observed in every recording: the CIC IIoT 2025 HTTP flood against port 1883 is observed as a SYN flood against a closed port. The combined dataset therefore keeps the source scenario (\ft{attack_type}, \ft{attack_type_source}) apart from the evidence of the observed mechanism, which stays in each record (the SYN and reset features); the two port-1883 HTTP-flood labels are listed as a known discrepancy in the README of the Zenodo record, and a study that groups attacks by observed mechanism should leave them out or treat them as SYN floods. Equal names are a statement about the scripted attack, checked against the documented mechanism of each attack (Supplementary Table~\ref{tab:v13labelevidence}), not a proof that every recording shows the same process. DDoS and DoS are the behavioural labels of the release, measured from the number of attacking machines, so they mean the same on every testbed. The same columns do not mean the same sensor: the snap length (128 bytes in the CICIoMT2024 mirror), the tap offset and the coalesced frames differ between the captures, so the features tagged \ft{snaplen_sensitive}, \ft{offset_sensitive} and \ft{superframe_sensitive} are not comparable across testbeds. Names are merged only where the attack is the same: the Mirai vectors of the two datasets that recorded Mirai, CICIoT2023's backdoor malware and uploading attack and CIC IIoT 2025's backdoor upload, and the MQTT connect floods of CICIoMT2024 and the TCP connect floods of CIC IIoT 2025 stay apart. The category follows the attack and is the same on every testbed. Categories group attacks by mechanism, what the attack does to its target: a flood is DoS when one machine sends it and DDoS when several do, whatever protocol it uses. The MQTT publish and connect floods of CICIoMT2024, a category of their own there, are therefore DoS and DDoS floods here, as CIC IIoT 2025 files its MQTT publish floods and as CICIoT2023 and CIC IIoT 2025 file their HTTP floods. The other categories are reconnaissance (scans), spoofing (man-in-the-middle), web exploitation, brute force (credential guessing), protocol abuse (malformed protocol messages sent to break a service: CICIoMT2024's MQTT malformed data) and malware. Malware holds the traffic of the Mirai botnet, its propagation and the floods it launches; these floods stay with it rather than with DDoS because they come from infected devices with the botnet's own packet patterns, and both datasets that recorded Mirai give it a category of its own. The protocol an attack targets is an attribute, not a category: a separate column gives it (MQTT, HTTP, SSH, Telnet or DNS for an attacked service, otherwise the TCP, UDP, ICMP, GRE, ARP or IP traffic the attack floods or abuses), so a grouping by protocol is one line away (Fig.~\ref{fig:protocols}). Each dataset's own category is kept in another column, for comparison with single-dataset results; it is not a training target, because the same attack would then carry two categories, and category-level results on the combined dataset differ from the published categories of CICIoMT2024 for its MQTT attacks. The combined training file holds the training blocks of the three datasets and the combined test file their test blocks, so every test record was recorded after the training records of its testbed.

\begin{figure*}[!t]\centering
\includegraphics[width=\textwidth]{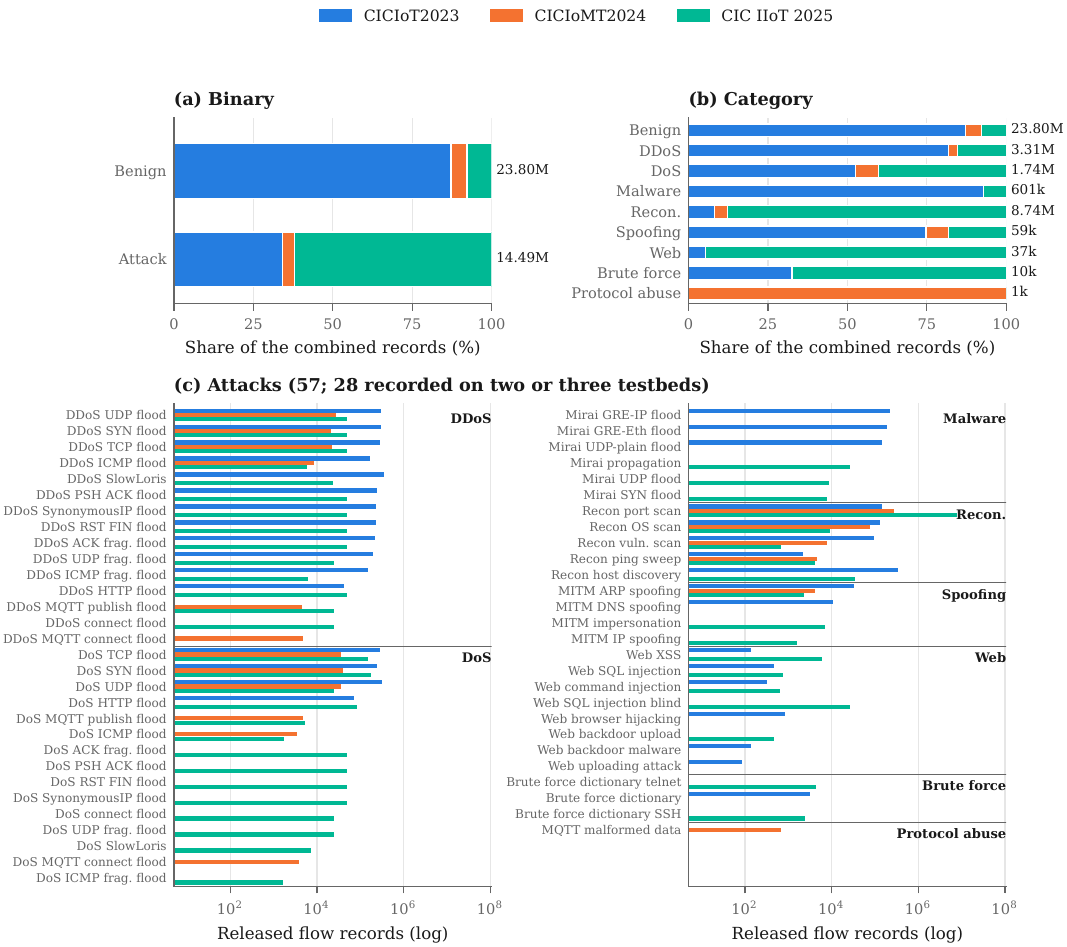}
\caption{The three datasets combined (training and test blocks; the attacking machines' own traffic left out; CIC IIoT 2025: network traffic only, attack types without the attacked port). (a) Benign and attack records and (b) records per category: share of each source dataset, with the combined number of records at the end of the bar. (c) Records of every attack type, coloured by the dataset it comes from and grouped by category, log scale (from the released counts).}\label{fig:merged}
\end{figure*}

\emph{Composition.} Fig.~\ref{fig:merged} shows the combined data at the three levels of the benchmark tasks. It holds \MergedRecords{} million records, \MergedBenign{} million benign and \MergedAttack{} million attack records (a), with \MergedTypes{} distinct attacks in \MergedCats{} attack categories (b, c), against \MergedTypesIoT{}, \MergedTypesIoMT{} and \MergedTypesIIoT{} attacks in \MergedCatsIoT{}, \MergedCatsIoMT{} and \MergedCatsIIoT{} categories in the single datasets. Of the \MergedTypesSource{} dataset-specific attack labels, \MergedShared{} attacks were recorded on two or three testbeds and \MergedSharedAll{} on all three (the DDoS ICMP, SYN, TCP and UDP floods, the DoS SYN, TCP and UDP floods, ARP spoofing and four reconnaissance scans), so the same attack can be studied on different networks; Malware, web and brute-force attacks come only from CICIoT2023 and CIC IIoT 2025, and protocol abuse only from CICIoMT2024. By target protocol (Fig.~\ref{fig:protocols}), reconnaissance scans hold most attack records (8.7 million), followed by TCP floods (3.0 million); HTTP is targeted by 12 attacks on two testbeds, and MQTT by 5 attacks on CICIoMT2024 and CIC IIoT 2025, so attacks on an IoT messaging protocol can be studied on two networks.

 The benign records come from three kinds of network, a consumer IoT testbed of 105 devices (CICIoT2023, \MergedBenignIoT{} million), a medical IoT testbed (CICIoMT2024, \MergedBenignIoMT{} million) and an industrial testbed (CIC IIoT 2025, \MergedBenignIIoT{} million), so a detector trained on them sees more than one network's normal behaviour. The composition is unbalanced: most benign records come from CICIoT2023 (87\%) and most attack records from CIC IIoT 2025 (62\%), above all from its reconnaissance scans (Fig.~\ref{fig:merged}a,b), so a study should sample per source dataset and class, as the benchmark samples each dataset per class (Section~\ref{sec:benchmark}).

\emph{Records per class.} Table~\ref{tab:mergedgain} gives the records of every category and of every attack recorded on two or three testbeds, in each dataset and combined. Combining adds most to the DoS floods (1.90 times the records of the largest single dataset for the category; 1.87--1.90 for the DoS SYN, HTTP and MQTT publish floods), to ping sweeps (2.35), SQL and command injection (1.64 and 1.49), brute force (1.48) and spoofing (1.34), 1.04--1.26 times to the DDoS floods, and 6--15\% to benign, web, reconnaissance and malware records, whose largest dataset already holds most of them. The gain in records per class matters most for the small classes; the floods exceed the per-class training sample of the benchmark in a single dataset already (Section~\ref{sec:benchmark}). Table~\ref{tab:mergedreconcile} reconciles the combined rows with the released rows of the three datasets. What combining adds above all is coverage and variety: \MergedTypes{} attacks against \MergedTypesIIoT{} in the largest single dataset, \MergedShared{} attacks recorded on more than one network, and benign traffic of three kinds of network.

\begin{table*}[!t]\centering\scriptsize
\caption{What combining adds: released flow records (training and test blocks, attacking machines' own traffic left out) of every category and of every attack recorded on two or three testbeds, in each dataset and combined, and the combined number over that of the largest single dataset (gain). One name per attack across the datasets; CIC IIoT 2025: network traffic only, without the attacked port. Flood records are capped per minute in the release, with a weight that restores the produced counts.}\label{tab:mergedgain}
\setlength{\tabcolsep}{4pt}
\begin{tabular}{lrrrrr}\toprule
Category / attack & CICIoT2023 & CICIoMT2024 & CIC IIoT 2025 & Combined & Gain\\\midrule
Benign & 20,752,819 & 1,212,870 & 1,837,591 & 23,803,280 & 1.15\\
DDoS & 2,707,017 & 87,624 & 510,628 & 3,305,269 & 1.22\\
DoS & 913,587 & 123,710 & 698,410 & 1,735,707 & 1.90\\
Malware & 557,419 & -- & 43,176 & 600,595 & 1.08\\
Recon. & 714,868 & 358,458 & 7,666,793 & 8,740,119 & 1.14\\
Spoofing & 44,122 & 4,183 & 10,759 & 59,064 & 1.34\\
Web & 1,977 & -- & 34,540 & 36,517 & 1.06\\
Brute force & 3,229 & -- & 6,691 & 9,920 & 1.48\\
Protocol abuse & -- & 692 & -- & 692 & 1.00\\
\midrule
\multicolumn{6}{l}{\emph{Attacks recorded on two or three testbeds}}\\
DDoS SlowLoris & 350,333 & -- & 23,615 & 373,948 & 1.07\\
DDoS UDP flood & 292,987 & 26,772 & 50,000 & 369,759 & 1.26\\
DDoS SYN flood & 295,962 & 20,658 & 50,000 & 366,620 & 1.24\\
DDoS TCP flood & 283,569 & 22,101 & 50,000 & 355,670 & 1.25\\
DDoS PSH ACK flood & 245,467 & -- & 50,000 & 295,467 & 1.20\\
DDoS SynonymousIP flood & 230,184 & -- & 50,000 & 280,184 & 1.22\\
DDoS RST FIN flood & 229,488 & -- & 50,000 & 279,488 & 1.22\\
DDoS ACK frag. flood & 220,589 & -- & 50,000 & 270,589 & 1.23\\
DDoS UDP frag. flood & 197,452 & -- & 25,000 & 222,452 & 1.13\\
DDoS ICMP flood & 167,244 & 8,722 & 5,909 & 181,875 & 1.09\\
DDoS ICMP frag. flood & 152,614 & -- & 6,104 & 158,718 & 1.04\\
DDoS HTTP flood & 41,128 & -- & 50,000 & 91,128 & 1.82\\
DDoS MQTT publish flood & -- & 4,544 & 25,000 & 29,544 & 1.18\\
DoS TCP flood & 277,649 & 35,471 & 150,000 & 463,120 & 1.67\\
DoS SYN flood & 245,814 & 40,184 & 174,611 & 460,609 & 1.87\\
DoS UDP flood & 317,394 & 35,911 & 25,008 & 378,313 & 1.19\\
DoS HTTP flood & 72,730 & -- & 82,857 & 155,587 & 1.88\\
DoS MQTT publish flood & -- & 4,866 & 5,402 & 10,268 & 1.90\\
DoS ICMP flood & -- & 3,484 & 1,735 & 5,219 & 1.50\\
Recon port scan & 147,134 & 271,026 & 7,618,695 & 8,036,855 & 1.05\\
Recon host discovery & 340,774 & -- & 34,124 & 374,898 & 1.10\\
Recon OS scan & 132,194 & 75,093 & 9,223 & 216,510 & 1.64\\
Recon vuln. scan & 92,524 & 7,685 & 692 & 100,901 & 1.09\\
Recon ping sweep & 2,242 & 4,654 & 4,059 & 10,955 & 2.35\\
MITM ARP spoofing & 33,250 & 4,183 & 2,283 & 39,716 & 1.19\\
Web XSS & 137 & -- & 6,135 & 6,272 & 1.02\\
Web SQL injection & 475 & -- & 743 & 1,218 & 1.64\\
Web command injection & 318 & -- & 646 & 964 & 1.49\\
\bottomrule\end{tabular}\end{table*}

\begin{table*}[!htbp]\centering\scriptsize
\caption{From the released rows to the combined dataset: rows of the released files of each dataset, the rows the combined dataset leaves out (records in the gaps between training and test blocks, and the attacking machines' own traffic in the blocks), and its training and test rows (the same rows as Fig.~\ref{fig:merged}).}\label{tab:mergedreconcile}
\setlength{\tabcolsep}{4pt}
\begin{tabular}{lrrrrrr}\toprule
Dataset & Released rows & Gap rows & Attackers' own traffic & Combined training & Combined test & Combined\\\midrule
CICIoT2023 & 27,780,501 & 715,692 & 1,369,771 & 20,483,775 & 5,211,263 & 25,695,038\\
CICIoMT2024 & 2,177,296 & 365,301 & 24,458 & 1,211,263 & 576,274 & 1,787,537\\
CIC IIoT 2025 & 11,149,118 & 316,243 & 24,287 & 8,867,687 & 1,940,901 & 10,808,588\\
\midrule Total & 41,106,915 & 1,397,236 & 1,418,516 & 30,562,725 & 7,728,438 & 38,291,163\\
\bottomrule\end{tabular}\end{table*}

\begin{table*}[!p]\centering\scriptsize
\caption{The attacks of the combined dataset: shared name, mechanism category, the protocol the attack targets, and the label of the attack in each source dataset (CIC IIoT 2025 without the attacked port; ``--'': not recorded). Categories group attacks by mechanism (a flood by one machine is DoS and by several DDoS, whatever its protocol); Malware is the traffic of the Mirai botnet; Protocol abuse is malformed protocol messages. Shared names are harmonised scenario names, merged where the datasets document the same attack; original labels are kept. $^\dagger$: the recordings against port 1883 show SYN floods against a closed port.}\label{tab:attackmapping}
\setlength{\tabcolsep}{3pt}
\begin{tabular}{lllp{3.3cm}p{3.3cm}p{3.3cm}}\toprule
Attack & Category & Protocol & CICIoT2023 & CICIoMT2024 & CIC IIoT 2025\\\midrule
DDoS HTTP flood & DDoS & HTTP & \texttt{\tiny DDOS-HTTP\_FLOOD} & -- & \texttt{\tiny DDOS-HTTP-FLOOD$^\dagger$}\\
DDoS SlowLoris & DDoS & HTTP & \texttt{\tiny DDOS-SLOWLORIS} & -- & \texttt{\tiny DDOS-SLOWLORIS}\\
DDoS ICMP flood & DDoS & ICMP & \texttt{\tiny DDOS-ICMP\_FLOOD} & \texttt{\tiny DDoS-ICMP} & \texttt{\tiny DDOS-ICMP-FLOOD}\\
DDoS ICMP frag. flood & DDoS & ICMP & \texttt{\tiny DDOS-ICMP\_FRAGMENTATION} & -- & \texttt{\tiny DDOS-ICMP-FRAG-FLOOD}\\
DDoS MQTT connect flood & DDoS & MQTT & -- & \texttt{\tiny MQTT-DDoS-Connect Flood} & --\\
DDoS MQTT publish flood & DDoS & MQTT & -- & \texttt{\tiny MQTT-DDoS-Publish Flood} & \texttt{\tiny DDOS-MQTT-PUBLISH-FLOOD}\\
DDoS ACK frag. flood & DDoS & TCP & \texttt{\tiny DDOS-ACK\_FRAGMENTATION} & -- & \texttt{\tiny DDOS-ACK-FRAG-FLOOD}\\
DDoS connect flood & DDoS & TCP & -- & -- & \texttt{\tiny DDOS-CONNECT-FLOOD}\\
DDoS PSH ACK flood & DDoS & TCP & \texttt{\tiny DDOS-PSHACK\_FLOOD} & -- & \texttt{\tiny DDOS-PUSH-ACK-FLOOD}\\
DDoS RST FIN flood & DDoS & TCP & \texttt{\tiny DDOS-RSTFINFLOOD} & -- & \texttt{\tiny DDOS-RST-FIN-FLOOD}\\
DDoS SYN flood & DDoS & TCP & \texttt{\tiny DDOS-SYN\_FLOOD} & \texttt{\tiny DDoS-SYN} & \texttt{\tiny DDOS-SYN-FLOOD}\\
DDoS SynonymousIP flood & DDoS & TCP & \texttt{\tiny DDOS-SYNONYMOUSIP\_FLOOD} & -- & \texttt{\tiny DDOS-SYNONYMOUSIP-FLOOD}\\
DDoS TCP flood & DDoS & TCP & \texttt{\tiny DDOS-TCP\_FLOOD} & \texttt{\tiny DDoS-TCP} & \texttt{\tiny DDOS-TCP-FLOOD}\\
DDoS UDP flood & DDoS & UDP & \texttt{\tiny DDOS-UDP\_FLOOD} & \texttt{\tiny DDoS-UDP} & \texttt{\tiny DDOS-UDP-FLOOD}\\
DDoS UDP frag. flood & DDoS & UDP & \texttt{\tiny DDOS-UDP\_FRAGMENTATION} & -- & \texttt{\tiny DDOS-UDP-FRAG-FLOOD}\\
DoS HTTP flood & DoS & HTTP & \texttt{\tiny DOS-HTTP\_FLOOD} & -- & \texttt{\tiny DOS-HTTP-FLOOD$^\dagger$}\\
DoS SlowLoris & DoS & HTTP & -- & -- & \texttt{\tiny DOS-SLOWLORIS}\\
DoS ICMP flood & DoS & ICMP & -- & \texttt{\tiny DoS-ICMP} & \texttt{\tiny DOS-ICMP-FLOOD}\\
DoS ICMP frag. flood & DoS & ICMP & -- & -- & \texttt{\tiny DOS-ICMP-FRAG-FLOOD}\\
DoS MQTT connect flood & DoS & MQTT & -- & \texttt{\tiny MQTT-DoS-Connect Flood} & --\\
DoS MQTT publish flood & DoS & MQTT & -- & \texttt{\tiny MQTT-DoS-Publish Flood} & \texttt{\tiny DOS-MQTT-PUBLISH-FLOOD}\\
DoS ACK frag. flood & DoS & TCP & -- & -- & \texttt{\tiny DOS-ACK-FRAG-FLOOD}\\
DoS connect flood & DoS & TCP & -- & -- & \texttt{\tiny DOS-CONNECT-FLOOD}\\
DoS PSH ACK flood & DoS & TCP & -- & -- & \texttt{\tiny DOS-PUSH-ACK-FLOOD}\\
DoS RST FIN flood & DoS & TCP & -- & -- & \texttt{\tiny DOS-RST-FIN-FLOOD}\\
DoS SYN flood & DoS & TCP & \texttt{\tiny DOS-SYN\_FLOOD} & \texttt{\tiny DoS-SYN} & \texttt{\tiny DOS-SYN-FLOOD}\\
DoS SynonymousIP flood & DoS & TCP & -- & -- & \texttt{\tiny DOS-SYNONYMOUSIP-FLOOD}\\
DoS TCP flood & DoS & TCP & \texttt{\tiny DOS-TCP\_FLOOD} & \texttt{\tiny DoS-TCP} & \texttt{\tiny DOS-TCP-FLOOD}\\
DoS UDP flood & DoS & UDP & \texttt{\tiny DOS-UDP\_FLOOD} & \texttt{\tiny DoS-UDP} & \texttt{\tiny DOS-UDP-FLOOD}\\
DoS UDP frag. flood & DoS & UDP & -- & -- & \texttt{\tiny DOS-UDP-FRAG-FLOOD}\\
Mirai GRE-Eth flood & Malware & GRE & \texttt{\tiny MIRAI-GREETH\_FLOOD} & -- & --\\
Mirai GRE-IP flood & Malware & GRE & \texttt{\tiny MIRAI-GREIP\_FLOOD} & -- & --\\
Mirai SYN flood & Malware & TCP & -- & -- & \texttt{\tiny MALWARE-MIRAI-SYN-FLOOD}\\
Mirai propagation & Malware & Telnet & -- & -- & \texttt{\tiny MALWARE-MIRAI-PROPAGATION}\\
Mirai UDP flood & Malware & UDP & -- & -- & \texttt{\tiny MALWARE-MIRAI-UDP-FLOOD}\\
Mirai UDP-plain flood & Malware & UDP & \texttt{\tiny MIRAI-UDPPLAIN} & -- & --\\
Recon host discovery & Recon. & Scan & \texttt{\tiny RECON-HOSTDISCOVERY} & -- & \texttt{\tiny RECON-HOST-DISCOVERY}\\
Recon OS scan & Recon. & Scan & \texttt{\tiny RECON-OSSCAN} & \texttt{\tiny Recon-OS Scan} & \texttt{\tiny RECON-OS-SCAN}\\
Recon ping sweep & Recon. & Scan & \texttt{\tiny RECON-PINGSWEEP} & \texttt{\tiny Recon-Ping Sweep} & \texttt{\tiny RECON-PING-SWEEP}\\
Recon port scan & Recon. & Scan & \texttt{\tiny RECON-PORTSCAN} & \texttt{\tiny Recon-Port Scan} & \texttt{\tiny RECON-PORT-SCAN}\\
Recon vuln. scan & Recon. & Scan & \texttt{\tiny VULNERABILITYSCAN} & \texttt{\tiny Recon-VulScan} & \texttt{\tiny RECON-VULN-SCAN}\\
MITM ARP spoofing & Spoofing & ARP & \texttt{\tiny MITM-ARPSPOOFING} & \texttt{\tiny ARP Spoofing} & \texttt{\tiny MITM-ARP-SPOOFING}\\
MITM DNS spoofing & Spoofing & DNS & \texttt{\tiny DNS\_SPOOFING} & -- & --\\
MITM impersonation & Spoofing & IP & -- & -- & \texttt{\tiny MITM-IMPERSONATION}\\
MITM IP spoofing & Spoofing & IP & -- & -- & \texttt{\tiny MITM-IP-SPOOFING}\\
Web backdoor malware & Web & HTTP & \texttt{\tiny BACKDOOR\_MALWARE} & -- & --\\
Web backdoor upload & Web & HTTP & -- & -- & \texttt{\tiny WEB-BACKDOOR-UPLOAD}\\
Web browser hijacking & Web & HTTP & \texttt{\tiny BROWSERHIJACKING} & -- & --\\
Web command injection & Web & HTTP & \texttt{\tiny COMMANDINJECTION} & -- & \texttt{\tiny WEB-COMMAND-INJECTION}\\
Web SQL injection & Web & HTTP & \texttt{\tiny SQLINJECTION} & -- & \texttt{\tiny WEB-SQL-INJECTION}\\
Web SQL injection blind & Web & HTTP & -- & -- & \texttt{\tiny WEB-SQL-INJECTION-BLIND}\\
Web uploading attack & Web & HTTP & \texttt{\tiny UPLOADING\_ATTACK} & -- & --\\
Web XSS & Web & HTTP & \texttt{\tiny XSS} & -- & \texttt{\tiny WEB-XSS}\\
Brute force dictionary SSH & Brute force & SSH & -- & -- & \texttt{\tiny BRUTEFORCE-DICTIONARY-SSH}\\
Brute force dictionary telnet & Brute force & Telnet & -- & -- & \texttt{\tiny BRUTEFORCE-DICTIONARY-TELNET}\\
Brute force dictionary & Brute force & Unspecified & \texttt{\tiny DICTIONARYBRUTEFORCE} & -- & --\\
MQTT malformed data & Protocol abuse & MQTT & -- & \texttt{\tiny MQTT-Malformed Data} & --\\
\bottomrule\end{tabular}\end{table*}

\emph{What combining adds, and its limits.} One detector trained on the three training samples together scores within 0.013 category macro F1 of the detector trained on each dataset alone, and on CICIoMT2024 it raises fewer false alarms (0.26\% against 0.85\% of the benign records), because it has seen more kinds of benign traffic. When a network has few records of its own, the other two datasets reduce its missed attacks or false alarms, and an attack category missing from one dataset's training data is often recognised from the others (reconnaissance of CICIoT2023 in 97\% of its records instead of 75\%). The same experiments set the limits: a detector trained on one testbed flags \MergeXferFPRMin--\MergeXferFPRMax\% of another testbed's benign records as attacks, a classifier tells which network a benign record comes from with a balanced accuracy of \MergeTestbedBA\%, and a category can hold different attacks on different testbeds (spoofing is ARP and DNS spoofing in CICIoT2023, but ARP spoofing, impersonation and IP spoofing in CIC IIoT 2025), which is why the combined dataset compares attacks by name, not by category. A model trained on the combined data can therefore learn the network as well as the attack, and its results should be reported per source dataset as well as overall (Supplementary Note~\ref{sec:merged}).

\subsection{Record keys and corrections}\label{sec:versions}
Every record has a key, \ft{record_id} (capture, piece and frame number of the record's first frame; the frame number is a position in the public capture file, not a time or address, and the absolute times, addresses and ports stay in the key files), that does not depend on the code that computed the record, so corrections of labels or features can be joined to the released records without a new extraction. The key is stable as long as the flow construction and the choice of a record's first frame stay as defined here; it is unique within a dataset, and (\ft{dataset}, \ft{record_id}) is unique in the combined dataset. Because it names a frame of the public capture, \ft{record_id} links every record to the public packets; the release therefore does not claim that its records are anonymous. The key files that link a record to its addresses and times are kept privately for the same purpose. Corrections made after the extraction, and known limits, are listed in the README of the Zenodo record.

\section{Technical Validation}\label{sec:validation}
The validation first checks that the extraction is complete and that a record depends only on the packets (Sections~\ref{sec:coverage}--\ref{sec:stability}), and then gives the evidence for the first three contributions: the labels (Section~\ref{sec:labelchecks}), the absence of leakage (Section~\ref{sec:leakage}) and the value of the features (Section~\ref{sec:featurevalue}).

\subsection{Coverage}\label{sec:coverage}
Every PCAP piece of both mirrors (\VXIIIPiecesIoT{} CICIoT2023 and \VXIIIPiecesIoMT{} CICIoMT2024 pieces) was checked against its SHA-256 before it was read and was read to its end: the extraction log lists the packets of every piece, there was no unexpected early termination, and no packet arrived later than the extractor's tail could take into its second (\VXIIIPacketsIoT{} and \VXIIIPacketsIoMT{} packets; Table~\ref{tab:v13extraction}). A capture is marked done only after its last piece, and a capture interrupted inside a piece starts again from the saved state before that piece. The released rows of every dataset equal the kept records of its extraction log, no \ft{record_id} occurs twice, and every record file passes a gzip integrity test. The extraction ran in sessions of limited length on several machines with the same code and package versions; a capture interrupted between two pieces was continued from its saved state, which gives identical records on a synthetic capture but was not compared with an uninterrupted run on the real captures. CICIoMT2024 was extracted in analysis spans of 100,000 packets with up to 50,000 packets of history, CICIoT2023 in spans of 400,000 with up to 400,000; the records kept by the flood cap depend on the span length.

CIC IIoT 2025 was checked the same way: its \VXIIIPiecesIIoT{} recordings (\VXIIIPacketsIIoT{} packets) were read to their end, every recording ended with status \ft{ok} and without late packets, and only one DDoS recording, which exceeded the memory of the extraction machine, was read to 60\% by plan (Section~\ref{sec:datasense}).

\subsection{Packet decoding}\label{sec:decoding}
The parser checks the link type and decodes Ethernet, 802.1Q and QinQ, ARP, IPv4 (with fragments) and IPv6, TCP, UDP and ICMP, and keeps the fields that the label rules need; tests on synthetic captures check every field it decodes. A capture census compares a fast parser with dpkt field by field on one 20-MB segment of every capture (53 segments, 7.3 million frames; Table~\ref{tab:capture}). This comparison found the one decoding error that matters for these captures: a parser that reads port numbers and TCP flags from the payload of non-first IPv4 fragments (32,726 frames of the fragmentation floods of CICIoT2023) gives the TCP fragments among them false ports and flags (10,890 frames) and the ICMP fragments false ICMP fields (10,867). The parser of the release reads no layer-4 header from a non-first fragment. Against dpkt, the release parser differs in 91,399 field values of the 3.93 million CICIoT2023 frames and 599,800 of the 3.35 million CICIoMT2024 frames (\ft{equivalence_<ds>.csv}). By design, 76,547 and 599,785 of them are on IPv6, truncated or short frames, whose fields the release decodes from the wire (IPv6 headers, wire lengths) where dpkt reports the captured bytes; almost all CICIoMT2024 differences come from its frames cut to 128 bytes. The census counts the other 14,852 CICIoT2023 differences as not covered by that rule, and each has a definitional cause (checked frame by frame on five captures, the MAC addresses in an earlier census): 10,887 TCP flags of non-first fragments, which the release marks as unknown where dpkt reports none; 2,769 DNS answers, where the release takes the first A record after any CNAME and the dpkt reference only the first answer; 772 payload lengths of ICMP error messages, where dpkt reports the parsed inner header and the release the raw ICMP payload; 406 MAC addresses that dpkt reports after removing a Cisco ISL encapsulation; and 18 shell-pattern counts, which the release also takes from the HTTP body. In CICIoMT2024, 15 values differ outside the by-design frames (nine DNS answers and six HTTP fields of two frames). Outside the by-design frames, no difference changes a port, an IP address or a protocol.

On CIC IIoT 2025 the same census (\VXIIIIIoTCensusCaptures{} segments, \VXIIIIIoTCensusFrames\,M frames) finds \VXIIIIIoTCensusParserFields{} field mismatches between the release's parser and dpkt, and the parser of release 1.1 again differs on the non-first fragments of the fragmentation floods (\VXIIIIIoTCensusFrag{} frames in \VXIIIIIoTCensusFragCaps{} captures).

\subsection{Capture contents and time stamps}\label{sec:capturecontents}
\emph{What the files contain.} Every file has Ethernet link type and microsecond time stamps (Table~\ref{tab:capture}); 98.5\% (CICIoT2023) and 99.6\% (CICIoMT2024) of the frames are IPv4 and 1.1\% and 0.4\% ARP. Packet counts and lengths are those of the captured frames: 0.62\% of the CICIoT2023 frames are super-frames larger than an Ethernet frame (receive coalescing, GRO/LRO, on the monitoring host merged consecutive wire segments; their share differs between captures from 0 to 9.4\%, e.g.\ 9.4\% in DoS-HTTP against 2.2\% in DDoS-HTTP, so packet counts and per-packet lengths of these classes are not comparable on the wire; the records carry the estimated wire segment count \ft{pkts_wire}), and in the CICIoMT2024 mirror every frame is cut to its first 128 bytes (8.7\% of the frames are longer), so the byte, payload-content and application features of CICIoMT2024 see at most 128 bytes per frame (lengths are taken from the frames' original length and the IP total length, so they are those of the wire). Supplementary Note~\ref{sec:valdetails} gives the details (IPv6, fragments, multicast, duplicate frames).

\emph{An offset between the two directions of the tap.} Matching requests to their replies (TCP SYN to SYN-ACK or reset, DNS, ARP) shows that frames from the two sides of the tap are time-stamped with a near-constant offset that differs between captures: $-0.34$ to $+0.36$\,s in CICIoMT2024 and $-0.16$ to $+0.16$\,s in CICIoT2023, for benign exchanges as well as attacks (Supplementary Table~\ref{tab:tapoffset}). A flow's direction taken from its first packet would then often be wrong, replies time-stamped before their requests would look like failed exchanges, and timing across the two directions carries the offset. The extractor therefore takes a record's direction from the flow's initiator by protocol rules, checks ARP and DNS consistency with a tolerance for the offset next to the strict checks, computes timing features per direction (the cross-direction timing features form a group of their own, \ft{xdir_timing}), and gives a record the TCP and DNS state of its flow up to the end of the following second, so that an exchange that crosses a second boundary is not read as a failed one. It records the tap side of every MAC (recovered by 2-colouring the graph of unicast MAC pairs) and does not shift time stamps.

\emph{CIC IIoT 2025.} Its captures are Ethernet with one interface; \VXIIIIIoTCensusIPvFour\% of the frames are IPv4 and \VXIIIIIoTCensusARP\% ARP, and \VXIIIIIoTCensusSuper{} frames in \VXIIIIIoTCensusSuperCaps{} captures are super-frames of up to \VXIIIIIoTCensusMaxFrame{} bytes, counted as estimated wire segments as in CICIoT2023. Unlike the CICIoT2023 and CICIoMT2024 testbeds, its tap shows no offset between the two directions outside the floods (Table~\ref{tab:capture}): outside the floods, \VXIIIIIoTTapSynOther\% of the TCP connection attempts, \VXIIIIIoTTapDnsOther\% of the DNS queries and \VXIIIIIoTTapArpOther\% of the ARP requests have their response time-stamped first (Supplementary Note~\ref{app:datasense}).

\subsection{Invariance to how the captures are processed}\label{sec:stability}
An extractor that processes a capture in chunks makes a record depend on where its chunk starts, through the state it carries and the windows it counts from the chunk's start. The extractor of the release processes the pieces of a capture as one stream and places every window on the absolute clock, so a record is a function of the packets alone. Synthetic tests check this on a capture built packet by packet: every record is identical for every chunk size tested (on those captures; where an event table reaches its cap, the chunk size can change the context features, see below) and wherever the capture is cut into pieces; analysed as an attack capture and as a benign capture without attackers, every model input and analysis feature is identical (only reference-label columns differ); shifting the capture by three days and seven seconds changes no feature (nothing encodes the date or time of day); and cutting the capture after 60\,s changes no feature of the records that start at least 3\,s before the cut (no feature reads more than 3\,s past its record's start; Supplementary Note~\ref{sec:v12}). Boundary tests run on two synthetic captures, of 40\,s (one block, 2-s gap) and 900\,s (65-s gaps). In one run the test side is changed from the start of the test block to its last second (attack traffic against the peers of the training records, extra packets on a connection that crosses the gap, a new heavy sender); in another the last 4\,s of the training side are changed in the same way. Each run asserts that every model input and every label column (label, behavioural label, rule, attacker flags, weight, history) of every record on the other side is identical, and that the change does alter records on its own side. In a dense flood an event table can reach its cap of 2{,}000{,}000 rows; the oldest seconds are then evicted at the next chunk cut, so the look-back of the windowed features becomes shorter than 61\,s and depends on where the chunks are cut. The records concerned have \ft{history_s} below 60\,s and \ft{history_incomplete} = 1, so the main benchmark of CICIoT2023 and CICIoMT2024 leaves them out; their context features are truncated, not wrong, and are invariant to the chunk size only where no table reached the cap. In CIC IIoT 2025, whose benchmark uses all records, 28,461 records (0.26\%) have a history shorter than the age of their chain allows (\ft{history_s} below \ft{chain_age_s}, capped at 60\,s), all of them training or gap records: 14--19\% of the training records of the DDoS PUSH-ACK, TCP and SYN floods and 3.4\% of those of the RST-FIN flood, and no test record. In CICIoT2023 no record is affected; in CICIoMT2024, 33,417 records (1.53\%), 8,874 of them test records, all with incomplete history, which the main benchmark leaves out. Before the extraction, a pilot repeated the chunk-size check on segments of real captures of every kind (the benign capture, a scan, a spoofing capture, a flood and, for CICIoMT2024, MQTT): every column agreed between one span and many chunks.

On CIC IIoT 2025, extracting \VXIIIIIoTInvCaptures{} segments, the benign capture included, with chunks of 30,000 and of 8,000 packets instead of the release's setting leaves every model input and analysis feature of all \VXIIIIIoTInvRecords{} records unchanged; only the sample that the flood cap keeps changes in one Mirai flood, with the same counts per minute and label.

\subsection{Labels}\label{sec:labelchecks}
\emph{What the capture label gets wrong.} The published tables give every row the name of its capture file. The window records of the release are cut from the captures exactly as the published rows were (10 consecutive packets), and each carries both labels, so the size of the error can be counted directly (all released windows, weighted by \ft{sample_weight}). In CICIoMT2024, \VXIIIRelabIoMTSpoofing\% of the windows of the spoofing captures and \VXIIIRelabIoMTRecon\% of the windows of the reconnaissance captures are benign traffic of the testbed under the corrected label: fewer than half of their packets are attack packets. In CICIoT2023 the error is larger: \VXIIIRelabIoTWeb\% of the windows of the web-attack captures, \VXIIIRelabIoTSpoofing\% of the spoofing, \VXIIIRelabIoTRecon\% of the reconnaissance and \VXIIIRelabIoTBruteForce\% of the brute-force captures are benign traffic. In the flood captures of CICIoT2023 and CICIoMT2024 the share is about 1\% or less, because the flood dominates the network while it runs. The error therefore concentrates in the attacks of low volume, which are the ones a detector most needs to learn.

CIC IIoT 2025 was published as raw captures; the release cuts them into the same windows (\VXIIIWindowsIIoT{} window records), and there \VXIIIRelabIIoTBruteForce\% of the windows of the brute-force recordings, \VXIIIRelabIIoTWeb\% of the web-attack, \VXIIIRelabIIoTMirai\% of the Mirai and \VXIIIRelabIIoTRecon\% of the reconnaissance recordings are benign traffic, and none of the flood windows: its one-minute recordings of one attack against one target hold less background than the long CIC captures.

\emph{What the error does to a model.} Table~\ref{tab:representation} trains the reference model on the window records with each labelling and scores it on the same test windows. The window records apply the published 39-feature definitions to fixed 10-frame windows of each piece; they do not reproduce the published rows (which also average over 100-packet windows) or the published splits, and the flow records change both the unit and the features, so the gains of Table~\ref{tab:representation} motivate the release rather than measure feature engineering alone. Trained on capture labels, the model learns to flag the ordinary traffic that surrounds an attack: scored against the corrected labels, it flags \VXIIIReprCapFPRIoMT\% of the benign test windows of CICIoMT2024 and \VXIIIReprCapFPRIoT\% of those of CICIoT2023. Trained on the corrected labels, the same model with the same 39 features flags \VXIIIReprWinFPRIoMT\% and \VXIIIReprWinFPRIoT\%, and its category macro F1 rises from \VXIIIReprCapFOneIoMT{} to \VXIIIReprWinFOneIoMT{} (CICIoMT2024) and from \VXIIIReprCapFOneIoT{} to \VXIIIReprWinFOneIoT{} (CICIoT2023). Scored against capture labels, as in the published evaluations, the first model looks worse than it is on attacks and better than it is on benign traffic, so results on the published labels are not a measure of either.

On CIC IIoT 2025 the pattern is the same: trained on capture labels, the model flags \VXIIIReprCapFPRIIoT\% of the benign test windows, and trained on the corrected labels \VXIIIReprWinFPRIIoT\%, while its category macro F1 rises from \VXIIIReprCapFOneIIoT{} to \VXIIIReprWinFOneIIoT{}.

\emph{A check that does not rest on the rules.} Because both models are scored against the corrected labels, part of this contrast holds by construction. The dedicated benign capture holds no attack traffic under either labelling, so the share of its test windows that a model flags does not depend on the label rules (the same five draws): the model trained on capture labels flags 1.95\%, 5.56\% and 3.05\% of them (CICIoT2023, CICIoMT2024, CIC IIoT 2025), the model trained on the corrected labels 0.17\%, 0.31\% and 0.40\%. On the benign windows of the attack recordings, where the capture labels call the traffic around an attack attack too, the first model flags 16.4\%, 27.9\% and 37.4\% and the second 1.3\%, 0.75\% and 2.7\%.

\emph{How the labels are made, rule by rule.} A record is attack traffic when it is traffic of an attacking machine outside its own benign profile, or when one of the rules of the second pass promotes it (Section~\ref{sec:methods}). Table~\ref{tab:v13rules} counts the records by the rule that made them attack traffic. In the benign captures (\VXIIIBenignCapIoT{} and \VXIIIBenignCapIoMT{} records) no rule fires: \VXIIIBenignCapAttackIoT{} and \VXIIIBenignCapAttackIoMT{} records are labelled as attack. This holds by construction: no rule labels a record of the benign capture, which also supplies the attacking machines' profiles and the thresholds of the second pass, so it checks the pipeline, not the rules. Most attack records are traffic of the attacking machines (rule 1); the rules of the second pass promote profile traffic of attacked peers in the floods (rule 2), traffic above the volume threshold (3), mechanism matches (4) and responses to attack packets (5); rules 6 and 8 fire on no record of these datasets. In the spoofing captures, relayed and poisoned traffic is attack traffic by definition (rule 7). Every record names its rule in \ft{label_rule} (rule 9, the infected devices of the CIC IIoT 2025 Mirai recordings, Section~\ref{sec:methods}), so the effect of a rule can be measured (exactly where no other rule would also have applied); the benchmark with the attacker rule alone (\ft{--labels v11_rule}, Table~\ref{tab:v13benchmark}) measures the effect of the second pass on the reference model. The attacking machines' own ordinary traffic (\ft{attacker_background}) is neither attack nor ordinary benign traffic: it is kept as a group of its own, and Section~\ref{sec:v13results} measures how its treatment changes a detector.

In the benign capture of CIC IIoT 2025 (\VXIIIBenignCapIIoT{} records) no rule fires either (\VXIIIBenignCapAttackIIoT{} attack records), and the attack records of an attack type show the documented mechanism of their attack in their own packets in a median of \VXIIIIIoTMechMedian\% of the records (\VXIIIIIoTMechHalf{} of \VXIIIIIoTMechClasses{} types above half; Supplementary Note~\ref{app:datasense}).

\begin{table}[!t]\centering\scriptsize
\caption{Records by the rule that made them attack traffic (\ft{label_rule}): produced by the extraction and kept by the per-minute flood cap, from the sampling frames, and the rows of the released files. Rules 2--8 are those of the second pass and of the spoofing captures, rule 9 the traffic of Mirai bots (Section~\ref{sec:methods}). In CICIoT2023 and CICIoMT2024 the kept records are the released rows; CIC IIoT 2025 caps its DoS and DDoS classes a second time after the extraction, to 25,000 records per behavioural label in training and test together (the two in proportion), so its released rows are fewer than its kept records.}\label{tab:v13rules}
\setlength{\tabcolsep}{2.5pt}
\resizebox{\columnwidth}{!}{\begin{tabular}{rlrrrrrr}\toprule
 & & \multicolumn{2}{c}{CICIoT2023} & \multicolumn{2}{c}{CICIoMT2024} & \multicolumn{2}{c}{CIC IIoT 2025}\\
\ft{label_rule} & Rule & produced & kept & produced & kept & produced & kept\\\midrule
0 & none (benign) & 22,637,173 & 22,637,173 & 1,346,120 & 1,346,120 & 2,034,886 & 2,034,886\\
1 & attacking machine (first pass) & 2,464,387,615 & 5,005,649 & 216,174,307 & 830,207 & 82,187,665 & 10,702,579\\
2 & profile traffic of an attacked peer & 57,821,936 & 52,160 & 0 & 0 & 287 & 256\\
3 & volume to the peer & 2,468,428 & 49,032 & 0 & 0 & 540 & 540\\
4 & mechanism, record & 1,505 & 1,493 & 0 & 0 & 0 & 0\\
5 & response to an attack packet & 592 & 113 & 2 & 2 & 80,083 & 2,169\\
6 & mechanism, host window (scans) & 0 & 0 & 0 & 0 & 0 & 0\\
7 & relayed or poisoned (spoofing) & 34,881 & 34,881 & 967 & 967 & 3,587 & 3,587\\
8 & error quoting an attack packet & 0 & 0 & 0 & 0 & 0 & 0\\
9 & Mirai bot (infected device) & 0 & 0 & 0 & 0 & 899,740 & 42,664\\
\midrule & all rules & 2,547,352,130 & 27,780,501 & 217,521,396 & 2,177,296 & 85,206,788 & 12,786,681\\
 & released rows &  & 27,780,501 &  & 2,177,296 &  & 11,149,118\\
\bottomrule\end{tabular}}\end{table}

\subsection{Audit of the reference labels by language-model reviewers}\label{sec:labelaudit}
Because the reference labels come from rules, a stratified sample of released records was judged from their packets without the labels. The sample draws 30 records per labelling stratum (Table~\ref{tab:labelaudit}: A$r$, the attack records labelled by rule~$r$, rules~6 and~8 labelling no released record; BG, the attacking machines' own ordinary traffic; BN, the reference-benign records of an attack capture whose target is attacked within the same 10\,s; BO, the other reference-benign records of the attack captures; BC, the benign capture), with probability proportional to \ft{sample_weight}: 782 records, 300 of CICIoT2023, 182 of CICIoMT2024 (where rules 2--4 label no record and rule~5 two) and 300 of CIC IIoT 2025. A card per record shows its own packets, read from the original captures, and the packets of its source and destination within $\pm$5\,s, with the scenario of the capture but no label, rule or stratum. The reviewers are language-model agents (Claude, Anthropic), each judging a batch of cards with only the cards and the public description of the testbeds, never the key, the rules or the code; every record gets one verdict, attack, benign or unsure, with a one-sentence reason. The audit is blind to the label but not to the capture, whose scenario the card names, and no human analyst checked a sub-sample, so the agreement of these reviewers with expert analysts is not measured. Three faults of the card builder were found while inspecting the cards behind disagreements (records without ports shown with the packets of another protocol between the same addresses, ARP records shown without their first packet, and layer-2 and IPv6 records shown without packets because they were matched by IP address); all cards of the affected record types were rebuilt and judged again by a new agent, and the verdicts reported are those of the corrected cards.

Every sampled record of the rules that label most attack traffic (attacking machine, volume and mechanism) and of the Mirai-bot rule (210 records) is judged attack, as are the 30 CICIoT2023 records of profile promotion and 57 of the 60 replies sampled on CICIoT2023 and CIC IIoT 2025 (one benign, two unsure); of the 270 sampled reference-benign records one is judged attack and six are unsure. Weighted by the produced records of each stratum, the reviewers confirm more than 99.99\% of the attack-labelled records of each dataset (the strata with disagreements are small) and 99.86\%, 99.96\% and 98.2\% of the reference-benign records (CICIoT2023, CICIoMT2024, CIC IIoT 2025), with 0, 0 and 1.4\% contradicted; with no disagreement among 30 records, the one-sided 95\% upper bound on a stratum's disagreement rate is 9.5\%, so the audit bounds the error of a small stratum only coarsely. The disagreements are of three kinds. First, the relayed traffic of the CICIoT2023 and CICIoMT2024 spoofing captures (rule~7) is judged attack in 6 and 16 of 30 records, benign in 8 and 2 and unsure in the rest: these are the victims' ordinary packets passing through the attacking machine, so whether they are attack traffic is a convention that the packets alone do not settle; in CIC IIoT 2025, whose rule-7 records are the ARP poisoning itself, 29 of 30 are judged attack. Second, the labels miss or over-reach on traffic that is attack-related without being an attack packet: four CIC IIoT 2025 records labelled reconnaissance by profile promotion are the scanning machine's own multicast name-service replies, and two CICIoT2023 records of the attacking machines' ordinary traffic are a web server's replies within an HTTP flood and a SlowLoris attack, low-rate application-layer connections that stay within the benign profile. Third, one reference-benign CIC IIoT 2025 record is a camera's reset answering a flood that spoofs its address, a reply that the reply rule does not reach. The treatment of relayed traffic, of the attackers' own service traffic and of low-rate application-layer attacks are therefore conventions to be stated with any result.

\begin{table}[!t]\centering\scriptsize
\caption{Blinded audit of the reference labels: verdicts of reviewers who see only the packets of each sampled record (attack / benign / unsure), 30 records per stratum drawn with probability proportional to the sampling weight. A1--A9: attack records by the rule that labelled them (1 attacking machine, 2 profile promotion, 3 volume, 4 mechanism, 5 replies, 7 relayed traffic and ARP poisoning, 9 Mirai bots; rules 6 and 8 label no released record); BG: the attacking machines' own ordinary traffic; BN: reference-benign records of an attack capture whose target is attacked within the same 10\,s; BO: the other reference-benign records of the attack captures; BC: the benign capture. --: rule not used, or no record of the stratum (CIC IoMT 2024 has two rule-5 records).}\label{tab:labelaudit}
\setlength{\tabcolsep}{4pt}
\begin{tabular}{llll}\toprule
Stratum & CIC IoT 2023 & CIC IoMT 2024 & CIC IIoT 2025\\\midrule
A1 & 30 / 0 / 0 & 30 / 0 / 0 & 30 / 0 / 0\\
A2 & 30 / 0 / 0 & -- & 26 / 4 / 0\\
A3 & 30 / 0 / 0 & -- & 30 / 0 / 0\\
A4 & 30 / 0 / 0 & -- & --\\
A5 & 27 / 1 / 2 & 0 / 0 / 2 & 30 / 0 / 0\\
A7 & 6 / 8 / 16 & 16 / 2 / 12 & 29 / 0 / 1\\
A9 & -- & -- & 30 / 0 / 0\\\midrule
BG & 2 / 27 / 1 & 0 / 26 / 4 & 0 / 27 / 3\\
BN & 0 / 28 / 2 & 0 / 29 / 1 & 0 / 27 / 3\\
BO & 0 / 30 / 0 & 0 / 30 / 0 & 1 / 29 / 0\\
BC & 0 / 30 / 0 & 0 / 30 / 0 & 0 / 30 / 0\\\midrule
Records & 300 & 182 & 300\\
\bottomrule\end{tabular}
\end{table}

\subsection{Leakage}\label{sec:leakage}
\emph{The published practice.} The published tables are usually split at random by row. Because a row averages consecutive packets of the whole network, neighbouring rows of the same flood minute and of the same session then fall on both sides of the split. Table~\ref{tab:representation} measures what this hides: with capture labels and the 39 published features, a random split gives a category macro F1 of \VXIIIReprPubFOneIoMT{} on CICIoMT2024 and \VXIIIReprPubFOneIoT{} on CICIoT2023, a split in time of the same records \VXIIIReprTimeFOneIoMT{} and \VXIIIReprTimeFOneIoT{}, and the binary detector misses about twice (CICIoMT2024) and 1.7 times (CICIoT2023) as many attacks under the split in time. The release fixes the split in the data: blocks in time per capture, with gaps between a training and a test block in which the extractor discards its state (Section~\ref{sec:methods}).

On CIC IIoT 2025 the random split of the windows gives \VXIIIReprPubFOneIIoT{} and the split in time \VXIIIReprTimeFOneIIoT{}.

\emph{Gate before any fit.} The analysis plan, fixed before the first model was fitted, required that no default input follow the age of the extractor's state, because the benign capture is one long recording and the attack recordings are short: an input that grows with the age of the state would separate them for a reason other than the traffic. On CICIoMT2024 the chain age of benign-capture records was predictable from the 206 candidate inputs ($R^2$ = \VXIIIDriftIoMTA{}), entirely through four cumulative per-flow counters, which on long-lived connections count from the start of the extractor's state ($R^2$ = \VXIIIDriftIoMTB{} without them, \VXIIIDriftIoMTC{} without any history-dependent input). The four counters were therefore removed from the default inputs before any reported fit. Three further inputs use references kept for the whole chain (the first TTL and the first sighting of an address: \ft{id_ttl_dev_share}, \ft{pair_dst_never_active}, \ft{pair_src_darknet_share_60s}), whose values drift with the chain's age even when the 60-s history is complete; they were excluded by design before the gate. The seven inputs (these three and the four counters) carry the tag \ft{chain_drift}; the default inputs are the 202 features without them, the same list in \ft{features_v13.json} and in the benchmark. The benchmark uses the 202 inputs; the 206-input results are reported next to it to show that they change no score (Table~\ref{tab:v13gate}). On CICIoT2023 no input follows the chain age ($R^2$ = \VXIIIDriftIoTA{}, \VXIIIDriftIoTB{} and \VXIIIDriftIoTC{}); the values below zero show variation that is specific to each chain (for instance the time of day of a capture) and does not carry over to another chain; it remains without the history-dependent inputs, so it is a property of the benign traffic, not of the extractor's memory. In CICIoMT2024, chain age alone also separates the benign capture from the attack records (Table~\ref{tab:v13gate}): this follows from how the captures were made, and reweighting on chain age cannot remove it, because most attack records are younger than any benign-capture record of the same split side.

On CIC IIoT 2025 the benign capture is redrawn in chains that match the attack recordings' chains (Section~\ref{sec:datasense}): the benign capture can no longer be told from the benign background of the attack recordings by chain age (AUC 0.515, against 0.993 with the uncut capture), but chain age alone still separates benign from attack records with an AUC of 0.63 (0.56 after reweighting on 1-s bins; Table~\ref{tab:v13gate}), against an expected 0.5; the four counters follow chain age there as well ($R^2$ \VXIIIDriftIIoTA{} with them, \VXIIIDriftIIoTB{} without).

\begin{table}[!t]\centering\scriptsize
\caption{Gate of the analysis plan after the extraction (random forests, folds by chain). Drift: $R^2$ of the chain age of benign-capture records with complete history, predicted from the inputs (expected near 0). Benign AUC: benign capture against the benign background of the attack recordings. Age AUC: benign capture against attack records from chain age alone, unweighted / reweighted on 1-s bins of chain age (pre-specified diagnostic). The four cumulative flow counters carry the tag \ft{chain_drift} since this gate.}\label{tab:v13gate}
\setlength{\tabcolsep}{3pt}
\begin{tabular}{llccc}\toprule
Dataset & Inputs & Drift $R^2$ & Benign AUC & Age AUC\\\midrule
CICIoT2023 & 206 (before the gate) & -0.748 & 0.923 & 0.489 / 0.332\\
 & 202 (main inputs) & -0.792 & 0.916 & \\
 & 180 (no history-dependent) & -0.772 & 0.897 & \\
\midrule
CICIoMT2024 & 206 (before the gate) & 0.626 & 0.970 & 0.769 / 0.652\\
 & 202 (main inputs) & -0.077 & 0.790 & \\
 & 180 (no history-dependent) & -0.088 & 0.718 & \\
\midrule
CIC IIoT 2025 & 206 (before the gate) & 0.241 & 0.863 & 0.627 / 0.563\\
 & 202 (main inputs) & -0.113 & 0.868 & \\
 & 180 (no history-dependent) & -0.114 & 0.851 & \\
\bottomrule\end{tabular}\end{table}

\emph{Audit of every record.} Table~\ref{tab:v13leakage} checks the records for the ways a model could score for a reason other than the traffic's behaviour. No input is a label, reference-label, sampling or key column; no record or flow is on both sides of the split; and no record's history reaches into a second that holds records of the other side, because the extractor discards its state in every gap between a training and a test block, also where the gap is shorter than the 60-s windows (seven short CICIoMT2024 captures and one CICIoT2023 capture). Identical input vectors in training and test are almost all benign. The binary detector separates the classes as well when the benign capture is never seen (only the benign background of the attack recordings as negatives), so it does not recognise the recording. Two limits remain: about half of the test records come from connections (the same addresses and ports) that also have training records (one testbed; addresses are not inputs), so the test does not measure performance on unseen hosts; and one input, the source's packet rate, carries most of the binary model's gain, so the binary task is easy on these datasets and says little about attacks of lower volume. The audit covers the history behind a record; forward dependencies stop at the same cut. A chain ends where it is cut inside the gap (at most 2\,s past the gap's start and never past its end), so neither the inputs tagged \ft{lookahead_1s} (the second after the record's own), nor the extractor's tail between chunks (up to 11\,s, within a chain), nor the label rules' look-ahead (up to 5\,s; reference-label columns, not inputs; \ft{lookahead_s}) read a packet past the cut; records whose look-ahead the cut shortens are flagged by \ft{lookahead_incomplete}. The inputs tagged \ft{lookahead_1s} are final 3\,s after the record starts; without them (Table~\ref{tab:v13benchmark}, no next-second inputs) the inputs are final after 2\,s; these are times at which the inputs are final, not measured detection latencies. The nine inputs are those with the tag \ft{lookahead_1s} in \ft{features_v13.json} (\ft{conn_state}, \ft{handshake}, \ft{dns_resp_without_query}, \ft{id_arp_unsolicited_tol}, \ft{id_dns_unmatched_tol}, \ft{ctx_src_failed_share_10s}, \ft{ctx_dst_failed_share_10s}, \ft{ctx_dst_halfopen_60s}, \ft{sess_short_hs_share_60s}). These times are counted from the first packet of the record and give when its inputs are final (algorithmic availability); they are not a measured detection latency, to which an implementation adds the time to receive the packets, compute the features and emit the decision. Zero shared \ft{flow_id}s is partly by construction, because a flow's segment starts again after the state reset; the canonical connection key \ft{tuple_id}, which ignores the split, is shared by about half of the CICIoT2023 and CICIoMT2024 test records and a quarter of the CIC IIoT 2025 ones. Host and testbed identity can still be learned from such connections and from fingerprints: Table~\ref{tab:v13benchmark} reruns T1 without the history-dependent inputs, the stack group, the layer-2 group and every input that needs layer 2.

On CIC IIoT 2025 the audit was run on the extraction's key files (\VXIIIIIoTLeakKeyRecords\,M records) and the evaluation pools, with the same result: no input is a label, key or sampling column, and no record, flow or history window crosses the split, although neighbouring training and test records of its short recordings lie only \VXIIIIIoTLeakMinGap\,s apart. \VXIIIIIoTLeakTupleShare\% of its test records belong to an address tuple that also has training records (51--52\% in CICIoT2023 and CICIoMT2024), and \VXIIIIIoTLeakDupAll\% repeat a training input vector exactly, almost all of them benign (Supplementary Note~\ref{app:datasense}).

\begin{table*}[!t]\centering\scriptsize
\caption{Leakage checks on every released record and on the main benchmark's pools (draw 0). Non-feature inputs: model inputs whose role in \ft{features_v13.json} is not \ft{feature} (labels, reference labels, sampling, keys). Flows on both sides: flow segments (\ft{flow_id}: protocol, addresses, ports and the start of the flow's idle segment) with records in train and test; a connection that continues across a gap starts a new segment after the state reset, so this column checks segments, and connections are checked by the shared-connection column. History across the split: records whose history (the last $\min(\ft{history_s}, 60)$\,s) reaches a second holding records of the other side, of all records that follow the other side in time. Same vector: test records whose 202 input values also occur in the training pool (attack classes / all); other label = with a different label there. Shared connections: test records whose connection (protocol, addresses and ports, \ft{tuple_id}, independent of the split) also has training records (same testbed; addresses and ports are not inputs). AUROC of the binary reference: all benign records / benign background of the attack recordings only (benign capture never seen) / without the 30 inputs of largest gain. Top input: share of the model's total gain.}\label{tab:v13leakage}
\setlength{\tabcolsep}{2.5pt}
\resizebox{\textwidth}{!}{\begin{tabular}{lccccccccc}\toprule
Dataset & \shortstack{Non-feature\\inputs} & \shortstack{Duplicate\\ids} & \shortstack{Flows on\\both sides} & \shortstack{History\\across split} & \shortstack{Same vector\\(attack / all)} & \shortstack{Other\\label} & \shortstack{Shared\\connections} & \shortstack{AUROC\\(all / same rec. / $-$30)} & Top input\\\midrule
CICIoT2023 & 0 & 0 & 0 of 14.2\,M & 0 of 3,726,147 & 0.08\% / 8.1\% & 24 & 51\% & 0.99989 / 0.99990 / 0.9952 & \ft{ctx_src_pkts_s} 65\%\\
CICIoMT2024 & 0 & 0 & 0 of 0.7\,M & 0 of 1,227,587 & 0.00\% / 9.4\% & 0 & 52\% & 0.99999 / 0.99999 / 0.9998 & \ft{ctx_src_pkts_s} 86\%\\
CIC IIoT 2025 & 0 & 0 & 0 of 10.7\,M & 0 of 3,058,556 & 0.02\% / 4.7\% & 21 & 25\% & 0.99981 / 0.99991 / 0.9997 & \ft{ctx_src_pkts_s} 77\%\\
\bottomrule\end{tabular}}\end{table*}

\subsection{Features}\label{sec:featurevalue}
\emph{Published features against the release.} The last two rows of each dataset in Table~\ref{tab:representation} hold the labels and the split fixed and change the representation. With the 39 window features of the published tables, the reference reaches a category macro F1 of \VXIIIReprWinFOneIoT{} on CICIoT2023 and \VXIIIReprWinFOneIoMT{} on CICIoMT2024; with the 202 inputs of the flow records it reaches \VXIIIReprFlowFOneIoT{} and \VXIIIReprFlowFOneIoMT{}, and it misses about eleven (CICIoT2023) and twenty (CICIoMT2024) times fewer attacks. Its benign false-positive rate is lower on CICIoT2023 and somewhat higher on CICIoMT2024 (Table~\ref{tab:representation}; the flow records' benign test set holds many short background flows of the attack recordings, which Table~\ref{tab:v13fpr} shows are the benign records flagged most often). The two representations are scored on their own test records (a window and a one-second flow slice are different units), so this compares what each representation lets a model learn, not two models on identical rows. CIC IIoT 2025 shows the same gain in detection and the same cost in false positives more clearly: with the flow records the category macro F1 rises from \VXIIIReprWinFOneIIoT{} to \VXIIIReprFlowFOneIIoT{} and the missed attacks fall from \VXIIIIIoTRepCorrMissed\% to \VXIIIMissedIIoT\%, while the benign false-positive rate rises from \VXIIIIIoTRepCorrFPR\% to \VXIIIFPRIIoT\%, almost all of it on the benign traffic of the attack recordings.

\begin{figure*}[!t]\centering
\includegraphics[width=\textwidth]{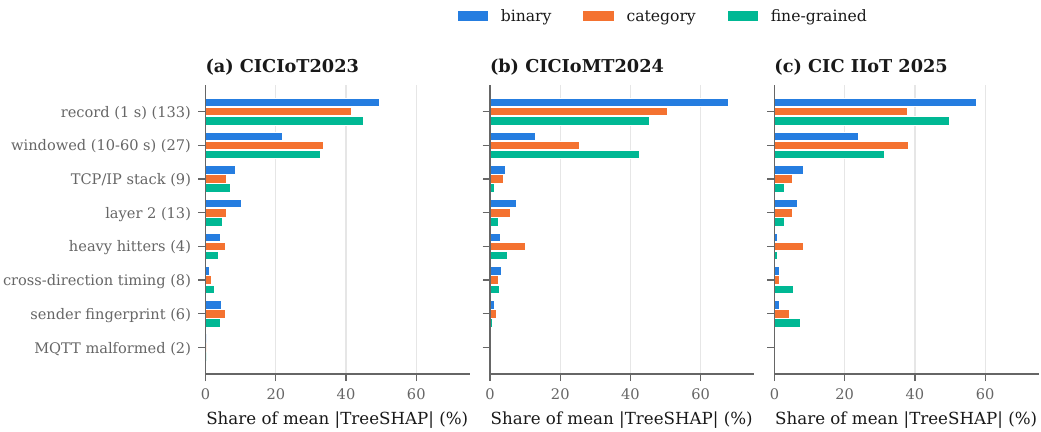}
\caption{Share of mean $|$TreeSHAP$|$ per feature group (number of reference inputs in brackets) on the three datasets, T1 reference models of draw 0, binary, category and fine-grained tasks.}\label{fig:v13importance}
\end{figure*}

\emph{What the features rest on.} Fig.~\ref{fig:v13importance} gives the share of the reference models' mean $|$TreeSHAP$|$ per feature group (saved models of draw 0, class-stratified samples of at most 4,000 test records; per feature in \ft{importance_<ds>.csv}; TreeSHAP values of the raw model output, log-odds or per-class margins, with an input's share its mean absolute value summed over the classes and divided by the sum over all inputs, an attribution rather than evidence of a causal mechanism). The binary detector rests on the per-second record features, above all on the source's packet and flow rates (together 41\% of the SHAP share and 93\% of the gain on CICIoMT2024), in line with the leakage audit. The finer the task, the more weight moves to the windowed features (10--60\,s), which the published tables do not have: from 13\% for the binary task to 43\% for the fine-grained task on CICIoMT2024, and from 24\% to 38\% (category) and 31\% (fine-grained) on CIC IIoT 2025, whose binary detector rests on the record features as well (58\% of the SHAP share). On CICIoT2023 the windowed features carry more of the weight already in the binary task (22\%, and about a third for the category and fine-grained tasks), the source's packet rate less (15\% of the SHAP share, 65\% of the gain), and the stack group 6--9\%: this is the group through which its brute-force and web attacks are detected and can be hidden (Supplementary Note~\ref{sec:robustness}). Otherwise the stack, sender-fingerprint and MQTT-malformed groups carry little weight, which agrees with the runs that leave them out (Table~\ref{tab:v13benchmark}): no result of the reference rests on one of them alone, and the gateway inputs (without every input that needs layer-2 visibility) give the results for a sensor at a gateway.

\begin{table*}[!t]\centering\scriptsize
\caption{What each correction changes. Window records (the 39 features of the published tables on 10-packet windows, recomputed from the captures) and flow records of the release, reference XGBoost, category task (macro F1 over the categories) and binary task (attacks missed, benign false-positive rate), mean $\pm$ s.d.\ over draws 0--4. Capture labels: the label of the capture file, as in the published tables; corrected: the label of the release. The flow records are scored on their own test records, so the last row compares representations, not identical records.}\label{tab:representation}
\setlength{\tabcolsep}{3pt}
\begin{tabular}{llcccc}\toprule
Dataset & Labels, split, inputs & Scored on & Category F1 & Missed & Benign FPR\\\midrule
CICIoT2023 & Published practice: capture labels, random split, 39 features & capture & 0.628$\pm$0.004 & 9.54$\pm$0.19\% & 3.52$\pm$0.31\%\\
 & \quad the same without \ft{IAT} (38 features) & capture & 0.627$\pm$0.004 & 9.27$\pm$0.36\% & 3.73$\pm$0.46\%\\
 & Capture labels, time split & capture & 0.580$\pm$0.001 & 15.88$\pm$0.06\% & 1.95$\pm$0.20\%\\
 & Capture labels, time split, scored on corrected labels & corrected & 0.492$\pm$0.002 & 1.00$\pm$0.16\% & 10.13$\pm$0.24\%\\
 & Corrected labels, time split, 39 features & corrected & 0.665$\pm$0.005 & 2.86$\pm$0.51\% & 0.82$\pm$0.04\%\\
 & Flow records of the release: corrected labels, time split, 202 features & corrected & 0.975$\pm$0.004 & 0.26$\pm$0.02\% & 0.62$\pm$0.09\%\\
\midrule
CICIoMT2024 & Published practice: capture labels, random split, 39 features & capture & 0.646$\pm$0.007 & 11.26$\pm$0.36\% & 3.60$\pm$0.27\%\\
 & \quad the same without \ft{IAT} (38 features) & capture & 0.647$\pm$0.005 & 11.09$\pm$0.17\% & 3.49$\pm$0.19\%\\
 & Capture labels, time split & capture & 0.539$\pm$0.007 & 20.62$\pm$0.25\% & 5.56$\pm$0.48\%\\
 & Capture labels, time split, scored on corrected labels & corrected & 0.653$\pm$0.008 & 0.59$\pm$0.07\% & 8.11$\pm$0.46\%\\
 & Corrected labels, time split, 39 features & corrected & 0.770$\pm$0.005 & 0.66$\pm$0.13\% & 0.36$\pm$0.04\%\\
 & Flow records of the release: corrected labels, time split, 202 features & corrected & 0.920$\pm$0.004 & 0.03$\pm$0.00\% & 0.85$\pm$0.28\%\\
\midrule
CIC IIoT 2025 & Published practice: capture labels, random split, 39 features & capture & 0.676$\pm$0.002 & 14.50$\pm$0.24\% & 3.33$\pm$0.43\%\\
 & \quad the same without \ft{IAT} (38 features) & capture & 0.675$\pm$0.002 & 14.39$\pm$0.12\% & 3.44$\pm$0.46\%\\
 & Capture labels, time split & capture & 0.650$\pm$0.003 & 15.59$\pm$0.32\% & 3.08$\pm$0.51\%\\
 & Capture labels, time split, scored on corrected labels & corrected & 0.636$\pm$0.002 & 0.79$\pm$0.18\% & 9.99$\pm$0.54\%\\
 & Corrected labels, time split, 39 features & corrected & 0.826$\pm$0.002 & 1.53$\pm$0.14\% & 0.86$\pm$0.08\%\\
 & Flow records of the release: corrected labels, time split, 202 features & corrected & 0.992$\pm$0.001 & 0.04$\pm$0.00\% & 2.71$\pm$0.17\%\\
\bottomrule\end{tabular}\end{table*}

\section{Benchmark Protocol}\label{sec:benchmark}
Published results on CICIoT2023 and CICIoMT2024 are hard to compare because every study draws its own sample and split. The release therefore fixes five tasks on benchmark samples drawn deterministically from the evaluation pools (at most 8,000 training and 4,000 test records per class, three times as many benign records; draw $d$ uses seed $d$), with one scoring function and a reference result for each (Section~\ref{sec:v13results}). The protocol was fixed before the first model fit in an analysis plan for CICIoT2023 and CICIoMT2024; changes after it are listed in the plan with their date and reason. The plan is not part of the Zenodo record and is available from the corresponding author with the code. CIC IIoT 2025 was added after the plan was fixed: its analyses follow the same procedures, and its comparisons are exploratory.

\emph{Reference settings.} XGBoost with 300 rounds, depth 8, learning rate 0.1 and square-root class weights, fitted by one procedure for every task (BENIGN first, so attack is class 1 of every binary task). Inputs: the 202 default features (the 209 model inputs without the tag \ft{chain_drift}); records: those with complete history (\ft{history_incomplete} = 0) on both sides of the split; the attacking machines' own traffic is left out of training and test and scored separately (T5). A user evaluates another model by replacing the model and keeping the samples, inputs and scoring; the label column, a feature group to leave out and the input set are the only other settings. The reference was not tuned on the test blocks; a user who tunes a model must do so on training blocks held out from training, never on the test blocks.

\emph{Reporting.} Report the benign false-positive rate and the share of missed attacks, which do not depend on the ratio of benign to attack records, the miss rate per attack category, the macro F1 over the frozen classes with at least 100 test records (\ft{classes_<ds>.json}, from draw 0; on CIC IIoT 2025 all 46 attack types and the benign class: each has at least 100 test records (the fewest, the web backdoor upload, 120), and the same number in every draw, because a type below the cap of 4,000 keeps all its test-pool records, so in the reference runs its F1$_{100}$ equals its macro F1 over all classes) as the primary score and over all classes as a secondary one, each as mean and standard deviation over draws 0--4, and, because the records are sampled, the same rates weighted by \ft{sample_weight}. The draws re-sample records from fixed pools within a fixed split, so their spread is a lower bound on sampling variation. Two models are compared by their paired difference per draw (same samples, models differing only in the factor compared): the mean difference, the five per-draw differences, the number of draws with the sign of the mean, and a 95\% interval from a paired cluster bootstrap that resamples test pieces (test blocks of single-file captures) and applies each resample to both models and all draws; a t-test over five overlapping draws is not appropriate. Classes with fewer than 100 test records are reported as confusion counts.

\emph{T1, fixed split.} Train on the training sample, test on the test sample, for the fine-grained (behavioural labels), category and binary tasks.

\emph{T2, unseen category.} For each attack category, every record of that category is removed from training; a binary detector is trained on the rest and scored on the held-out category (share flagged as attack, AUROC) and on the benign test records. T2 measures whether a detector recognises an attack family it was not trained on; report it as AUROC and as detection at a benign FPR fixed on held-out benign training records.

\emph{T3, transfer.} Train on one dataset and test on another, on the categories they share and on binary detection. CICIoT2023 and CICIoMT2024 share twelve attacks run from the same attacking machines, so between them T3 tests transfer of the benign context, not transfer to new attackers or tools; CIC IIoT 2025 was recorded on another testbed with other attacking machines. Its results are reported with the combined dataset (Supplementary Table~\ref{tab:mergetransfer}).

\emph{T4, temporal.} For the captures recorded in several pieces, the earliest 75\% of the pieces of each capture train and the rest test; T4 asks whether a detector trained on the beginning of an attack recognises its later phases. It covers only captures with at least four pieces, so its scores are not comparable with T1.

\emph{T5, background-aware.} The attacking machines' own benign traffic is kept in the samples, and detectors trained without it, with it as benign, or with it as a class of its own (whose prediction counts as no alarm) are scored on three errors: false alarms on ordinary benign records, false alarms on the attacking machines' benign records and missed attacks.

\emph{Feature groups.} Runs that leave out one group of \ft{features_v13.json} (the stack group, the layer-2 group, the malformed-MQTT group) or use another input set (with four cumulative counters, without history-dependent inputs) show what a result rests on and give the result for sensors that lack a group (Table~\ref{tab:v13benchmark}). Results for a gateway sensor without layer-2 visibility should be reported on the gateway inputs (without the layer-2 group and without every feature tagged \ft{l2_sensor}, and the ARP requests of the source, 178 inputs); leaving out the layer-2 group alone keeps the heavy-hitter counts by MAC and is not a gateway view. The windowed features use only earlier traffic (Supplementary Note~\ref{sec:v12}); nine inputs (tag \ft{lookahead_1s}) use the second after the record's own, and a detector that must decide when the record's second ends leaves them out (193 inputs; Table~\ref{tab:v13benchmark}).

\section{Benchmark Results}\label{sec:v13results}
This section gives the reference values of the benchmark (Section~\ref{sec:benchmark}) for the three datasets side by side: the fixed split and the feature groups (T1), unseen categories (T2), the temporal task and the attacking machines' own traffic (T4, T5) with the benign false positives by stratum, and the paired comparisons of the analysis plan. Each paragraph states what the task measures, the values on the three datasets and what they mean for a user of the release.

\emph{T1 and the feature groups.} Table~\ref{tab:v13benchmark} gives task T1 for the reference inputs and for each run that leaves out one feature group or changes one setting. The four cumulative counters change no score. Without the history-dependent inputs the fine-grained score falls on CICIoT2023 and CICIoMT2024, and on CICIoT2023 the binary detector misses about eight times as many attacks. A detector that has to decide when the record's second ends can use none of the nine inputs that look into the next second (tag \ft{lookahead_1s}); without them no score of CICIoT2023 and CICIoMT2024 in Table~\ref{tab:v13benchmark} changes beyond the spread between draws (fine-grained macro F1 0.882 against 0.878 on CICIoT2023 and 0.949 in both runs on CICIoMT2024; the binary detector misses 0.26\% of the CICIoT2023 attacks in both runs), so on these datasets a detector built on the release can decide as soon as the record's second ends; the category score of CICIoT2023 falls slightly (0.968 against 0.975). On CIC IIoT 2025 the binary detector without them flags \VXIIIIIoTNoLaFPR\% of the benign records instead of \VXIIIIIoTRefFPR\% at the same detection (fine-grained F1$_{100}$ \VXIIIIIoTNoLaFine{} against \VXIIIIIoTRefFine), as without the history-dependent inputs, four of which are among the nine; an unseen DDoS category is then detected in \VXIIIIIoTNoLaDDoS\% of its records instead of \VXIIIIIoTRefDDoS\% (T2, \ft{benchmark_behaviour_no_lookahead_main_iiot2025_draws01234.csv}). CIC IIoT 2025 is benchmarked on all its records (its recordings are one minute long, so almost none has 60\,s of history) and without T4, because none of its captures is recorded in consecutive pieces: the reference reaches a fine-grained macro F1 of \VXIIIFineIIoT{} over its 46 attack types and benign (the fine labels without the attacked port, Section~\ref{sec:datasense}), misses \VXIIIMissedIIoT\% of the attacks at a benign FPR of \VXIIIFPRIIoT\%, and no feature group carries it alone. Its false positives fall from 2.71\% to 0.34\% without the history-dependent or the look-ahead inputs, at the same detection: on one-minute recordings these inputs add false alarms rather than detections. The 202 inputs remain the reference so that the three datasets share one protocol; a study of CIC IIoT 2025 alone may prefer the 180 inputs without history-dependent features and should say so.

\begin{table*}[!t]\centering\scriptsize
\caption{Task T1 (fixed time split), reference XGBoost, mean $\pm$ s.d.\ over draws 0--4 of the benchmark samples. Records with complete history (\ft{history_incomplete} = 0) except the run without history-dependent inputs (all records); CIC IIoT 2025: all records in every run, because its one-minute recordings leave few records with complete history. F1$_{100}$: macro F1 over the frozen classes with at least 100 test records (\ft{classes_<ds>.json}); F1: over all test classes. Missed and FPR: binary task, threshold 0.5. Rows below the reference leave out one feature group or change one setting; CIC IIoT 2025: the fine task is on its 46 attack types, the fine labels without the attacked port (Section~\ref{sec:datasense}).}\label{tab:v13benchmark}
\setlength{\tabcolsep}{3pt}
\begin{tabular}{llccccc}\toprule
Dataset & Inputs / setting & Fine F1$_{100}$ & Fine F1 & Missed attacks & Benign FPR & Binary AUROC\\\midrule
CICIoT2023 & Reference (202 inputs) & 0.911$\pm$0.004 & 0.878$\pm$0.004 & 0.26$\pm$0.02\% & 0.62$\pm$0.09\% & 0.9999$\pm$0.0000\\
 & + 4 cumulative counters (206) & 0.910$\pm$0.006 & 0.877$\pm$0.005 & 0.26$\pm$0.01\% & 0.60$\pm$0.07\% & 0.9999$\pm$0.0000\\
 & $-$ history-dependent (180), all records & 0.890$\pm$0.001 & 0.875$\pm$0.001 & 2.04$\pm$0.04\% & 1.21$\pm$0.09\% & 0.9963$\pm$0.0002\\
 & $-$ stack group & 0.913$\pm$0.003 & 0.887$\pm$0.002 & 0.28$\pm$0.02\% & 0.66$\pm$0.02\% & 0.9999$\pm$0.0000\\
 & $-$ layer-2 group (189) & 0.891$\pm$0.004 & 0.863$\pm$0.008 & 2.12$\pm$0.06\% & 1.37$\pm$0.07\% & 0.9963$\pm$0.0001\\
 & Gateway sensor: no input needing layer 2 (178) & 0.887$\pm$0.005 & 0.863$\pm$0.005 & 2.21$\pm$0.03\% & 1.31$\pm$0.09\% & 0.9961$\pm$0.0002\\
 & Decision at the end of the second: no look-ahead input (193) & 0.914$\pm$0.003 & 0.882$\pm$0.002 & 0.26$\pm$0.02\% & 0.63$\pm$0.04\% & 0.9999$\pm$0.0000\\
 & Attacker rule only (no second pass) & 0.882$\pm$0.002 & 0.854$\pm$0.002 & 0.20$\pm$0.02\% & 0.75$\pm$0.04\% & 0.9998$\pm$0.0001\\
\midrule
CICIoMT2024 & Reference (202 inputs) & 0.979$\pm$0.001 & 0.949$\pm$0.002 & 0.03$\pm$0.00\% & 0.85$\pm$0.28\% & 1.0000$\pm$0.0000\\
 & + 4 cumulative counters (206) & 0.979$\pm$0.002 & 0.949$\pm$0.002 & 0.03$\pm$0.00\% & 0.94$\pm$0.20\% & 1.0000$\pm$0.0000\\
 & $-$ history-dependent (180), all records & 0.913$\pm$0.001 & 0.882$\pm$0.003 & 0.08$\pm$0.01\% & 0.75$\pm$0.18\% & 1.0000$\pm$0.0000\\
 & $-$ stack group & 0.979$\pm$0.003 & 0.950$\pm$0.004 & 0.03$\pm$0.00\% & 0.82$\pm$0.26\% & 1.0000$\pm$0.0000\\
 & $-$ layer-2 group (189) & 0.978$\pm$0.002 & 0.945$\pm$0.006 & 0.07$\pm$0.03\% & 0.58$\pm$0.40\% & 1.0000$\pm$0.0000\\
 & Gateway sensor: no input needing layer 2 (178) & 0.978$\pm$0.002 & 0.940$\pm$0.003 & 0.07$\pm$0.03\% & 0.81$\pm$0.36\% & 1.0000$\pm$0.0000\\
 & Decision at the end of the second: no look-ahead input (193) & 0.979$\pm$0.002 & 0.949$\pm$0.003 & 0.03$\pm$0.00\% & 0.85$\pm$0.22\% & 1.0000$\pm$0.0000\\
 & $-$ MQTT-malformed flag & 0.979$\pm$0.001 & 0.949$\pm$0.002 & 0.03$\pm$0.00\% & 0.91$\pm$0.29\% & 1.0000$\pm$0.0000\\
 & Attacker rule only (no second pass) & 0.979$\pm$0.002 & 0.974$\pm$0.002 & 0.00$\pm$0.00\% & 0.63$\pm$0.51\% & 1.0000$\pm$0.0000\\
\midrule
CIC IIoT 2025 & Reference (202 inputs) & 0.968$\pm$0.002 & 0.968$\pm$0.002 & 0.04$\pm$0.00\% & 2.71$\pm$0.17\% & 0.9998$\pm$0.0000\\
 & + 4 cumulative counters (206) & 0.968$\pm$0.003 & 0.968$\pm$0.003 & 0.04$\pm$0.00\% & 2.72$\pm$0.17\% & 0.9997$\pm$0.0001\\
 & $-$ history-dependent (180), all records & 0.967$\pm$0.003 & 0.967$\pm$0.003 & 0.05$\pm$0.01\% & 0.34$\pm$0.09\% & 1.0000$\pm$0.0000\\
 & $-$ stack group & 0.972$\pm$0.001 & 0.972$\pm$0.001 & 0.05$\pm$0.01\% & 2.73$\pm$0.17\% & 0.9997$\pm$0.0001\\
 & $-$ layer-2 group (189) & 0.966$\pm$0.002 & 0.966$\pm$0.002 & 0.08$\pm$0.00\% & 2.77$\pm$0.19\% & 0.9999$\pm$0.0000\\
 & Gateway sensor: no input needing layer 2 (178) & 0.964$\pm$0.001 & 0.964$\pm$0.001 & 0.08$\pm$0.00\% & 2.78$\pm$0.19\% & 0.9999$\pm$0.0000\\
 & Decision at the end of the second: no look-ahead input (193) & 0.971$\pm$0.001 & 0.971$\pm$0.001 & 0.04$\pm$0.00\% & 0.34$\pm$0.09\% & 1.0000$\pm$0.0000\\
 & $-$ MQTT-malformed flag & 0.968$\pm$0.002 & 0.968$\pm$0.002 & 0.04$\pm$0.00\% & 2.71$\pm$0.17\% & 0.9998$\pm$0.0000\\
 & Attacker rule only (no second pass) & 0.932$\pm$0.002 & 0.921$\pm$0.003 & 0.03$\pm$0.00\% & 1.98$\pm$0.11\% & 0.9999$\pm$0.0000\\
\bottomrule\end{tabular}\end{table*}

\emph{T2, unseen categories.} A category never seen in training (Table~\ref{tab:v13unseen}) is detected almost completely when it shares its mechanics with a trained category---the floods of every testbed (99--100\%), CICIoMT2024 reconnaissance, and CIC IIoT 2025 brute force and web attacks---and unevenly otherwise: spoofing hardly at all on CICIoT2023 and CICIoMT2024 and in 77\% of its records on CIC IIoT 2025, the MQTT attacks of CICIoMT2024 about half of the time, the brute-force and web attacks of CICIoT2023 mainly through the stack features, and unseen Mirai in only 13\% of its CIC IIoT 2025 records. Every model retrained without a category flags about as many benign test records as the T1 binary reference (0.35--0.62\% on CICIoT2023, 0.02--1.17\% on CICIoMT2024, 0.85--2.75\% on CIC IIoT 2025, mean over draws per held-out category; with DoS held out on CIC IIoT 2025 the s.d.\ over draws, 1.08 points, exceeds the mean; column \ft{benign_fpr} of the T2 rows of \ft{benchmark_behaviour_all_main_<dataset>_draws01234.csv}), so the detection rates are not bought with more false alarms. These rates depend on where the argmax puts the threshold for each held-out category; Table~\ref{tab:v13t2scores} scores the same saved probabilities without it. On CICIoMT2024, the flood and scan categories are separated from benign traffic almost perfectly even when never seen. MQTT attacks are ranked well (AUROC above 0.99) but are not caught at a strict threshold: 59\% at a benign false-positive rate of 0.1\%, with a large spread over draws. Spoofing (46 test records per draw) is ranked better than chance but is detected only at the looser rate (7\% of its records at a benign false-positive rate of 1\%, varying widely between draws; none at 0.1\%). Leaving out the stack group changes these scores by about their spread over draws or less (MQTT at 0.1\%: 69\% against 59\%, s.d.\ 10 points). On CIC IIoT 2025 every unseen category is ranked above benign traffic (AUROC 0.91--1.00), but at the threshold that flags 1\% of the benign test records only 57\% of unseen reconnaissance, 17\% of spoofing and 0.2\% of Mirai are detected: a good ranking does not give detection at an operational threshold. Thresholds set as the protocol prescribes, on held-out benign records of the training recordings to flag 1\% of them (Table~\ref{tab:v13t2scores}), detect more of them (99\%, 85\% and 39\%) but flag 3.3--4.0\% of the benign test records instead of 1\%; on CICIoMT2024 they flag 1.5--2.4\%, detect every unseen DDoS, DoS and reconnaissance record and 73\% of the unseen MQTT attacks, but only 8\% of the unseen spoofing; on CICIoT2023 they flag 1.2--1.4\% and detect 92--100\% of every unseen category except spoofing (21\%). The benign traffic of the test period differs from that of training, so a threshold calibrated on training traffic gives more false alarms than it was set for.

\begin{table}[!t]\centering\scriptsize
\caption{Task T2: one attack category left out of training (binary model); share of its test records flagged as attack, mean $\pm$ s.d.\ over draws 0--4. Ref.: 202 inputs; $-$hist.: without history-dependent inputs (all records); $-$stack: without the stack group; $-$L2: without the layer-2 group; Gateway: without every input that needs layer-2 visibility (the layer-2 group and the tag \ft{l2_sensor}: heavy-hitter counts by MAC, DNS and TTL checks by MAC, retransmissions seen from both sides).}\label{tab:v13unseen}
\setlength{\tabcolsep}{2.5pt}
\begin{tabular}{llccccc}\toprule
Dataset & Held out & Ref. & $-$hist. & $-$stack & $-$L2 & Gateway\\\midrule
CICIoT2023 & BruteForce & 91.1$\pm$2.5\% & 71.7$\pm$6.6\% & 27.5$\pm$0.8\% & 77.2$\pm$7.2\% & 61.6$\pm$12.5\%\\
 & DDoS & 98.9$\pm$0.3\% & 97.4$\pm$1.6\% & 98.5$\pm$0.7\% & 98.4$\pm$1.0\% & 98.3$\pm$0.5\%\\
 & DoS & 100.0$\pm$0.0\% & 99.9$\pm$0.0\% & 99.9$\pm$0.0\% & 99.9$\pm$0.0\% & 99.9$\pm$0.0\%\\
 & Mirai & 80.1$\pm$4.8\% & 97.2$\pm$4.9\% & 77.1$\pm$0.5\% & 94.1$\pm$4.6\% & 96.1$\pm$3.3\%\\
 & Recon & 76.8$\pm$10.3\% & 72.9$\pm$3.0\% & 90.7$\pm$3.9\% & 69.5$\pm$7.2\% & 69.8$\pm$5.6\%\\
 & Spoofing & 11.8$\pm$0.5\% & 12.4$\pm$0.5\% & 11.6$\pm$0.5\% & 12.5$\pm$0.2\% & 11.8$\pm$0.3\%\\
 & Web & 80.7$\pm$3.9\% & 83.3$\pm$1.6\% & 42.8$\pm$1.1\% & 81.7$\pm$4.4\% & 80.9$\pm$4.5\%\\
\midrule
CICIoMT2024 & DDoS & 100.0$\pm$0.0\% & 100.0$\pm$0.0\% & 100.0$\pm$0.0\% & 100.0$\pm$0.0\% & 100.0$\pm$0.0\%\\
 & DoS & 99.8$\pm$0.3\% & 100.0$\pm$0.0\% & 99.9$\pm$0.1\% & 100.0$\pm$0.0\% & 100.0$\pm$0.0\%\\
 & MQTT & 48.7$\pm$8.3\% & 58.4$\pm$12.5\% & 51.2$\pm$9.8\% & 62.7$\pm$4.7\% & 61.6$\pm$6.5\%\\
 & Recon & 99.5$\pm$0.1\% & 99.2$\pm$0.1\% & 99.5$\pm$0.1\% & 99.5$\pm$0.1\% & 99.5$\pm$0.1\%\\
 & Spoofing & 0.0$\pm$0.0\% & 0.0$\pm$0.0\% & 0.0$\pm$0.0\% & 0.0$\pm$0.0\% & 0.0$\pm$0.0\%\\
\midrule
CIC IIoT 2025 & BruteForce & 100.0$\pm$0.0\% & 99.9$\pm$0.1\% & 99.9$\pm$0.0\% & 100.0$\pm$0.0\% & 100.0$\pm$0.0\%\\
 & DDoS & 99.9$\pm$0.0\% & 72.1$\pm$24.2\% & 99.8$\pm$0.1\% & 100.0$\pm$0.0\% & 100.0$\pm$0.0\%\\
 & DoS & 99.9$\pm$0.1\% & 99.6$\pm$0.3\% & 99.6$\pm$0.6\% & 100.0$\pm$0.0\% & 100.0$\pm$0.0\%\\
 & Mirai & 13.1$\pm$6.1\% & 27.0$\pm$3.2\% & 12.1$\pm$5.6\% & 12.3$\pm$7.8\% & 12.5$\pm$7.7\%\\
 & Recon & 74.1$\pm$4.3\% & 74.3$\pm$4.5\% & 76.3$\pm$5.1\% & 73.1$\pm$5.1\% & 73.6$\pm$4.2\%\\
 & Spoofing & 77.3$\pm$1.3\% & 77.3$\pm$1.0\% & 78.6$\pm$0.5\% & 77.2$\pm$1.5\% & 77.2$\pm$1.3\%\\
 & Web & 99.9$\pm$0.0\% & 99.9$\pm$0.0\% & 99.8$\pm$0.0\% & 99.9$\pm$0.0\% & 99.9$\pm$0.0\%\\
\bottomrule\end{tabular}\end{table}

\ifdefined\SkipMoreResults\else\begin{table*}[!t]\centering\scriptsize
\caption{Task T2 without the argmax threshold (from the saved test probabilities): AUROC of the held-out category's test records against the benign test records, and the share of them detected at the thresholds that flag 1\% and 0.1\% of the benign test records (weighted; set on the test records, so for comparison only: the protocol sets thresholds on held-out benign training records, Section~\ref{sec:v13results}); mean $\pm$ s.d.\ over draws 0--4. Attack: held-out test records per draw. Calibrated 1\%: threshold set, as the protocol prescribes, on held-out benign records of the training recordings to flag 1\% of them; detection and the benign false-positive rate it gives on the test records (reference inputs; \ft{t2_calib_<ds>.csv}).}\label{tab:v13t2scores}
\setlength{\tabcolsep}{2pt}
\begin{tabular}{lllrccccc}\toprule
Dataset & Inputs & Held out & Attack & AUROC & Det.\ at 1\% & Det.\ at 0.1\% & \shortstack{Det.\ at\\calibr.\ 1\%} & \shortstack{Test FPR at\\calibr.\ 1\%}\\\midrule
CICIoT2023 & Ref. & BruteForce & 1,019 & 0.9959$\pm$0.0013 & 94.2$\pm$1.2 & 38.6$\pm$13.7 & 94.6$\pm$1.0 & 1.28$\pm$0.16\\
 &  & DDoS & 48,000 & 0.9999$\pm$0.0001 & 100.0$\pm$0.0 & 96.3$\pm$1.7 & 99.5$\pm$0.1 & 1.23$\pm$0.13\\
 &  & DoS & 16,000 & 1.0000$\pm$0.0000 & 100.0$\pm$0.0 & 100.0$\pm$0.0 & 100.0$\pm$0.0 & 1.26$\pm$0.19\\
 &  & Mirai & 12,000 & 0.9973$\pm$0.0008 & 88.2$\pm$6.8 & 75.9$\pm$0.1 & 92.2$\pm$8.2 & 1.28$\pm$0.12\\
 &  & Recon & 12,627 & 0.9955$\pm$0.0011 & 91.0$\pm$6.6 & 41.5$\pm$15.9 & 95.7$\pm$1.4 & 1.42$\pm$0.12\\
 &  & Spoofing & 4,314 & 0.7754$\pm$0.0089 & 18.6$\pm$0.6 & 9.4$\pm$0.4 & 21.1$\pm$0.6 & 1.38$\pm$0.17\\
 &  & Web & 589 & 0.9962$\pm$0.0011 & 89.3$\pm$5.8 & 38.0$\pm$8.0 & 91.7$\pm$5.7 & 1.34$\pm$0.11\\
 & $-$stack & BruteForce & 1,019 & 0.9197$\pm$0.0249 & 30.9$\pm$2.0 & 14.6$\pm$4.4 & -- & --\\
 &  & DDoS & 48,000 & 0.9998$\pm$0.0000 & 100.0$\pm$0.0 & 95.9$\pm$1.5 & -- & --\\
 &  & DoS & 16,000 & 1.0000$\pm$0.0000 & 100.0$\pm$0.0 & 100.0$\pm$0.0 & -- & --\\
 &  & Mirai & 12,000 & 0.9962$\pm$0.0010 & 81.3$\pm$3.8 & 75.9$\pm$0.2 & -- & --\\
 &  & Recon & 12,627 & 0.9975$\pm$0.0005 & 95.7$\pm$1.1 & 57.6$\pm$8.6 & -- & --\\
 &  & Spoofing & 4,314 & 0.7952$\pm$0.0095 & 17.3$\pm$0.4 & 8.3$\pm$0.8 & -- & --\\
 &  & Web & 589 & 0.9825$\pm$0.0049 & 51.7$\pm$4.7 & 14.6$\pm$3.3 & -- & --\\
\midrule
CICIoMT2024 & Ref. & DDoS & 7,907 & 1.0000$\pm$0.0000 & 100.0$\pm$0.0 & 100.0$\pm$0.0 & 100.0$\pm$0.0 & 2.43$\pm$0.13\\
 &  & DoS & 13,121 & 1.0000$\pm$0.0000 & 100.0$\pm$0.0 & 100.0$\pm$0.0 & 100.0$\pm$0.0 & 2.39$\pm$0.20\\
 &  & MQTT & 3,768 & 0.9959$\pm$0.0025 & 81.9$\pm$16.6 & 58.9$\pm$10.1 & 73.3$\pm$0.2 & 2.14$\pm$0.18\\
 &  & Recon & 8,014 & 0.9999$\pm$0.0000 & 99.8$\pm$0.1 & 99.5$\pm$0.1 & 99.8$\pm$0.1 & 2.12$\pm$0.38\\
 &  & Spoofing & 46 & 0.8380$\pm$0.0049 & 7.0$\pm$9.9 & 0.0$\pm$0.0 & 8.3$\pm$12.5 & 1.51$\pm$0.48\\
 & $-$stack & DDoS & 7,907 & 1.0000$\pm$0.0000 & 100.0$\pm$0.0 & 100.0$\pm$0.0 & -- & --\\
 &  & DoS & 13,121 & 1.0000$\pm$0.0000 & 100.0$\pm$0.0 & 100.0$\pm$0.0 & -- & --\\
 &  & MQTT & 3,768 & 0.9971$\pm$0.0020 & 87.2$\pm$13.4 & 69.2$\pm$10.0 & -- & --\\
 &  & Recon & 8,014 & 0.9999$\pm$0.0000 & 99.8$\pm$0.1 & 99.6$\pm$0.1 & -- & --\\
 &  & Spoofing & 46 & 0.8426$\pm$0.0153 & 5.7$\pm$7.1 & 0.0$\pm$0.0 & -- & --\\
\midrule
CIC IIoT 2025 & Ref. & BruteForce & 1,359 & 0.9919$\pm$0.0020 & 65.0$\pm$4.9 & 59.2$\pm$4.2 & 100.0$\pm$0.0 & 3.77$\pm$0.24\\
 &  & DDoS & 80,596 & 0.9949$\pm$0.0052 & 77.1$\pm$23.6 & 74.9$\pm$24.5 & 100.0$\pm$0.0 & 3.91$\pm$0.23\\
 &  & DoS & 108,058 & 0.9998$\pm$0.0001 & 100.0$\pm$0.0 & 98.5$\pm$1.8 & 100.0$\pm$0.0 & 3.34$\pm$1.06\\
 &  & Mirai & 5,136 & 0.9564$\pm$0.0087 & 0.2$\pm$0.1 & 0.1$\pm$0.1 & 38.5$\pm$8.0 & 3.49$\pm$0.39\\
 &  & Recon & 10,424 & 0.9855$\pm$0.0007 & 57.2$\pm$1.8 & 56.3$\pm$1.7 & 98.7$\pm$0.4 & 4.00$\pm$0.10\\
 &  & Spoofing & 1,774 & 0.9104$\pm$0.0020 & 16.6$\pm$4.8 & 15.4$\pm$4.0 & 84.6$\pm$0.4 & 3.93$\pm$0.23\\
 &  & Web & 6,190 & 0.9957$\pm$0.0063 & 82.3$\pm$26.0 & 79.4$\pm$27.9 & 100.0$\pm$0.0 & 3.86$\pm$0.19\\
\bottomrule\end{tabular}\end{table*}

\emph{T4, T5 and benign false positives.} Table~\ref{tab:v13t4t5} and Fig.~\ref{fig:v13background} give the temporal task and the treatment of the attacking machines' own benign traffic (T4 does not apply to CIC IIoT 2025, whose captures are one-minute recordings of different targets). Trained without that traffic, the binary reference flags 28.7\% of it on CICIoT2023, 28.6\% on CICIoMT2024 and 22.4\% on CIC IIoT 2025; trained on it, as benign or as a class of its own, 0.0--2.7\%. Because the T5 samples keep this traffic (capped like benign traffic), their benign test records differ from those of T1, and so do the benign false-positive rates of the T5 model trained without it (0.62\%, 0.72\% and 2.61\% against 0.62\%, 0.85\% and 2.71\% in T1). Table~\ref{tab:v13fpr} gives the benign false positives by stratum: on all three datasets the benign records of the attack recordings are flagged more often than those of the idle benign capture (at the threshold calibrated to flag 1\% of held-out benign records: 1.12\% against 0.62\% on CICIoT2023, 3.14\% against 0.25\% on CICIoMT2024, 3.12\% against 0.43\% on CIC IIoT 2025), and most often when their target is under attack. By chain age (\ft{fpr_strata_<ds>.csv}, benchmark samples, mean of five draws), the benign records of the CICIoMT2024 attack recordings are flagged more often in the first 15 minutes of a chain than later (4.0--6.4\% against 1.3--1.7\% at the 1\% threshold); on CICIoT2023 the first two hours of a chain are flagged alike (0.8--1.5\%), and only chains older than two hours more often (4.0\%). The gap records, which are never trained on or tested, are flagged at 1.7\%, 0.5\% and 0.3\% at the same threshold.

\begin{table*}[!t]\centering\scriptsize
\caption{Tasks T4 (train on the earlier 75\% of a capture's pieces, test on the later ones; multi-piece captures) and T5 (the attacking machines' own benign traffic: left out of training, trained as benign, or as a class of its own; binary task), reference inputs, mean $\pm$ s.d.\ over draws 0--4. Bg.\ flagged: share of the attackers' benign test records flagged as attack. The T5 samples keep the attacking machines' own traffic (capped like benign traffic), so their benign test records, and the benign FPR of the model trained without that traffic, differ from those of T1 (Table~\ref{tab:v13benchmark}).}\label{tab:v13t4t5}
\setlength{\tabcolsep}{2.5pt}
\begin{tabular}{llcccc}\toprule
Dataset & Task & F1 & Missed & Benign FPR & Bg.\ flagged\\\midrule
CICIoT2023 & T4 later pieces, fine & 0.986$\pm$0.000 & 0.16$\pm$0.03\% & 0.09$\pm$0.04\% & --\\
 & T4 later pieces, binary & 0.997$\pm$0.000 & 0.11$\pm$0.02\% & 0.11$\pm$0.04\% & --\\
 & T5 release (no background) & 0.993$\pm$0.001 & 0.26$\pm$0.03\% & 0.62$\pm$0.07\% & 28.7$\pm$3.8\%\\
 & T5 background as benign & 0.989$\pm$0.001 & 0.43$\pm$0.04\% & 0.49$\pm$0.03\% & 2.6$\pm$0.1\%\\
 & T5 background as own class & 0.990$\pm$0.000 & 0.38$\pm$0.01\% & 0.54$\pm$0.07\% & 2.7$\pm$0.1\%\\
\midrule
CICIoMT2024 & T4 later pieces, fine & 0.971$\pm$0.002 & 0.06$\pm$0.01\% & 0.04$\pm$0.02\% & --\\
 & T4 later pieces, binary & 0.999$\pm$0.000 & 0.04$\pm$0.02\% & 0.05$\pm$0.03\% & --\\
 & T5 release (no background) & 0.997$\pm$0.001 & 0.03$\pm$0.01\% & 0.72$\pm$0.15\% & 28.6$\pm$25.9\%\\
 & T5 background as benign & 0.999$\pm$0.000 & 0.04$\pm$0.01\% & 0.07$\pm$0.02\% & 0.0$\pm$0.0\%\\
 & T5 background as own class & 0.999$\pm$0.001 & 0.04$\pm$0.01\% & 0.16$\pm$0.26\% & 0.0$\pm$0.0\%\\
\midrule
CIC IIoT 2025 & T4 & \multicolumn{4}{c}{not applicable (one-minute recordings of different targets)}\\
 & T5 release (no background) & 0.991$\pm$0.000 & 0.04$\pm$0.00\% & 2.61$\pm$0.09\% & 22.4$\pm$3.5\%\\
 & T5 background as benign & 0.990$\pm$0.000 & 0.06$\pm$0.00\% & 2.57$\pm$0.08\% & 0.1$\pm$0.0\%\\
 & T5 background as own class & 0.990$\pm$0.000 & 0.06$\pm$0.00\% & 2.54$\pm$0.10\% & 0.1$\pm$0.0\%\\
\bottomrule\end{tabular}\end{table*}

\begin{figure*}[!t]\centering
\includegraphics[width=\textwidth]{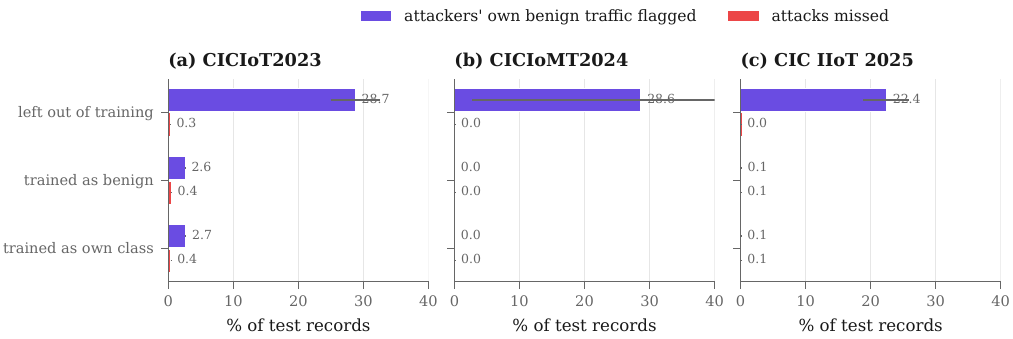}
\caption{Task T5 (binary, reference inputs) on the three datasets: share of the attacking machines' own benign test traffic flagged as attack, and of attacks missed, by how that traffic is treated in training; mean $\pm$ s.d.\ over draws 0--4.}\label{fig:v13background}
\end{figure*}
\begin{table*}[!t]\centering\scriptsize
\caption{Operational view of the T1 binary reference (202 inputs, draws 0--4, mean $\pm$ s.d.). Every benign record of the test pool is scored, weighted to the released benign test records (\ft{sample_weight}); thresholds at the argmax or set on held-out benign records of the training recordings to flag 1\%, 0.1\% or 0.01\% of them. Strata: the benign capture, the benign records of the attack recordings, and those of them whose target is attacked in the same 10\,s. Alerts per hour: flagged records per hour of benign-capture traffic (idle) and of attack-recording traffic (under attack); a record is a one-second slice of a flow, so these are not deduplicated alerts. Gap records are not part of the test set; their rates are given in the text (\ft{fpr_strata_<ds>.csv}).}\label{tab:v13fpr}
\setlength{\tabcolsep}{3pt}
\begin{tabular}{llccccccc}\toprule
Dataset & Threshold & FPR (weighted) & \shortstack{FPR benign\\capture} & \shortstack{FPR attack\\recordings} & \shortstack{FPR near\\attack} & Detection & \shortstack{Alerts/h\\idle} & \shortstack{Alerts/h\\under attack}\\\midrule
CICIoT2023 & argmax (0.5) & 0.59$\pm$0.03\% & 0.26$\pm$0.05\% & 0.63$\pm$0.03\% & 2.66$\pm$0.44\% & 99.73$\pm$0.01\% & 180 & 455\\
 & 1\% (calibrated) & 1.06$\pm$0.04\% & 0.62$\pm$0.08\% & 1.12$\pm$0.03\% & 4.16$\pm$0.71\% & 99.83$\pm$0.01\% & 426 & 806\\
 & 0.1\% (calibrated) & 0.14$\pm$0.03\% & 0.00$\pm$0.00\% & 0.16$\pm$0.03\% & 0.62$\pm$0.38\% & 99.06$\pm$0.20\% & 0 & 117\\
 & 0.01\% (calibrated) & 0.01$\pm$0.01\% & 0.00$\pm$0.00\% & 0.02$\pm$0.01\% & 0.12$\pm$0.15\% & 96.47$\pm$1.01\% & 0 & 12\\
\midrule
CICIoMT2024 & argmax (0.5) & 0.48$\pm$0.20\% & 0.03$\pm$0.01\% & 1.38$\pm$0.59\% & 0.93$\pm$0.39\% & 99.97$\pm$0.01\% & 13 & 451\\
 & 1\% (calibrated) & 1.19$\pm$0.21\% & 0.25$\pm$0.15\% & 3.14$\pm$0.37\% & 8.75$\pm$3.98\% & 99.99$\pm$0.01\% & 96 & 1,027\\
 & 0.1\% (calibrated) & 0.42$\pm$0.18\% & 0.02$\pm$0.01\% & 1.22$\pm$0.54\% & 0.76$\pm$0.41\% & 99.97$\pm$0.00\% & 8 & 401\\
 & 0.01\% (calibrated) & 0.00$\pm$0.00\% & 0.00$\pm$0.00\% & 0.00$\pm$0.00\% & 0.02$\pm$0.04\% & 99.48$\pm$0.53\% & 0 & 1\\
\midrule
CIC IIoT 2025 & argmax (0.5) & 1.01$\pm$0.03\% & 0.07$\pm$0.02\% & 2.29$\pm$0.05\% & 1.87$\pm$0.40\% & 99.95$\pm$0.01\% & 67 & 1,974\\
 & 1\% (calibrated) & 1.57$\pm$0.11\% & 0.43$\pm$0.08\% & 3.12$\pm$0.16\% & 5.71$\pm$0.43\% & 99.97$\pm$0.00\% & 388 & 2,692\\
 & 0.1\% (calibrated) & 0.90$\pm$0.03\% & 0.02$\pm$0.02\% & 2.10$\pm$0.05\% & 1.08$\pm$0.45\% & 99.91$\pm$0.02\% & 14 & 1,809\\
 & 0.01\% (calibrated) & 0.69$\pm$0.27\% & 0.00$\pm$0.00\% & 1.62$\pm$0.63\% & 0.32$\pm$0.08\% & 99.65$\pm$0.08\% & 0 & 1,398\\
\bottomrule\end{tabular}\end{table*}

\emph{Paired comparisons.} Table~\ref{tab:v13paired} gives the comparisons of the analysis plan that the saved runs allow (C2 and C5); the plan's comparisons C3 and C4 were not run and are not reported. CIC IIoT 2025 was added after the plan was fixed, so its rows repeat the procedure but are exploratory. On CICIoMT2024, leaving out the stack group changes neither the attacks missed by the binary detector nor the ranking of unseen scans (C2, descriptive on this dataset). Training on the attacking machines' own benign traffic, as a class of its own or as benign, lowers the share of that traffic flagged as attack by about 29 percentage points; this holds in all five draws and after the Holm adjustment. It does not measurably change the attacks missed: the difference is about 0.01 percentage points and its interval contains zero (C5). The spread over draws is large (8--58 points), because the attacking machines and their traffic differ between the training samples of the draws. On CICIoT2023, where C2 is confirmatory, it holds: without the stack group the binary detector misses slightly more attacks (+0.02 percentage points) and ranks unseen brute-force (AUROC $-$0.076) and web attacks ($-$0.014) worse, while unseen reconnaissance is ranked slightly better (+0.002); all four hold in five of five draws after the Holm adjustment. C5 holds on CICIoT2023 as well: the attacking machines' own traffic flagged falls by 26 percentage points, at a small but significant cost of 0.12 percentage points more missed attacks.

\begin{table*}[!t]\centering\scriptsize
\caption{Paired comparisons of the analysis plan: difference second arm $-$ first arm on the same test records of each draw, mean over draws 0--4; CI from a paired cluster bootstrap over test pieces (single-file captures: five time blocks), Holm-adjusted over the confirmatory comparisons of a dataset; Same sign: draws with the sign of the mean. Holds: the CI excludes 0 and at least 4 of 5 draws agree. $^{d}$\,descriptive only (plan: secondary), unadjusted 95\% CI. $^{e}$\,exploratory: CIC IIoT 2025 was added after the plan was fixed, so its comparisons repeat the plan's procedure (including the Holm adjustment) but were not pre-specified. C2: stack dependence; C5: treatment of the attacking machines' own benign traffic (T5, binary). pp: percentage points.}\label{tab:v13paired}
\setlength{\tabcolsep}{3pt}
\begin{tabular}{lllllccc}\toprule
Dataset & Claim & Comparison & Metric & $\Delta$ & CI & Same sign & Holds\\\midrule
CICIoT2023 & C2a & $-$stack vs.\ ref. & missed attacks & +0.021\,pp & [+0.002, +0.046] & 5/5 & yes\\
 & C2b & $-$stack vs.\ ref. & AUROC BruteForce & $-$0.0762 & [$-$0.1094, $-$0.0007] & 5/5 & yes\\
 & C2b & $-$stack vs.\ ref. & AUROC Web & $-$0.0137 & [$-$0.0242, $-$0.0065] & 5/5 & yes\\
 & C2b & $-$stack vs.\ ref. & AUROC Recon & +0.0020 & [+0.0004, +0.0043] & 5/5 & yes\\
 & C5 & own class vs.\ left out & missed attacks & +0.121\,pp & [+0.024, +0.240] & 5/5 & yes\\
 & C5 & own class vs.\ left out & bg.\ flagged & $-$26.07\,pp & [$-$32.91, $-$21.23] & 5/5 & yes\\
 & C5$^{d}$ & as benign vs.\ left out & missed attacks & +0.170\,pp & [+0.077, +0.280] & 5/5 & yes\\
 & C5$^{d}$ & as benign vs.\ left out & bg.\ flagged & $-$26.17\,pp & [$-$31.35, $-$21.92] & 5/5 & yes\\
\midrule
CICIoMT2024 & C2a$^{d}$ & $-$stack vs.\ ref. & missed attacks & +0.000\,pp & [+0.000, +0.000] & no change & no\\
 & C2b$^{d}$ & $-$stack vs.\ ref. & AUROC Recon & +0.0000 & [$-$0.0000, +0.0000] & 3/5 & no\\
 & C5 & own class vs.\ left out & missed attacks & +0.010\,pp & [$-$0.004, +0.024] & 3/5 & no\\
 & C5 & own class vs.\ left out & bg.\ flagged & $-$28.65\,pp & [$-$35.88, $-$20.60] & 5/5 & yes\\
 & C5$^{d}$ & as benign vs.\ left out & missed attacks & +0.012\,pp & [$-$0.002, +0.028] & 4/5 & no\\
 & C5$^{d}$ & as benign vs.\ left out & bg.\ flagged & $-$28.65\,pp & [$-$34.89, $-$21.77] & 5/5 & yes\\
\midrule
CIC IIoT 2025 & C2a$^{e}$ & $-$stack vs.\ ref. & missed attacks & +0.011\,pp & [+0.002, +0.030] & 5/5 & yes\\
 & C2b$^{e}$ & $-$stack vs.\ ref. & AUROC BruteForce & $-$0.0073 & [$-$0.0218, $-$0.0005] & 5/5 & yes\\
 & C2b$^{e}$ & $-$stack vs.\ ref. & AUROC Web & $-$0.0007 & [$-$0.0027, $-$0.0001] & 4/5 & yes\\
 & C2b$^{e}$ & $-$stack vs.\ ref. & AUROC Recon & +0.0001 & [$-$0.0005, +0.0007] & 3/5 & no\\
 & C5$^{e}$ & own class vs.\ left out & missed attacks & +0.021\,pp & [+0.002, +0.058] & 5/5 & yes\\
 & C5$^{e}$ & own class vs.\ left out & bg.\ flagged & $-$22.35\,pp & [$-$34.46, $-$13.78] & 5/5 & yes\\
 & C5$^{e}$ & as benign vs.\ left out & missed attacks & +0.022\,pp & [+0.004, +0.051] & 5/5 & yes\\
 & C5$^{e}$ & as benign vs.\ left out & bg.\ flagged & $-$22.33\,pp & [$-$31.50, $-$14.64] & 5/5 & yes\\
\bottomrule\end{tabular}\end{table*}

\FloatBarrier
\fi

\section{Usage Notes}\label{sec:usage}
This section gives practical guidance for using the release: how to load it, which inputs to use, what threat model the records assume, how the labels, splits and class weights should be handled, and the known limits. Unless a paragraph names a dataset, the guidance applies to all three.

\emph{Loading.} The files are gzip-compressed CSV and can be read in chunks; files cut by rows (\ft{.part<k>}) are concatenated in order. Every flow-record file of the three datasets has the same 291 columns. Exact uniform per-class samples can be drawn over all files in one pass; the pools of the main benchmark use only records with complete history.

\emph{Inputs.} Use the model-input features of \ft{features_v13.json} (role \ft{feature}) and nothing else, optionally without some of their groups or tags. For the main benchmark leave out the tag \ft{chain_drift} (202 inputs): these features compare with a reference kept for the whole chain or count from its start, so their values follow the age of the extractor's state (Section~\ref{sec:v13results}). For recordings much shorter than a minute, or for a comparison across datasets with different recording lengths, leave out \ft{history_dependent} as well. Never use identifiers, reference-label or sampling columns, or the analysis features, as inputs. Never use the published \ft{Number}, \ft{IAT} or \ft{Weight} columns of the original tables, whose dominance in models trained on those tables reflects the recording, not the traffic (Supplementary Note~\ref{sec:defects}); in the released window records \ft{IAT} is recomputed from the window's packets and \ft{Number} is always 10.

\emph{Threat model and vantage point.} The records describe what a sensor with layer-2 visibility of the monitored network sees: a network tap on the wired side of the testbed's LAN (Section~\ref{sec:methods}), with MAC addresses and ARP. That it observes every frame between the devices, the attackers and the gateway is an assumption: a wired tap does not see traffic that an access point bridges between two of its own wireless clients, and the captures are Ethernet frames without 802.11 headers, management or radio information, so ``Wi-Fi'' in CICIoMT2024 describes how the devices connect, not the layer that was captured; Wi-Fi-layer attacks (deauthentication, rogue access points, attacks on the EAPOL four-way handshake such as PMKID capture or KRACK), IPv6 neighbour-discovery spoofing and IPv6-based IoT traffic (IPv6 is 0.04--0.19\% of the frames) are out of scope for detection. IPv6 frames are in the records; the attacking machines' own IPv6 neighbour-discovery and MLD frames are treated like their ARP traffic. The attackers are dedicated machines on the victims' segment that carry no ordinary traffic apart from their own background, which is what makes their MAC address a label; the attacks are floods (DoS, DDoS, and the GRE and UDP floods of the Mirai attack module; the SYN, ACK and ICMP floods and the SynonymousIP flood forge their source addresses, the Mirai floods use the attackers' real addresses, and the Mirai classes of CICIoT2023 contain no Mirai propagation, i.e.\ no Telnet scanning, credential brute force, loader or command-and-control traffic, while CIC IIoT 2025 has a propagation class, \ft{MALWARE-MIRAI-PROPAGATION}), reconnaissance, web attacks, dictionary brute force (in CICIoT2023 all its attack records are SSH; the outcome of an SSH login is encrypted, so the authentication features are zero for it), ARP and DNS spoofing and, in CICIoMT2024, MQTT floods and malformed MQTT. Not covered are compromised devices that also carry benign traffic, attacks from outside the gateway or outbound from the LAN, encrypted command-and-control and lateral movement, low-and-slow attacks longer than a capture (and, within a capture, attacks whose connections send less often than every 5\,s appear as unrelated short flows), manipulation of the content of medical telemetry (e.g.\ forged MQTT publish payloads), MQTT-level attacks other than floods and malformed packets (unauthenticated wildcard subscription to eavesdrop on all topics, retained-message poisoning, client-identifier takeover, abuse of will messages) and the Bluetooth attacks of CICIoMT2024. The 13 features of the group \ft{l2} and 11 further features tagged \ft{l2_sensor} (heavy-hitter counts by MAC, DNS and TTL checks by MAC, retransmissions seen from both sides) need layer-2 visibility; a sensor at a gateway or a flow exporter sees neither MAC bindings nor device-to-device traffic and should be evaluated on the gateway inputs (Table~\ref{tab:v13benchmark}), and only on the traffic it would observe.

\emph{Robustness and evasion.} The benchmark measures detection of non-adaptive attacks run by fixed attacking machines with fixed tools and settings; it gives no evidence of robustness to an attacker who changes rate, TCP/IP stack, padding or payload. The attack classes are recorded at fixed, mostly high rates, and the source's packet rate carries most of the binary reference's gain (Table~\ref{tab:v13leakage}), so flood detection on this release largely amounts to rate detection; rate-limited or pulsed floods are not represented. The runs without the stack group (Tables~\ref{tab:v13benchmark}, \ref{tab:v13unseen}) show which detections rest on the attacking machines' TCP/IP stack, which an attacker controls at no cost.

\emph{Labels.} Use \ft{label_behaviour} for a behavioural task, \ft{label} for one that keeps the capture's DoS/DDoS naming, and \ft{label_capture} only to reproduce the original labelling. \ft{label_rule} names the rule behind every attack label; a study can leave out the records of a rule, or relabel them, and report the effect. Decide explicitly how to treat the attacking machines' own traffic (\ft{attacker_background}): T1--T4 leave it out, and T5 shows that a detector trained without it flags much of it (Fig.~\ref{fig:v13background}).

\emph{Splits and history.} Keep the \ft{split} column and leave the \ft{gap} records out of training and testing; a random split of records would put records of the same flood minute and of the same session on both sides. Records with \ft{history_incomplete} = 1 have less than 60\,s of extractor state behind them; their history-dependent features are truncated, so the main benchmark leaves them out. A held-out block is a later part of the same recording, not an independent scenario.

\emph{Class balance and weights.} The attack classes of the flood captures are capped per minute; \ft{sample_weight} restores their produced counts, and the sampling frame gives produced and kept records per piece, minute, label, rule, split and chain, so prevalence-weighted counts can be computed (exact per first-stage stratum, estimates per split and for CIC IIoT 2025 after its class cap; Section~\ref{sec:methods}). Report per-class metrics as well as macro averages, and the weighted false-positive and miss rates next to the unweighted ones. Most benign records are background traffic of the attack captures; draw benign training records from all captures (the evaluation pools hold up to 5,000 per capture), not from the benign capture alone.

\emph{Combined dataset.} To use the three datasets as one, stack the three downloaded dataset folders as described in Section~\ref{sec:combined}, which gives one training and one test file with the source dataset, attack (one name per attack across the datasets), the dataset's own label, category and binary label of every record (Section~\ref{sec:combined}). Sample per source dataset and class, keep the released split, and report results per source dataset as well as overall, because a model can tell the testbeds apart from their benign traffic. The combined data suit questions that one testbed cannot answer: whether a method detects attacks on networks of different kinds, how many false alarms it raises on normal traffic it was not trained on, and whether attacks recorded on one testbed help to detect related attacks on another.

\emph{Known issues and comparability.} The README of the Zenodo record lists the corrections made after the extraction and the known limits of the release. Results on this release are comparable only with results under the same label column, input set, split and draws; results on the published CSV tables of CICIoT2023 and CICIoMT2024 measure a different task (capture labels, leaking columns, random record splits; Supplementary Note~\ref{sec:defects}); they should not be tabulated next to them. Results should report the label column, feature group, input set and release used.

Protocol-aware features (TCP flags and handshake state, MQTT and DNS fields, ICMP errors) describe the same packet properties that some label rules test (rules 4, 5 and 8), so a model can reach the label through them; this is a risk of semantic shortcuts, not leakage of a label column, and Table~\ref{tab:v13benchmark} shows the effect of leaving groups out. \emph{Limitations.} The records are laboratory traffic of three testbeds; the CICIoMT2024 part covers the Wi-Fi and MQTT training captures of the public mirror, not the Bluetooth traffic. Labels are as good as the inventory of the attacking machines and the label rules, and the labels have not been audited record by record by hand (Section~\ref{sec:labelchecks}); probes sent from a machine other than an inventoried attacker are missed. Two label cases are unresolved and stay as they are: 41 CICIoT2023 connections with HTTP probes (HTTPing) and their replies, sent by a host outside the inventory of attacking machines, are benign although they may belong to the attack scenario; and the CIC IIoT 2025 HTTP floods against port 1883 show SYN floods against a closed port but keep their scenario name (marked in Table~\ref{tab:attackmapping}). The invariance tests exclude direct label injection (the same packets analysed as an attack and as a benign capture give the same inputs), not correlations of the inputs with the attacking machine, the tap offset, the length of a recording or the service; the feature-group runs of the benchmark measure how much a detector rests on them. A portable input set (105 of the 202 inputs, without the layer-2, TCP/IP-stack and sender-fingerprint groups, the inputs tagged as sensitive to the tap clock, frame coalescing, truncation or attack-tool constants, and the port-derived service) keeps most of the detection on the later test traffic (five draws): fine-grained F1$_{100}$ 0.882, 0.981 and 0.921 for CICIoT2023, CICIoMT2024 and CIC IIoT 2025 (0.911, 0.979 and 0.968 with the 202 inputs), missed attacks 2.4\%, 0.06\% and 0.08\% (0.26\%, 0.03\%, 0.04\%) and benign false-positive rates 1.5\%, 1.2\% and 2.8\% (0.6\%, 0.9\%, 2.7\%); across testbeds it lowers the false-positive rate on CICIoMT2024 benign traffic of detectors trained on CICIoT2023 from 56\% to 10\% and of detectors trained on CIC IIoT 2025 from 74\% to 4\%. These sets are still measured on the same testbeds, so no input set is established as independent of the sensor. Since some label rules test packet properties that inputs also describe, a model may partly reproduce the labelling heuristic; scores per rule (\ft{label_rule}) separate this from detection of what the rules do not encode. About half of the test records come from connections (the same addresses and ports) that also have training records, so the benchmark does not measure performance on unseen hosts (Section~\ref{sec:v13results}). In CICIoMT2024, chain age separates the benign capture from the attack records because of how the captures were recorded. CICIoT2023 and CICIoMT2024 were extracted with different analysis spans, and some of their captures were continued from a checkpoint between pieces (Section~\ref{sec:v13results}). The key files that link a record to its addresses and times are not released.

\section{Code Availability}\label{sec:code}
The code that extracts, labels and checks the records and runs the benchmark is described in a separate technical report; until that report is public, it is available from the corresponding author on request. The analysis plan and the result files named in the text and captions (CSV and JSON files other than those of Table~\ref{tab:zenodo}) are outputs of that code and are available with it.

\FloatBarrier
\appendix

\section{Feature Definitions}\label{app:features}
Tables~\ref{tab:v13catalogue}--\ref{tab:v13catalogue3} define the 209 model-input features of the flow records by group, with the tags that name what a value depends on besides the traffic's behaviour (\ft{features_v13.json}). The default inputs of the benchmark are the 202 features without the tag \ft{chain_drift}.
\begin{table*}[p]\centering\scriptsize
\caption{Definitions of the 209 model-input features, by group. fwd / bwd and initiator / responder: the flow's initiator by protocol rules (Section~\ref{sec:capturecontents}); source / target: the record's initiator and responder; windows are the 1, 10 or 60 absolute seconds ending with the record's first second, so every feature uses only earlier traffic, except the two \ft{_tol} checks, which look ahead by the tap offset + 0.25\,s and the TCP and DNS state, which includes the following second; references (IP--MAC bindings, first TTL, first sighting) are kept for the whole chain of pieces. Tags: $^h$ history-dependent, $^c$ follows the age of the extractor's state (not a default input), $^o$ sensitive to the tap offset, $^s$ sensitive to receive-coalesced super-frames; $^\ddagger$ needs layer-2 visibility. \emph{CICIoMT2024:} frames are captured to 128 bytes; length features use the wire lengths (frame and IP lengths), while byte, payload-content and application features see at most 128 bytes per frame.}\label{tab:v13catalogue}
\setlength{\tabcolsep}{3pt}\renewcommand{\arraystretch}{0.98}
\begin{adjustbox}{max width=\textwidth}\begin{tabular}{p{3.95cm}p{4.6cm}@{\hskip 6pt}p{3.95cm}p{4.6cm}}\toprule
Feature & Definition & Feature & Definition\\\midrule
\multicolumn{2}{l}{\emph{Record (1\,s) (138)}} & {\fontsize{6.3}{7.5}\selectfont\texttt{http\_xss}} & script tokens (<script, onerror, javascript: ...)\\
{\fontsize{6.3}{7.5}\selectfont\texttt{proto}} & IP protocol number (ARP = 1000, other L2 = 2000) & {\fontsize{6.3}{7.5}\selectfont\texttt{http\_shell}} & shell tokens in URI (;, |, \&\&, \$(, wget ...)\\
{\fontsize{6.3}{7.5}\selectfont\texttt{pkts}}$^{s}$ & packets & {\fontsize{6.3}{7.5}\selectfont\texttt{http\_traversal}} & path-traversal tokens (../, /etc/passwd)\\
{\fontsize{6.3}{7.5}\selectfont\texttt{pkts\_fwd}}$^{s}$ & packets fwd & {\fontsize{6.3}{7.5}\selectfont\texttt{http\_pct}} & percent-encoded characters\\
{\fontsize{6.3}{7.5}\selectfont\texttt{pkts\_bwd}}$^{s}$ & packets bwd & {\fontsize{6.3}{7.5}\selectfont\texttt{http\_body\_bytes}} & TCP payload bytes of POST segments (headers included)\\
{\fontsize{6.3}{7.5}\selectfont\texttt{bytes\_fwd}} & frame bytes fwd & {\fontsize{6.3}{7.5}\selectfont\texttt{http\_2xx}} & HTTP 2xx responses\\
{\fontsize{6.3}{7.5}\selectfont\texttt{bytes\_bwd}} & frame bytes bwd & {\fontsize{6.3}{7.5}\selectfont\texttt{http\_4xx}} & HTTP 4xx responses\\
{\fontsize{6.3}{7.5}\selectfont\texttt{payload\_fwd}} & L4 payload bytes fwd & {\fontsize{6.3}{7.5}\selectfont\texttt{http\_5xx}} & HTTP 5xx responses\\
{\fontsize{6.3}{7.5}\selectfont\texttt{payload\_bwd}} & L4 payload bytes bwd & {\fontsize{6.3}{7.5}\selectfont\texttt{dns\_queries}} & DNS queries\\
{\fontsize{6.3}{7.5}\selectfont\texttt{len\_min}} & minimum frame length & {\fontsize{6.3}{7.5}\selectfont\texttt{dns\_responses}} & DNS responses\\
{\fontsize{6.3}{7.5}\selectfont\texttt{len\_max}}$^{s}$ & maximum frame length & {\fontsize{6.3}{7.5}\selectfont\texttt{dns\_nxdomain}} & NXDOMAIN responses\\
{\fontsize{6.3}{7.5}\selectfont\texttt{len\_mean}}$^{s}$ & mean frame length & {\fontsize{6.3}{7.5}\selectfont\texttt{dns\_answers}} & DNS answer records\\
{\fontsize{6.3}{7.5}\selectfont\texttt{len\_std}}$^{s}$ & std.\ of frame length & {\fontsize{6.3}{7.5}\selectfont\texttt{app\_mqtt\_connect}} & MQTT CONNECT messages (every CONNECT of a segment; a lower bound on frames cut by the snap length)\\
{\fontsize{6.3}{7.5}\selectfont\texttt{len\_fwd\_mean}}$^{s}$ & mean frame length fwd & {\fontsize{6.3}{7.5}\selectfont\texttt{app\_mqtt\_connack}} & MQTT CONNACK messages\\
{\fontsize{6.3}{7.5}\selectfont\texttt{len\_bwd\_mean}}$^{s}$ & mean frame length bwd & {\fontsize{6.3}{7.5}\selectfont\texttt{app\_mqtt\_publish}} & MQTT PUBLISH messages\\
{\fontsize{6.3}{7.5}\selectfont\texttt{iat\_fwd\_mean}}$^{s}$ & mean inter-arrival time fwd & {\fontsize{6.3}{7.5}\selectfont\texttt{app\_mqtt\_subscribe}} & MQTT SUBSCRIBE messages\\
{\fontsize{6.3}{7.5}\selectfont\texttt{iat\_bwd\_mean}}$^{s}$ & mean inter-arrival time bwd & {\fontsize{6.3}{7.5}\selectfont\texttt{app\_mqtt\_pingreq}} & MQTT PINGREQ messages\\
{\fontsize{6.3}{7.5}\selectfont\texttt{syn\_fwd}} & SYN (without ACK) fwd & {\fontsize{6.3}{7.5}\selectfont\texttt{app\_mqtt\_disconnect}} & MQTT DISCONNECT messages\\
{\fontsize{6.3}{7.5}\selectfont\texttt{synack\_bwd}}$^{o}$ & SYN-ACK bwd & {\fontsize{6.3}{7.5}\selectfont\texttt{app\_mqtt\_refused}} & CONNACK with non-zero return code\\
{\fontsize{6.3}{7.5}\selectfont\texttt{ack\_cnt}} & packets with ACK & {\fontsize{6.3}{7.5}\selectfont\texttt{app\_gre\_type}} & GRE payload: IPv4 / transparent Ethernet / other\\
{\fontsize{6.3}{7.5}\selectfont\texttt{fin\_cnt}} & packets with FIN & {\fontsize{6.3}{7.5}\selectfont\texttt{app\_gre\_inner\_proto}} & IP protocol inside GRE\\
{\fontsize{6.3}{7.5}\selectfont\texttt{rst\_fwd}} & RST fwd & {\fontsize{6.3}{7.5}\selectfont\texttt{app\_icmp\_quoted\_proto}} & protocol quoted in an ICMP error\\
{\fontsize{6.3}{7.5}\selectfont\texttt{rst\_bwd}} & RST bwd & {\fontsize{6.3}{7.5}\selectfont\texttt{app\_auth\_prompt}} & login / password prompts in payloads\\
{\fontsize{6.3}{7.5}\selectfont\texttt{psh\_cnt}} & packets with PSH & {\fontsize{6.3}{7.5}\selectfont\texttt{app\_auth\_fail}} & authentication-failure tokens (incorrect, denied, 401, 530 ...)\\
{\fontsize{6.3}{7.5}\selectfont\texttt{urg\_cnt}} & packets with URG & {\fontsize{6.3}{7.5}\selectfont\texttt{app\_http\_incomplete}} & HTTP requests without end of headers\\
{\fontsize{6.3}{7.5}\selectfont\texttt{null\_cnt}} & TCP packets without flags & {\fontsize{6.3}{7.5}\selectfont\texttt{bwd\_fwd\_pkt\_ratio}}$^{o}$ & pkts\_bwd / pkts\_fwd\\
{\fontsize{6.3}{7.5}\selectfont\texttt{xmas\_cnt}} & packets with at least FIN, PSH and URG set & {\fontsize{6.3}{7.5}\selectfont\texttt{dns\_resp\_without\_query}}$^{o}$ & record has DNS responses but no query\\
{\fontsize{6.3}{7.5}\selectfont\texttt{synfin\_cnt}} & SYN+FIN packets & {\fontsize{6.3}{7.5}\selectfont\texttt{handshake}}$^{oh}$ & SYN, SYN-ACK and ACK observed\\
{\fontsize{6.3}{7.5}\selectfont\texttt{finonly\_cnt}} & FIN-only packets & {\fontsize{6.3}{7.5}\selectfont\texttt{conn\_state}}$^{oh}$ & state of the record's 1-s slice (not of the connection): S0, REJ, established, reset, mid-stream (no SYN in the slice), non-TCP\\
{\fontsize{6.3}{7.5}\selectfont\texttt{frag\_share}} & share of IP fragments & {\fontsize{6.3}{7.5}\selectfont\texttt{pkts\_wire}} & estimated wire segments (a receive-coalesced super-frame counts as payload / 1,448 segments)\\
{\fontsize{6.3}{7.5}\selectfont\texttt{icmp\_echo\_req}} & ICMP echo requests & {\fontsize{6.3}{7.5}\selectfont\texttt{payload\_fwd\_mean}}$^{s}$ & mean payload bytes of the initiator's packets\\
{\fontsize{6.3}{7.5}\selectfont\texttt{icmp\_echo\_rep}} & ICMP echo replies & {\fontsize{6.3}{7.5}\selectfont\texttt{payload\_fwd\_max}}$^{s}$ & largest payload of the initiator's packets\\
{\fontsize{6.3}{7.5}\selectfont\texttt{icmp\_unreach}} & ICMP destination unreachable & {\fontsize{6.3}{7.5}\selectfont\texttt{iat\_fwd\_std}}$^{s}$ & s.d.\ of inter-arrival times, initiator\\
{\fontsize{6.3}{7.5}\selectfont\texttt{icmp\_other}} & other ICMP types & {\fontsize{6.3}{7.5}\selectfont\texttt{iat\_fwd\_min}}$^{s}$ & shortest inter-arrival time, initiator\\
{\fontsize{6.3}{7.5}\selectfont\texttt{first\_payload\_entropy}} & byte entropy of the first 64 TCP/UDP payload bytes ($-1$ for other IP protocols, NaN without payload) & {\fontsize{6.3}{7.5}\selectfont\texttt{iat\_fwd\_max}}$^{s}$ & longest inter-arrival time, initiator\\
{\fontsize{6.3}{7.5}\selectfont\texttt{zero\_payload\_share}} & share of packets without payload & {\fontsize{6.3}{7.5}\selectfont\texttt{duration\_fwd}} & last minus first packet time of the initiator in the record (s)\\
{\fontsize{6.3}{7.5}\selectfont\texttt{http\_reqs}} & HTTP requests & {\fontsize{6.3}{7.5}\selectfont\texttt{payload\_bwd\_mean}}$^{s}$ & mean payload bytes of the responder's packets\\
{\fontsize{6.3}{7.5}\selectfont\texttt{http\_post}} & HTTP POST requests & {\fontsize{6.3}{7.5}\selectfont\texttt{payload\_bwd\_max}}$^{s}$ & largest payload of the responder's packets\\
{\fontsize{6.3}{7.5}\selectfont\texttt{http\_uri\_len\_max}} & longest request URI & {\fontsize{6.3}{7.5}\selectfont\texttt{iat\_bwd\_std}}$^{s}$ & s.d.\ of inter-arrival times, responder\\
{\fontsize{6.3}{7.5}\selectfont\texttt{http\_sql}} & SQL tokens in URI/body (union, select, sleep(, ' ...) & {\fontsize{6.3}{7.5}\selectfont\texttt{iat\_bwd\_min}}$^{s}$ & shortest inter-arrival time, responder\\
\bottomrule\end{tabular}\end{adjustbox}\end{table*}

\begin{table*}[p]\centering\scriptsize
\caption{Definitions of the 209 model-input features, by group (continued). }\label{tab:v13catalogue2}
\setlength{\tabcolsep}{3pt}\renewcommand{\arraystretch}{0.98}
\begin{adjustbox}{max width=\textwidth}\begin{tabular}{p{3.95cm}p{4.6cm}@{\hskip 6pt}p{3.95cm}p{4.6cm}}\toprule
Feature & Definition & Feature & Definition\\\midrule
{\fontsize{6.3}{7.5}\selectfont\texttt{iat\_bwd\_max}}$^{s}$ & longest inter-arrival time, responder & {\fontsize{6.3}{7.5}\selectfont\texttt{payload\_repeat\_share\_fwd}} & share of the initiator's TCP/UDP payload packets whose first 32 bytes equal the first one's\\
{\fontsize{6.3}{7.5}\selectfont\texttt{duration\_bwd}} & last minus first packet time of the responder in the record (s) & {\fontsize{6.3}{7.5}\selectfont\texttt{payload\_entropy\_fwd\_mean}} & mean entropy of the first 64 payload bytes, initiator\\
{\fontsize{6.3}{7.5}\selectfont\texttt{payload\_std}}$^{s}$ & s.d.\ of payload bytes (both directions) & {\fontsize{6.3}{7.5}\selectfont\texttt{payload\_entropy\_fwd\_min}} & lowest entropy of the first 64 payload bytes, initiator\\
{\fontsize{6.3}{7.5}\selectfont\texttt{dns\_private\_answer}} & DNS A answers with a private (RFC 1918) address for a name that is not local (rebinding) & {\fontsize{6.3}{7.5}\selectfont\texttt{frag\_orphan\_share}} & share of non-first TCP/UDP fragments whose first fragment was not seen\\
{\fontsize{6.3}{7.5}\selectfont\texttt{icmp\_code\_max}} & largest ICMP code in the record & {\fontsize{6.3}{7.5}\selectfont\texttt{frag\_small\_cnt}} & non-last fragments with fewer than 64 bytes of IP payload\\
{\fontsize{6.3}{7.5}\selectfont\texttt{ip6}} & record is IPv6 & {\fontsize{6.3}{7.5}\selectfont\texttt{icmp\_ts\_mask\_req}} & ICMP timestamp and address-mask requests\\
{\fontsize{6.3}{7.5}\selectfont\texttt{tcp\_retx\_fwd}} & TCP retransmissions of the initiator (data or SYN at or below the highest sequence seen) & {\fontsize{6.3}{7.5}\selectfont\texttt{icmp\_time\_exceeded}} & ICMP time-exceeded messages\\
{\fontsize{6.3}{7.5}\selectfont\texttt{tcp\_retx\_bwd}} & TCP retransmissions of the responder & {\fontsize{6.3}{7.5}\selectfont\texttt{icmp\_redirect}} & ICMP redirects\\
{\fontsize{6.3}{7.5}\selectfont\texttt{flow\_age\_s}}$^{h}$ & seconds since the flow started (carried across chunks and pieces, at most 60) & {\fontsize{6.3}{7.5}\selectfont\texttt{app\_tls\_client\_hello}} & TLS ClientHello records\\
{\fontsize{6.3}{7.5}\selectfont\texttt{ctx\_dst\_pkts\_s}} & packets received by the target in second t & {\fontsize{6.3}{7.5}\selectfont\texttt{app\_tls\_alert}} & TLS alert records\\
{\fontsize{6.3}{7.5}\selectfont\texttt{ctx\_dst\_n\_src}} & distinct source IPs sending to the target in t & {\fontsize{6.3}{7.5}\selectfont\texttt{app\_ssh\_banner}} & SSH identification strings\\
{\fontsize{6.3}{7.5}\selectfont\texttt{ctx\_dst\_src\_entropy}} & entropy of the target's packets over sources in t & {\fontsize{6.3}{7.5}\selectfont\texttt{app\_mqtt\_clean\_session}} & clean-session flag of the record's MQTT CONNECT ($-1$ without one)\\
{\fontsize{6.3}{7.5}\selectfont\texttt{ctx\_dst\_top\_src\_share}} & share of the target's packets from its top source in t & {\fontsize{6.3}{7.5}\selectfont\texttt{app\_mqtt\_publish\_bytes}} & bytes of MQTT PUBLISH messages\\
{\fontsize{6.3}{7.5}\selectfont\texttt{ctx\_dst\_syn\_s}} & SYNs received by the target in t & {\fontsize{6.3}{7.5}\selectfont\texttt{tcp\_dup\_ack\_fwd}} & duplicate ACKs of the initiator\\
{\fontsize{6.3}{7.5}\selectfont\texttt{ctx\_dst\_synack\_per\_syn}}$^{o}$ & SYN-ACKs sent / (SYNs received + 1) by the target in t & {\fontsize{6.3}{7.5}\selectfont\texttt{tcp\_dup\_ack\_bwd}} & duplicate ACKs of the responder\\
{\fontsize{6.3}{7.5}\selectfont\texttt{ctx\_dst\_rst\_out\_share}} & RSTs sent by the target / packets it receives in t (can exceed 1) & {\fontsize{6.3}{7.5}\selectfont\texttt{ctx\_src\_dport\_entropy}} & entropy of the source's destination ports in the record's second\\
{\fontsize{6.3}{7.5}\selectfont\texttt{ctx\_dst\_icmp\_rep\_per\_req}}$^{o}$ & echo replies sent / (echo requests received + 1) in t & {\fontsize{6.3}{7.5}\selectfont\texttt{ctx\_src\_dst\_entropy}} & entropy of the source's destination addresses in the record's second\\
{\fontsize{6.3}{7.5}\selectfont\texttt{ctx\_dst\_frag\_share}} & fragment share of the target's traffic in t & {\fontsize{6.3}{7.5}\selectfont\texttt{dns\_qtype}} & question type of the record's first DNS query ($-1$ without one)\\
{\fontsize{6.3}{7.5}\selectfont\texttt{ctx\_dst\_flows\_s}} & records (flow slices) towards the target starting in t & {\fontsize{6.3}{7.5}\selectfont\texttt{http\_uri\_entropy}} & largest entropy of a request URI (empty without a request)\\
{\fontsize{6.3}{7.5}\selectfont\texttt{ctx\_src\_pkts\_s}} & packets sent by the source in the record's second & \multicolumn{2}{l}{\emph{Windowed (10--60\,s) (28)}}\\
{\fontsize{6.3}{7.5}\selectfont\texttt{ctx\_src\_n\_dst}} & distinct targets of the source in t & {\fontsize{6.3}{7.5}\selectfont\texttt{ctx\_dst\_n\_dport\_10s}} & distinct destination ports received by the target in 10\,s\\
{\fontsize{6.3}{7.5}\selectfont\texttt{ctx\_src\_n\_dport}} & distinct destination ports of the source in t & {\fontsize{6.3}{7.5}\selectfont\texttt{ctx\_dst\_n\_src\_10s}} & distinct sources of the target in 10\,s\\
{\fontsize{6.3}{7.5}\selectfont\texttt{ctx\_src\_odd\_flag\_share}} & share of NULL/FIN/XMAS/SYN-FIN packets of the source in t & {\fontsize{6.3}{7.5}\selectfont\texttt{ctx\_src\_n\_dst\_10s}} & distinct targets of the source in 10\,s\\
{\fontsize{6.3}{7.5}\selectfont\texttt{ctx\_src\_syn\_share}} & share of SYNs among the source's packets in t & {\fontsize{6.3}{7.5}\selectfont\texttt{ctx\_src\_n\_dport\_10s}} & distinct destination ports of the source in 10\,s\\
{\fontsize{6.3}{7.5}\selectfont\texttt{ctx\_src\_echo\_s}} & echo requests sent by the source in t & {\fontsize{6.3}{7.5}\selectfont\texttt{ctx\_src\_failed\_share\_10s}} & share of the source's TCP records in S0/REJ state in 10\,s\\
{\fontsize{6.3}{7.5}\selectfont\texttt{ctx\_src\_arp\_req\_s}} & ARP requests sent by the source in t & {\fontsize{6.3}{7.5}\selectfont\texttt{pair\_syn\_10s}} & SYNs from the source to the target in 10\,s\\
{\fontsize{6.3}{7.5}\selectfont\texttt{ctx\_src\_flows\_s}} & records started by the source in t & {\fontsize{6.3}{7.5}\selectfont\texttt{pair\_ndport\_10s}} & distinct destination ports of those SYNs in 10\,s\\
{\fontsize{6.3}{7.5}\selectfont\texttt{id\_dns\_unmatched}}$^{o}$ & DNS responses without a query (client, id) in 5 s & {\fontsize{6.3}{7.5}\selectfont\texttt{pair\_syn\_per\_port\_10s}} & pair\_syn / pair\_ndport (repetition) in 10\,s\\
{\fontsize{6.3}{7.5}\selectfont\texttt{id\_dns\_unmatched\_tol}}$^{o}$ & as \ft{id_dns_unmatched}, with the window widened by the tap offset + 0.25\,s on both sides (looks ahead by that much) & {\fontsize{6.3}{7.5}\selectfont\texttt{pair\_synack\_share\_10s}} & SYN-ACKs returned by the target / SYNs in 10\,s\\
{\fontsize{6.3}{7.5}\selectfont\texttt{id\_dns\_duplicate}} & second response to the same (client, id) within 2 s & {\fontsize{6.3}{7.5}\selectfont\texttt{pair\_rst\_share\_10s}} & RSTs returned by the target / SYNs in 10\,s\\
{\fontsize{6.3}{7.5}\selectfont\texttt{id\_dns\_answer\_changed}}$^{h}$ & A answer differing from the first answer for the name & {\fontsize{6.3}{7.5}\selectfont\texttt{pair\_syn\_60s}}$^{h}$ & SYNs from the source to the target in 60\,s\\
{\fontsize{6.3}{7.5}\selectfont\texttt{pair\_dst\_never\_active}}$^{hc}$ & the target had not sent any packet before the record & {\fontsize{6.3}{7.5}\selectfont\texttt{pair\_ndport\_60s}}$^{h}$ & distinct SYN destination ports in 60\,s\\
{\fontsize{6.3}{7.5}\selectfont\texttt{flow\_pkts\_fwd\_cum}}$^{hc}$ & packets of the initiator since the flow started (to the end of the record's second) & {\fontsize{6.3}{7.5}\selectfont\texttt{pair\_syn\_per\_port\_60s}}$^{h}$ & SYNs per port in 60\,s\\
{\fontsize{6.3}{7.5}\selectfont\texttt{flow\_pkts\_bwd\_cum}}$^{hc}$ & packets of the responder since the flow started & {\fontsize{6.3}{7.5}\selectfont\texttt{pair\_sweep\_max\_targets\_60s}}$^{h}$ & largest number of targets the source contacted on one port in 60\,s\\
{\fontsize{6.3}{7.5}\selectfont\texttt{flow\_payload\_fwd\_cum}}$^{hc}$ & payload bytes of the initiator since the flow started & {\fontsize{6.3}{7.5}\selectfont\texttt{pair\_src\_darknet\_share\_60s}}$^{hc}$ & share of the source's targets in 60\,s never seen sending\\
{\fontsize{6.3}{7.5}\selectfont\texttt{flow\_payload\_bwd\_cum}}$^{hc}$ & payload bytes of the responder since the flow started & {\fontsize{6.3}{7.5}\selectfont\texttt{sess\_attempts\_60s}}$^{h}$ & TCP connection attempts source$\to$target:port in 60\,s\\
{\fontsize{6.3}{7.5}\selectfont\texttt{flow\_fin\_seen}}$^{h}$ & a FIN has been seen in the flow & {\fontsize{6.3}{7.5}\selectfont\texttt{sess\_short\_hs\_share\_60s}}$^{h}$ & share of those whose slice contains a completed handshake\\
{\fontsize{6.3}{7.5}\selectfont\texttt{flow\_rst\_seen}}$^{h}$ & a reset has been seen in the flow & {\fontsize{6.3}{7.5}\selectfont\texttt{sess\_mqtt\_connect\_10s}} & MQTT CONNECTs sent by the source in 10\,s\\
{\fontsize{6.3}{7.5}\selectfont\texttt{tcp\_zero\_win\_fwd}} & zero-window segments of the initiator (slow read, overloaded host) & {\fontsize{6.3}{7.5}\selectfont\texttt{sess\_mqtt\_publish\_10s}} & MQTT PUBLISHes sent by the source in 10\,s\\
{\fontsize{6.3}{7.5}\selectfont\texttt{tcp\_zero\_win\_bwd}} & zero-window segments of the responder & {\fontsize{6.3}{7.5}\selectfont\texttt{ctx\_dst\_syn\_10s}} & flows with an initiator SYN to the target in 10\,s\\
\bottomrule\end{tabular}\end{adjustbox}\end{table*}

\begin{table*}[p]\centering\scriptsize
\caption{Definitions of the 209 model-input features, by group (continued). }\label{tab:v13catalogue3}
\setlength{\tabcolsep}{3pt}\renewcommand{\arraystretch}{0.98}
\begin{adjustbox}{max width=\textwidth}\begin{tabular}{p{3.95cm}p{4.6cm}@{\hskip 6pt}p{3.95cm}p{4.6cm}}\toprule
Feature & Definition & Feature & Definition\\\midrule
{\fontsize{6.3}{7.5}\selectfont\texttt{ctx\_dst\_failed\_share\_10s}} & share of the target's TCP flows in 10\,s that failed (rejected, reset or unanswered) & {\fontsize{6.3}{7.5}\selectfont\texttt{ece\_cnt}} & packets with ECE\\
{\fontsize{6.3}{7.5}\selectfont\texttt{ctx\_dst\_halfopen\_60s}}$^{h}$ & half-open TCP flows (SYN without completion) to the target in 60\,s & {\fontsize{6.3}{7.5}\selectfont\texttt{cwr\_cnt}} & packets with CWR\\
{\fontsize{6.3}{7.5}\selectfont\texttt{ctx\_dst\_mqtt\_connect\_10s}} & MQTT CONNECT messages to the target in 10\,s & {\fontsize{6.3}{7.5}\selectfont\texttt{init\_win\_fwd}} & TCP window of the initiator's first packet (0 for non-TCP)\\
{\fontsize{6.3}{7.5}\selectfont\texttt{ctx\_dst\_mqtt\_publish\_10s}} & MQTT PUBLISH messages to the target in 10\,s & {\fontsize{6.3}{7.5}\selectfont\texttt{init\_win\_bwd}} & TCP window of the first bwd packet\\
{\fontsize{6.3}{7.5}\selectfont\texttt{ctx\_dst\_mqtt\_refused\_10s}} & MQTT connections refused by the target in 10\,s & {\fontsize{6.3}{7.5}\selectfont\texttt{df\_share}} & share with Don't-Fragment (both directions)\\
{\fontsize{6.3}{7.5}\selectfont\texttt{sess\_http\_reqs\_10s}} & HTTP requests of the pair and port in 10\,s & {\fontsize{6.3}{7.5}\selectfont\texttt{ttl\_std}} & std.\ of TTL inside the record (both directions, so it mixes the two hosts' initial TTLs and path lengths)\\
{\fontsize{6.3}{7.5}\selectfont\texttt{sess\_http\_4xx\_share\_60s}}$^{h}$ & share of 4xx responses of the pair and port in 60\,s & {\fontsize{6.3}{7.5}\selectfont\texttt{ttl\_change\_fwd}} & TTL changes between consecutive initiator packets (route or sender changes, forged packets)\\
{\fontsize{6.3}{7.5}\selectfont\texttt{ctx\_src\_dns\_nxdomain\_share\_60s}}$^{h}$ & share of NXDOMAIN among the DNS responses to the source in 60\,s & {\fontsize{6.3}{7.5}\selectfont\texttt{ttl\_change\_bwd}} & TTL changes between consecutive responder packets\\
\multicolumn{2}{l}{\emph{Heavy hitters (4)}} & {\fontsize{6.3}{7.5}\selectfont\texttt{id\_ttl\_dev\_share}}$^{hc}$ & share of packets with a TTL other than the source's first TTL\\
{\fontsize{6.3}{7.5}\selectfont\texttt{hh\_dst\_heavy\_senders\_10s}} & MACs sending $\ge$1,000 packets to the target in 10\,s (cap 3) & \multicolumn{2}{l}{\emph{Cross-direction timing (8)}}\\
{\fontsize{6.3}{7.5}\selectfont\texttt{hh\_dst\_heavy\_senders\_s}} & MACs sending $\ge$100 packets to the target in t (cap 3) & {\fontsize{6.3}{7.5}\selectfont\texttt{duration}} & last minus first packet time of the record (s)\\
{\fontsize{6.3}{7.5}\selectfont\texttt{hh\_dst\_active\_senders\_s}} & MACs sending $\ge$10 packets to the target in t (cap 3) & {\fontsize{6.3}{7.5}\selectfont\texttt{iat\_mean}}$^{s}$ & mean inter-arrival time\\
{\fontsize{6.3}{7.5}\selectfont\texttt{hh\_dst\_sync\_senders\_s}} & active MACs sharing the dominant (protocol, port) at the target in t (cap 3) & {\fontsize{6.3}{7.5}\selectfont\texttt{iat\_std}}$^{s}$ & std.\ of inter-arrival time\\
\multicolumn{2}{l}{\emph{Layer 2 (13)}} & {\fontsize{6.3}{7.5}\selectfont\texttt{iat\_min}}$^{s}$ & minimum inter-arrival time\\
{\fontsize{6.3}{7.5}\selectfont\texttt{arp\_req}} & ARP requests & {\fontsize{6.3}{7.5}\selectfont\texttt{iat\_max}}$^{s}$ & maximum inter-arrival time\\
{\fontsize{6.3}{7.5}\selectfont\texttt{arp\_rep}} & ARP replies & {\fontsize{6.3}{7.5}\selectfont\texttt{pkts\_per\_s}}$^{s}$ & packets / duration (NaN when the duration is 0)\\
{\fontsize{6.3}{7.5}\selectfont\texttt{arp\_gratuitous}} & gratuitous ARP (sender = target address) & {\fontsize{6.3}{7.5}\selectfont\texttt{bytes\_per\_s}} & bytes / duration\\
{\fontsize{6.3}{7.5}\selectfont\texttt{id\_src\_ipmac\_mismatch\_share}}$^{h}$ & share of packets whose source IP arrives from a MAC other than its binding & {\fontsize{6.3}{7.5}\selectfont\texttt{pkts\_wire\_per\_s}} & \ft{pkts_wire} per second of the record's duration\\
{\fontsize{6.3}{7.5}\selectfont\texttt{id\_dst\_ipmac\_mismatch\_share}}$^{h}$ & share of packets sent to a MAC other than the destination's binding & \multicolumn{2}{l}{\emph{Sender fingerprint (6)}}\\
{\fontsize{6.3}{7.5}\selectfont\texttt{id\_arp\_conflict}}$^{h}$ & ARP packets claiming an address bound to another MAC & {\fontsize{6.3}{7.5}\selectfont\texttt{svc}} & service class code (caption): a named service when either port is its port, otherwise the range of the lower port\\
{\fontsize{6.3}{7.5}\selectfont\texttt{id\_arp\_unsolicited}}$^{oh}$ & ARP replies without a request by the reply's target for that address in the 3\,s before the reply (gratuitous replies excluded) & {\fontsize{6.3}{7.5}\selectfont\texttt{first\_payload\_fwd}} & size of the first fwd payload\\
{\fontsize{6.3}{7.5}\selectfont\texttt{id\_arp\_unsolicited\_tol}}$^{o}$ & as \ft{id_arp_unsolicited}, with the window widened by the capture's tap offset + 0.25\,s on both sides (looks ahead by that much)$^\ddagger$ & {\fontsize{6.3}{7.5}\selectfont\texttt{app\_icmp\_quoted\_svc}} & service class of the port quoted in an ICMP error\\
{\fontsize{6.3}{7.5}\selectfont\texttt{id\_mac\_conflicting\_claims\_60s}}$^{h}$ & distinct addresses claimed in conflicting ARP replies by the record's MAC in 60\,s & {\fontsize{6.3}{7.5}\selectfont\texttt{app\_http\_hdr\_lines}} & mean HTTP request header lines\\
{\fontsize{6.3}{7.5}\selectfont\texttt{id\_mac\_relay\_share\_10s}} & share of the MAC's IP packets that violate the source binding in 10\,s & {\fontsize{6.3}{7.5}\selectfont\texttt{app\_http\_no\_ua}} & HTTP requests without User-Agent\\
{\fontsize{6.3}{7.5}\selectfont\texttt{id\_fwd\_src\_macs}} & distinct source MACs carrying the initiator's address (2+: relayed or forged)$^\ddagger$ & {\fontsize{6.3}{7.5}\selectfont\texttt{app\_mqtt\_keepalive}} & keep-alive of the record's MQTT CONNECT ($-1$ without one)\\
{\fontsize{6.3}{7.5}\selectfont\texttt{id\_mac\_arp\_replies\_60s}}$^{h}$ & ARP replies sent by the source MAC in 60\,s$^\ddagger$ & \multicolumn{2}{l}{\emph{MQTT malformed (2)}}\\
{\fontsize{6.3}{7.5}\selectfont\texttt{id\_mac\_gratuitous\_60s}}$^{h}$ & gratuitous ARP sent by the source MAC in 60\,s$^\ddagger$ & {\fontsize{6.3}{7.5}\selectfont\texttt{app\_mqtt\_malformed}} & MQTT packets with invalid type or remaining length\\
\multicolumn{2}{l}{\emph{TCP/IP stack (10)}} & {\fontsize{6.3}{7.5}\selectfont\texttt{app\_mqtt\_cut}} & MQTT parsing stopped at the end of the captured bytes (truncated frames)\\
{\fontsize{6.3}{7.5}\selectfont\texttt{hdr\_len\_mean}} & mean L4 header length (TCP incl.\ options) &  & \\
\bottomrule\end{tabular}\end{adjustbox}\end{table*}

\section{Defects of the Published Tables}\label{sec:defects}
The published CICIoT2023 and CICIoMT2024 feature tables are what almost every study of these datasets uses. Both were traced back to the packet captures by building a per-capture inventory of senders (MAC and IP addresses, protocols, flags) and comparing it with the tables. Table~\ref{tab:defects} lists the defects found; this section explains the three that make a new extraction necessary---wrong labels, leaking features and an unsound evaluation unit---and Section~\ref{sec:requirements} derives the rules the new extraction follows.

\begin{table*}[!t]\centering\footnotesize
\caption{Defects found in the published CICIoT2023 and CICIoMT2024 feature tables. L = labelling, F = feature extraction.}\label{tab:defects}
\renewcommand{\arraystretch}{1.12}
\begin{adjustbox}{max width=\textwidth}\begin{tabular}{p{0.6cm}p{4.0cm}p{8.1cm}p{3.6cm}}\toprule
 & Defect & Evidence & Consequence\\\midrule
L1 & Labels are capture-file names & Every packet of a capture inherits the attack's name. In 14 of 33 CICIoT2023 attack captures and 2 of 18 CICIoMT2024 captures, attack packets are a minority (Fig.~\ref{fig:share}); XSS 1.6\%, command injection 2.0\%, uploading 2.8\%, backdoor 3.7\%; CICIoMT2024 ARP spoofing 3.0\%, malformed MQTT 13.1\%. & Benign traffic of 105 devices is taught as ``attack''; scores measure session recognition.\\
L2 & Attacker background traffic & The attacking Pis also keep ordinary traffic (Chromecast casting on 8009, Hue/SSDP, mDNS, ARP) during every capture. & Even attacker-only labels mislabel some flows.\\
L3 & DoS/DDoS by file name & In the release, 9.4\%, 7.3\% and 1.9\% of the released CICIoT2023 DDoS-SYN, TCP and UDP attack records (not weighted by \ft{sample_weight}) (and 71 of the 46,766 DDoS-HTTP records) have a single attacker at their target within 10\,s; in CICIoMT2024, 9--19\% of the records of the four DDoS floods. & DoS-SYN and DDoS-SYN become inseparable.\\
L4 & Spoofing attacks are partial & ARP and DNS spoofing affect only some exchanges; the attacker claims the gateway address 192.168.137.1. DNS spoofing includes the same ARP man-in-the-middle stage as MITM. & Per-row labels need per-exchange evidence.\\
L5 & Behaviour changes inside a class & CICIoMT2024 DoS-SYN floods one port from rotating source ports; in piece~1 and parts of pieces 2--4 the victim answers each SYN with a SYN-ACK (to tens of thousands of distinct source ports) that the attacker resets, elsewhere it stops answering and the flows are bare SYNs. CICIoT2023 vulnerability scanning is 97\% TCP in the first 40\% of the capture and 32--60\% TCP afterwards; DNS-spoofing attack traffic is mostly TCP early and 92\% UDP in a burst at 80--90\% of the capture. Some last pieces are short remainders without attack traffic. & A single train/test cut tests behaviours never seen in training.\\\midrule
F1 & Rows average consecutive packets of the network & Rows aggregate 10 (non-flood captures) or 100 (flood captures) consecutive packets regardless of host or flow (\ft{Number} is 10 or 100 in $\ge$99\% of rows of each CICIoT2023 capture). & Attack and background packets are mixed in a row; no flow or host notion.\\
F2 & \ft{Number}/\ft{Weight} are processing constants & CICIoT2023: \ft{Number}=100 in every DDoS, DoS and Mirai capture (SlowLoris included), 10 in every other. CICIoMT2024: \ft{Number}/\ft{Weight} = 9.5/141.55 in $\ge$99.5\% of the rows of all 12 flood classes; 5.5/38.5 or 13.5/244.6 in about half of the rows of every other class. & Encodes the attack family through the extraction setting.\\
F3 & \ft{IAT} encodes capture time & CICIoMT2024 official CSV: \ft{IAT} $\times 20$ gives the capture date of each flood class (28 Aug--5 Sep 2023), $\times 10$ that of the ping-sweep, vulnerability-scan and MQTT-malformed classes (28 Aug--12 Sep 2023); in the 46-feature CICIoT2023 release, \ft{IAT} $\times 10$ ($\times 20$ for ping sweep and vulnerability scan) gives the capture time (Sep--Nov 2022). & One feature identifies the recording day, hence the class.\\
F4 & Counters and flags & Flag counts are totals over the averaging window; \ft{LLC} is 1 on every IP row (the extractor's LLC test is always true); \ft{IRC} is set for TCP port 21 (FTP). & Values depend on window position.\\
F5 & Duplicates & 23.8\% of the rows of the CICIoT2023 merged release are exact duplicates within their file (39.9\% ignoring \ft{IAT}), over 45.0\,M rows. & Inflates random-split scores.\\
F6 & IP addresses are not identities & Attackers change IP addresses between captures; CICIoMT2024 simulated devices share one VM MAC, producing IP--MAC conflicts in benign traffic. & Ground truth must use MAC addresses.\\\bottomrule
\end{tabular}\end{adjustbox}
\end{table*}

\subsection{The label is the file name}
In the published tables every row of a capture file carries the file's name as its label (Fig.~\ref{fig:labels}a). This would be harmless if each capture contained only attack traffic, but the testbeds kept running during every attack: the 105 IoT devices of CICIoT2023 and the 40 IoMT devices of CICIoMT2024 continued their ordinary traffic, and the attacking machines kept their own background exchanges. Fig.~\ref{fig:share} measures the consequence. Volumetric floods are almost pure (85--100\% attack packets over all pieces, Fig.~\ref{fig:share}), but in 14 of the 33 CICIoT2023 attack captures and in 2 of the 18 CICIoMT2024 captures most packets are ordinary traffic of the other devices---1.6\% of the packets of the XSS capture, 2.0\% of command injection, 2.8\% of the uploading attack, and 3.0\% of CICIoMT2024 ARP spoofing and 13.1\% of its malformed-MQTT capture belong to the attack. A model trained on these labels is taught that the benign traffic of a recording session is an attack. The effect is measurable: with the same 10-packet windows and the same model, a detector trained on the capture labels flags \VXIIIReprCapFPRIoMT\% of the genuinely benign CICIoMT2024 test windows as attacks, against \VXIIIReprWinFPRIoMT\% when it is trained on corrected labels (Table~\ref{tab:representation}, Section~\ref{sec:labelchecks}). DoS and DDoS are also named by file, although several DDoS captures contain long stretches flooded by a single machine (L3), and two attack families change their behaviour within one recording (L5).

\subsection{Each dataset has a leaking feature}
The published rows average 10 or 100 consecutive packets of the whole network, and three of their columns describe how and when the traffic was recorded rather than what it does (F2, F3).

\begin{figure*}[!t]\centering
\includegraphics[width=\textwidth]{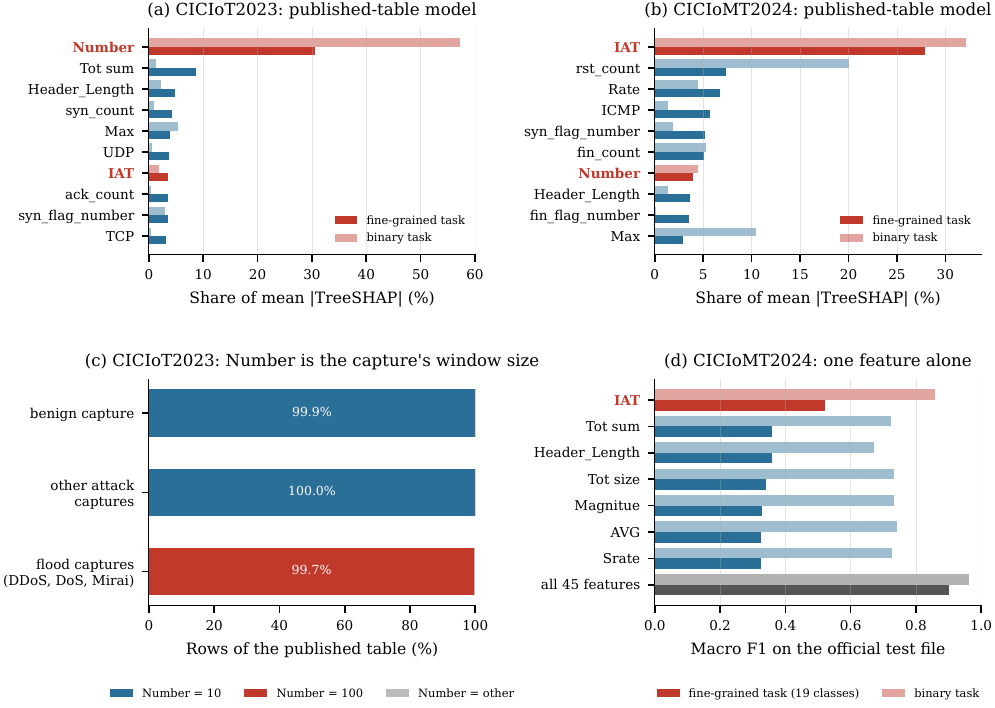}
\caption{Each published table has a leaking feature (red: recording artefacts). (a, b) The ten most important features (share of mean $|$TreeSHAP$|$) of a LightGBM model trained on the published table of each dataset, fine-grained (dark) and binary (light) task; \ft{Number} dominates CICIoT2023 and \ft{IAT} CICIoMT2024. (c) The CICIoT2023 \ft{Number} column is the averaging window chosen per capture: 100 for the flood captures, 10 for all others (rows of the first published piece of every capture, at most 3,000 per class). (d) Macro F1 of a LightGBM model trained on one published CICIoMT2024 feature alone, on the official test file (3,000 training and 1,500 test rows per class), against all 45 features. The figure covers the published tables of CICIoT2023 and CICIoMT2024, which carry the three defects; CIC IIoT 2025 enters this comparison through its rebuilt window records (Table~\ref{tab:representation}).}\label{fig:leak}
\end{figure*}

\emph{CICIoT2023: \ft{Number}.} The averaging window was chosen per capture---100 packets for every DDoS, DoS and Mirai capture, 10 for every other capture---and its value is published as the feature \ft{Number} (99.7\% of the published rows of the flood captures carry 100; none of the rows of the benign capture or of the other attack captures does, Fig.~\ref{fig:leak}c). \ft{Number} therefore states whether a row comes from a flood capture, independently of the traffic in the row. A LightGBM model trained on the published CICIoT2023 table makes it its most important feature: 30.5\% of the TreeSHAP attribution of the fine-grained model and 57.2\% of the binary model (Fig.~\ref{fig:leak}a). In the 46-feature release of CICIoT2023, \ft{IAT} additionally encodes the capture time (multiplied by 10 or 20 it gives dates between September and November 2022).

\begin{figure*}[!t]\centering
\includegraphics[width=\textwidth]{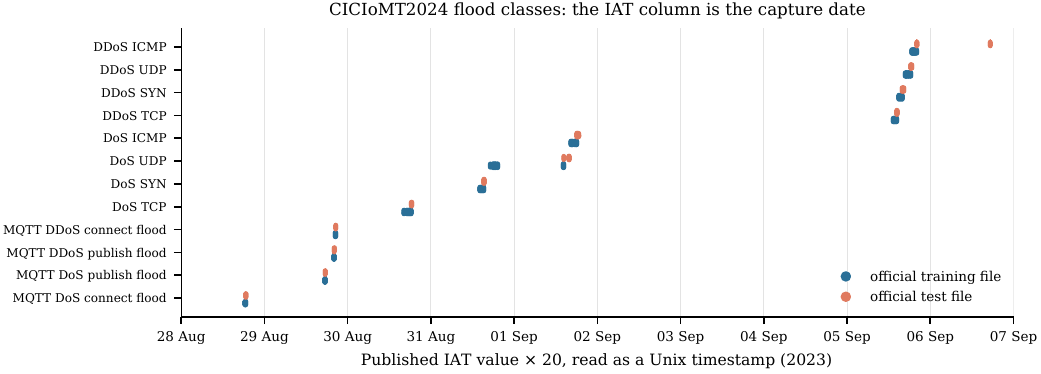}
\caption{The \ft{IAT} column of the official CICIoMT2024 files read as a timestamp (\ft{IAT}$\times$20 Unix seconds), for the 12 flood classes (sample of 3,000 training and 1,500 test rows per class). Each class occupies its own narrow band---the day it was recorded---and its test rows start where its training rows end, so the column identifies the class without describing the traffic. The column is specific to the CICIoMT2024 files, so the figure has no counterpart for the other two datasets.}\label{fig:iat}
\end{figure*}

\emph{CICIoMT2024: \ft{IAT}.} Despite its name, \ft{IAT} is not an inter-arrival time but a capture clock: multiplied by 20 it gives the date on which each flood class was recorded (28 August to 5 September 2023), and every class occupies its own narrow band of values, and the official test rows of a class start within a second of its last training row: the official split is a cut in time at the end of each recording, and \ft{IAT} tells which recording a row belongs to (Fig.~\ref{fig:iat}). A model given \ft{IAT} alone reaches a fine-grained macro F1 of 0.521 on the official test file---the best of all 45 published features, far ahead of the next one (0.359, \ft{Tot sum}), and 0.859 in the binary task (next: 0.800)---and \ft{IAT} is the most important feature of the models trained on all features, with 27.9\% of the attribution of the fine-grained model and 32.1\% of the binary model (Fig.~\ref{fig:leak}b, d). Removing \ft{IAT} lowers the official 19-class macro F1 from 0.860 to 0.711 (LightGBM, five seeds), and removing \ft{Number} and \ft{Weight} with it changes this by at most 0.002, without it by at most 0.008: the date is \emph{necessary} for the published score. \ft{Number} and \ft{Weight} are processing constants here as well (9.5 and 141.55 in more than 99.4\% of the rows of each of the 12 flood classes).

Together, the artefacts carry 34--59\% of the attribution of these LightGBM models (Fig.~\ref{fig:leak}). In CICIoT2023 removing them does not lower the score (0.611 vs.\ 0.610 on a held-out piece) because packet sizes restate the flood/non-flood split; the model uses the artefact because it is the shortest path. In both cases a high score on the published tables does not certify features that a deployed detector will see. The tables also contain duplicates: 23.8\% of the rows of the merged CICIoT2023 release are exact duplicates within their file, 39.9\% when \ft{IAT} is ignored (F5), which inflates random-split scores.

\subsection{Why the tables cannot be repaired}
Dropping the leaking columns removes the symptom, not the cause, and the labels cannot be corrected inside the tables. A published row is an average over 10 or 100 consecutive network packets and contains no MAC or IP address, port, flow identifier or packet index, so it cannot be traced back to the hosts that produced it; the reference---who sent which packets to whom---is visible only in the captures. Even with correct labels, a window of consecutive packets of the whole network cannot represent an attack that makes up 2--8\% of the traffic: almost no window is dominated by attack packets, and its averages describe the background. With corrected labels on the published feature definition, benign false positives fall sharply, but the category macro F1 of CICIoMT2024 stays at \VXIIIReprWinFOneIoMT{}, against \VXIIIReprFlowFOneIoMT{} with the flow records of the release (Table~\ref{tab:representation}). Relabelling and re-extraction are therefore one operation: both start from the packets.

\section{Positioning and lessons for dataset builders}\label{sec:lessons}
Table~\ref{tab:relwork} compares the release with the re-extractions of other intrusion-detection datasets from their packet captures. The entries for the other datasets follow their publications; CIC IoT-DIAD 2024 was not examined here.

\begin{table*}[!t]\centering\footnotesize
\caption{Re-extractions of intrusion-detection datasets from their packet captures. ``Original label kept'': the label of the source dataset is a column of the same record; ``evidence'': a per-record indication of how well the label is supported; ``split'': a train/test split fixed in the release.}\label{tab:relwork}
\begin{adjustbox}{max width=\textwidth}\begin{tabular}{@{}p{3.6cm}p{3.0cm}p{4.0cm}p{1.5cm}p{1.4cm}p{1.2cm}@{}}
\toprule
Release & Observation unit & Label source & Original label kept & Evidence & Split \\
\midrule
NetFlow-v2/v3~\cite{sarhan2022standard,luay2025netflowv3} & NetFlow records (nProbe) & ground-truth event lists of the source datasets & no & no & no \\
CICIDS2017 corrected~\cite{engelen2021troubleshooting,lanvin2023errors}, LycoS-IDS2017~\cite{rosay2022lycos} & corrected bidirectional flows & attack schedule (addresses and time) & no & no & no \\
CSE-CIC-IDS2018 corrected~\cite{liu2022error} & corrected bidirectional flows & attack schedule (addresses and time) & no & no & no \\
CIC IoT-DIAD 2024~\cite{rabbani2025iotdiad} & packets; CICFlowMeter flows & not documented & -- & -- & -- \\
This release & one-second slices of bidirectional flows & attacking machines' MAC addresses, with their own background traffic as a separate class & yes & yes & yes (by piece) \\
\bottomrule
\end{tabular}\end{adjustbox}
\end{table*}

The rebuild exposed problems that are not specific to CICIoT2023 and CICIoMT2024. They are listed as recommendations for builders of new datasets, with the pitfall of~\cite{arp2022dos} each one guards against (see also the design smells of~\cite{flood2024smells}).
\begin{enumerate}
\item \emph{Label by who sends, not by file.} A capture file of an attack contains ordinary traffic of every other device; a label taken from the file name labels that traffic as the attack (label inaccuracy; Fig.~\ref{fig:share}).
\item \emph{Keep processing constants and recording clocks out of the features.} The published \ft{Number} and \ft{IAT} columns encode the averaging window and the capture clock, and models trained on the tables rely on them most (spurious correlations~\cite{dhooge2022metadata}; Supplementary Note~\ref{sec:defects}).
\item \emph{Record the attacker inventory and the attackers' ordinary traffic.} Without a list of the attacking machines and a recording of their benign behaviour, attack traffic cannot be told from the attackers' background, and a detector can learn to recognise the attacking machines instead of the attack (spurious correlations; Section~\ref{sec:benchmark}). Varying the attacking machines, operating systems and tool settings between captures would make that shortcut visible in a benchmark.
\item \emph{Synchronise, or at least document, the clocks of the capture points.} A tap recorded with two clocks reverses or stretches request--reply pairs by a capture-specific offset, which changes record directions and timing features (Section~\ref{sec:capturecontents}).
\item \emph{Do not truncate frames, or keep their original lengths.} The 128-byte snap length of the CICIoMT2024 mirror turns length features and the MQTT malformation flag into truncation measures.
\item \emph{Split by recording, and publish the split.} Records of the same flood minute and the same session are near-duplicates; a random record split puts them on both sides (data snooping).
\item \emph{Document the tool, its version and its settings behind every class.} Classes that share a name can come from different configurations, and tool defaults become features (sampling bias, inappropriate threat model).
\item \emph{Release the original and the corrected labels, and per-record evidence.} Users can then measure the effect of the labels and filter on the best-supported records.
\item \emph{Ship an evaluation key, and a way back to the packets.} A separate file with relative time and pseudonymised host and flow identifiers, never a model input, makes incident-level evaluation possible; flow identifiers that lead back to the PCAP make every label checkable.
\end{enumerate}

\section{Definitions of the extraction}\label{sec:v12}
Table~\ref{tab:v12} lists the extractor's definitions. Tests on synthetic captures check the parser fields, the direction rules, the fragment join, the response matching, the relayed-traffic rule, the column roles, the time-based split, the key pseudonymisation and the invariance of every record to the chunk size and to cutting the capture into pieces. Three tests check for leakage on the same capture: (i) analysed as an attack capture (attacker inventory, profile, mechanism rule) and as a benign capture without attackers, every model input and analysis feature is identical, so features are functions of the packets alone and only reference-label columns differ; (ii) shifting the capture by three days and seven seconds changes no feature, so nothing encodes the date or time of day; (iii) cutting the capture after 60\,s changes no feature of the records that start at least 3\,s before the cut, so no feature reads more than 3\,s past the start of its record. The dependency is finite, not zero: a record uses its own second, the direction of its flow at most the first second of the flow, and the inputs tagged \ft{lookahead_1s} (connection state with one second of grace, the tap-tolerant ARP and DNS checks) the second after its own; a strictly streaming detector leaves out the \ft{lookahead_1s} inputs and decides within 2\,s of the record's start, otherwise within 3\,s. These times are counted from the first packet of the record and give when its inputs are final (algorithmic availability); they are not a measured detection latency, to which an implementation adds the time to receive the packets, compute the features and emit the decision. The test shows invariance beyond the tested margin, not the absence of any look-ahead. Boundary tests run on two synthetic captures, of 40\,s (one block, 2-s gap) and 900\,s (65-s gaps). In one run the test side is changed from the start of the test block to its last second (attack traffic against the peers of the training records, extra packets on a connection that crosses the gap, a new heavy sender); in another the last 4\,s of the training side are changed in the same way. Each run asserts that every model input and every label column (label, behavioural label, rule, attacker flags, weight, history) of every record on the other side is identical, and that the change does alter records on its own side. Before the extraction, a pilot run repeats the invariance check on segments of the benign capture, a scan, a spoofing capture, a flood and (CICIoMT2024) MQTT, and checks that no rule fires on the benign capture.

\begin{table*}[!t]\centering\scriptsize
\caption{Definitions of the extraction. Reference-label columns (role \ft{ground_truth}) = never a model input; key = evaluation-key archive only. The column roles are fixed by \ft{features_v13.json}.}\label{tab:v12}
\begin{adjustbox}{max width=\textwidth}\begin{tabular}{@{}p{2.6cm}p{14.4cm}@{}}
\toprule
Aspect & Definition \\
\midrule
State across chunks & Chunks are cut on whole seconds, and everything before a cut is folded once into the capture state: per-second event tables of the last 61\,s (host pairs, ports, SYN, SYN-ACK and reset counts per pair, heavy senders, conflicting ARP claims, relay counts, flow records, MQTT commands, attacked targets, attack packets), from which every windowed feature and attacker count is computed together with the events of the current chunk; first TTL and first sighting of every sender, IP--MAC binding counts, first DNS answer per name; ARP and DNS requests and DNS responses of the last 12\,s; the initiator and start of open flows; first fragments, MQTT stream positions and the attack packets of the last 76\,s. Only the two whole seconds before a chunk are re-read as packets. An event table holds at most 2\,M rows, which only floods with random source addresses reach; \ft{history_s} gives the seconds of history behind every record (\ft{history_incomplete} = less than 60\,s). The pieces of a capture are one stream; the chain is cut where the split changes. Every record is emitted, also in the first seconds of a capture. \\
Slices, buckets & 1-s slices and all windows on the absolute clock. The 44 capture-wide analysis features (\ft{st_*}, \ft{ctx_all_*}; never model inputs) are redefined so that they no longer depend on the analysed span: instead of 10-s and 60-s buckets counted from the start of the span they use the 10 and 60 absolute seconds ending with the record's first second, computed on the carried event tables. As before, a host's aggregate is expressed as its Z-score among all hosts active in the same window, with the window's coefficient of variation and the margin $Z-\mathrm{CV}$; \ft{st_src_z_sizes_10s} is scored among all senders of the window, \ft{ctx_all_ipmac_conflicts_10s} counts the addresses announced in ARP replies by two or more MACs in the last 10\,s, and \ft{ctx_all_new_src_share} uses the first sightings of the whole capture. The published-definition windows are frames $10k+1$ to $10k+10$ of a piece, so they do not depend on the chunking either. Non-first fragments join their datagram's flow by IP ID. ARP replies are keyed by the claimed MAC as well. \\
Direction & Initiator of the flow (\ft{dir_basis}): TCP SYN without ACK in the first second; a TCP segment without SYN, ACK and RST (NULL, FIN or Xmas probe) in the first second; ARP requester; ICMP request sender (receiver of a reply or error); DNS querier; DHCP client; for UDP and TCP without SYN the side opposite to the service when exactly one port is a known service or a well-known port; else the first packet (two high ports say nothing, as in a scan of high ports). The DNS and port rules hold only if the side they name sends within the first second of the flow; otherwise the first packet decides, so the sender of a one-way flood with random ports is always the forward side. A flow continuing from the previous chunk keeps its initiator. \\
Parser & Ethernet link type checked; 802.1Q and QinQ; IPv6 decoded (next header, ports, ICMPv6 type; addresses hashed); wire lengths; truncation flag; receive-coalesced super-frames (\ft{pkts_wire} = estimated wire segments); IP ID, TCP sequence and acknowledgement numbers, ICMP code, echo id and sequence (labels and keys only); ICMP error quotes checked (types 3, 4, 5, 11, 12; ports only from a first fragment); MQTT: every control packet counted from the message boundary carried by TCP sequence numbers, retransmissions once, malformed only for invalid encodings (type 15 is AUTH from protocol level 5), \ft{app_mqtt_cut} for messages cut by the snap length; DNS answers walked to the first A record, \ft{dns_private_answer}. \\
New features & Flow age (seconds since the flow started, carried across chunks), TCP retransmissions per direction, distinct destination ports received by the target in 10\,s (\ft{ctx_dst_n_dport_10s}), per-direction payload means and maxima, per-direction inter-arrival s.d./min/max and durations (not affected by the tap offset), TTL changes per direction, \ft{pkts_wire}, \ft{pkts_wire_per_s}, \ft{icmp_code_max}, \ft{ip6}; strict and tap-tolerant ARP and DNS checks (\ft{id_arp_unsolicited} / \ft{_tol}, \ft{id_dns_unmatched} / \ft{_tol}: the tolerant window is widened by the capture's measured offset plus 0.25\,s on both sides; ARP requests must come from the reply's target for the replied address; gratuitous ARP excluded); host context on IPv4 and ARP endpoints, empty for other records (E4); protocol-aware service codes with one coarse vendor code (Tuya, Kasa, Ubiquiti, casting ports) and a separate MQTT-over-TLS code. \\
Feature groups & \ft{stack}, \ft{sender_fingerprint}, \ft{xdir_timing} (timing across the two directions, affected by the tap offset), \ft{windowed}, \ft{l2}, \ft{mqtt_malformed}, \ft{hh}, \ft{record}; the benchmark drops whole groups (\ft{--features no_stack}, \ft{ip_only}, \ldots). \\
Labels: first pass & Attacker MAC rule with the background profile keyed by the target address for ARP and multicast destinations (a request to the gateway and one to a swept address no longer share the broadcast MAC); background services add WS-Discovery, DHCPv6 and LLMNR, multicast discovery without a size threshold, and the exception needs a quiet sender (fewer than 50 IP packets of the attacking machine in the record's second), so packets of a random-port flood that happen to use a service port stay attack traffic; IPv6 neighbour discovery and MLD like ARP; spoofing captures: relayed traffic and ARP poisoning (attacker MAC with a foreign address, from an inventory of the attackers' own addresses) are attack (\ft{label_rule} 7), the attackers' own services follow the background rules. \\
\bottomrule
\end{tabular}\end{adjustbox}
\end{table*}

\begin{table*}[!t]\centering\scriptsize
\caption{Definitions of the extraction (continued from Table~\ref{tab:v12}).}
\begin{adjustbox}{max width=\textwidth}\begin{tabular}{@{}p{2.6cm}p{14.4cm}@{}}
\toprule
Aspect & Definition \\
\midrule
Labels: second pass & Profile traffic is promoted (2) when its peer (for background services: the same service of the peer) is attacked in the seconds $t-5$ to $t+5$ around the record, not anywhere in the analysed chunk. Then, with the attacker's fan-out counted in the same centred window (the reference labels may look ahead) and direction-free mechanism predicates (a reset-answered probe is a TCP record of at most two packets with a reset in either direction): volume rule (3); R2 with the mechanism list re-derived by a statistical criterion (95\% Wilson lower bound of the background share at least five times the upper bound of the control share, no share floor; \ft{label_rules_v12_sensitivity.csv}), split into record-level matches (4) and matches only through host-window features (6: promoted in scan captures only; \ft{r2_window_match} marks them in every capture); not applied in the spoofing captures, where the relayed-traffic rule is the definition. Then responses (5): TCP SYN-ACK with ack = seq\,+\,1 of an attack SYN, resets acknowledging an attack packet, ICMP echo replies with the id and sequence of an attack echo request, ICMP errors quoting an attack packet, within $-0.5$ to $+75$\,s of it; UDP replies counted (\ft{attack_response_udp}) without a label change. R3 explicit (8). DoS versus DDoS from the attackers sending attack packets to the target in the 10 absolute seconds ending with the record (\ft{n_attackers_10s}), from the carried attack-packet events. \\
Sampling & Flood cap per minute and behavioural label as before; \ft{sample_weight} = inverse inclusion probability; sampling frame of produced and kept records per piece, minute, label and rule; promoted records (codes 2, 3, 4, 6--8) dropped by the cap are kept in \ft{dropped/}. \\
Split & Pieces in the order of their first packet, the chain of pieces cut at a change of split and the last 65\,s before the change marked \ft{gap}; single-file captures by active capture time (occupied seconds, so idle days between sessions do not count): up to five blocks of 70\% train and 30\% test, each side ending with a gap of length $g$: for a block of at least 650\,s, $g$ = max(5\% of the block, 65\,s); for a shorter block (a capture shorter than 650\,s of active time is one block), $g$ = max(5\% of the block, min(2\,s, 25\% of the block)), so the gaps of the one-minute CIC IIoT 2025 recordings are 2--3\,s; a capture whose gap would be shorter than 2\,s (under 8\,s of active time) is not split, at which the chain is cut and the state discarded; a record goes to the side of its own time, and the records inside a gap are released with \ft{split} = \ft{gap}. \\
Datasets, names & One extractor for three datasets: CICIoT2023, CICIoMT2024 and CIC IIoT 2025 (DataSense), so that their records share columns and definitions. What differs per dataset is declared in a per-dataset profile: capture names and labels, attacking machines, captures whose attack uses ARP, flood captures, and whether the files of a capture are consecutive pieces (chained: CICIoT2023 and CICIoMT2024) or separate recordings (each its own chain: CIC IIoT 2025). The DataSense label refinements (multicast peers, brute force by service, reconnaissance by behaviour, Mirai bots, \ft{label_rule} 9) run only for CIC IIoT 2025. Two definitions were added in the merge and hold for all datasets: a frame shorter than 60 bytes counts as 60 bytes (a frame captured before its sender padded it), and the reference-label flag \ft{victim_effect} marks benign-labelled records without an attacking machine of a host that receives attack packets in the seconds $t-60$ to $t+5$, with a protocol, service port and peer side (local or external) that the host never shows in the benign capture. \\
Volume rule & Volume rule (3): packets per second of the attacking machine (by MAC) to the record's peer address, \ft{att_peer_pkts_s}, above the 99.9th percentile of the benign capture (learned in the extraction, at least 20 packets/s), not the host totals of the endpoints. Background services: an exchange (or a multicast announcement) below a per-service packet limit (5, 20 or 50) in the record and from the attacker to the peer in that second. Mechanism rule (4, 6): also needs an attacked peer (a first-pass target within $\pm5$\,s, or the attacking machine sending more than the volume threshold on average to the peer in that window). Peers outside the local networks are named by address, not by the gateway's MAC. IP--MAC bindings: the reference is the first MAC seen with an address and changes only after 300\,s of silence (a majority by packet count was inverted by floods and relaying). DataSense Mirai: bots and flood target from a first pass over the recording. Connection state from the flow's cumulative state with the initiator's ACK as third step, and states for half-open connections (6, 7); a new SYN on a tuple starts a new flow. Forty further model inputs: cumulative flow counters, connection attempts and MQTT rates seen from the destination, zero-window counts, the number of source MACs that carry the record's source address, payload repetition and entropy of the initiator, fragment anomalies, further ICMP types, TLS and SSH handshake presence, MQTT CONNECT fields, web-session request and error rates, ARP reply rates per MAC, duplicate ACKs, DNS question type, a source's name-error share, URI entropy, and the entropy of a source's destination ports and addresses (209 model inputs in all). New reference-label columns: \ft{att_peer_pkts_s}, \ft{target_under_attack}; new flag \ft{refs_incomplete}; \ft{flow_age_s} capped at 60\,s; feature tags \ft{offset_sensitive}, \ft{l2_sensor}, \ft{history_dependent}, \ft{superframe_sensitive}. \\
Keys, provenance & \ft{record_id} = capture/piece\#frame number of the record's first frame. Internal key file (addresses, MACs as 48-bit integers, ports, times, frames, direction basis, flow id, tap-side counts); at packaging pseudonymised: host numbers with roles, testbed and public address namespaces, one class for spoofed flood sources, times relative to the capture, no vendor prefixes. Piece SHA-256 checked; hashes of the code and rule files in \ft{manifest_v13.json}. \\
Tap offset & The tap side is recovered of every MAC by 2-colouring the graph of unicast MAC pairs and checks it against the request/response pairs of the census; the side counts go to the key file. Timestamps are not shifted; instead the TCP and DNS state of a record (\ft{conn_state}, \ft{handshake}, \ft{dns_resp_without_query}) is that of its flow up to the end of the following second, so that an exchange that crosses a second boundary is not read as a failed one. \\
\bottomrule
\end{tabular}\end{adjustbox}
\end{table*}

\section{Model families, training size and confusions}\label{sec:models}
This note reports four analyses of the reference on the three datasets side by side: the model family (does another tree ensemble change the conclusions?), the training size (how much data the reference needs), the category confusions (which errors remain) and the inputs the binary detector relies on (why some datasets are easier than others).

\emph{Model families.} Table~\ref{tab:v13families} compares model families on the same benchmark samples (draws 0--2, 202 inputs, square-root class weights). Each family's settings are chosen on a validation split of the training sample by recording stretches, never on the test records, so that no family is judged by settings that suit another; the reference XGBoost keeps its fixed settings. Release 1.3 adds families tuned in the same way on all three datasets: scikit-learn's histogram gradient boosting, extremely randomised trees, CatBoost and, on CIC IIoT 2025, LightGBM with a minimum hessian of 1 per leaf; on CIC IIoT 2025 these families and the random forest are tuned on at most 2,000 training records per class and then refitted on the whole sample (footnote c). No family dominates. On the fine-grained task the random forest leads on CICIoT2023 (0.922 against 0.908 for the reference), histogram gradient boosting on CICIoMT2024 (0.982 against 0.980) and the reference on CIC IIoT 2025 (0.967); on the category task the extremely randomised trees lead on CICIoT2023 (0.980) and the random forest on CICIoMT2024 and CIC IIoT 2025 (0.947 and 0.996). CatBoost stays close to the reference (fine-grained 0.910, 0.969 and 0.959) at the longest fit times. Histogram gradient boosting collapses on the fine-grained task of CICIoT2023 in every draw (macro F1 0.26, 0.49 and 0.34) and of CIC IIoT 2025 in draw~0 (0.45, against 0.97 and 0.96 in draws 1--2), although it is the best family on CICIoMT2024 and its category scores are unaffected (0.969 and 0.994). The tuned XGBoost does not improve on the reference settings, which supports keeping them as the reference. The multilayer perceptron, tuned in the same way, stays 2--5 points below the best trees on the fine-grained and category tasks; on the binary task it raises fewer benign false alarms than the reference on CICIoMT2024 and CIC IIoT 2025 (0.11\% and 0.49\% against 1.01\% and 2.63\%), but on CICIoT2023 it misses more attacks (0.58\% against 0.26\%) and flags more benign records (1.20\% against 0.66\%). An earlier version of this table, with untuned settings, showed LightGBM failing on the fine-grained tasks of CICIoT2023 and CIC IIoT 2025 (macro F1 0.26 and 0.34); with tuned settings it reaches 0.898 on CICIoT2023, and on CIC IIoT 2025 the failure is a divergence of its training with the default minimum hessian per leaf, which a minimum of 1 removes (Table~\ref{tab:v13families}, footnote b). A comparison of families therefore needs settings chosen for each family, and a user who reports another family should report its benign false-positive rate next to its F1.

\begin{table*}[!t]\centering\scriptsize
\caption{Model families on the benchmark samples (202 inputs, square-root class weights, 300 rounds or trees), mean $\pm$ s.d.\ over draws 0--2. Each family's settings are chosen among at most six on a validation split of the training sample by recording stretches (capture, piece and 10-minute block) and refitted on the whole sample; the reference XGBoost keeps the reference settings (depth 8, learning rate 0.1). Fine: macro F1 over the classes with at least 100 test records; Cat.: category macro F1; binary task: attacks missed and benign false-positive rate (tuned on the fine and category tasks only, so -- for the families tuned there); s: mean fit time of the fine task (Kaggle CPU, two cores). Best fine and category score per dataset in bold. $^{a}$\,default settings, draw~0 only. $^{b}$\,LightGBM with a minimum hessian of 1 per leaf: with the default (0.001) and square-root class weights it diverges on CIC IIoT 2025 (training loss rises from 0.10 to 23 after round 10, training macro F1 0.29; \ft{lgbm_diag_iiot2025.csv}). $^{c}$\,LightGBM, histogram gradient boosting, CatBoost, random forest and extra trees are tuned on at most 2,000 training records per class, then refitted on the whole sample. Histogram gradient boosting collapses on the fine task of CICIoT2023 in every draw (0.26, 0.49, 0.34) and of CIC IIoT 2025 in draw~0 (0.45; 0.97 and 0.96 in draws 1--2), hence its means and spreads.}\label{tab:v13families}
\setlength{\tabcolsep}{3pt}
\begin{tabular}{llccccr}\toprule
Dataset & Model & Fine F1 & Cat.\ F1 & Missed & Benign FPR & s\\\midrule
CICIoT2023 & XGBoost, reference settings & 0.908$\pm$0.004 & 0.973$\pm$0.001 & 0.26$\pm$0.02\% & 0.66$\pm$0.10\% & 1,573\\
 & XGBoost & 0.901$\pm$0.006 & 0.973$\pm$0.001 & -- & -- & 907\\
 & LightGBM & 0.898$\pm$0.005 & 0.964$\pm$0.003 & -- & -- & 959\\
 & Hist.\ gradient boosting & 0.362$\pm$0.119 & 0.969$\pm$0.005 & -- & -- & 3,060\\
 & CatBoost & 0.910$\pm$0.002 & 0.972$\pm$0.002 & -- & -- & 7,096\\
 & Random forest & \textbf{0.922$\pm$0.001} & 0.976$\pm$0.003 & -- & -- & 133\\
 & Extra trees & 0.919$\pm$0.004 & \textbf{0.980$\pm$0.001} & -- & -- & 383\\
 & MLP & 0.878$\pm$0.003 & 0.944$\pm$0.008 & 0.58$\pm$0.07\% & 1.20$\pm$0.35\% & 106\\
\midrule
CICIoMT2024 & XGBoost, reference settings & 0.980$\pm$0.001 & 0.920$\pm$0.006 & 0.03$\pm$0.00\% & 1.01$\pm$0.26\% & 243\\
 & XGBoost & 0.980$\pm$0.004 & 0.920$\pm$0.004 & -- & -- & 114\\
 & LightGBM & 0.964$\pm$0.006 & 0.890$\pm$0.006 & -- & -- & 75\\
 & Hist.\ gradient boosting & \textbf{0.982$\pm$0.002} & 0.932$\pm$0.020 & -- & -- & 757\\
 & CatBoost & 0.969$\pm$0.007 & 0.901$\pm$0.005 & -- & -- & 1,565\\
 & Random forest & 0.980$\pm$0.001 & \textbf{0.947$\pm$0.020} & -- & -- & 80\\
 & Extra trees & 0.975$\pm$0.003 & 0.946$\pm$0.003 & -- & -- & 141\\
 & MLP & 0.953$\pm$0.006 & 0.922$\pm$0.004 & 0.07$\pm$0.05\% & 0.11$\pm$0.07\% & 33\\
\midrule
CIC IIoT 2025$^{c}$ & XGBoost, reference settings & \textbf{0.967$\pm$0.001} & 0.992$\pm$0.000 & 0.04$\pm$0.00\% & 2.63$\pm$0.15\% & 3,124\\
 & LightGBM$^{b}$ & 0.949$\pm$0.012 & 0.989$\pm$0.000 & -- & -- & 1,015\\
 & Hist.\ gradient boosting & 0.792$\pm$0.298 & 0.994$\pm$0.002 & -- & -- & 6,822\\
 & CatBoost & 0.959$\pm$0.007 & 0.990$\pm$0.001 & -- & -- & 7,002\\
 & Random forest & 0.956$\pm$0.022 & \textbf{0.996$\pm$0.001} & -- & -- & 605\\
 & Extra trees & 0.937$\pm$0.012 & 0.976$\pm$0.002 & -- & -- & 250\\
 & MLP & 0.918$\pm$0.007 & 0.964$\pm$0.008 & 0.11$\pm$0.01\% & 0.49$\pm$0.08\% & 373\\
\bottomrule\end{tabular}\end{table*}

\begin{figure*}[!t]\centering
\includegraphics[width=\textwidth]{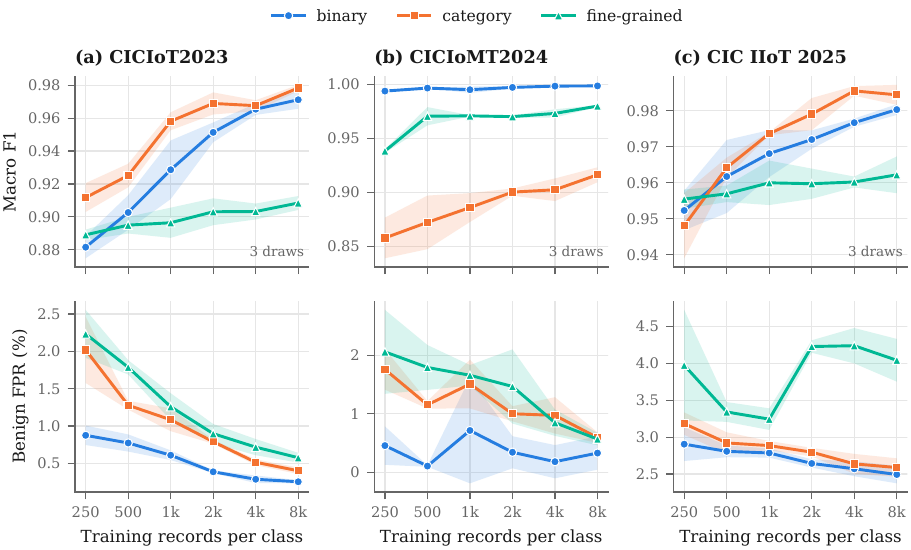}
\caption{Learning curve of the reference XGBoost on the three datasets: macro F1 (top; fine-grained: F1$_{100}$) and benign false-positive rate (bottom) against the training records per class (benign three times as many), binary, category and fine-grained tasks; line: mean over draws 0--2, band: $\pm$1 s.d., fixed test sample per draw.}\label{fig:v13lc}
\end{figure*}

\begin{figure*}[!t]\centering
\includegraphics[width=\textwidth]{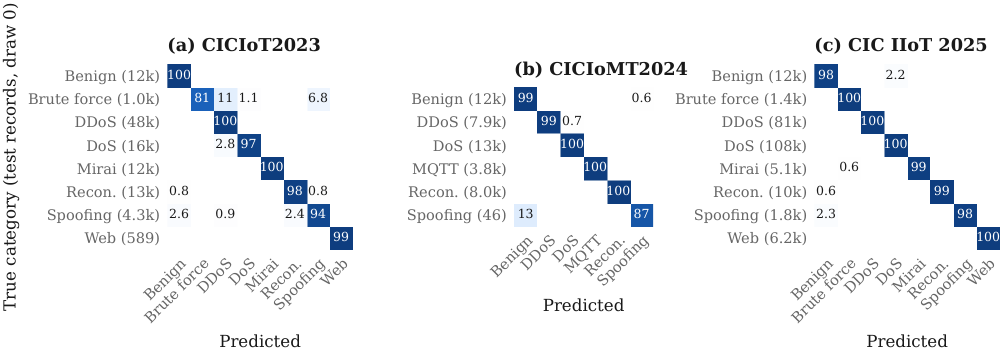}
\caption{Category confusion of the reference XGBoost on the three datasets, T1, draw 0: share of each true category's test records (row-normalised, \%; shares below 0.5\% left blank), test records per category in brackets.}\label{fig:v13confusion}
\end{figure*}

\emph{Training size.} Fig.~\ref{fig:v13lc} trains the reference on $n$ records per class (benign $3n$) for $n$ from 250 to 8,000, scored on the fixed test sample of each of draws 0--2. On CICIoMT2024 the binary task is saturated from the smallest size on (macro F1 above 0.99), but its missed attacks fall tenfold, from 0.52\% at 250 records per class to 0.05\% at 8,000; the fine-grained task reaches 0.97 from 500 records per class and gains little after; the category task keeps rising up to 8,000 (0.858 to 0.916), because its small spoofing class is confused with benign traffic (Fig.~\ref{fig:v13confusion}). On CICIoT2023 the binary task needs more data: its missed attacks fall from 6.3\% at 250 records per class to 1.3\% at 8,000 (macro F1 0.88 to 0.97), the category score rises from 0.912 to 0.978 and the fine-grained score from 0.889 to 0.908. On both CIC datasets, the benign false-positive rate of the fine and category tasks falls from about 2\% to 0.6\% as the training set grows: more benign training records buy fewer false alarms, which is what an operator pays for. On CIC IIoT 2025 the binary task starts high (macro F1 0.952 at 250 records per class, 0.980 at 8,000) and its missed attacks fall threefold, from 0.92\% to 0.29\%; the category score rises from 0.948 to 0.984. Its benign false-positive rate falls only from 3.2\% to 2.6\% (category task) and from 2.9\% to 2.5\% (binary task), the highest of the three datasets: about 2\% of the benign test records are classified as DoS at every size (Fig.~\ref{fig:v13confusion}), so on this dataset more data does not remove the false alarms that the benign--DoS overlap causes. Its fine-grained score over the 46 attack types is nearly flat (0.955 at 250 records per class, 0.962 at 8,000), and the benign false-positive rate of that task does not fall with more data (3.3--4.2\%): the remaining errors are between attack types whose records the extraction cannot tell apart, the spoofed-source SYN flood and the SYN floods, SlowLoris by one and by several attackers, and host discovery and port scans (Supplementary Note~\ref{app:datasense}).

\emph{Confusions.} Fig.~\ref{fig:v13confusion} gives the row-normalised confusion matrix of the reference for the category task on the three datasets. Floods, Mirai and reconnaissance are recognised almost without error on all three (97--100\% of their test records), and the remaining confusions follow the mechanics of the attacks. On CICIoMT2024 the only substantial confusion is between spoofing and benign traffic (13\% of the spoofing test records predicted benign): ARP spoofing relays ordinary traffic, and its records differ from benign records mainly in the layer-2 binding checks. On CICIoT2023 the largest confusion is of brute force with DDoS (11\% of its test records) and with spoofing (7\%). CIC IIoT 2025 has the cleanest attack rows (every category's recall at least \VXIIIIIoTCatMinRecall\%), but 2.2\% of its benign test records are predicted as DoS; its attack-type confusions are given per class in Supplementary Note~\ref{app:datasense}.

\begin{figure*}[!t]\centering
\includegraphics[width=\textwidth]{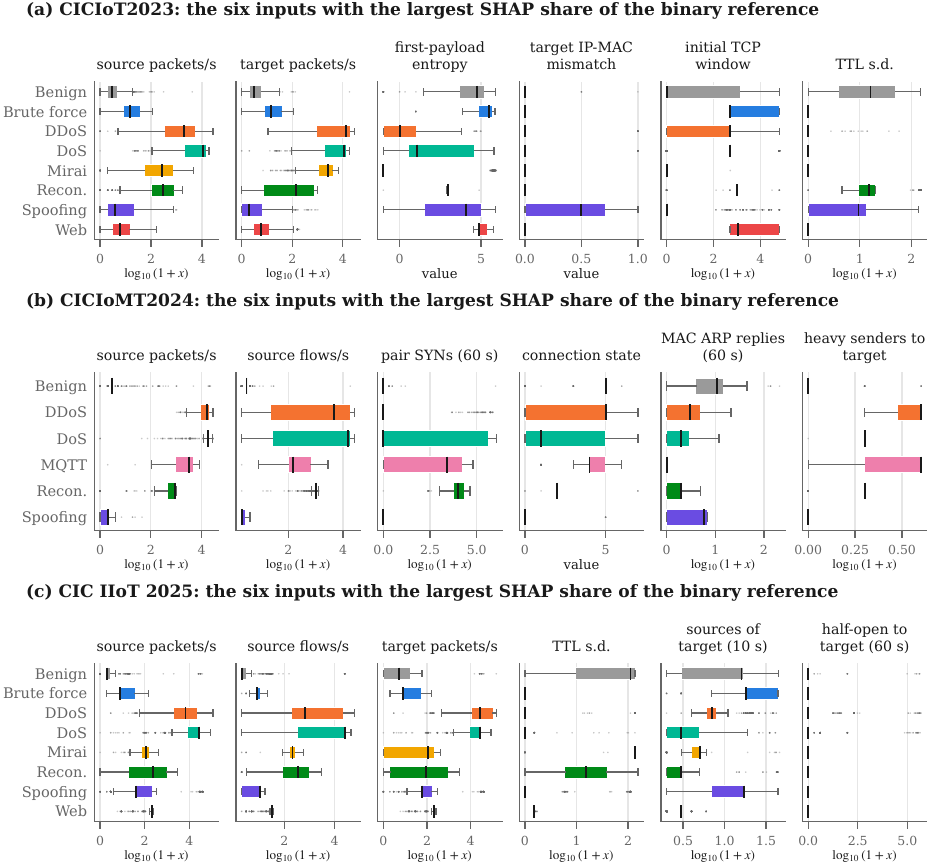}
\caption{The six inputs with the largest SHAP share of the binary reference on each dataset: distribution per category on balanced test samples of draw 0 (at most 600 records per category; box: quartiles, line: median, whiskers: 1.5 interquartile ranges, dots: records beyond them). Counts and rates on $\log_{10}(1+x)$.}\label{fig:v13pairplot}\label{fig:v13pairplotiot}
\end{figure*}

\emph{What the binary detector relies on.} Fig.~\ref{fig:v13pairplot} shows, per category, the six inputs with the largest SHAP share of the binary reference on each dataset (test records of draw 0, at most 600 per category). On CICIoMT2024 the source's packet rate alone nearly separates the two classes: 94\% of the plotted benign records send at most 30 packets per second and 97\% of the attack records more (medians 2 against 878--18,261 packets per second for the reconnaissance, MQTT and flood categories); the attack records below that rate are almost all spoofing (45 of 84) and reconnaissance (34), the categories for which the other inputs (ARP replies of the sender's MAC, connection state, SYNs of the pair) matter. On CIC IIoT 2025 the same rate separates the floods from benign traffic by two to three orders of magnitude, and the low-volume categories lie between the two; they are told apart partly by the spread of the TTL, which is high for the testbed's benign devices and near zero for every attack category except reconnaissance, and by the number of sources that reach the target within 10\,s, which is highest for brute force and spoofing. On CICIoT2023 the same rate leaves 37\% of the plotted attack records among the benign ones (92\% of the benign records send at most 30 packets per second): most web (464 of 589), spoofing (456 of 600) and brute-force records (391 of 600) send little traffic, so for them the separation has to come from the target's packet rate, the first payload's entropy, the IP--MAC mismatch of the target and the sender's TCP/IP stack (initial window, TTL variation).

\section{Shortcuts, robustness and independent label checks}\label{sec:robustness}
The analyses of this note use the reference model, the 202 reference inputs and the benchmark samples of the three datasets. Three sets of TCP/IP-stack features occur: the benchmark runs without the stack group leave out its nine features among the 202 inputs (Table~\ref{tab:v13catalogue}); the host-identity probe and the retrained models of the mimicry test leave out the six stack features that fingerprint the sending host (initial windows, header length, DF share, TTL spread and TTL deviation; five of them among the 202 inputs, so 197 remain); and the mimicry test copies the five of them that the sender sets.

\emph{The attacking machines can be recognised.} The attack label rests on the attacking machines' identity (Section~\ref{sec:methods}), so a model could learn \emph{who} sends rather than \emph{what} is sent. A host-identity probe trains the reference to tell the attacking machines' own benign traffic from the other hosts' benign traffic of the attack recordings, and tests it on the benign capture, where no attack runs (Table~\ref{tab:v13identity}). It separates the attacking machines with an AUC of 0.997 on CICIoT2023 and 0.999 on CICIoMT2024, also without the sender stack features and at the IP level; the six sender stack features alone reach 0.91 and 0.94. On CIC IIoT 2025 the AUC is lower, 0.90, and the stack features alone reach 0.83. The machines are distinguishable by what they do even when idle, so the release keeps their own traffic as a group of its own (\ft{attacker_background}) and T5 scores it.

\emph{What that does to a detector.} Trained without the attacking machines' own traffic (the T1 protocol), the binary reference flags 27\%, 28\% and 36\% of their own records of the attack recordings on CICIoT2023, CICIoMT2024 and CIC IIoT 2025 (Table~\ref{tab:v13identity}; on CICIoMT2024 between 8\% and 58\% over the draws). Of their records in the benign capture it flags 73\% on CICIoT2023, where they are 2.4\% of the benign capture, none of the 83 test records on CICIoMT2024, where they are 0.04\% (\ft{identity_attshare}), and 0.7\% on CIC IIoT 2025. Adding their benign-capture traffic to training as benign removes the second kind of false alarm but changes the first little (24\%, 9\% and 36\%); adding all of their own traffic as benign lowers both to at most 3.5\%. The cost in missed attacks is small: 0.16 percentage points on CICIoT2023 (0.26\% to 0.42\%), none on CICIoMT2024 and 0.02 points on CIC IIoT 2025, while the benign false-positive rate falls on CICIoT2023 (0.62\% to 0.46\%) and CICIoMT2024 (0.85\% to 0.08\%) and stays at 2.7\% on CIC IIoT 2025. Task T5 (Table~\ref{tab:v13t4t5}) measures the same effect on its own samples, which hold the attacker background of both kinds, so its rates differ from those of Table~\ref{tab:v13identity}.

\emph{DoS and DDoS.} The behavioural label separates DoS from DDoS by the number of attacking machines. The single threshold ``at least two heavy senders to the target in 10\,s'' (\ft{hh_dst_heavy_senders_10s} $\geq 2$) reproduces it for 99.3\% of the CICIoMT2024 DoS/DDoS test records but only for 88.3\% on CICIoT2023 and 89.9\% on CIC IIoT 2025; the reference reaches 99.8\% on all three (Table~\ref{tab:v13identity}). Without the heavy-hitter inputs, or at the IP level, the model keeps 99.0--99.6\% on CICIoT2023 and CIC IIoT 2025 but only 95.7--95.8\% on CICIoMT2024, so there a sensor without layer-2 visibility loses part of this distinction.

\emph{Test-time mimicry.} Table~\ref{tab:v13evasion} copies the five sender-side stack features of a random benign training record of the same protocol and service into every attack test record, which costs an attacker nothing, or the 30 features that an attacker controls in feature space (A1). On CICIoMT2024 the detections do not rest on the attacking machines' stack: detection is unchanged (99.97\%) with the stack mimicked and 99.63\% with the A1 features mimicked (draws 0--4). On CICIoT2023 they do, for two families: with the stack features copied from benign records, the reference detects 60\% of the brute-force and 56\% of the web-attack records instead of 100\% and 99.7\%, and a detector that has never seen the family detects 20\% and 24\% of them instead of 91\% and 81\% (draws 0--4). A detector retrained without the sender stack features is not affected (100\% and 99\%) and loses nothing on clean records, so on CICIoT2023 the stack gives a detection that an attacker can remove at no cost; studies of these two families should report results without it. On CIC IIoT 2025 no attack is recognised through the stack: with the stack mimicked, detection stays at 98.9--99.9\% in every category, and only an unseen spoofing attack falls, from 77\% to 38\% of its records. CICIoMT2024 spoofing, when held out of training, is detected in no draw, with or without mimicry.

\emph{Alerts per hour.} A false-positive rate per record says little to an operator. The operational view (Table~\ref{tab:v13fpr}) sets thresholds on held-out benign records of the training side, applies them to every benign test record weighted to the released population, and converts the rates into flagged records per hour of traffic. On all three datasets the false alarms fall mostly on the benign traffic of the attack recordings, and most of it near hosts under attack. At the threshold that flags 0.1\% of the calibration records, the reference raises no alert per hour on the idle CICIoT2023 network, about 8 on CICIoMT2024 and 14 on CIC IIoT 2025, against about 117, 400 and 1,800 per hour of attack-recording traffic, at 99.1\%, 99.97\% and 99.9\% detection. At 0.01\% the idle networks raise none; during attacks CICIoT2023 and CICIoMT2024 raise about 12 and 1 per hour at 96.5\% and 99.5\% detection, while CIC IIoT 2025 still raises about 1,400: its benign records near an attack resemble attack traffic. The idle benign capture is a small stratum (Table~\ref{tab:v13fpr}), so its rates are less precise than those of the attack recordings.

\begin{table*}[!t]\centering\scriptsize
\caption{Attacker identity (binary reference, 202 inputs, draws 0--4, mean $\pm$ s.d.). Top: false alarms and missed attacks on the T1 test sample, and the share flagged as attack of the attacking machines' own records of the benign capture, of their own (background) records of the attack recordings (a sample of at most 4,000 test records) and of the other hosts' benign-capture records, by what is added to training as benign. These samples differ from those of task T5 (Table~\ref{tab:v13t4t5}), which keeps the attacker background of both kinds in its own training and test samples, so the rates of the two tables differ. Middle: host-identity probe, the attacking machines against the other hosts on the non-attack traffic of the attack recordings, tested on the benign capture (ROC AUC; number of inputs). Sender stack features: the six TCP/IP-stack features that fingerprint the sending host (initial windows, header length, DF share, TTL spread and TTL deviation), five of them among the 202 inputs. Bottom: share of the DoS/DDoS test records whose DoS or DDoS name a single threshold or the reference model reproduces.}\label{tab:v13identity}
\setlength{\tabcolsep}{3pt}
\begin{tabular}{llccccc}\toprule
Dataset & Added to training as benign & FPR (\%) & Missed (\%) & \shortstack{Attackers,\\benign capture (\%)} & \shortstack{Attackers,\\attack recordings (\%)} & \shortstack{Other hosts,\\benign capture (\%)}\\\midrule
CICIoT2023 & nothing (T1 protocol) & 0.62$\pm$0.09 & 0.26$\pm$0.02 & 72.6$\pm$1.7 & 27.1$\pm$3.5 & 0.16$\pm$0.14\\
 & attackers' benign-capture records & 0.55$\pm$0.06 & 0.35$\pm$0.02 & 4.9$\pm$0.5 & 23.9$\pm$3.8 & 0.00$\pm$0.00\\
 & all attacker background & 0.46$\pm$0.05 & 0.42$\pm$0.02 & 3.5$\pm$0.1 & 2.8$\pm$0.1 & 0.16$\pm$0.23\\
\midrule
CICIoMT2024 & nothing (T1 protocol) & 0.85$\pm$0.28 & 0.03$\pm$0.00 & 0.0$\pm$0.0 & 28.3$\pm$26.5 & 0.03$\pm$0.04\\
 & attackers' benign-capture records & 0.47$\pm$0.25 & 0.03$\pm$0.00 & 0.0$\pm$0.0 & 9.3$\pm$1.2 & 0.03$\pm$0.04\\
 & all attacker background & 0.08$\pm$0.05 & 0.03$\pm$0.00 & 0.0$\pm$0.0 & 0.1$\pm$0.1 & 0.03$\pm$0.04\\
\midrule
CIC IIoT 2025 & nothing (T1 protocol) & 2.71$\pm$0.17 & 0.04$\pm$0.00 & 0.7$\pm$0.2 & 35.7$\pm$1.7 & 0.02$\pm$0.05\\
 & attackers' benign-capture records & 2.71$\pm$0.17 & 0.04$\pm$0.00 & 0.0$\pm$0.0 & 36.4$\pm$1.9 & 0.05$\pm$0.11\\
 & all attacker background & 2.69$\pm$0.18 & 0.06$\pm$0.00 & 0.0$\pm$0.0 & 0.2$\pm$0.1 & 0.05$\pm$0.11\\
\midrule
 & Host-identity probe, inputs & \multicolumn{5}{c}{ROC AUC: CICIoT2023 / CICIoMT2024 / CIC IIoT 2025}\\\midrule
 & all reference inputs (202) & \multicolumn{5}{c}{0.997$\pm$0.001 / 0.999$\pm$0.000 / 0.903$\pm$0.002}\\
 & without the six sender stack features (197) & \multicolumn{5}{c}{0.998$\pm$0.001 / 0.999$\pm$0.000 / 0.903$\pm$0.002}\\
 & IP level (178; CIC IIoT 2025: 188) & \multicolumn{5}{c}{0.995$\pm$0.001 / 0.999$\pm$0.000 / 0.904$\pm$0.002}\\
 & the six sender stack features only & \multicolumn{5}{c}{0.915$\pm$0.008 / 0.941$\pm$0.000 / 0.829$\pm$0.006}\\
\midrule
 & DoS/DDoS name reproduced by & \multicolumn{5}{c}{accuracy (\%): CICIoT2023 / CICIoMT2024 / CIC IIoT 2025}\\\midrule
 & \ft{hh_dst_heavy_senders_10s} $\geq 2$ & \multicolumn{5}{c}{88.3 / 99.3 / 89.9}\\
 & reference model & \multicolumn{5}{c}{99.8 / 99.8 / 99.8}\\
 & model without the heavy-hitter inputs & \multicolumn{5}{c}{99.1 / 95.8 / 99.6}\\
 & model, IP level & \multicolumn{5}{c}{99.0 / 95.7 / 99.6}\\
\bottomrule\end{tabular}\end{table*}

\begin{table*}[!t]\centering\scriptsize
\caption{Test-time mimicry of the attacking machines (binary reference): detection (\%) per attack category of the T1 test records, clean and with the sender-side stack features (or the A1 features, which an attacker controls at no cost) of every attack record copied from a random benign training record of the same protocol and service; models retrained without the six sender stack features or on the V and I tiers only; last rows of each dataset: a category left out of training (T2), clean and with the stack mimicked. Benign FPR (\%) of the same model. Mean over draws 0--4. --: category absent from the dataset.}\label{tab:v13evasion}
\setlength{\tabcolsep}{2.5pt}
\begin{tabular}{llccccccccc}\toprule
Dataset & Model and test records & FPR & BruteForce & DDoS & DoS & Mirai & MQTT & Recon & Spoofing & Web\\\midrule
CICIoT2023 & T1, clean & 0.62 & 100.0 & 100.0 & 100.0 & 99.9 & -- & 99.5 & 96.8 & 99.7\\
 & T1, stack mimicked & 0.62 & 60.2 & 99.7 & 99.8 & 99.7 & -- & 98.6 & 96.2 & 56.4\\
 & T1, A1 features mimicked & 0.62 & 58.9 & 99.2 & 99.7 & 97.2 & -- & 98.1 & 94.4 & 53.0\\
 & T1 without stack, clean & 0.65 & 100.0 & 99.9 & 100.0 & 99.9 & -- & 99.4 & 96.9 & 99.4\\
 & T1 without stack, A1 mimicked & 0.65 & 100.0 & 99.7 & 99.9 & 98.7 & -- & 99.3 & 95.5 & 98.1\\
 & T1, V and I tiers only, clean & 1.61 & 99.4 & 99.5 & 99.8 & 99.9 & -- & 98.2 & 93.2 & 99.3\\
 & T2, BruteForce unseen, clean & 0.59 & 91.1 &  &  &  & -- &  &  & \\
 & T2, BruteForce unseen, stack mimicked & 0.59 & 20.3 &  &  &  & -- &  &  & \\
 & T2, Web unseen, clean & 0.62 &  &  &  &  & -- &  &  & 80.7\\
 & T2, Web unseen, stack mimicked & 0.62 &  &  &  &  & -- &  &  & 24.3\\
 & T2, Recon unseen, clean & 0.52 &  &  &  &  & -- & 76.8 &  & \\
 & T2, Recon unseen, stack mimicked & 0.52 &  &  &  &  & -- & 78.7 &  & \\
 & T2, Spoofing unseen, clean & 0.35 &  &  &  &  & -- &  & 11.8 & \\
 & T2, Spoofing unseen, stack mimicked & 0.35 &  &  &  &  & -- &  & 10.9 & \\
\midrule
CICIoMT2024 & T1, clean & 0.85 & -- & 100.0 & 100.0 & -- & 100.0 & 100.0 & 83.5 & --\\
 & T1, stack mimicked & 0.85 & -- & 100.0 & 100.0 & -- & 100.0 & 100.0 & 83.5 & --\\
 & T1, A1 features mimicked & 0.85 & -- & 99.1 & 99.7 & -- & 100.0 & 100.0 & 84.3 & --\\
 & T1 without stack, clean & 0.82 & -- & 100.0 & 100.0 & -- & 100.0 & 100.0 & 83.5 & --\\
 & T1 without stack, A1 mimicked & 0.82 & -- & 98.8 & 99.3 & -- & 100.0 & 100.0 & 84.3 & --\\
 & T1, V and I tiers only, clean & 1.30 & -- & 66.0 & 91.1 & -- & 99.9 & 99.9 & 82.2 & --\\
 & T2, Recon unseen, clean & 0.21 & -- &  &  & -- &  & 99.5 &  & --\\
 & T2, Recon unseen, stack mimicked & 0.21 & -- &  &  & -- &  & 99.5 &  & --\\
 & T2, Spoofing unseen, clean & 0.02 & -- &  &  & -- &  &  & 0.0 & --\\
 & T2, Spoofing unseen, stack mimicked & 0.02 & -- &  &  & -- &  &  & 0.0 & --\\
\midrule
CIC IIoT 2025 & T1, clean & 2.71 & 100.0 & 100.0 & 100.0 & 99.7 & -- & 99.5 & 99.9 & 100.0\\
 & T1, stack mimicked & 2.71 & 99.7 & 99.8 & 99.9 & 98.9 & -- & 99.5 & 99.7 & 99.8\\
 & T1, A1 features mimicked & 2.71 & 99.6 & 99.8 & 99.9 & 98.7 & -- & 99.4 & 99.8 & 99.8\\
 & T1 without stack, clean & 2.73 & 100.0 & 100.0 & 100.0 & 99.7 & -- & 99.4 & 99.9 & 100.0\\
 & T1 without stack, A1 mimicked & 2.73 & 100.0 & 100.0 & 100.0 & 99.4 & -- & 99.4 & 99.9 & 99.9\\
 & T1, V and I tiers only, clean & 2.13 & 100.0 & 99.3 & 97.4 & 99.6 & -- & 92.7 & 99.1 & 99.9\\
 & T2, BruteForce unseen, clean & 2.73 & 100.0 &  &  &  & -- &  &  & \\
 & T2, BruteForce unseen, stack mimicked & 2.73 & 99.5 &  &  &  & -- &  &  & \\
 & T2, Web unseen, clean & 2.71 &  &  &  &  & -- &  &  & 99.9\\
 & T2, Web unseen, stack mimicked & 2.71 &  &  &  &  & -- &  &  & 99.8\\
 & T2, Recon unseen, clean & 2.65 &  &  &  &  & -- & 74.1 &  & \\
 & T2, Recon unseen, stack mimicked & 2.65 &  &  &  &  & -- & 74.1 &  & \\
 & T2, Spoofing unseen, clean & 2.73 &  &  &  &  & -- &  & 77.3 & \\
 & T2, Spoofing unseen, stack mimicked & 2.73 &  &  &  &  & -- &  & 38.0 & \\
\bottomrule\end{tabular}\end{table*}

\emph{Mechanism evidence per record.} The label rules use the attacking machines' identity, profiles and volume, not the packet-level signs of an attack (payload tokens, TCP-flag patterns, fragmentation, ARP and DNS consistency, MQTT message types). These signs are released as features, so they give evidence that does not rest on the labelling assumptions: Table~\ref{tab:v13labelevidence} counts, per attack capture or type, the attack records that show the documented mechanism of their attack in their own packets. In the median unit the mechanism is visible in 90\% (CICIoT2023), 97\% (CICIoMT2024) and 95\% (CIC IIoT 2025) of the attack records, and its base rate in the benign capture is low for most mechanisms. A few classes show their mechanism in few records: on CICIoT2023 the DNS-spoofing capture (2.4\%), the small web-attack captures (4--15\%) and the HTTP and SlowLoris floods (18--37\%); on CICIoMT2024 the malformed-MQTT capture (0.1\%), ARP spoofing (19.7\%) and the MQTT DDoS floods (34--42\%). These cases were not resolved packet by packet, as they were for CIC IIoT 2025 (Supplementary Note~\ref{app:datasense}): a low share can mean that the test is too narrow for the attack as recorded (in CIC IIoT 2025, of the four such classes whose packets were read, three are labelled correctly and their tests were too narrow) or that records labelled through the attacking machine's identity carry none of the attack's signs. For these classes the label rests mainly on the attacking machine's identity and the rules of its capture, so a study of them should check the rule behind each record (\ft{label_rule}) and may prefer the records with mechanism evidence. Where the benign capture shows the same sign often (MQTT publishing, host fan-out of the network's own discovery traffic), the mechanism supports the label but is not specific evidence.

\begin{table*}[!t]\centering\scriptsize
\caption{Independent label checks on the three datasets (all released records): share of the attack-labelled records of a unit that show the documented mechanism of its attack in their own packets (a predicate on released features that the label rules do not use), and the mechanism's base rate in the benign capture, which is recorded without an attack. Units: the attack captures of CICIoT2023 and CICIoMT2024 and the attack types of CIC IIoT 2025 (recordings against different ports summed). Per dataset: the median share and the units above half, then the six units with the lowest share; per unit and mechanism in \ft{label_evidence_<ds>.csv}. A low share means that the mechanism test is too narrow for the attack as recorded, or that the label rests on the attacking machine's identity alone; Section~\ref{sec:labelchecks} and Supplementary Note~\ref{sec:robustness} discuss the cases.}\label{tab:v13labelevidence}
\setlength{\tabcolsep}{3pt}
\begin{tabular}{lllrrr}\toprule
Dataset & Unit & Mechanism & Attack records & Share & Benign capture\\\midrule
CICIoT2023 & \multicolumn{2}{l}{33 attack captures: median 90\%, 26 above half} & & & \\
 & DNS\_Spoofing & DNS inconsistency & 37,892 & 2.4\% & 3.5\%\\
 & Uploading\_Attack & HTTP POST & 97 & 4.1\% & 0.0\%\\
 & CommandInjection & shell tokens & 359 & 12.8\% & 0.8\%\\
 & XSS & script tokens & 157 & 15.3\% & 0.0\%\\
 & DDoS-HTTP\_Flood & web request & 46,766 & 18.1\% & 14.5\%\\
 & DDoS-SlowLoris & incomplete HTTP request & 392,526 & 24.5\% & 0.0\%\\
\midrule
CICIoMT2024 & \multicolumn{2}{l}{18 attack captures: median 97\%, 14 above half} & & & \\
 & MQTT-Malformed\_Data & malformed MQTT & 743 & 0.1\% & 0.0\%\\
 & ARP\_Spoofing & ARP/MAC inconsistency & 4,239 & 19.7\% & 4.2\%\\
 & MQTT-DDoS-Publish\_Flood & MQTT PUBLISH & 5,053 & 34.3\% & 77.5\%\\
 & MQTT-DDoS-Connect\_Flood & MQTT CONNECT & 5,358 & 42.4\% & 0.0\%\\
 & MQTT-DoS-Connect\_Flood & MQTT CONNECT & 4,183 & 51.4\% & 0.0\%\\
 & DDoS-SYN & SYN without handshake & 27,041 & 78.4\% & 0.0\%\\
\midrule
CIC IIoT 2025 & \multicolumn{2}{l}{46 attack types: median 95\%, 42 above half} & & & \\
 & DOS-SYNONYMOUSIP-FLOOD & SYN without handshake & 57,329 & 35.7\% & 0.0\%\\
 & RECON-HOST-DISCOVERY & host fan-out or ARP/ICMP probe & 34,124 & 37.6\% & 24.3\%\\
 & DOS-SLOWLORIS & incomplete HTTP request & 7,782 & 45.6\% & 0.0\%\\
 & DDOS-HTTP-FLOOD & web request & 57,731 & 46.4\% & 4.1\%\\
 & DDOS-MQTT-PUBLISH-FLOOD & MQTT PUBLISH & 28,768 & 54.5\% & 37.7\%\\
 & DDOS-SLOWLORIS & incomplete HTTP request & 24,286 & 58.0\% & 0.0\%\\
\bottomrule\end{tabular}\end{table*}

\emph{Independent label checks.} Suricata 7 with the Emerging Threats Open rules, run on one packet segment of every capture, raised attack-category alerts on 68 CICIoMT2024 connections; all 68 are labelled attack in the release, and no connection labelled benign or attacker background raised one (the policy and information rules, which fire on ordinary device traffic, are counted separately). On CICIoT2023, 198 connections with attack-category alerts are labelled attack and 194 labelled benign; 153 of the latter carry only signatures that also fire in the benign capture, where no attack runs (UPnP and SSDP chatter of the devices, web servers answering 403), so they more likely describe the devices than missed attacks. The remaining 41, in eleven attack captures, are almost all probes of an HTTP monitoring tool (HTTPing) and the 403 replies to them, sent by a host that is not in the inventory of attacking machines; whether they belong to the attack scenario cannot be decided from the captures, so the rules leave them benign and they are listed in \ft{suricata_labels_ciciot2023.csv} for inspection. These comparisons are triangulation, not estimates of the labels' precision or recall: no record-by-record manual audit was made, and the alerts cover one packet segment per capture. The on-wire profile of every attack class finds one systematic case of attack-caused traffic labelled benign: in the UDP floods, 0.7--0.9\% of the benign records are ICMP errors quoting UDP, against 0.01\% in the benign capture---port-unreachable replies of the targets to the flood. They answer attack packets but are not sent by an attacking machine; the extractor counts them (\ft{attack_response_udp}) and leaves their label benign by design, so a study that wants them as attack traffic can relabel them from that column. In CICIoT2023 the UDP floods show no such excess (0.6--1.7\% against 1.2\% in the benign capture). On CIC IIoT 2025, \VXIIIIIoTSuriAttackLabelled{} of the \VXIIIIIoTSuriAttackConns{} connections with an attack-category signature are released as attack traffic and \VXIIIIIoTSuriBenign{} as benign, all of them a UPnP rule that fires on the devices' own announcements also in the benign capture; the other alerted connections were sampled out by the flood cap, not mislabelled (Supplementary Note~\ref{app:datasense}).

\emph{Sensitivity to the label rules.} Table~\ref{tab:v13labelsens} recomputes the labels of the evaluation pools with one label rule switched off at a time, or with another convention for the attacker background and for DoS versus DDoS, and retrains the reference on each (draws 0--2). On CICIoMT2024 only two rules besides the attacker's own traffic label any record of the pools: responses (rule~5, one record) and relayed traffic and ARP poisoning (rule~7, 912 records, 38\% of the ARP-spoofing records). Without rule~7 the remaining spoofing records are easier and macro F1 rises to 0.971, but the same model scored on the released test labels falls to 0.917, because it no longer recognises relayed traffic as spoofing. Labelling the attacker background as attack changes 21,000 records of the pools and lowers macro F1 by 0.053 on its own labels, since background records that resemble benign traffic become attack classes; scored on the released test labels the model reaches 0.963 against 0.949. Deciding DoS versus DDoS within 1\,s or with at least three attackers moves macro F1 by $+0.012$ and $-0.006$ on the variant's labels and by at most 0.004 on the released ones. On CICIoT2023 five rules besides the attacker's own traffic label records of the pools. Switching off profile promotion (rule~2, 4,952 records), the volume rule (rule~3, 6,290) or the record-level mechanisms (rule~4, 151) moves macro F1 on the released test labels by at most 0.002; responses (rule~5) change 18 records and are not refitted. Without rule~7 (19,673 records, the relayed traffic and ARP poisoning of the spoofing captures) macro F1 falls from 0.880 to 0.858 on its own labels and to 0.837 on the released ones. Labelling the attacker background as attack (21,000 records) gives 0.870 on its own labels and 0.885 on the released ones. The DoS/DDoS conventions change 18,430 (within 1\,s) and 19,121 records (three attackers) and lower macro F1 to 0.854 and 0.853 on their own labels and to 0.834 and 0.833 on the released ones. The second-pass rules therefore change the scores little; what moves them is the treatment of the spoofing captures and, on CICIoT2023, the DoS/DDoS convention, by about 0.03 on its own labels, so fine-grained scores are comparable only under the same convention. On CIC IIoT 2025, switching off profile promotion, the volume rule or rule~7 moves macro F1 on the variant's own labels by at most 0.003, but scored on the released labels the model trained without rule~7 falls from 0.966 to 0.927; without the Mirai-bot rule (34,164 records) it falls to 0.951 (0.894 on the released labels), and counting the attacker background as attack lowers it to 0.871. Its DoS/DDoS convention changes few records (3,356 within 1\,s, 1,894 with three attackers) and does not lower the score.

\begin{table*}[!t]\centering\scriptsize
\caption{Label sensitivity (fine-grained task of the reference, main inputs, mean of draws 0--2): the labels of the evaluation pools recomputed with one label rule switched off (its records become benign, or attacker background when an attacking machine is involved) or with another attacker background or DoS/DDoS convention, and the model retrained on each. Changed: records of the training and test pools whose label differs from the released one or that enter or leave the benchmark (attacker background); macro F1 on the variant's test labels (difference to the released labels) and on the released test labels; benign false-positive rate and missed attacks of the same predictions. A rule that changes fewer than 20 records of the pools is not refitted.}\label{tab:v13labelsens}
\setlength{\tabcolsep}{3pt}
\begin{tabular}{llccccc}\toprule
Dataset & Labels & Changed & Macro F1 & F1, released test & Benign FPR & Missed\\\midrule
CICIoT2023 & Released labels & 0 & 0.880 (+0.000) & 0.880 & 0.55\% & 0.39\%\\
 & Rule 2 off (profile promotion) & 4,952 & 0.881 (+0.001) & 0.881 & 0.57\% & 0.44\%\\
 & Rule 3 off (volume) & 6,290 & 0.895 (+0.015) & 0.878 & 0.52\% & 0.41\%\\
 & Rule 4 off (record-level mechanisms) & 151 & 0.880 (+0.000) & 0.880 & 0.53\% & 0.39\%\\
 & Rule 5 off (responses) & 18 & --- & --- & --- & ---\\
 & Rule 7 off (relayed traffic / poisoning) & 19,673 & 0.858 (-0.022) & 0.837 & 0.56\% & 0.33\%\\
 & Attacker background as attack & 21,000 & 0.870 (-0.010) & 0.885 & 0.81\% & 0.66\%\\
 & DoS/DDoS within 1\,s & 18,430 & 0.854 (-0.026) & 0.834 & 0.54\% & 0.38\%\\
 & DDoS: $\geq$3 attackers in 10\,s & 19,121 & 0.853 (-0.027) & 0.833 & 0.55\% & 0.37\%\\
\midrule
CICIoMT2024 & Released labels & 0 & 0.949 (+0.000) & 0.949 & 0.60\% & 0.03\%\\
 & Rule 5 off (responses) & 1 & --- & --- & --- & ---\\
 & Rule 7 off (relayed traffic / poisoning) & 912 & 0.971 (+0.022) & 0.917 & 0.31\% & 0.01\%\\
 & Attacker background as attack & 21,000 & 0.896 (-0.053) & 0.963 & 1.15\% & 0.16\%\\
 & DoS/DDoS within 1\,s & 2,376 & 0.961 (+0.012) & 0.945 & 0.61\% & 0.03\%\\
 & DDoS: $\geq$3 attackers in 10\,s & 7,176 & 0.943 (-0.006) & 0.949 & 0.64\% & 0.03\%\\
\midrule
CIC IIoT 2025 & Released labels & 0 & 0.966 (+0.000) & 0.966 & 4.12\% & 0.40\%\\
 & Rule 2 off (profile promotion) & 41 & 0.966 (+0.000) & 0.966 & 4.14\% & 0.41\%\\
 & Rule 3 off (volume) & 540 & 0.966 (-0.000) & 0.966 & 4.12\% & 0.39\%\\
 & Rule 5 off (responses) & 712 & 0.958 (-0.008) & 0.958 & 4.23\% & 0.11\%\\
 & Rule 7 off (relayed traffic / poisoning) & 3,587 & 0.963 (-0.003) & 0.927 & 4.19\% & 0.25\%\\
 & Rule 9 off (Mirai bots) & 34,164 & 0.951 (-0.014) & 0.894 & 3.99\% & 0.09\%\\
 & Attacker background as attack & 20,319 & 0.871 (-0.095) & 0.959 & 5.37\% & 0.55\%\\
 & DoS/DDoS within 1\,s & 3,356 & 0.973 (+0.008) & 0.969 & 2.71\% & 0.42\%\\
 & DDoS: $\geq$3 attackers in 10\,s & 1,894 & 0.964 (-0.002) & 0.968 & 2.71\% & 0.36\%\\
\bottomrule\end{tabular}\end{table*}

\emph{A class-stratified split.} For a few classes of single-file captures the released time blocks leave very few test records: 46 ARP-spoofing and 14 vulnerability-scan records in CICIoMT2024. Table~\ref{tab:v13split2} replaces the blocks of the single-file captures by a split per label, the first 70\% of a label's records in time for training and the last 25\% for testing. ARP spoofing then has 600 test records and its F1 rises from 0.52 to 0.85. The vulnerability scan goes the other way: its last quarter is not recognised at all (F1 0.00 on 91 records, against 0.89 on 14), so the late part of that scan differs from its early part. Over all classes the fine-grained macro F1 falls from 0.949 to 0.916 and the missed attacks rise from 0.03\% to 0.48\%, while the category score rises from 0.925 to 0.970 because spoofing is no longer scored on 46 records. On CICIoT2023 the released split leaves the ping sweep without test records (1,287 training records) and the vulnerability scan with 627; the secondary split gives the ping sweep 322 test records, on which it reaches an F1 of 0.70, while the vulnerability scan falls from 0.39 to 0.15 on 3,907 test records, the same pattern as in CICIoMT2024. Over all classes the fine-grained macro F1 falls from 0.880 to 0.866 and the missed attacks rise from 0.26\% to 1.38\%. The class-stratified split is therefore a check for these classes, not a replacement for the released split: it gives every class test records, but it also shows that the vulnerability scans of CICIoT2023 and CICIoMT2024 change during their own recordings. CIC IIoT 2025 has no stranded class, and the stratified split barely moves its fine-grained and category scores (0.966 to 0.971, 0.991 to 0.993), but it trades errors of the binary task: benign false positives fall from 2.72\% to 0.31\% while missed attacks rise from 0.03\% to 0.33\%.

\begin{table*}[!t]\centering\scriptsize
\caption{Secondary, class-stratified split of the single-file captures (reference, main inputs, mean of draws 0--2): within every single-file capture the records of each label are ordered in time and the first 70\% train, the last 25\% test (a 5\% gap between them); multi-piece captures keep the released split. Fine-grained macro F1 over all classes and over the frozen classes with at least 100 test records, category macro F1, binary missed attacks and benign false-positive rate, and the F1 of the classes that the released split strands on one side (training / test records in the pools). Samples are drawn with one random key per record, so the released-split row differs slightly from Table~\ref{tab:v13benchmark}.}\label{tab:v13split2}
\setlength{\tabcolsep}{3pt}
\begin{tabular}{llccccc>{\raggedright\arraybackslash}p{5.2cm}}\toprule
Dataset & Split & Fine F1 & F1$_{100}$ & Cat.\ F1 & Missed & Benign FPR & Stranded classes: F1 (train/test)\\\midrule
CICIoT2023 & released & 0.880 & 0.910 & 0.975 & 0.26\% & 0.62\% & RECON-PINGSWEEP: --- (1,287/0); VULNERABILITYSCAN: 0.39 (15,000/627)\\
 & secondary & 0.866 & 0.891 & 0.961 & 1.38\% & 0.66\% & RECON-PINGSWEEP: 0.70 (901/322); VULNERABILITYSCAN: 0.15 (10,939/3,907)\\
\midrule
CICIoMT2024 & released & 0.949 & 0.979 & 0.925 & 0.03\% & 1.02\% & ARP Spoofing: 0.52 (2,352/46); Recon-VulScan: 0.89 (348/14)\\
 & secondary & 0.916 & 0.977 & 0.970 & 0.48\% & 1.03\% & ARP Spoofing: 0.85 (1,679/600); Recon-VulScan: 0.00 (253/91)\\
\midrule
CIC IIoT 2025 & released & 0.966 & 0.966 & 0.991 & 0.03\% & 2.72\% & none\\
 & secondary & 0.971 & 0.971 & 0.993 & 0.33\% & 0.31\% & none\\
\bottomrule\end{tabular}\end{table*}

\section{Combining the three datasets}\label{sec:merged}
The three datasets come from one extractor and have the same columns, so their records can be concatenated. CIC IIoT 2025 recordings are one minute long and almost none of its records has 60\,s of history, so every analysis of this note uses the 180 inputs without history-dependent features and the pools of all records, for all three datasets; labels are compared at the category level (BENIGN, DDoS, DoS, Recon and Spoofing in all three; Mirai, Web and BruteForce in CICIoT2023 and CIC IIoT 2025; MQTT in CICIoMT2024 only), and the attacking machines' own traffic is left out (draws 0--2). These experiments use each dataset's own categories (with MQTT and Mirai as categories), while the combined dataset groups attacks by mechanism (Section~\ref{sec:combined}).

\emph{Transfer.} Table~\ref{tab:mergetransfer} trains the reference on one dataset and tests it on another, on the categories the two share. The floods mostly transfer: DoS records of another testbed are missed in at most 1.6\% of cases and DDoS records in at most 1.4\%, except the CICIoT2023 DDoS records for a detector trained on CICIoMT2024 (11\%). What does not transfer is the benign traffic. A detector trained on one testbed flags \MergeXferFPRMin--\MergeXferFPRMax\% of the benign records of another as attacks, against 1.2\% or less on its own; the category scores fall accordingly. Spoofing transfers worst (18--99\% of its records missed on another testbed), and reconnaissance (up to 10\%) and Mirai (10--16\%) less well than the floods. A detector of these records learns the benign profile of its testbed, so a detector meant for several networks needs benign traffic of each.

\begin{table}[!t]\centering\scriptsize
\caption{Transfer between the three datasets (T3): reference XGBoost on the 180 inputs without history-dependent features, trained on one dataset and tested on another, on the categories the two share; binary task (attacks missed and benign false-positive rate, \%) and category task (macro F1 over the shared categories), mean over draws 0--2. Bold: the same dataset.}\label{tab:mergetransfer}
\setlength{\tabcolsep}{3pt}
\begin{tabular}{llccc}\toprule
Trained on & Tested on & Missed (\%) & Benign FPR (\%) & Category F1\\\midrule
CICIoT2023 & CICIoT2023 & \textbf{2.05} & \textbf{1.17} & \textbf{0.919}\\
 & CICIoMT2024 & 0.57 & 55.51 & 0.801\\
 & CIC IIoT 2025 & 1.02 & 19.63 & 0.541\\
\midrule
CICIoMT2024 & CICIoT2023 & 12.02 & 3.89 & 0.650\\
 & CICIoMT2024 & \textbf{0.08} & \textbf{0.85} & \textbf{0.886}\\
 & CIC IIoT 2025 & 1.11 & 26.61 & 0.602\\
\midrule
CIC IIoT 2025 & CICIoT2023 & 5.95 & 6.41 & 0.615\\
 & CICIoMT2024 & 0.25 & 74.20 & 0.759\\
 & CIC IIoT 2025 & \textbf{0.06} & \textbf{0.28} & \textbf{0.993}\\
\bottomrule\end{tabular}\end{table}

\emph{One detector for three networks.} Table~\ref{tab:mergemerged} trains the reference on the three training samples together and scores it on each dataset's own test sample. It loses almost nothing against the detector trained on that dataset alone: the category scores differ by at most 0.013, the missed attacks by about 0.2 percentage points at most, and on CICIoMT2024 the merged detector raises fewer false alarms (0.26\% against 0.85\% of benign records), because it has seen more kinds of benign traffic. A detector meant for several networks can therefore be trained on all of them together; what it cannot do is generalise to a network whose benign traffic it has not seen (Table~\ref{tab:mergetransfer}).

\begin{table}[!t]\centering\scriptsize
\caption{One detector for the three networks (180 inputs, draws 0--2): the reference trained on one dataset (alone) or on the three training samples together (merged), scored on the dataset's own test sample. Category macro F1 over the dataset's categories; binary task: attacks missed and benign false-positive rate (\%), alone / merged.}\label{tab:mergemerged}
\setlength{\tabcolsep}{3pt}
\begin{tabular}{lcccc}\toprule
Test set & F1 alone & F1 merged & Missed (\%) & Benign FPR (\%)\\\midrule
CICIoT2023 & 0.919 & 0.920 & 2.05 / 2.26 & 1.17 / 0.86\\
CICIoMT2024 & 0.886 & 0.874 & 0.08 / 0.07 & 0.85 / 0.26\\
CIC IIoT 2025 & 0.993 & 0.990 & 0.06 / 0.09 & 0.28 / 0.29\\
\bottomrule\end{tabular}\end{table}

\emph{The networks can be told apart.} A classifier trained on equal numbers of benign records of the three datasets tells which network a benign record of the test blocks comes from with a balanced accuracy of \MergeTestbedBA\% (chance 33\%), mainly through \MergeTestbedTop. These describe the devices of each testbed (their TCP/IP stacks, MQTT telemetry, fan-out), not the attacks. In merged data a model can therefore learn which network a record comes from; a study of a merged detector should report its scores per dataset, as Table~\ref{tab:mergemerged} does, and check that no class occurs in one network only when a category is compared across networks (MQTT occurs only in CICIoMT2024, Mirai, web and brute-force attacks not in it).

\emph{An attack the target has not seen.} Table~\ref{tab:mergeunseen} removes one attack category from a dataset's training data and asks whether the other datasets, which contain it, teach a detector to recognise it in the target's test data. They often do: reconnaissance of CICIoT2023 is detected in 97\% of its records instead of 75\%, brute force of CICIoT2023 in 94\% instead of 71\%, DDoS of CIC IIoT 2025 in 90\% instead of 62\%, and spoofing of CICIoMT2024 in 25\% instead of none; the merged detector also raises fewer false alarms on CICIoT2023 and CICIoMT2024. But it does not always help: spoofing of CIC IIoT 2025 (its MITM attacks) is detected less often with the other datasets (39\% against 77\%), and so are the web attacks of CICIoT2023 (72\% against 83\%), because a category holds different attacks on different testbeds: the spoofing of CIC IIoT 2025 includes impersonation and IP spoofing, which the other testbeds did not record, and the web attacks of CICIoT2023 and CIC IIoT 2025 share only SQL injection, command injection and XSS. Attacks with the same name are compared directly in the combined dataset (Section~\ref{sec:combined}). Combining datasets is a way to cover attacks a network has not recorded, but each such gain should be checked per category.

\begin{table}[!t]\centering\scriptsize
\caption{An attack category the target dataset has not seen in training (binary task, 180 inputs, draws 0--2): share of its test records detected by the detector trained on the target alone without that category, and by the detector that also has the other datasets' training samples (which contain it); benign false-positive rate (\%), target only / merged.}\label{tab:mergeunseen}
\setlength{\tabcolsep}{3pt}
\begin{tabular}{llccc}\toprule
Target & Held out & Target only (\%) & Merged (\%) & Benign FPR (\%)\\\midrule
CICIoT2023 & BruteForce & 70.8 & 94.1 & 1.15 / 0.88\\
 & DDoS & 96.9 & 99.5 & 1.21 / 0.81\\
 & DoS & 99.9 & 99.9 & 1.21 / 0.90\\
 & Mirai & 95.9 & 98.8 & 1.20 / 0.84\\
 & Recon & 74.6 & 97.3 & 1.11 / 0.86\\
 & Spoofing & 12.1 & 13.5 & 0.21 / 0.21\\
 & Web & 82.9 & 71.9 & 1.13 / 0.86\\
\midrule
CICIoMT2024 & DDoS & 100.0 & 99.9 & 0.72 / 0.27\\
 & DoS & 100.0 & 100.0 & 0.70 / 0.26\\
 & Recon & 99.2 & 99.9 & 0.76 / 0.26\\
 & Spoofing & 0.0 & 24.6 & 0.09 / 0.17\\
\midrule
CIC IIoT 2025 & BruteForce & 100.0 & 99.0 & 0.33 / 0.28\\
 & DDoS & 62.3 & 90.4 & 0.30 / 0.29\\
 & DoS & 99.5 & 99.8 & 0.36 / 0.29\\
 & Mirai & 27.2 & 25.4 & 0.12 / 0.16\\
 & Recon & 75.5 & 88.6 & 0.23 / 0.31\\
 & Spoofing & 76.9 & 39.1 & 0.29 / 0.29\\
 & Web & 99.9 & 99.8 & 0.32 / 0.26\\
\bottomrule\end{tabular}\end{table}

\emph{A network with few records of its own.} Table~\ref{tab:mergefew} cuts the target's training data to $n$ records per class and trains with or without the full training data of the other two datasets. The other datasets help most when the target has least: with 100 records per class, CICIoMT2024 misses 0.12\% of the attacks instead of 0.62\%, the false-positive rate of CICIoT2023 falls from 4.3\% to 1.4\%, and the category score of CIC IIoT 2025 rises from 0.904 to 0.947. The help has a price that depends on the network: on CIC IIoT 2025 the benign false-positive rate rises (from 1.1\% to 5.6\% at 100 records per class, and from 0.3\% to 1.1\% at 2,000), on CICIoT2023 slightly more attacks are missed, and on CICIoMT2024 the category score falls once the target has 500 records per class or more (0.879 to 0.856 at 500). Other networks' data are therefore a remedy for a network with very few records of its own, not a free improvement; the trade-off should be measured on the target.

\begin{table}[!t]\centering\scriptsize
\caption{Few training records of the target (category task, 180 inputs, draws 0--2): the target's training sample cut to $n$ records per class (benign $3n$), trained alone / with the full training samples of the other two datasets, scored on the target's test sample: category macro F1, attacks missed and benign false-positive rate (\%).}\label{tab:mergefew}
\setlength{\tabcolsep}{3pt}
\begin{tabular}{lrccc}\toprule
Target & $n$ & Macro F1 & Missed (\%) & Benign FPR (\%)\\\midrule
CICIoT2023 & 100 & 0.845 / 0.852 & 3.55 / 4.92 & 4.30 / 1.44\\
 & 500 & 0.882 / 0.893 & 3.16 / 3.63 & 2.18 / 1.62\\
 & 2,000 & 0.905 / 0.907 & 2.93 / 3.10 & 1.47 / 1.25\\
\midrule
CICIoMT2024 & 100 & 0.831 / 0.846 & 0.62 / 0.12 & 2.53 / 2.20\\
 & 500 & 0.879 / 0.856 & 0.11 / 0.10 & 1.78 / 1.61\\
 & 2,000 & 0.887 / 0.862 & 0.09 / 0.09 & 1.10 / 1.16\\
\midrule
CIC IIoT 2025 & 100 & 0.904 / 0.947 & 0.48 / 0.54 & 1.10 / 5.58\\
 & 500 & 0.943 / 0.972 & 0.27 / 0.24 & 0.49 / 2.13\\
 & 2,000 & 0.975 / 0.981 & 0.21 / 0.22 & 0.30 / 1.10\\
\bottomrule\end{tabular}\end{table}

\FloatBarrier
\section{CIC IIoT 2025: validation details}\label{app:datasense}
\begingroup\sloppy                    
This note gives the checks of CIC IIoT 2025 that have no counterpart in the three-dataset tables of the article, or that need more detail there; its benchmark results are in Section~\ref{sec:v13results}, its model analyses in Supplementary Note~\ref{sec:models}, its shortcut, mimicry and operational analyses in Supplementary Note~\ref{sec:robustness}, and Table~\ref{tab:v13iiotcmattack} gives its attack-type confusions per class (the category confusions of the three datasets are in Fig.~\ref{fig:v13confusion}).

\emph{Validation and benchmark.} The analyses of the plan were run on CIC IIoT 2025 with the same reference model, the same 202 inputs and draws 0--4; T3 belongs to the comparison of the three datasets and T4 does not apply (Section~\ref{sec:v13results}). Without the 22 history-dependent inputs (180 inputs, all records; Table~\ref{tab:v13benchmark}) the binary reference flags \VXIIIIIoTNoHistFPR\% of the benign test records instead of \VXIIIIIoTRefFPR\% and misses \VXIIIIIoTNoHistMissed\% of the attack records, and the fine (attack-type) F1$_{100}$ is \VXIIIIIoTNoHistFine{} instead of \VXIIIIIoTRefFine{}: on these one-minute recordings, where only a few percent of the records have a full history, the history-dependent inputs add false alarms rather than detections. Held-out categories move both ways (Table~\ref{tab:v13unseen}): an unseen DDoS category is detected in \VXIIIIIoTNoHistDDoS\% of its records instead of \VXIIIIIoTRefDDoS\%, unseen Mirai in \VXIIIIIoTNoHistMirai\% instead of \VXIIIIIoTRefMirai\%. A sensor at a gateway, without layer-2 visibility (178 inputs: no layer-2 group, no input tagged \ft{l2_sensor}, no ARP counts of the source), misses \VXIIIIIoTGwMissed\% of the attack records at a false-positive rate of \VXIIIIIoTGwFPR\% (\VXIIIIIoTRefFPRtwo\% with all inputs), and the category macro F1$_{100}$ is \VXIIIIIoTGwCat{} instead of \VXIIIIIoTRefCat{}; the loss is in spoofing, of which it misses \VXIIIIIoTGwSpoof\% instead of \VXIIIIIoTRefSpoof\%, while held-out categories are detected as with all inputs (Table~\ref{tab:v13unseen}). On the published representation (the 39 features of the CIC CSVs on 10-packet windows; Table~\ref{tab:representation}), the published practice, capture labels and a random split, reaches a category macro F1 of \VXIIIIIoTRepPubFone{} and misses \VXIIIIIoTRepPubMissed\% of the attack windows; on the time split it is \VXIIIIIoTRepTimeFone. Scored against the corrected labels, the model trained on capture labels flags \VXIIIIIoTRepCapFPR\% of the benign windows; trained on the corrected labels, the same features reach \VXIIIIIoTRepCorrFone{} and flag \VXIIIIIoTRepCorrFPR\% of benign windows while missing \VXIIIIIoTRepCorrMissed\% of attack windows.

\emph{Independent label checks.} The attack records of an attack type show the documented mechanism of their attack in their own packets in a median of \VXIIIIIoTMechMedian\% of the records (\VXIIIIIoTMechHalf{} of \VXIIIIIoTMechClasses{} types above half; Table~\ref{tab:v13labelevidence}). The benign capture shows several mechanisms in a large share of its records (MQTT publishing, host and port fan-out of the network's own discovery traffic), so for those types the mechanism supports the labels of the capture but is not specific evidence; \VXIIIIIoTEvMechanism\% of the attack records have specific mechanism evidence and \VXIIIIIoTEvVolume\% rest on the volume criterion, which is part of the label rules. Per recorded attack and port, six classes show their mechanism in few or no records; reading their packets resolves the four large ones (\ft{low_evidence_iiot2025.csv}). In the SYN flood against SSH (port 22) and the SynonymousIP flood against port 1883 the target's port is open: it answers every SYN with a SYN-ACK and the attacking host resets, so the test's condition ``no SYN-ACK'' fails although \VXIIIIIoTLowSynTwentytwo\% and \VXIIIIIoTLowSynonymous\% of the records are SYNs without a completed handshake (none of the benign records of the same recordings), at about 26,000 SYNs per second to the target. In the TCP flood against port 443, \VXIIIIIoTLowTcpFourFour\% of the records are bare TCP segments without SYN, each answered by a reset, where the test expected no reply. These labels are right and the mechanism tests too narrow. The HTTP flood against port 1883 is different: the port is closed on the targeted sensor, so \VXIIIIIoTLowHttpMqtt\% of its records are a SYN answered by a reset and no HTTP request is ever sent; its traffic is a SYN flood against a closed port, which the class name does not describe, and users who need HTTP-level behaviour should not rely on this class. The small SlowLoris and HTTP-flood classes against ports 443 and 554 are not yet resolved. The DoS/DDoS name is robust to the attacker-count rule: of \VXIIIIIoTDosDdosRecords{} released DoS and DDoS records (after both caps), counting attackers within one second changes \VXIIIIIoTDosDdosChangedOneSec{} names and requiring three attackers \VXIIIIIoTDosDdosChangedThreeAtt{}.

\emph{Leakage.} The leakage checks of the CIC datasets (Tables~\ref{tab:v13leakage} and~\ref{tab:v13fpr}) were run on the extraction's key files, \VXIIIIIoTLeakKeyRecords\,M records, and on the evaluation pools. No input is a label, key or sampling column; no record and no flow has records on both sides of the split, and no record's history window reaches a second that holds records of the other side. The recordings are short, so many have neighbouring training and test records only \VXIIIIIoTLeakMinGap\,s apart; the extractor discards its state in every gap, so nothing is carried across. \VXIIIIIoTLeakTupleShare\% of the test records belong to an address tuple that also has training records (51--52\% in CICIoT2023 and CICIoMT2024): the same devices talk to each other on both sides, and addresses are not inputs. \VXIIIIIoTLeakDupAll\% of the test records repeat a training input vector exactly, almost all of them benign (\VXIIIIIoTLeakDupBenign\% of benign test records: repetitive device traffic), and \VXIIIIIoTLeakDupOther{} of them carry another label there; no input is constant per split side. The binary reference keeps its AUROC without its ten or thirty most important inputs, and a reference model trained to tell the benign capture from the benign background of the attack recordings (draw~0) reaches an AUROC of \VXIIIIIoTLabelLeakCapAUC{} (0.86 on CICIoT2023 and 0.85 on CICIoMT2024; the gate's random-forest probe with folds by chain gives 0.87, Table~\ref{tab:v13gate}): the two benign sources differ, as expected for recordings seven months apart. By stratum, the false positives sit almost entirely in the background of the attack recordings (Table~\ref{tab:v13fpr}); without the ten inputs of largest gain, led by the source's packet rate, the default false alarms drop from \VXIIIIIoTLabelLeakRefFA\% to \VXIIIIIoTLabelLeakTopTenFA\%, so the background is flagged for the traffic rates of hosts near an attack. The gate without history-dependent inputs gives the same result as with the main inputs (Table~\ref{tab:v13gate}): the age of the benign capture's chain cannot be read from the 180 inputs, and nothing follows it.

\emph{Packet captures.} The checks that read the packets ran on one 20-MB segment of the first recording of every capture, cut from the official archives in one streaming pass (\VXIIIIIoTCensusCaptures{} captures, \VXIIIIIoTCensusFrames\,M frames). Every capture is Ethernet with one interface, with nanosecond timestamps in the \VXIIIIIoTCensusPcapng{} pcapng files and microsecond timestamps in the others; no frame is truncated and no timestamp runs backwards. \VXIIIIIoTCensusIPvFour\% of the frames are IPv4 and \VXIIIIIoTCensusARP\% ARP; \VXIIIIIoTCensusSuper{} frames in \VXIIIIIoTCensusSuperCaps{} captures are longer than 1,514 bytes (receive-coalesced super-frames up to \VXIIIIIoTCensusMaxFrame{} bytes, which the parser counts as estimated wire segments, \ft{pkts_wire}; Table~\ref{tab:v12}); \VXIIIIIoTCensusDupOneMs\% of the frames repeat a frame byte for byte within 1\,ms. As for CICIoT2023 and CICIoMT2024, the census decodes every frame with dpkt, with the parser of release 1.1 and with the current parser: the current parser and dpkt agree on every field of every frame (\VXIIIIIoTCensusParserFields{} field mismatches; \VXIIIIIoTCensusParserRows{} frames counted differently at the segments' cut ends), while the v1.1 parser differs on the non-first fragments of the fragmentation floods (\VXIIIIIoTCensusFrag{} frames in \VXIIIIIoTCensusFragCaps{} captures), as on CICIoT2023, and does not decode the port quoted in ICMP errors. Unlike the CICIoT2023 and CICIoMT2024 testbeds, CIC IIoT 2025 shows no offset between the directions of its tap outside the floods (Table~\ref{tab:capture}): in the median capture no TCP handshake, DNS answer or ARP reply is time-stamped before its request. The TCP answers first (up to 49\% of the SYN pairs of a capture) are in SYN floods, in which many SYNs to the same port make the nearest-reply matching ambiguous, and the DNS answers first in one capture, by a median of 1.6\,ms; per capture in Table~\ref{tab:tapoffset}. Extracting nine of the segments, the benign capture included, with analysis spans of 100,000, 30,000 and 8,000 packets instead of the whole segment at once leaves every model input and analysis feature of all \VXIIIIIoTInvRecords{} records unchanged; the only difference is which records the flood cap keeps in the Mirai SYN flood (up to \VXIIIIIoTInvSwapMax{} of 8,893, with the same counts per minute and label, and \VXIIIIIoTInvWeightMax{} sample weights), since the cap draws its sample per span (Table~\ref{tab:v13iiotcaptures}). The on-wire profile of the classes (\ft{wire_profile_iiot2025.csv}) confirms the low-evidence findings above and shows that two DoS classes are empty in effect: \ft{DOS-UDP-FLOOD-PORT-80} and \ft{DOS-UDP-FLOOD-PORT-1883} hold four records each, all TCP.

\emph{Signature-based cross-check.} Suricata~7.0.3 with the Emerging Threats Open rules for Suricata 7.0.3 (53,044 rules; \ft{EXTERNAL_NET} and \ft{HOME_NET} any, as for CICIoT2023 and CICIoMT2024) was run on the same \VXIIIIIoTSuriCaptures{} segments and every alerted connection joined to the released records of its capture. Of \VXIIIIIoTSuriAttackConns{} connections with an attack-category signature, \VXIIIIIoTSuriAttackLabelled{} in \VXIIIIIoTSuriAttackCaps{} captures are released as attack traffic (SQL injection, cross-site scripting, the SSH scan signature on the SYN flood against port 22, the vulnerability scan, brute force, among others), and \VXIIIIIoTSuriBenign{} as benign: all \VXIIIIIoTSuriBenignUPnP{} are the rule ``GPL MISC UPnP malformed advertisement'' on the testbed devices' own announcements, which it also raises in the benign capture, not missed attacks. The rule set has no signature for the MITM attacks of the testbed (ARP and IP spoofing, impersonation): on their segments it raises only the UPnP rule. \VXIIIIIoTSuriNoRecord{} alerted connections have no released record, \VXIIIIIoTSuriNoRecordTop{} of them in \VXIIIIIoTSuriNoRecordTopCap{}, whose three-packet connections the flood cap samples (40,000 records per minute and label in this extraction); \VXIIIIIoTSuriNoRecordMirai{} connections of the two Mirai captures with BusyBox, Telnet-infection and ELF-download signatures also have no released record: they are infection sessions labelled \ft{MALWARE-MIRAI-PROPAGATION}, a label that the bots' Telnet scanning makes a flood-sized class, so the flood cap keeps \VXIIIIIoTMiraiPropKept{} of its \VXIIIIIoTMiraiPropProduced{} records, and \VXIIIIIoTMiraiInfKept{} of the \VXIIIIIoTMiraiInfProduced{} records of the attacking machine's own infection sessions (rule~1; \ft{sampling_frame.csv}, weights restore the totals). The connections were sampled out, not mislabelled; a study of the infection phase should read the sampling weights, or re-extract the two captures without the cap.

\begin{table}[!htbp]\centering\scriptsize
\caption{CIC IIoT 2025, invariance to the chunk settings: one 20-MB segment of the first recording of nine captures, the benign capture included, extracted with the release's and with smaller analysis spans (core / history packets) and compared by \ft{record_id} with the whole segment extracted as one span: records, records kept by the flood cap in one run only, records kept in both runs, and, among those, records whose model inputs, analysis features, reference-label columns (\ft{label}, \ft{label_behaviour}, \ft{label_rule}, \ft{split} and the attacker and victim flags) or sampling weight (\ft{sample_weight}) differ.}\label{tab:v13iiotcaptures}
\setlength{\tabcolsep}{2.5pt}
\resizebox{\columnwidth}{!}{\begin{tabular}{lrrrrrrr}\toprule
Chunk setting & Records & Other kept & Both & Inputs & Analysis & Labels & Weights\\\midrule
100,000 / 50,000 (release) & 106,095 & 0 & 106,095 & 0 & 0 & 0 & 0\\
30,000 / 20,000 & 106,095 & 2,239 & 103,856 & 0 & 0 & 0 & 96\\
8,000 / 8,000 & 106,095 & 2,757 & 103,338 & 0 & 0 & 0 & 203\\
\bottomrule\end{tabular}}\end{table}

\FloatBarrier
\definecolor{catBENIGN}{HTML}{8C8C8C}
\definecolor{catDDoS}{HTML}{2A6F97}
\definecolor{catDoS}{HTML}{61A5C2}
\definecolor{catMirai}{HTML}{D1495B}
\definecolor{catMQTT}{HTML}{EDAE49}
\definecolor{catRecon}{HTML}{3D8B37}
\definecolor{catSpoofing}{HTML}{8E5EA2}
\definecolor{catWeb}{HTML}{E07A5F}
\definecolor{catBruteForce}{HTML}{81B29A}
\definecolor{catBackground}{HTML}{C9C9C9}
\definecolor{cmblue}{HTML}{1D3D63}

\makeatletter\if@twocolumn\def\cmrestore{\twocolumn}\onecolumn\else\let\cmrestore\relax\clearpage\fi\makeatother
\begin{landscape}
{\tiny\setlength{\tabcolsep}{2.2pt}\renewcommand{\arraystretch}{1.0}
\begin{longtable}{lrrrrrrlll}
\caption{CIC IIoT 2025, confusion of the attack types: the reference XGBoost trained and tested on the fine labels without the attacked port (T1, draw 0, the records of the fine task; 225,537 test records), one row per class (47: benign and 46 attack types), grouped and coloured by category. $n$: test records of the class; correct: records predicted as the class (records, share of $n$, shaded); precision, recall and F1 of the class (F1 below 0.5 in red); the three classes it is most often predicted as instead, coloured by their category, with records and share of $n$. Full counts in \ft{iiot2025_ref_attack_draw0.csv}.}\label{tab:v13iiotcmattack}\\\toprule
True class & $n$ & \multicolumn{2}{c}{Correct} & Prec. & Rec. & F1 & \multicolumn{3}{c}{Most frequent confusions (records, share of $n$)}\\
\cmidrule(lr){3-4}\cmidrule(lr){8-10}
 & & records & share & & & & 1st & 2nd & 3rd\\\midrule
\endfirsthead
\multicolumn{10}{l}{\footnotesize Table~\ref{tab:v13iiotcmattack} (continued)}\\\toprule
True class & $n$ & \multicolumn{2}{c}{Correct} & Prec. & Rec. & F1 & \multicolumn{3}{c}{Most frequent confusions (records, share of $n$)}\\
\cmidrule(lr){3-4}\cmidrule(lr){8-10}
 & & records & share & & & & 1st & 2nd & 3rd\\\midrule
\endhead
\bottomrule\endfoot
\cellcolor{catBENIGN!18}\textcolor{catBENIGN}{\textbf{Benign}} & 12,000 & 11,547 & \cellcolor{cmblue!82}\color{white}96.2\% & 0.97 & 0.96 & 0.97 & \textcolor{catDoS}{DoS SynonymousIP flood} 416 (3.5\%) & \textcolor{catMirai}{Mirai propagation} 17 (0.1\%) & \textcolor{catRecon}{Recon host discovery} 8 (0.1\%)\\
\midrule
\cellcolor{catBruteForce!18}\textcolor{catBruteForce}{\textbf{Brute force SSH}} & 760 & 759 & \cellcolor{cmblue!85}\color{white}99.9\% & 1.00 & 1.00 & 1.00 & \textcolor{catMirai}{Mirai propagation} 1 (0.1\%) &  & \\
\cellcolor{catBruteForce!18}\textcolor{catBruteForce}{\textbf{Brute force Telnet}} & 599 & 597 & \cellcolor{cmblue!85}\color{white}99.7\% & 1.00 & 1.00 & 1.00 & \textcolor{catDDoS}{DDoS SlowLoris} 2 (0.3\%) &  & \\
\midrule
\cellcolor{catDDoS!18}\textcolor{catDDoS}{\textbf{DDoS ACK fragment flood}} & 8,000 & 8,000 & \cellcolor{cmblue!85}\color{white}100.0\% & 0.99 & 1.00 & 0.99 &  &  & \\
\cellcolor{catDDoS!18}\textcolor{catDDoS}{\textbf{DDoS CONNECT flood}} & 4,000 & 3,999 & \cellcolor{cmblue!85}\color{white}100.0\% & 1.00 & 1.00 & 1.00 & \textcolor{catDDoS}{DDoS UDP flood} 1 (0.0\%) &  & \\
\cellcolor{catDDoS!18}\textcolor{catDDoS}{\textbf{DDoS HTTP flood}} & 8,000 & 8,000 & \cellcolor{cmblue!85}\color{white}100.0\% & 1.00 & 1.00 & 1.00 &  &  & \\
\cellcolor{catDDoS!18}\textcolor{catDDoS}{\textbf{DDoS ICMP flood}} & 1,245 & 1,237 & \cellcolor{cmblue!84}\color{white}99.4\% & 0.99 & 0.99 & 0.99 & \textcolor{catDDoS}{DDoS ICMP fragment flood} 7 (0.6\%) & \textcolor{catDDoS}{DDoS SlowLoris} 1 (0.1\%) & \\
\cellcolor{catDDoS!18}\textcolor{catDDoS}{\textbf{DDoS ICMP fragment flood}} & 1,279 & 1,271 & \cellcolor{cmblue!84}\color{white}99.4\% & 0.99 & 0.99 & 0.99 & \textcolor{catDDoS}{DDoS ICMP flood} 7 (0.5\%) & \textcolor{catDDoS}{DDoS SlowLoris} 1 (0.1\%) & \\
\cellcolor{catDDoS!18}\textcolor{catDDoS}{\textbf{DDoS MQTT publish flood}} & 4,000 & 4,000 & \cellcolor{cmblue!85}\color{white}100.0\% & 1.00 & 1.00 & 1.00 &  &  & \\
\cellcolor{catDDoS!18}\textcolor{catDDoS}{\textbf{DDoS PSH-ACK flood}} & 8,000 & 7,997 & \cellcolor{cmblue!85}\color{white}100.0\% & 0.97 & 1.00 & 0.98 & \textcolor{catDDoS}{DDoS ACK fragment flood} 3 (0.0\%) &  & \\
\cellcolor{catDDoS!18}\textcolor{catDDoS}{\textbf{DDoS RST-FIN flood}} & 4,000 & 4,000 & \cellcolor{cmblue!85}\color{white}100.0\% & 1.00 & 1.00 & 1.00 &  &  & \\
\cellcolor{catDDoS!18}\textcolor{catDDoS}{\textbf{DDoS SYN flood}} & 7,983 & 7,969 & \cellcolor{cmblue!85}\color{white}99.8\% & 0.78 & 1.00 & 0.88 & \textcolor{catDDoS}{DDoS ACK fragment flood} 14 (0.2\%) &  & \\
\cellcolor{catDDoS!18}\textcolor{catDDoS}{\textbf{DDoS SlowLoris}} & 6,393 & 5,807 & \cellcolor{cmblue!77}\color{white}90.8\% & 0.96 & 0.91 & 0.94 & \textcolor{catDoS}{DoS SlowLoris} 453 (7.1\%) & \textcolor{catBENIGN}{Benign} 98 (1.5\%) & \textcolor{catMirai}{Mirai propagation} 19 (0.3\%)\\
\cellcolor{catDDoS!18}\textcolor{catDDoS}{\textbf{DDoS SynonymousIP flood}} & 8,000 & 7,965 & \cellcolor{cmblue!85}\color{white}99.6\% & 1.00 & 1.00 & 1.00 & \textcolor{catDDoS}{DDoS ACK fragment flood} 29 (0.4\%) & \textcolor{catDoS}{DoS SynonymousIP flood} 6 (0.1\%) & \\
\cellcolor{catDDoS!18}\textcolor{catDDoS}{\textbf{DDoS TCP flood}} & 7,696 & 7,694 & \cellcolor{cmblue!85}\color{white}100.0\% & 0.96 & 1.00 & 0.98 & \textcolor{catDDoS}{DDoS ACK fragment flood} 2 (0.0\%) &  & \\
\cellcolor{catDDoS!18}\textcolor{catDDoS}{\textbf{DDoS UDP flood}} & 8,000 & 7,996 & \cellcolor{cmblue!85}\color{white}100.0\% & 1.00 & 1.00 & 1.00 & \textcolor{catDDoS}{DDoS ICMP fragment flood} 3 (0.0\%) & \textcolor{catDoS}{DoS UDP flood} 1 (0.0\%) & \\
\cellcolor{catDDoS!18}\textcolor{catDDoS}{\textbf{DDoS UDP fragment flood}} & 4,000 & 3,998 & \cellcolor{cmblue!85}\color{white}100.0\% & 1.00 & 1.00 & 1.00 & \textcolor{catDDoS}{DDoS ACK fragment flood} 1 (0.0\%) & \textcolor{catDoS}{DoS UDP fragment flood} 1 (0.0\%) & \\
\midrule
\cellcolor{catDoS!18}\textcolor{catDoS}{\textbf{DoS ACK fragment flood}} & 8,000 & 7,984 & \cellcolor{cmblue!85}\color{white}99.8\% & 1.00 & 1.00 & 1.00 & \textcolor{catRecon}{Recon host discovery} 16 (0.2\%) &  & \\
\cellcolor{catDoS!18}\textcolor{catDoS}{\textbf{DoS CONNECT flood}} & 4,000 & 4,000 & \cellcolor{cmblue!85}\color{white}100.0\% & 1.00 & 1.00 & 1.00 &  &  & \\
\cellcolor{catDoS!18}\textcolor{catDoS}{\textbf{DoS HTTP flood}} & 10,963 & 10,916 & \cellcolor{cmblue!85}\color{white}99.6\% & 1.00 & 1.00 & 1.00 & \textcolor{catBENIGN}{Benign} 24 (0.2\%) & \textcolor{catMirai}{Mirai propagation} 15 (0.1\%) & \textcolor{catWeb}{Web command injection} 7 (0.1\%)\\
\cellcolor{catDoS!18}\textcolor{catDoS}{\textbf{DoS ICMP flood}} & 311 & 306 & \cellcolor{cmblue!84}\color{white}98.4\% & 0.99 & 0.98 & 0.99 & \textcolor{catDoS}{DoS ICMP fragment flood} 5 (1.6\%) &  & \\
\cellcolor{catDoS!18}\textcolor{catDoS}{\textbf{DoS ICMP fragment flood}} & 312 & 309 & \cellcolor{cmblue!84}\color{white}99.0\% & 0.98 & 0.99 & 0.98 & \textcolor{catDoS}{DoS ICMP flood} 2 (0.6\%) & \textcolor{catDoS}{DoS MQTT publish flood} 1 (0.3\%) & \\
\cellcolor{catDoS!18}\textcolor{catDoS}{\textbf{DoS MQTT publish flood}} & 1,600 & 1,600 & \cellcolor{cmblue!85}\color{white}100.0\% & 0.98 & 1.00 & 0.99 &  &  & \\
\cellcolor{catDoS!18}\textcolor{catDoS}{\textbf{DoS PSH-ACK flood}} & 7,255 & 7,186 & \cellcolor{cmblue!84}\color{white}99.0\% & 1.00 & 0.99 & 1.00 & \textcolor{catDoS}{DoS SYN flood} 35 (0.5\%) & \textcolor{catDDoS}{DDoS ACK fragment flood} 23 (0.3\%) & \textcolor{catRecon}{Recon host discovery} 10 (0.1\%)\\
\cellcolor{catDoS!18}\textcolor{catDoS}{\textbf{DoS RST-FIN flood}} & 7,553 & 7,553 & \cellcolor{cmblue!85}\color{white}100.0\% & 1.00 & 1.00 & 1.00 &  &  & \\
\cellcolor{catDoS!18}\textcolor{catDoS}{\textbf{DoS SYN flood}} & 26,893 & 26,860 & \cellcolor{cmblue!85}\color{white}99.9\% & 0.94 & 1.00 & 0.97 & \textcolor{catRecon}{Recon host discovery} 16 (0.1\%) & \textcolor{catDDoS}{DDoS ACK fragment flood} 11 (0.0\%) & \textcolor{catDoS}{DoS RST-FIN flood} 4 (0.0\%)\\
\cellcolor{catDoS!18}\textcolor{catDoS}{\textbf{DoS SlowLoris}} & 1,207 & 900 & \cellcolor{cmblue!63}\color{white}74.6\% & 0.66 & 0.75 & 0.70 & \textcolor{catDDoS}{DDoS SlowLoris} 214 (17.7\%) & \textcolor{catBENIGN}{Benign} 91 (7.5\%) & \textcolor{catBruteForce}{Brute force SSH} 2 (0.2\%)\\
\cellcolor{catDoS!18}\textcolor{catDoS}{\textbf{DoS SynonymousIP flood}} & 8,000 & 4,015 & \cellcolor{cmblue!43}50.2\% & 0.90 & 0.50 & 0.65 & \textcolor{catDDoS}{DDoS SYN flood} 2,246 (28.1\%) & \textcolor{catDoS}{DoS SYN flood} 1,702 (21.3\%) & \textcolor{catDoS}{DoS MQTT publish flood} 37 (0.5\%)\\
\cellcolor{catDoS!18}\textcolor{catDoS}{\textbf{DoS TCP flood}} & 23,960 & 23,392 & \cellcolor{cmblue!83}\color{white}97.6\% & 1.00 & 0.98 & 0.99 & \textcolor{catDDoS}{DDoS TCP flood} 282 (1.2\%) & \textcolor{catDDoS}{DDoS PSH-ACK flood} 270 (1.1\%) & \textcolor{catDDoS}{DDoS ACK fragment flood} 11 (0.0\%)\\
\cellcolor{catDoS!18}\textcolor{catDoS}{\textbf{DoS UDP flood}} & 4,004 & 4,001 & \cellcolor{cmblue!85}\color{white}99.9\% & 1.00 & 1.00 & 1.00 & \textcolor{catDoS}{DoS ICMP flood} 1 (0.0\%) & \textcolor{catDoS}{DoS ICMP fragment flood} 1 (0.0\%) & \textcolor{catDoS}{DoS SlowLoris} 1 (0.0\%)\\
\cellcolor{catDoS!18}\textcolor{catDoS}{\textbf{DoS UDP fragment flood}} & 4,000 & 3,998 & \cellcolor{cmblue!85}\color{white}100.0\% & 1.00 & 1.00 & 1.00 & \textcolor{catDDoS}{DDoS ACK fragment flood} 1 (0.0\%) & \textcolor{catDoS}{DoS ICMP fragment flood} 1 (0.0\%) & \\
\midrule
\cellcolor{catMirai!18}\textcolor{catMirai}{\textbf{Mirai SYN flood}} & 823 & 791 & \cellcolor{cmblue!82}\color{white}96.1\% & 0.99 & 0.96 & 0.98 & \textcolor{catMirai}{Mirai propagation} 31 (3.8\%) & \textcolor{catMirai}{Mirai UDP flood} 1 (0.1\%) & \\
\cellcolor{catMirai!18}\textcolor{catMirai}{\textbf{Mirai UDP flood}} & 1,123 & 1,069 & \cellcolor{cmblue!81}\color{white}95.2\% & 0.98 & 0.95 & 0.97 & \textcolor{catMirai}{Mirai propagation} 54 (4.8\%) &  & \\
\cellcolor{catMirai!18}\textcolor{catMirai}{\textbf{Mirai propagation}} & 3,190 & 3,141 & \cellcolor{cmblue!84}\color{white}98.5\% & 0.96 & 0.98 & 0.97 & \textcolor{catBENIGN}{Benign} 25 (0.8\%) & \textcolor{catMirai}{Mirai UDP flood} 15 (0.5\%) & \textcolor{catMirai}{Mirai SYN flood} 4 (0.1\%)\\
\midrule
\cellcolor{catRecon!18}\textcolor{catRecon}{\textbf{Recon OS scan}} & 1,105 & 1,046 & \cellcolor{cmblue!80}\color{white}94.7\% & 0.96 & 0.95 & 0.95 & \textcolor{catRecon}{Recon host discovery} 59 (5.3\%) &  & \\
\cellcolor{catRecon!18}\textcolor{catRecon}{\textbf{Recon host discovery}} & 4,000 & 2,870 & \cellcolor{cmblue!61}\color{white}71.8\% & 0.96 & 0.72 & 0.82 & \textcolor{catRecon}{Recon port scan} 1,070 (26.8\%) & \textcolor{catRecon}{Recon OS scan} 37 (0.9\%) & \textcolor{catBENIGN}{Benign} 22 (0.6\%)\\
\cellcolor{catRecon!18}\textcolor{catRecon}{\textbf{Recon ping sweep}} & 1,161 & 1,120 & \cellcolor{cmblue!82}\color{white}96.5\% & 1.00 & 0.96 & 0.98 & \textcolor{catBENIGN}{Benign} 41 (3.5\%) &  & \\
\cellcolor{catRecon!18}\textcolor{catRecon}{\textbf{Recon port scan}} & 4,000 & 3,987 & \cellcolor{cmblue!85}\color{white}99.7\% & 0.79 & 1.00 & 0.88 & \textcolor{catRecon}{Recon host discovery} 10 (0.2\%) & \textcolor{catRecon}{Recon OS scan} 3 (0.1\%) & \\
\cellcolor{catRecon!18}\textcolor{catRecon}{\textbf{Recon vulnerability scan}} & 158 & 158 & \cellcolor{cmblue!85}\color{white}100.0\% & 1.00 & 1.00 & 1.00 &  &  & \\
\midrule
\cellcolor{catSpoofing!18}\textcolor{catSpoofing}{\textbf{MITM ARP spoofing}} & 572 & 560 & \cellcolor{cmblue!83}\color{white}97.9\% & 0.99 & 0.98 & 0.99 & \textcolor{catBENIGN}{Benign} 12 (2.1\%) &  & \\
\cellcolor{catSpoofing!18}\textcolor{catSpoofing}{\textbf{MITM IP spoofing}} & 312 & 312 & \cellcolor{cmblue!85}\color{white}100.0\% & 1.00 & 1.00 & 1.00 &  &  & \\
\cellcolor{catSpoofing!18}\textcolor{catSpoofing}{\textbf{MITM impersonation}} & 890 & 890 & \cellcolor{cmblue!85}\color{white}100.0\% & 1.00 & 1.00 & 1.00 &  &  & \\
\midrule
\cellcolor{catWeb!18}\textcolor{catWeb}{\textbf{Web SQL injection}} & 147 & 147 & \cellcolor{cmblue!85}\color{white}100.0\% & 0.99 & 1.00 & 0.99 &  &  & \\
\cellcolor{catWeb!18}\textcolor{catWeb}{\textbf{Web SQL injection (blind)}} & 4,000 & 4,000 & \cellcolor{cmblue!85}\color{white}100.0\% & 1.00 & 1.00 & 1.00 &  &  & \\
\cellcolor{catWeb!18}\textcolor{catWeb}{\textbf{Web XSS}} & 1,730 & 1,730 & \cellcolor{cmblue!85}\color{white}100.0\% & 1.00 & 1.00 & 1.00 &  &  & \\
\cellcolor{catWeb!18}\textcolor{catWeb}{\textbf{Web backdoor upload}} & 120 & 119 & \cellcolor{cmblue!84}\color{white}99.2\% & 1.00 & 0.99 & 1.00 & \textcolor{catWeb}{Web SQL injection} 1 (0.8\%) &  & \\
\cellcolor{catWeb!18}\textcolor{catWeb}{\textbf{Web command injection}} & 193 & 192 & \cellcolor{cmblue!85}\color{white}99.5\% & 0.96 & 0.99 & 0.98 & \textcolor{catWeb}{Web SQL injection} 1 (0.5\%) &  & \\
\end{longtable}}
\end{landscape}

\cmrestore
\endgroup

\section{Clock offset of the tap}\label{app:tapoffset}
Table~\ref{tab:tapoffset} gives, per capture, the offset between the two directions of the tap (Section~\ref{sec:capturecontents}).

{\scriptsize\setlength{\tabcolsep}{3pt}
\begin{longtable}{@{}llrrr@{}}
\caption{Offset between the two directions of the tap, per capture (from the capture census of one segment per capture): for TCP SYNs and their SYN-ACK or reset, DNS queries and their responses, and ARP requests and their replies, the number of matched pairs, the share (\%) answered before the request and the median time from request to answer (s; negative: answer time-stamped first). Fewer than 10 pairs: --. In the CICIoT2023 and CICIoMT2024 testbeds the offset is nearly constant within a capture and its size and sign differ between captures; CIC IIoT 2025 shows no such offset: its answers follow their requests, except in SYN floods, where many SYNs to the same port make the nearest-reply matching ambiguous, and in one capture's DNS pairs, by about 2\,ms. In the floods the TCP times also contain the victims' delay under load.}\label{tab:tapoffset}\\
\toprule
Data & Capture & TCP SYN & DNS & ARP\\\midrule
\endfirsthead
\multicolumn{5}{@{}l}{\emph{Table~\ref{tab:tapoffset}, continued}}\\\toprule
Data & Capture & TCP SYN & DNS & ARP\\\midrule
\endhead
\bottomrule
\endlastfoot
CICIoT2023 & Backdoor\_Malware & 318 / 20 / +0.045 & 712 / 84 / -0.035 & 470 / 89 / -0.062\\
 & Benign\_Final & 90 / 0 / +0.092 & 298 / 49 / +0.002 & 197 / 90 / -0.023\\
 & BrowserHijacking & 231 / 2 / +0.051 & 536 / 1 / +0.026 & 458 / 41 / +0.001\\
 & CommandInjection & 160 / 3 / +0.039 & 565 / 54 / -0.012 & 271 / 91 / -0.016\\
 & DDoS-ACK\_Fragmentation & 24 / 4 / +0.146 & 28 / 0 / +0.161 & 27 / 4 / +0.134\\
 & DDoS-HTTP\_Flood & 1,476 / 5 / +1.113 & 103 / 92 / -0.072 & 96 / 83 / -0.080\\
 & DDoS-ICMP\_Flood & -- & 31 / 52 / -0.024 & 52 / 81 / -0.027\\
 & DDoS-ICMP\_Fragmentation & 67 / 0 / +0.275 & 68 / 0 / +0.154 & 29 / 10 / +0.129\\
 & DDoS-PSHACK\_Flood & 44 / 7 / +0.001 & 52 / 100 / -0.083 & 97 / 95 / -0.086\\
 & DDoS-RSTFINFlood & 21 / 0 / +0.100 & 31 / 0 / +0.015 & 44 / 5 / +0.013\\
 & DDoS-SYN\_Flood & 2,393 / 1 / +1.430 & 91 / 97 / -0.060 & 144 / 83 / -0.063\\
 & DDoS-SlowLoris & 1,567 / 0 / +0.019 & 428 / 7 / +0.028 & 330 / 70 / -0.001\\
 & DDoS-SynonymousIP\_Flood & 13 / 8 / +0.028 & 15 / 33 / +0.008 & 27 / 78 / -0.024\\
 & DDoS-TCP\_Flood & 108 / 3 / +0.037 & 82 / 0 / +0.004 & 20 / 30 / +0.000\\
 & DDoS-UDP\_Flood & 108 / 43 / +0.005 & 122 / 99 / -0.080 & 65 / 86 / -0.082\\
 & DDoS-UDP\_Fragmentation & 47 / 11 / +0.198 & 22 / 14 / +0.074 & 38 / 18 / +0.072\\
 & DNS\_Spoofing & 903 / 3 / +0.145 & 1,138 / 5 / +0.150 & 436 / 34 / +0.140\\
 & DictionaryBruteForce & 1,079 / 0 / +0.095 & 643 / 40 / +0.016 & 892 / 78 / -0.013\\
 & DoS-HTTP\_Flood & 1,609 / 3 / +0.938 & 62 / 0 / +0.024 & 23 / 4 / +0.020\\
 & DoS-SYN\_Flood & 49,335 / 1 / +0.399 & 66 / 0 / +0.043 & 109 / 1 / +0.041\\
 & DoS-TCP\_Flood & 69 / 35 / +0.152 & 49 / 96 / -0.128 & 40 / 92 / -0.157\\
 & DoS-UDP\_Flood & 88 / 64 / -0.020 & 108 / 99 / -0.110 & 114 / 96 / -0.117\\
 & MITM-ArpSpoofing & 311 / 1 / +0.042 & 578 / 57 / -0.009 & 267 / 75 / -0.012\\
 & Mirai-greeth\_flood & -- & 32 / 0 / +0.041 & 15 / 20 / +0.040\\
 & Mirai-greip\_flood & 55 / 4 / +0.229 & 51 / 0 / +0.147 & 80 / 1 / +0.144\\
 & Mirai-udpplain & 10 / 0 / +0.076 & 41 / 44 / +0.017 & 14 / 100 / -0.011\\
 & Recon-HostDiscovery & 55,001 / 93 / -0.121 & 1,365 / 0 / +0.137 & 2,993 / 33 / +0.106\\
 & Recon-OSScan & 6,332 / 3 / +0.115 & 839 / 71 / -0.005 & 276 / 83 / -0.011\\
 & Recon-PingSweep & 460 / 20 / +0.043 & 579 / 99 / -0.082 & 461 / 40 / +0.116\\
 & Recon-PortScan & 31,153 / 5 / +0.074 & 2,514 / 76 / -0.023 & 920 / 74 / -0.040\\
 & SqlInjection & 1,707 / 10 / +0.112 & 2,093 / 33 / +0.004 & 725 / 37 / +0.002\\
 & Uploading\_Attack & 105 / 5 / +0.038 & 494 / 68 / -0.012 & 206 / 90 / -0.014\\
 & VulnerabilityScan & 3,264 / 3 / +0.107 & 4,868 / 76 / -0.033 & 1,790 / 77 / -0.038\\
 & XSS & 304 / 2 / +0.044 & 825 / 36 / +0.017 & 610 / 89 / -0.010\\
\midrule
CICIoMT2024 & ARP\_Spoofing & 72 / 99 / -0.122 & 254 / 99 / -0.156 & 475 / 15 / +0.002\\
 & Benign & -- & -- & 2,085 / 2 / +0.002\\
 & MQTT-DDoS-Connect\_Flood & 20,112 / 98 / -0.344 & -- & --\\
 & MQTT-DDoS-Publish\_Flood & 4,024 / 98 / -0.343 & -- & --\\
 & MQTT-DoS-Connect\_Flood & 23,494 / 0 / +0.018 & -- & 23 / 26 / +0.001\\
 & MQTT-DoS-Publish\_Flood & -- & -- & --\\
 & MQTT-Malformed\_Data & 663 / 0 / +0.007 & 53 / 11 / +0.029 & 141 / 13 / +0.001\\
 & Recon-OS\_Scan & 69,740 / 100 / -0.275 & 123 / 0 / +0.326 & 367 / 21 / +0.002\\
 & Recon-Ping\_Sweep & -- & -- & 52 / 52 / -0.097\\
 & Recon-Port\_Scan & 88,083 / 100 / -0.294 & 60 / 0 / +0.332 & 219 / 43 / +0.001\\
 & Recon-VulScan & 6,077 / 99 / -0.197 & 35 / 0 / +0.250 & 23 / 39 / +0.213\\
 & TCP\_IP-DDoS-ICMP & -- & 29 / 100 / -0.062 & --\\
 & TCP\_IP-DDoS-SYN & 25,202 / 0 / +0.363 & -- & 13 / 15 / +0.004\\
 & TCP\_IP-DDoS-TCP & -- & 21 / 29 / +0.035 & --\\
 & TCP\_IP-DoS-ICMP & -- & -- & --\\
 & TCP\_IP-DoS-SYN & -- & -- & --\\
 & TCP\_IP-DoS-TCP & -- & -- & --\\
 & TCP\_IP-DoS-UDP & -- & -- & --\\
\midrule
CIC IIoT 2025 & BRUTEFORCE-DICTIONARY-SSH & 62 / 0 / +0.001 & 121 / 0 / +0.024 & 426 / 0 / +0.028\\
 & BRUTEFORCE-DICTIONARY-TELNET & 1,907 / 0 / +0.001 & -- & 1,362 / 0 / +0.033\\
 & Benign & 68 / 0 / +0.001 & 43 / 0 / +0.026 & 8,853 / 0 / +0.027\\
 & DDOS-ACK-FRAG-FLOOD-PORT-1883 & -- & -- & --\\
 & DDOS-ACK-FRAG-FLOOD-PORT-80 & -- & -- & --\\
 & DDOS-CONNECT-FLOOD & 23,590 / 1 / +0.000 & -- & 45 / 0 / +0.027\\
 & DDOS-HTTP-FLOOD-PORT-1883 & 101,539 / 0 / +0.012 & -- & 217 / 0 / +0.029\\
 & DDOS-HTTP-FLOOD-PORT-80 & 274 / 0 / +0.003 & -- & --\\
 & DDOS-ICMP-FLOOD & -- & -- & --\\
 & DDOS-ICMP-FRAG-FLOOD & -- & -- & --\\
 & DDOS-MQTT-PUBLISH-FLOOD & 6,419 / 0 / +0.001 & -- & --\\
 & DDOS-PUSH-ACK-FLOOD-PORT-1883 & -- & -- & 14 / 0 / +0.101\\
 & DDOS-PUSH-ACK-FLOOD-PORT-80 & -- & -- & --\\
 & DDOS-RST-FIN-FLOOD-PORT-1883 & -- & -- & --\\
 & DDOS-RST-FIN-FLOOD-PORT-80 & -- & -- & --\\
 & DDOS-SLOWLORIS-PORT-1883 & 8,626 / 0 / +0.000 & -- & 299 / 0 / +0.033\\
 & DDOS-SLOWLORIS-PORT-554 & 2,656 / 0 / +0.001 & -- & 266 / 0 / +0.038\\
 & DDOS-SLOWLORIS-PORT-80 & 864 / 0 / +0.000 & -- & 258 / 0 / +0.030\\
 & DDOS-SLOWLORIS-PORT-8000 & 2,506 / 0 / +0.000 & -- & 265 / 0 / +0.029\\
 & DDOS-SYN-FLOOD-PORT-1883 & 999 / 44 / +1.387 & -- & --\\
 & DDOS-SYN-FLOOD-PORT-80 & 180 / 16 / +0.691 & -- & --\\
 & DDOS-SYNONYMOUSIP-FLOOD-PORT-1883 & 6,641 / 49 / +0.016 & -- & --\\
 & DDOS-SYNONYMOUSIP-FLOOD-PORT-80 & 29,797 / 39 / +0.104 & -- & --\\
 & DDOS-TCP-FLOOD-PORT-1883 & -- & -- & --\\
 & DDOS-TCP-FLOOD-PORT-80 & -- & -- & --\\
 & DDOS-UDP-FLOOD-PORT-1883 & -- & -- & --\\
 & DDOS-UDP-FLOOD-PORT-80 & -- & -- & --\\
 & DDOS-UDP-FRAG-FLOOD & -- & -- & --\\
 & DOS-ACK-FRAG-FLOOD-PORT-1883 & -- & -- & --\\
 & DOS-ACK-FRAG-FLOOD-PORT-80 & -- & -- & --\\
 & DOS-CONNECT-FLOOD & 24,180 / 0 / +0.000 & -- & 85 / 0 / +0.030\\
 & DOS-HTTP-FLOOD-PORT-1883 & 2,161 / 0 / +0.005 & -- & 33 / 0 / +0.031\\
 & DOS-HTTP-FLOOD-PORT-443 & 101 / 0 / +0.003 & -- & 230 / 0 / +0.036\\
 & DOS-HTTP-FLOOD-PORT-554 & 282 / 0 / +0.001 & -- & 231 / 0 / +0.045\\
 & DOS-HTTP-FLOOD-PORT-6668 & 1,213 / 0 / +0.027 & -- & 100 / 0 / +0.044\\
 & DOS-HTTP-FLOOD-PORT-80 & 1,401 / 0 / +0.084 & -- & --\\
 & DOS-HTTP-FLOOD-PORT-9595 & 34,989 / 0 / +0.012 & -- & 49 / 0 / +0.056\\
 & DOS-ICMP-FLOOD & -- & -- & 50 / 0 / +0.039\\
 & DOS-ICMP-FRAG-FLOOD & -- & -- & --\\
 & DOS-MQTT-PUBLISH-FLOOD & 202 / 0 / +0.000 & -- & 234 / 0 / +0.025\\
 & DOS-PUSH-ACK-FLOOD-PORT-1883 & -- & -- & 39 / 0 / +0.040\\
 & DOS-PUSH-ACK-FLOOD-PORT-80 & -- & 12 / 0 / +0.042 & 162 / 0 / +0.041\\
 & DOS-RST-FIN-FLOOD-PORT-1883 & -- & -- & --\\
 & DOS-RST-FIN-FLOOD-PORT-80 & -- & -- & 51 / 0 / +0.048\\
 & DOS-SLOWLORIS-PORT-1883 & 1,493 / 0 / +0.000 & -- & 187 / 0 / +0.050\\
 & DOS-SLOWLORIS-PORT-554 & 319 / 0 / +0.001 & 15 / 0 / +0.084 & 201 / 0 / +0.046\\
 & DOS-SLOWLORIS-PORT-80 & 438 / 0 / +0.000 & -- & 230 / 0 / +0.048\\
 & DOS-SLOWLORIS-PORT-8000 & 306 / 0 / +0.000 & -- & 192 / 0 / +0.051\\
 & DOS-SYN-FLOOD-PORT-1883 & 5,547 / 0 / +0.199 & -- & --\\
 & DOS-SYN-FLOOD-PORT-22 & 75,891 / 0 / +0.000 & -- & --\\
 & DOS-SYN-FLOOD-PORT-23 & 47,866 / 0 / +0.045 & -- & 34 / 0 / +0.035\\
 & DOS-SYN-FLOOD-PORT-443 & 50,925 / 0 / +0.101 & -- & --\\
 & DOS-SYN-FLOOD-PORT-554 & -- & -- & 13 / 0 / +0.172\\
 & DOS-SYN-FLOOD-PORT-557 & 53,486 / 0 / +0.103 & -- & 38 / 0 / +0.053\\
 & DOS-SYN-FLOOD-PORT-80 & 284 / 48 / +0.044 & -- & --\\
 & DOS-SYNONYMOUSIP-FLOOD-PORT-1883 & 113,644 / 0 / +0.000 & -- & 35 / 0 / +0.032\\
 & DOS-SYNONYMOUSIP-FLOOD-PORT-80 & -- & -- & 55 / 0 / +0.035\\
 & DOS-TCP-FLOOD-PORT-1883 & -- & -- & --\\
 & DOS-TCP-FLOOD-PORT-22 & -- & -- & --\\
 & DOS-TCP-FLOOD-PORT-23 & -- & -- & 42 / 0 / +0.021\\
 & DOS-TCP-FLOOD-PORT-443 & -- & -- & 49 / 0 / +0.037\\
 & DOS-TCP-FLOOD-PORT-554 & -- & -- & 43 / 0 / +0.014\\
 & DOS-TCP-FLOOD-PORT-80 & -- & -- & 43 / 0 / +0.049\\
 & DOS-UDP-FLOOD & -- & -- & --\\
 & DOS-UDP-FRAG-FLOOD & -- & -- & --\\
 & MALWARE-MIRAI-SYN-FLOOD & 13,794 / 0 / +0.000 & 435 / 0 / +0.025 & 1,243 / 0 / +0.036\\
 & MALWARE-MIRAI-UDP-FLOOD & 4,160 / 0 / +0.007 & 316 / 0 / +0.025 & 1,010 / 0 / +0.036\\
 & MITM-ARP-SPOOFING & -- & -- & 444 / 0 / +0.031\\
 & MITM-IMPERSONATION & 11 / 0 / +0.000 & -- & 248 / 0 / +0.032\\
 & MITM-IP-SPOOFING & -- & -- & --\\
 & RECON-HOST-DISC-ARP-PING & 5,905 / 0 / +0.008 & -- & 239 / 0 / +0.034\\
 & RECON-HOST-DISC-TCP-ACK-PING & 3,804 / 0 / +0.012 & -- & 232 / 0 / +0.025\\
 & RECON-HOST-DISC-TCP-SYN-PING & 110,991 / 0 / +0.000 & 111 / 0 / +0.026 & 304 / 0 / +0.000\\
 & RECON-HOST-DISC-TCP-SYN-STEALTH & 6,605 / 0 / +0.006 & -- & 203 / 0 / +0.036\\
 & RECON-HOST-DISC-UDP-PING & 1,575 / 0 / +0.015 & -- & 220 / 0 / +0.037\\
 & RECON-OS-SCAN & 2,815 / 0 / +0.010 & -- & 206 / 0 / +0.042\\
 & RECON-PING-SWEEP & -- & -- & 312 / 0 / +0.021\\
 & RECON-PORT-SCAN & 6,365 / 0 / +0.009 & 18 / 0 / +0.025 & 245 / 0 / +0.032\\
 & RECON-VULN-SCAN & 7,142 / 0 / +0.003 & 10 / 0 / +0.025 & 246 / 0 / +0.039\\
 & WEB-BACKDOOR-UPLOAD & 475 / 0 / +0.000 & 53 / 0 / +0.028 & 759 / 0 / +0.036\\
 & WEB-COMMAND-INJECTION & 511 / 0 / +0.000 & 1,862 / 0 / +0.024 & 3,693 / 0 / +0.032\\
 & WEB-SQL-INJECTION & 697 / 0 / +0.000 & 83 / 31 / +0.025 & 1,401 / 0 / +0.030\\
 & WEB-SQL-INJECTION-BLIND & 3,980 / 0 / +0.000 & -- & 527 / 0 / +0.031\\
 & WEB-XSS & 6,170 / 0 / +0.000 & -- & 714 / 0 / +0.040\\
\end{longtable}}

\section{Validation details}\label{sec:valdetails}
This note gives the details behind the checks of the capture contents in Section~\ref{sec:capturecontents}.

\subsection{Offset between the two directions of the tap}
\emph{An offset between the two directions of the tap.} Matching TCP SYNs to the SYN-ACK or reset of the same connection, DNS queries to their responses and ARP requests to their replies shows that frames from one side of the tap are time-stamped with a near-constant offset against frames from the other side (Supplementary Table~\ref{tab:tapoffset}). In the two complete CICIoMT2024 scan files the offset is $-0.29$\,s with an interquartile range of a few milliseconds over the whole recording, so it is a clock offset between the two sides, not a variable path delay; exchanges started on the late side appear reversed (the reply time-stamped first: 98\% of the handshakes of the median CICIoMT2024 capture), and exchanges started on the early side appear about 0.3\,s slower than they are (a device's ARP request to the gateway is answered after $+0.29$\,s, its DNS queries after $+0.30$ to $+0.36$\,s, and an MQTT PINGRESP precedes the PINGREQ of a 60-s keep-alive). Size and sign differ between captures, in CICIoT2023 and CICIoMT2024: in CICIoMT2024 from $-0.34$\,s (the MQTT DDoS floods, the scans) to $+0.36$\,s (the DDoS-SYN flood), with no offset in the MQTT DoS connect flood; in CICIoT2023 by $-0.16$ to $+0.16$\,s, with DNS answered first in 92--100\% of the pairs of seven captures and in at most 84\% of the others (none in nine) (and ARP replies first in 70--96\% of the pairs of 19 captures, including the benign capture, and in all pairs of Mirai-udpplain). Benign exchanges between ordinary devices and the gateway are affected as well, so the effect belongs to the capture, not to the attacks; it is what a capture that merges the two directions of a tap recorded with two clocks produces, as CICIoT2023 was recorded by two monitoring computers (Section~\ref{sec:methods}). Because it differs between captures, it can stand in for the capture and so for its class (below). It has four consequences, each handled by the extractor. (a) A direction taken from the first packet of a record would often make the record's source the target: taking the direction from the flow's initiator instead (checked on one segment of every capture) changes the source of 0.9\% of the CICIoT2023 and 26\% of the CICIoMT2024 records (84--97\% in the CICIoMT2024 OS, port and vulnerability scans, 86\% in its DoS-SYN capture), and changes no label. The release therefore takes the direction from the flow's initiator by protocol rules (TCP SYN, ARP requester, ICMP request, DNS querier, DHCP client, service port; Supplementary Note~\ref{sec:v12}). (b) Identity references match a reply to an earlier request (ARP and DNS, within 3--5\,s), so with a strict check a reply time-stamped before its request counts as unsolicited or unmatched; in a CICIoT2023 benign-capture piece this would make 17\% of the benign ARP-reply records unsolicited. The release keeps the strict checks and adds checks that tolerate the offset (\ft{id_arp_unsolicited_tol}, \ft{id_dns_unmatched_tol}). (c) Durations, inter-arrival times and rates of every two-sided record carry the capture's offset (up to about 0.4\,s in CICIoMT2024 and 0.16\,s in CICIoT2023); the release computes timing per direction and puts the timing across the two directions into a group of its own (\ft{xdir_timing}, tag \ft{offset_sensitive}), so a study can leave it out. (d) Because the offset differs between captures, order and timing features can tell captures, and so classes, apart: the MQTT DoS connect flood has no offset and the MQTT DDoS connect flood $-0.34$\,s, and although their MQTT content is the same, their attack records differ in handshake and mid-stream shares and in median duration; a model can therefore separate such sibling classes by the capture's offset, and results on them should be checked without the \ft{xdir_timing} group. The side of the tap is not recorded in the files, but it can be recovered: a frame is captured only when it crosses the tap, so every unicast frame goes from a host on one side to a host on the other, and the side of every MAC follows from 2-colouring the graph of unicast MAC pairs (checked against the sign of the request/response pairs above). The release records the side counts of every record in its key file and does not shift time stamps.

\begin{table*}[!t]\centering\scriptsize
\caption{What the source PCAPs contain (one segment of 20\,MB of every capture; CIC IIoT 2025: of the first recording of every capture). Decoder comparison: decoded field values of the parser of release 1.1 and of the release parser that differ from dpkt, summed over the fields (a frame can count several times); in parentheses, those outside IPv6, truncated and short frames, whose fields the release decodes from the wire by design (Section~\ref{sec:decoding}). CIC IIoT 2025: the release parser of its extraction; $^{a}$frames counted differently at the segments' cut ends, no field value differs. Timestamp order: TCP SYNs matched to the SYN-ACK or reset of the same connection within 2\,s, DNS queries to their answers and ARP requests to their replies, in captures with at least 50 such pairs (per capture in Table~\ref{tab:tapoffset}); $^{b}$CIC IIoT 2025: the TCP answers first are in SYN floods (up to 49\%), in which many SYNs to the same port make the nearest-reply matching ambiguous; the DNS answers first are in one capture (SQL injection, 31\% of 83 pairs), by a median of 1.6\,ms; no other capture has an answer first.}\label{tab:capture}
\setlength{\tabcolsep}{3pt}
\resizebox{\textwidth}{!}{\begin{tabular}{p{4.2cm}lll}\toprule
 & CICIoT2023 & CICIoMT2024 & CIC IIoT 2025\\\midrule
Captures / frames read & 34 / 3,930,874 & 19 / 3,352,096 & 84 / 10,553,439\\
Format, link type, time stamps & pcap, Ethernet, $\mu$s & pcapng, Ethernet, $\mu$s & pcapng (78; ns) and pcap (6; $\mu$s), Ethernet\\
Interfaces per file & 1 (no offset) & 1 (no offset) & 1 (no offset)\\
IPv4 / ARP / IPv6 / LLC (\% of frames) & 98.51 / 1.07 / 0.19 / 0.19 & 99.57 / 0.39 / 0.04 / 0.00 & 98.00 / 1.51 / 0.03 / 0.00\\
802.1Q-tagged (\%) & 0.00 & 0.00 & 0.00\\
Frames $>$1,514\,B (\%) & 0.62 (max 33,694) & 0.00 (max 128) & 0.28 (max 7,306)\\
Truncated frames (\%) & 0.00 & 8.73 (all frames $\le$128\,B) & 0.00\\
Non-first IPv4 fragments & 32,726 & 0 & 67,669\\
Byte-identical frames within 1\,ms & 20,598 & 31,794 & 69,463\\
Decoded field values that differ from dpkt: earlier parser / release parser (outside IPv6, truncated and short frames) & 4,079,544 / 91,399 (14,852) & 3,352,552 / 599,800 (15) & 10,877,331 / 3$^{a}$\\
TCP handshakes with the reply first (\%; median and range over captures) & 3 (0--93) of 26 & 98 (0--100) of 9 & 0 (0--49)$^{b}$ of 49\\
DNS answers first (\%; median and range) & 51 (0--100) of 26 & 6 (0--99) of 4 & 0 (0--31)$^{b}$ of 7\\
ARP replies first (\%; median and range) & 79 (1--96) of 24 & 18 (2--52) of 6 & 0 (0--0) of 39\\
Median lead of TCP replies first (s) & 0.05 & 0.32 & 0.87$^{b}$\\
\bottomrule\end{tabular}}\end{table*}

\subsection{Capture contents}
\emph{What the files contain.} Every CICIoT2023 file is a pcap and every CICIoMT2024 file a pcapng with one section and one interface (no timestamp offset), all with Ethernet link type and microsecond time stamps, monotonic within every segment up to steps back of tens of microseconds (556 steps of at most 56\,$\mu$s in two complete CICIoMT2024 scan files, which the extractor's chunk sort absorbs; together with an interface snap length of 262,144 bytes and frames cut to 128 bytes, they point to captures merged from taps and truncated afterwards) (Table~\ref{tab:capture}). 98.5\% (CICIoT2023) and 99.6\% (CICIoMT2024) of the frames are IPv4 and 1.1\% and 0.4\% ARP; IPv6 (0.19\% and 0.04\%) and IEEE~802.3/LLC frames (0.19\% and less than 0.01\%) are keyed by their MAC pair, so all IPv6 traffic between two hosts in a second forms one record. 0.62\% of the CICIoT2023 frames are larger than an Ethernet frame (up to 33,694 bytes). A passive monitor sends nothing, so these are not segmentation-offload frames but receive coalescing (GRO/LRO) on the monitoring NIC, which merged consecutive wire segments of one TCP stream; packet counts and lengths are those of the captured frames, not of the wire. Their share differs between captures (0 to 9.4\% of the frames; 9.4\% in DoS-HTTP against 2.2\% in DDoS-HTTP), so the packet-count and per-packet-length features of such sibling classes differ partly by capture. The records carry the estimated number of wire segments (\ft{pkts_wire}, payload divided by a 1,448-byte MSS) and keeps the super-frame share of every record in the key file. Fragmented datagrams are not reassembled; the non-first fragments join their datagram's flow through the IP identification field. Retransmitted TCP segments are counted as captured. 2.5\% and 0.5\% of the frames go to multicast or broadcast MAC addresses; their group address becomes the record's target. Byte-identical frames within 1\,ms make up 0.5\% and 0.9\% of the frames, and within 1\,s 0.7\% and 1.7\% (27,504 and 55,972 frames), almost all in the fragmentation floods (about 48\% of their frames) and the MQTT floods (up to 22\%), whose tools resend identical packets; in the benign captures they are 81 of 31,381 and 161 of 185,278 frames within 1\,s. Two monitors merged with an offset of up to 0.36\,s would produce copies about one offset apart; the 1-s window covers that, and its benign counts show that the files do not hold a second copy of the traffic. In the CICIoMT2024 mirror every frame is cut to its first 128 bytes (8.7\% of the frames are longer and truncated); lengths are taken from the frame's original length and the IP total length, so the length features are those of the wire, but the byte, payload-content and application features of CICIoMT2024 see at most 128 bytes per frame, and application fields beyond them are not seen. The CICIoT2023 files are not truncated.

\ifdefined\SkipProvenance\else

\fi

\FloatBarrier
\providecommand{\DSRefDefects}{Supplementary Note~\ref{sec:defects}}\providecommand{\DSRefBenchmark}{Section~\ref{sec:benchmark}}\providecommand{\DSRefRepresentation}{Table~\ref{tab:representation}}
\section{Datasheet}\label{app:datasheet}
\small
\paragraph*{Motivation} \emph{Purpose.} To provide rule-derived reference-labelled, leakage-controlled flow records of CICIoT2023, CICIoMT2024 and CIC IIoT 2025 covering all packets within the selected extraction ranges, with features that describe the traffic's behaviour, so that IoT, IoMT and IIoT intrusion detectors can be trained and evaluated on what the traffic does rather than on file names and recording artefacts (\DSRefDefects). \emph{Creators and funding.} Hassan N. Noura (Institut FEMTO-ST, CNRS UMR 6174, Universit\'e Marie et Louis Pasteur, Belfort, France) and Ola Salman (DeepVu, California, USA); no specific grant from any funding agency. The source captures were created by the Canadian Institute for Cybersecurity (CIC)~\cite{neto2023ciciot,dadkhah2024ciciomt,firouzi2025datasense}; the release is a third-party derivative, not produced or endorsed by CIC or the University of New Brunswick.

\paragraph*{Composition} \emph{Instances.} Flow records (one-second slices of bidirectional flows) and window records (10 consecutive packets of the whole network, published feature definition), each tied to a capture and PCAP piece. \emph{Counts.} \VXIIIRecordsIoT{} CICIoT2023, \VXIIIRecordsIoMT{} CICIoMT2024 and \VXIIIRecordsIIoT{} CIC IIoT 2025 flow records released, and \VXIIIWindowsIoT{}, \VXIIIWindowsIoMT{} and \VXIIIWindowsIIoT{} window records (Table~\ref{tab:v13extraction}). \emph{Sample or complete.} All packets within the selected extraction ranges were processed (all captures of CICIoT2023, the Wi-Fi and MQTT training captures of CICIoMT2024, the CIC IIoT 2025 recordings listed in its plans, one of them read to 60\%); all benign and attacker-background records and the records of the attacks that are not sampled are released, the attack records of the flood captures as a uniform sample per analysed span, minute and behavioural label, and in CIC IIoT 2025 a second uniform sample per DoS and DDoS label, with a weight whose sums equal the produced counts exactly after the first stage and estimate them after the second (Section~\ref{sec:records}); the sampling frame gives the produced and kept records. \emph{Content of an instance.} 209 model-input features, analysis features, identification, reference-label and sampling columns (Table~\ref{tab:v13labels}, Supplementary Note~\ref{app:features}). The records contain no raw packets, payloads, addresses, ports or timestamps (\ft{svc} holds a port-derived service class). \emph{Labels.} Corrected label, behavioural DoS/DDoS label, original capture label, the rule behind every attack label, attacker-involvement and attacker-background flags, attacker counts. \emph{Missing values.} Undefined ratios are empty (NaN), never zero. \emph{Splits.} Fixed train/test/gap assignment in time, in the \ft{split} column. \emph{Errors and noise.} Labels are rule-based; every attack record names its rule (\ft{label_rule}), Section~\ref{sec:labelchecks} gives the checks and the known residual errors. \emph{External resources.} The source PCAPs remain hosted by their public mirrors and by CIC. \emph{Confidential or personal data.} No independent audit of the captures or the records for personal data was made. The records hold no payloads, addresses, ports or timestamps, and the key files that link records to addresses and times are not released; but \ft{record_id} names the first frame of every record in the public capture, so every record is linkable to the public packets, and some features (TCP/IP stack, MQTT telemetry, sender fingerprints) can tell the devices of a testbed apart. The source articles describe the testbeds as laboratory devices without users; the release does not claim anonymity. \emph{Legal, reputational and dual-use risk.} Class names include malware families; no vendor is assessed. The release holds features, not attack tooling or replayable traffic.

\paragraph*{Collection process} The traffic was recorded by CIC on laboratory testbeds (CICIoT2023: 105 IoT devices; CICIoMT2024: 40 IoMT devices, 25 physical and 15 simulated; CIC IIoT 2025: an industrial-IoT network with sensors, an MQTT broker and controllers) while dedicated attacking machines executed scripted attacks; no clinical protocols are present (Section~\ref{sec:methods}). The captures were obtained from public mirrors and the official raw files and processed in October and November 2026. No new traffic was recorded and no human subjects were involved in their processing, so no ethics review applied to it; whether the source recordings underwent ethics review is not documented in the source papers.

\paragraph*{Preprocessing and labelling} \emph{Who labelled.} The labels are computed by the released rules (no manual labelling); the rules were designed by the authors. Extraction of every packet as one stream per capture, flow construction, context features, labelling in two passes, behavioural DoS/DDoS labels, flood sampling and the split are described in Section~\ref{sec:methods}. The raw captures are not modified; the extraction code is available as stated in Section~\ref{sec:code}.

\paragraph*{Uses} \emph{Intended.} Training and evaluating flow-based IoT, IoMT and IIoT intrusion detectors on the fixed splits; studying label noise and representation (both labels and the published window representation are kept); cross-testbed transfer; the five benchmark tasks of \DSRefBenchmark. \\
\emph{Previous uses.} None published yet. \\
\emph{Not recommended.} Random re-splitting of records (it lets near-duplicate records of one recording cross the split; \DSRefRepresentation); using the analysis features or any reference-label, sampling or key column as model inputs; treating the attacker background as benign without checking it; inferring the prevalence of attacks in real networks from the class frequencies, which reflect the recording design and the flood sampling; claims about performance in deployed networks (laboratory traffic, layer-2 sensor, dedicated attackers; Usage Notes); using results on these data as evidence of the clinical safety or effectiveness of a detector, or as cybersecurity evidence for medical-device regulatory submissions or hospital procurement, without validation on traffic of the target clinical environment. \emph{Risks.} A detector tuned on these records may look better than it is in a real network (closed device set, scripted attacks); report false alarms per hour, not only per record.

\paragraph*{Distribution} Gzip-compressed CSV files per capture piece with a manifest, SHA-256 checksums and a README per dataset (Table~\ref{tab:v13files}). CIC's dataset pages allow its datasets to be redistributed, republished and mirrored on condition that any use or redistribution cites the dataset and its paper (Section~\ref{sec:methods}); users of this release must cite~\cite{neto2023ciciot,dadkhah2024ciciomt,firouzi2025datasense} and this descriptor. The release is deposited in Zenodo as one zip file per dataset (with the sampling frame and the dropped records of CIC IIoT 2025 in two further zips), without the key files, with a README, the column roles (\ft{features_v13.json}) and checksums (\url{https://doi.org/10.5281/zenodo.24382005}; DOI 10.5281/zenodo.24382005, published 2 December 2026, open access~\cite{noura2026prismdata}). Name and version: IoT-PRISM, release 1.3. Licence: Creative Commons Attribution 4.0 International (CC BY 4.0) for the released records and files; the source captures stay under CIC's terms.

\paragraph*{Maintenance} \emph{Maintainer and contact.} Hassan N. Noura (\texttt{hassan.noura@umlp.fr}). \emph{Errata and updates.} Errors can be reported to the maintainer; confirmed errors are listed in the README of the Zenodo record and corrected in a new release with a changelog; because every record keeps its \ft{record_id}, corrections can be joined to the released records (Section~\ref{sec:versions}). \emph{Retention and hosting.} Zenodo (CERN), with a DOI per version; Zenodo keeps published records and their files for the lifetime of the repository, and older versions remain available under their own DOIs. Extensions (new captures, features or rules) should be released as separately named derivatives that cite this release.
\normalsize

\section*{Use of generative AI}
During the preparation of this work the authors used Claude (Anthropic) to judge the audit cards of sampled records (Section~\ref{sec:labelaudit}) and to assist with language correction. After using this tool, the authors reviewed and edited the content as needed and take full responsibility for the content.

\end{document}